\documentclass[11pt]{article}

\usepackage[english]{babel}
\usepackage[T1]{fontenc}

\usepackage[
    letterpaper,
    top=3cm,
    bottom=3cm,
    left=2cm,
    right=2cm,
    marginparwidth=2cm
]{geometry}

\usepackage{amsmath}
\usepackage{amsfonts}
\usepackage{amssymb}
\usepackage{amsthm}
\usepackage{graphicx}
\usepackage{calc}
\usepackage{accents}
\usepackage{comment}
\usepackage{slashed}
\usepackage[colorinlistoftodos]{todonotes}
\usepackage{thmtools}
\usepackage{thm-restate}
\usepackage{float}
\usepackage{afterpage}
\usepackage{tikzfill}
\usepackage{lipsum}
\usepackage[justification=centering]{caption}
\usepackage{subcaption}
\usepackage{titling}
\usepackage[
    colorlinks=true,
    hypertexnames=false,
    allcolors=black
]{hyperref}

\allowdisplaybreaks

\newtheorem{lemma}{Lemma}[section]
\newtheorem{theorem}{Theorem}[section]
\newtheorem*{theorem*}{Theorem}

\newtheorem{definition}{Definition}[section]
\newtheorem{remark}{Remark}[section]

\newtheorem{proposition}{Proposition}[section]
\newtheorem*{proposition*}{Proposition}

\usepackage[nameinlink]{cleveref}
\crefname{theorem}{theorem}{theorems}
\Crefname{theorem}{Theorem}{Theorems}

\crefname{lemma}{lemma}{lemmas}
\Crefname{lemma}{Lemma}{Lemmas}

\crefname{definition}{definition}{definitions}
\Crefname{definition}{Definition}{Definitions}

\crefname{remark}{remark}{remarks}
\Crefname{remark}{Remark}{Remarks}

\crefname{corollary}{corollary}{corollaries}
\Crefname{corollary}{Corollary}{Corollaries}

\crefname{proposition}{proposition}{propositions}
\Crefname{proposition}{Proposition}{Propositions}

\crefname{assumption}{assumption}{assumptions}
\Crefname{assumption}{Assumption}{Assumptions}

\numberwithin{equation}{section}

\title{On critical collapse in the $(2+1)$-dimensional \\ Einstein-scalar field system}
\author{%
  Serban~Cicortas\thanks{\href{mailto:serbancicortas@nyu.edu}{serbancicortas@nyu.edu}}\kern0.45em\textsuperscript{1}
  and Igor~Rodnianski\thanks{\href{mailto:irod@math.princeton.edu}{irod@math.princeton.edu}}\kern0.45em\textsuperscript{2}\\[0.65em]
  \small\textsuperscript{1}Courant Institute of Mathematical Sciences,\\
  \small 251 Mercer Street, New York, NY 10012\\[0.35em]
  \small\textsuperscript{2}Department of Mathematics, Princeton University,\\
  \small Fine Hall, Washington Road, Princeton, NJ 08544%
}

\begin{document}

\maketitle

\vspace{-2em}

\begin{abstract}    
    We give the first rigorous proof that locally naked singularities can arise in critical collapse, in agreement with numerical relativity predictions. More precisely, we consider the circularly symmetric Einstein-scalar field system in $2+1$ dimensions with a negative cosmological constant. We show that locally naked singularities arise on the threshold of non-collapse and trapped surface formation, by constructing one-parameter families of solutions that interpolate between the two regimes. Additionally, these are the first examples of locally naked singularity spacetimes with regular initial data in the Einstein-scalar field model.
\end{abstract}

\setcounter{tocdepth}{2}
\tableofcontents

\section{Introduction}\label{introduction section}

In general relativity, the phenomenon of \textit{critical collapse} arises at the threshold between two regimes in the dynamics of the Einstein equations: non-collapse and black hole formation. One way to study this phenomenon is by constructing 1-parameter families of solutions that interpolate between the two~regimes. 

A particularly important model for gravity is the Einstein-scalar field system. In $3+1$ dimensions, it represents the simplest model which admits nontrivial dynamics in spherical symmetry \cite{Chr71, ChrBH, BV}. Similarly, the most elementary nontrivial model in $2+1$ dimensions is the circularly symmetric Einstein-scalar field system with a negative cosmological constant $\Lambda<0$ \cite{Pretorius, jalmuzna, WCC2}. $2+1$ gravity with a negative cosmological constant has been a popular testing model in high energy physics, see \cite{BTZsurvey} and the references therein. The model admits both a non-collapsing solution -- the pure AdS space-time -- and a 1-parameter family of black hole solutions -- the BTZ space-times \cite{Banados:1992wn}. Both of these solutions are described by the metric (and a vanishing scalar field):
$$
 g= -\left(1-M - \Lambda{r^2}\right) dt^2 + \left(1-M -\Lambda{r^2}\right)^{-1} dr^2 + r^2 d\theta^2.
$$
with AdS corresponding to $M=0$ and the BTZ black holes to $M>1$.

For these models, the equations take the following form: 
\begin{equation}\label{Einstein equations}
    \begin{cases}
        Ric_{\mu\nu}-\frac{1}{2}Rg_{\mu\nu}+\Lambda g_{\mu\nu}=\nabla_{\mu}\phi\nabla_{\nu}\phi-\frac{1}{2}g_{\mu\nu}|\nabla\phi|^2,\\
        \square_{g}\phi=0,
    \end{cases}
\end{equation}
with the understanding that we set $\Lambda=0$ for spherically symmetric solutions in $3+1$ dimensions and $\Lambda<0$ for circularly symmetric solutions in $2+1$ dimensions.

Based on their global behavior, the solutions of \eqref{Einstein equations} that arise as the maximal development of regular initial data can be classified as: non-collapsing spacetimes, black hole spacetimes, or naked singularity spacetimes. We refer the reader to \cite{kommemi,WCC2} for a detailed description of the global properties of these solutions. The Penrose diagrams in \Cref{fig:global-outcomes} illustrate the three possible outcomes in global dynamics in $2+1$ dimensions.

\stepcounter{footnote}
\edef\globaloutcomesnotenumber{\number\value{footnote}}
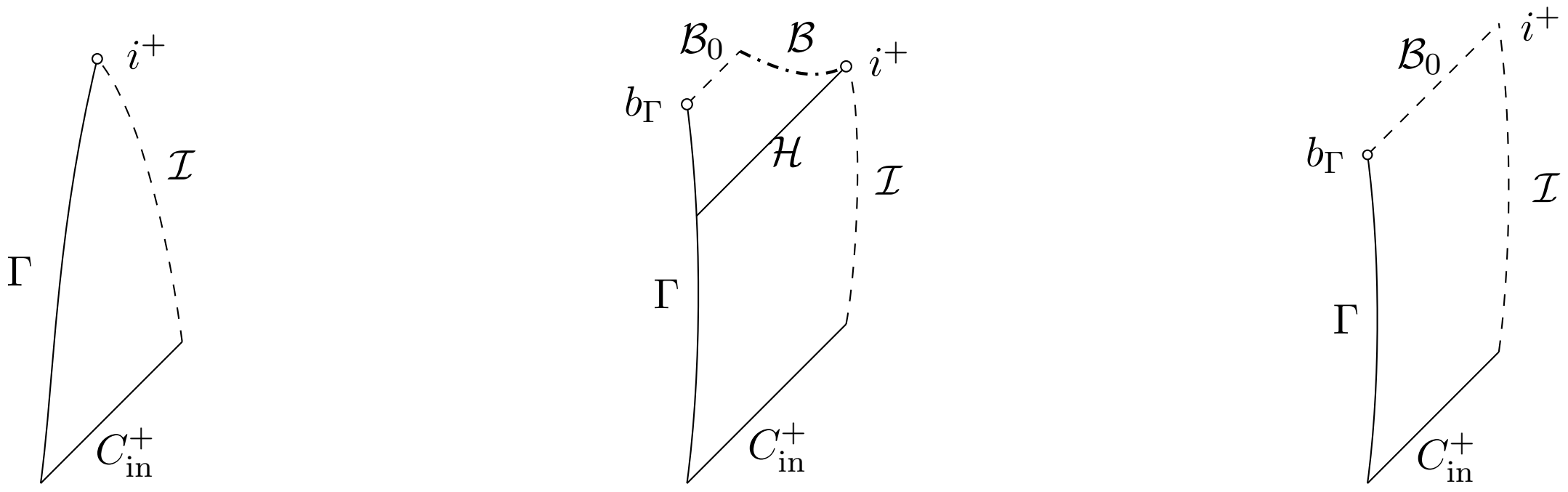
\begin{figure}[!ht]
\begin{minipage}{\linewidth}
\centering
\captionsetup{singlelinecheck=false}
\makebox[.31\linewidth][c]{%
\begin{tikzpicture}[baseline=(origin),scale=0.644]
    \coordinate (origin) at (0,-2);

    \draw (0,-2) .. controls (0.2,-0.5) and (0.2,1.5) .. (0.8,4);
    \draw[dashed] (2,0) .. controls (1.8,1.5) and (1.4,3.3) .. (0.8,4); 
    \draw (0,-2) -- (2,0);

    \filldraw[color=black, fill=white] (0.8,4) circle (2pt);

    \draw (1.6,2.5) node[anchor=west] {$\mathcal{I}$};
    \draw (0.1,1)   node[anchor=east] {$\Gamma$};
    \draw (1,4.1)   node[anchor=west] {$i^+$};
    \draw (1.2,-1)  node[anchor=north] {$C_{\mathrm{in}}^+$};
\end{tikzpicture}%
}\hfill%
\makebox[.31\linewidth][c]{%
\begin{tikzpicture}[baseline=(origin),scale=0.69]
    \coordinate (origin) at (0,-2);

    \draw (0,-2) .. controls (0.2,-0.5) and (0.2,1.5) .. (0,3);
    \draw[dashed] (0,3) -- (0.7,3.7);
    \draw[thick, dashdotted] (0.7,3.7) .. controls (1.3,3.4) and (1.7,3.3) .. (2.1,3.5);
    \draw[dashed] (2.1,0.1) .. controls (2.3,1.2) and (2.3,3.3) .. (2.1,3.5); 
    \draw (0,-2) -- (2.1,0.1);
    \draw (0.125,1.525) -- (2.1,3.5);

    \filldraw[color=black, fill=white] (0,3) circle (2pt);
    \filldraw[color=black, fill=white] (2.1,3.5) circle (2pt);

    \draw (2.2,3.6) node[anchor=west] {$i^+$};
    \draw (2.3,2)   node[anchor=west] {$\mathcal{I}$};
    \draw (0.1,0.5) node[anchor=east] {$\Gamma$};
    \draw (-0.1,3)  node[anchor=east] {$b_{\Gamma}$};
    \draw (1.2,-1)  node[anchor=north] {$C_{\mathrm{in}}^+$};
    \draw (0.2,3.4) node[anchor=south] {$\mathcal{B}_0$};
    \draw (1.5,3.5) node[anchor=south] {$\mathcal{B}$};
    \draw (1.3,2)   node[anchor=south] {$\mathcal{H}$};
\end{tikzpicture}%
}\hfill%
\makebox[.31\linewidth][c]{%
\begin{tikzpicture}[baseline=(origin),scale=0.598]
    \coordinate (origin) at (0,-2);

    \draw (0,-2) .. controls (0.2,-0.5) and (0.2,1.5) .. (0,3);
    \draw[dashed] (0,3) -- (2,5);
    \draw[dashed] (2,0) .. controls (2.2,1.5) and (2.2,3.5) .. (2,5); 
    \draw (0,-2) -- (2,0);

    \filldraw[color=black, fill=white] (0,3) circle (2pt);

    \draw (2.3,2.5) node[anchor=west] {$\mathcal{I}$};
    \draw (0.1,0.5) node[anchor=east] {$\Gamma$};
    \draw (-0.1,3)  node[anchor=east] {$b_{\Gamma}$};
    \draw (1.2,-1)  node[anchor=north] {$C_{\mathrm{in}}^+$};
    \draw (2.1,5)   node[anchor=west] {$i^+$};
    \draw (0.8,4)   node[anchor=south] {$\mathcal{B}_0$};
\end{tikzpicture}%
}
\caption[Penrose diagram of a non-collapsing spacetime (left), a black hole spacetime (middle), a naked singularity spacetime (right).]{Penrose diagrams of a non-collapsing spacetime (left),\\
a black hole spacetime\protect\hyperlink{note:global-outcomes}{\textsuperscript{\globaloutcomesnotenumber}} (middle), and a~naked singularity spacetime (right).}
\label{fig:global-outcomes}
\end{minipage}
\end{figure}
\newcommand{\globaloutcomesfootnote}{%
  \ifnum\getpagerefnumber{fig:global-outcomes}>\value{page}\relax
    \afterpage{\globaloutcomesfootnote}%
  \else
    \footnotetext[\globaloutcomesnotenumber]{\hypertarget{note:global-outcomes}{}We note that for the black hole spacetime illustrated, the null piece $\mathcal{B}_0$ of the singular boundary is nonempty. This piece can also be empty, in which case the singular boundary would be spacelike-only. See \cite{WCC2} for more details on this case.}%
  \fi}
\globaloutcomesfootnote

Until now, our understanding of the critical collapse phenomenon for the Einstein-scalar field system has been restricted to numerical results, see the pioneering work \cite{Cho93} in $3+1$ dimensions, \cite{Pretorius,jalmuzna} for the $(2+1)$-dimensional setting, and \cite{Gundlach2007} for a survey of the problem. These numerical relativity works predict that the threshold of non-collapse and black hole formation consists of naked singularities. More precisely, they construct several one-parameter families of initial data that interpolate between non-collapse and black hole formation. As the initial data parameter is tuned towards the threshold, the numerical evolution approaches a naked singularity spacetime.

From a mathematical perspective, for the Einstein-scalar field models introduced above, we have a good understanding of non-collapsing spacetimes (see \cite{BV, LukOhdisp,LukOhYangdisp, LukOhstab,WCC2}) and of black hole formation (see \cite{ChrBH, Dafermos_trapped,WCC2}). Additionally, examples of naked singularity spacetimes have been constructed by Christodoulou in $3+1$ dimensions \cite{C94}. Moreover, for both models considered, any putative naked singularity has been shown to be unstable to black hole formation in $3+1$ dimensions \cite{ChrWCC} and in $2+1$ dimensions \cite{WCC2}. These instability results established \textit{weak cosmic censorship} for the two models, and will be discussed further in \Cref{idea section}. We point out that none of the naked singularity examples that have been previously rigorously constructed are believed to be on the threshold between non-collapse and black hole formation, so the above results leave open the question of whether naked singularities can indeed arise in critical collapse, as suggested by the numerical works.

The question of critical collapse can also be studied locally. In the current paper, we are concerned with solutions of \eqref{Einstein equations} that represent the maximal development of regular initial data in a bounded domain. We can classify all such solutions as: non-collapsing spacetimes, spacetimes containing trapped surfaces, or locally naked singularity spacetimes, which are defined by the fact that they form a singularity $b_{\Gamma},$ they have $\mathcal{B}_0\neq\emptyset,$ but do not contain any trapped surfaces. We illustrate these possibilities in the Penrose diagrams in \Cref{fig:local-outcomes}.

\stepcounter{footnote}
\edef\localOutcomesNoteNumber{\number\value{footnote}}
\begin{figure}[H]
  \centering
  \tikzset{local outcome/.style={
    baseline=(G0),scale=0.552,line width=0.4pt,line cap=round,line join=round,
    every node/.style={inner sep=2pt,outer sep=0pt}
  }}

  \begin{subfigure}[t]{0.25\textwidth}
    \centering
    \begin{tikzpicture}[local outcome]
      \path[use as bounding box] (-1.00,-2.10) rectangle (4.00,5.40);
      \coordinate (G0) at (0,-2);
      \coordinate (Gtop) at (0,5);
      \coordinate (Outer) at (3.5,1.5);

      \draw (G0) .. controls (0.20,0.333333) and (0.20,2.666667) .. (Gtop);
      \draw (G0) -- (Outer) -- (Gtop);

      \node[anchor=east] at (-0.14,0.55) {$\Gamma$};
      \node[anchor=north west] at (1.45,-0.70) {$C_{\mathrm{in}}^+$};
    \end{tikzpicture}
  \end{subfigure}
  \hspace{0.02\textwidth}
  \begin{subfigure}[t]{0.25\textwidth}
    \centering
    \begin{tikzpicture}[local outcome]
      \path[use as bounding box] (-1.00,-2.10) rectangle (4.00,5.40);
      \coordinate (G0) at (0,-2);
      \coordinate (bG) at (0,3);
      \coordinate (Outer) at (3.5,1.5);
      \coordinate (Bend) at (1.56,3.44);
      \coordinate (Join) at (0.56,3.56);

      \draw (G0) .. controls (0.2,-0.5) and (0.2,1.5) .. (bG);
      \draw (G0) -- (Outer) -- (Bend);
      \draw[dashed] (bG) -- (Join);
      \draw[thick,dashdotted] (Join) .. controls (0.88,3.50) and (1.23,3.46) .. (Bend);
      \filldraw[draw=black,fill=white] (bG) circle[radius=2pt];

      \node[anchor=east] at (-0.14,0.55) {$\Gamma$};
      \node[anchor=east] at (-0.14,3.08) {$b_{\Gamma}$};
      \node[anchor=south east] at (0.40,3.47) {$\mathcal B_0$};
      \node[anchor=south] at (1.20,3.57) {$\mathcal B$};
      \node[anchor=north west] at (1.45,-0.70) {$C_{\mathrm{in}}^+$};
    \end{tikzpicture}
  \end{subfigure}
  \hspace{0.02\textwidth}
  \begin{subfigure}[t]{0.25\textwidth}
    \centering
    \begin{tikzpicture}[local outcome]
      \path[use as bounding box] (-1.00,-2.10) rectangle (4.00,5.40);
      \coordinate (G0) at (0,-2);
      \coordinate (bG) at (0,3);
      \coordinate (Outer) at (3.5,1.5);
      \coordinate (Top) at (1,4);

      \draw (G0) .. controls (0.2,-0.5) and (0.2,1.5) .. (bG);
      \draw (G0) -- (Outer) -- (Top);
      \draw[dashed] (bG) -- (Top);
      \filldraw[draw=black,fill=white] (bG) circle[radius=2pt];

      \node[anchor=east] at (-0.14,0.55) {$\Gamma$};
      \node[anchor=east] at (-0.14,3.08) {$b_{\Gamma}$};
      \node[anchor=south east] at (0.50,3.65) {$\mathcal B_0$};
      \node[anchor=north west] at (1.45,-0.70) {$C_{\mathrm{in}}^+$};
    \end{tikzpicture}
  \end{subfigure}
  \caption[Penrose diagrams for the evolution of initial data in a bounded domain]{%
    Maximal developments of initial data in a bounded domain:
    a non-collapsing spacetime (left), a spacetime containing trapped surfaces%
    \IfPackageLoadedTF{hyperref}{\hyperlink{fn.local-outcomes}{\footnotemark[\localOutcomesNoteNumber]}}{\footnotemark[\localOutcomesNoteNumber]} (middle),
    and a locally naked singularity spacetime (right).}
  \label{fig:local-outcomes}
\end{figure}
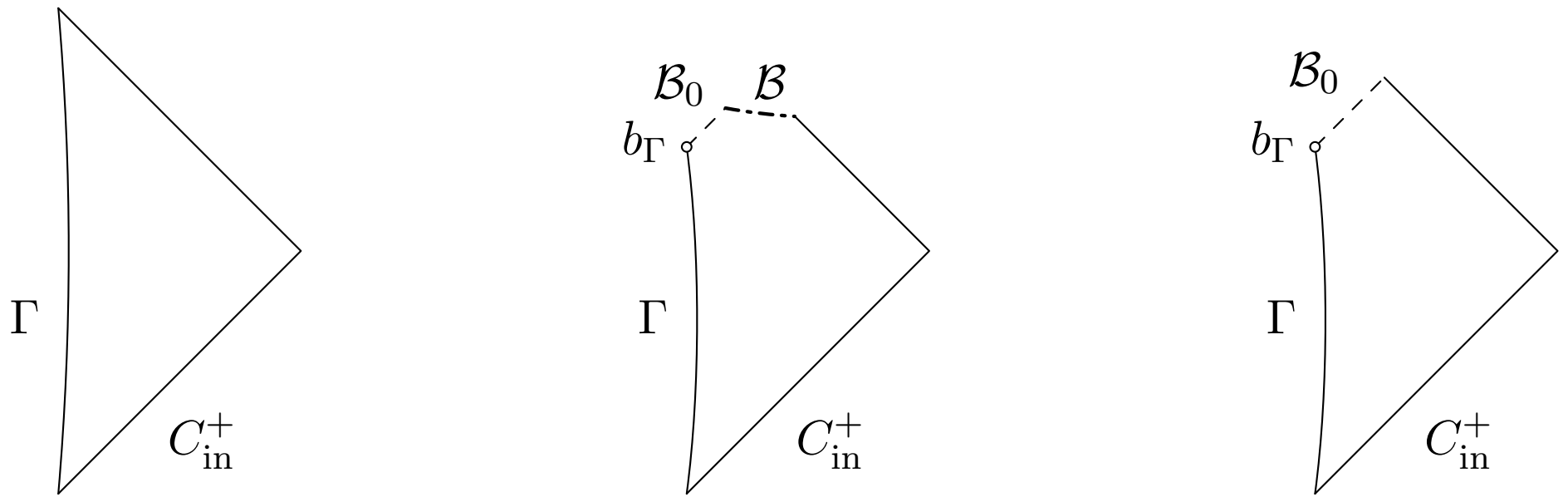
\newcommand*{\localOutcomesPlaceNote}{%
  \ifnum\value{page}<\getpagerefnumber{fig:local-outcomes}\relax
    \afterpage{\localOutcomesPlaceNote}%
  \else
    \footnotetext[\localOutcomesNoteNumber]{%
      \IfPackageLoadedTF{hyperref}{\hypertarget{fn.local-outcomes}{}}{}%
      The null piece $\mathcal B_0$ in the middle diagram can also be empty.
      In this case, the singular boundary would be spacelike-only.}%
  \fi}
\localOutcomesPlaceNote

In the present paper, we construct the first examples of locally naked singularity spacetimes that arise in critical collapse. More specifically, in the setting of circularly symmetric solutions of \eqref{Einstein equations} in $2+1$ dimensions, we construct examples of locally naked singularities and we show that they are on the threshold between non-collapse and trapped surface formation. Moreover, unlike any of the naked singularity examples that have been previously constructed for the Einstein-scalar field system, the examples in our paper arise from regular initial data, as made precise in \Cref{main theorem}.

We remark that the previous constructions of naked singularity spacetimes in $3+1$ dimensions exploited the scaling symmetry of the equations. In our setting, the cosmological constant $\Lambda<0$ breaks the scaling symmetry. As a result, our construction employs two distinct scales, which are dominant in different regions of spacetime. As the solution on the first scale threatens to become singular, it forces a transition into the regime of the second dominant scale. We believe that our approach can be used more generally to construct examples of singularities for other problems without scaling symmetry. 

\subsection{Main result}\label{main result into section}

We state the main result of the paper:

\begin{theorem}\label{main theorem} Consider the $(2+1)$-dimensional Einstein-scalar field system \eqref{Einstein equations} with negative cosmological constant $\Lambda<0$. There exist circularly symmetric examples of locally naked singularities on the threshold of non-collapse and trapped surface formation. More precisely, for any integer $n\geq4$ we take $|u_{\mathrm{in}}|, r_{\mathrm{in}}, \epsilon>0$ to be sufficiently small in terms of $n, |\Lambda|$, and we construct on the finite outgoing cone $C_{\mathrm{in}}^+=\big\{u=u_\mathrm{in},\ 0\leq r\leq r_{\mathrm{in}}\big\},$ a 2-parameter family of $C^3$ characteristic data: \[\phi_{\lambda}^n(r)\in L^{\infty}_{\lambda}\Big((-\epsilon,\epsilon);C^3_r\big([0,r_{\mathrm{in}}]\big)\Big)\cap C^{0}_{\lambda}\Big((-\epsilon,\epsilon);C^2_r\big([0,r_{\mathrm{in}}]\big)\Big)\] which satisfies the following properties:
    \begin{enumerate}
        \item (Existence of locally naked singularities). For $\lambda=0,$ the maximal development of the characteristic data is a locally naked singularity spacetime, with $\mathcal{B}_0\neq\emptyset,$ and containing no trapped surfaces. 
    Moreover, the case $(\lambda,n)=(0,4)$ corresponds to the numerical examples in \cite{Pretorius,jalmuzna}.
    \item (Instability to non-collapse). For $\lambda<0,$ the maximal development of the characteristic data does not form singularities.
    \item (Instability to trapped surface formation). For $\lambda>0,$ the maximal development of the characteristic data contains trapped surfaces and terminates in a spacelike-only singularity.
    \end{enumerate}
\end{theorem}
\vspace{-\baselineskip}
\begin{figure}[H]
  \tikzset{every picture/.append style={scale=0.90}}
  \centering

  \begin{subfigure}[t]{0.25\textwidth}
    \centering
    \begin{tikzpicture}[
      scale=0.65,
      line width=0.4pt,
      line cap=round,
      line join=round,
      every node/.style={inner sep=2pt,outer sep=0pt}
    ]
      \path[use as bounding box] (-1.00,-3.15) rectangle (4.00,5.40);

      \coordinate (G0) at (0,-2);
      \coordinate (Gtop) at (0,5);
      \coordinate (Outer) at (3.5,1.5);

      \draw (G0)
        .. controls (0.20,0.333333) and (0.20,2.666667) .. (Gtop);
      \draw (G0) -- (Outer) -- (Gtop);

      \node[anchor=east] at (-0.14,0.55) {$\Gamma$};
      \node[anchor=north west] at (1.45,-0.70) {$C_{\mathrm{in}}^+$};
      \node at (1.55,-2.75) {$\lambda<0$};
    \end{tikzpicture}
  \end{subfigure}
  \hspace{0.02\textwidth}
  \begin{subfigure}[t]{0.25\textwidth}
    \centering
    \begin{tikzpicture}[
      scale=0.65,
      line width=0.4pt,
      line cap=round,
      line join=round,
      every node/.style={inner sep=2pt,outer sep=0pt}
    ]
      \path[use as bounding box] (-1.00,-3.15) rectangle (4.00,5.40);

      \coordinate (G0) at (0,-2);
      \coordinate (bG) at (0,3);
      \coordinate (Outer) at (3.5,1.5);
      \coordinate (Top) at (1,4);

      \draw (G0) .. controls (0.2,-0.5) and (0.2,1.5) .. (bG);
      \draw (G0) -- (Outer) -- (Top);
      \draw[dashed] (bG) -- (Top);

      \node[anchor=east] at (-0.14,0.55) {$\Gamma$};
      \node[anchor=east] at (-0.14,3.08) {$b_{\Gamma}$};
      \node[anchor=south east] at (0.50,3.65) {$\mathcal B_0$};
      \node[anchor=north west] at (1.45,-0.70) {$C_{\mathrm{in}}^+$};
      \node at (1.55,-2.75) {$\lambda=0$};

      \filldraw[draw=black,fill=white] (bG) circle[radius=2pt];
    \end{tikzpicture}
  \end{subfigure}
  \hspace{0.02\textwidth}
  \begin{subfigure}[t]{0.25\textwidth}
    \centering
    \begin{tikzpicture}[
      scale=0.65,
      line width=0.4pt,
      line cap=round,
      line join=round,
      every node/.style={inner sep=2pt,outer sep=0pt}
    ]
      \path[use as bounding box] (-1.00,-3.15) rectangle (4.00,5.40);

      \coordinate (G0) at (0,-2);
      \coordinate (bG) at (0,3);
      \coordinate (Outer) at (3.5,1.5);
      \coordinate (Bend) at (1.7,3.3);

      \draw (G0) .. controls (0.2,-0.5) and (0.2,1.5) .. (bG);
      \draw (G0) -- (Outer) -- (Bend);
      \draw[thick,dashdotted]
        (bG) .. controls (0.50,3.02) and (1.10,3.12) .. (Bend);

      \node[anchor=east] at (-0.14,0.55) {$\Gamma$};
      \node[anchor=east] at (-0.14,3.08) {$b_{\Gamma}$};
      \node[anchor=south] at (0.80,3.36) {$\mathcal B$};
      \node[anchor=north west] at (1.45,-0.70) {$C_{\mathrm{in}}^+$};
      \node at (1.55,-2.75) {$\lambda>0$};

      \filldraw[draw=black,fill=white] (bG) circle[radius=2pt];
    \end{tikzpicture}
  \end{subfigure}
\end{figure}

\begin{remark}
    In \Cref{main theorem}, we prove that the initial data constructed is $C^3$ regular. There seem to be no obstructions to higher regularity, but this requires a proof that would generalize our arguments. As explained in \Cref{idea section}, the main reason we restrict to $C^3$ regularity is that the approximation used for our locally naked singularity spacetimes near the center of symmetry $\Gamma=\{r=0\}$ is only suitable up to third order. Additionally, we note that in the case $(\lambda,n)=(0,4)$, the numerical works \cite{Pretorius,jalmuzna} provide evidence that the initial data is $C^{\infty}$ smooth.
\end{remark}

We outline the structure of the rest of the introduction. In \Cref{idea section}, we explain the main ideas of the proof of \Cref{main theorem}. In \Cref{conjecture section}, we state the critical collapse conjecture, motivated by the numerical relativity works on critical collapse. In \Cref{other results section}, we discuss some related results to our work.

\subsection{Idea of the proof}\label{idea section}

The numerical relativity approach to critical collapse is to start with a non-collapsing spacetime and a spacetime containing trapped surfaces, then use a binary search to approximate the threshold solution. We take an entirely different approach in the proof of \Cref{main theorem}, and we first construct a 1-parameter family of locally naked singularities (i.e. the $\lambda=0$ solutions in \Cref{main theorem}). The proof of weak cosmic censorship in \cite{WCC2} implies the instability of our solutions to trapped surface formation. Finally, we prove the instability of our family of locally naked singularities to non-collapse.

We briefly introduce some of the notation used below, and we refer the reader to \Cref{set up section} for the precise set up of the proof. The circularly symmetric spacetimes $\big(\mathcal{M},g\big)$ that we consider can be covered by double null coordinate systems $(u,v,\theta):$
\begin{equation}\label{metric in double null intro}
    g(u,v)=-\Omega^2(u,v)dudv+r^2(u,v)d\theta^2,
\end{equation}
where $\Omega$ represents the lapse of the metric $g$ and $r$ represents the area radius function. The system \eqref{Einstein equations} is equivalent to the following system of equations for the unknowns $\Omega(u,v), r(u,v),$ and $\phi(u,v)$:
\begin{align}
    2r\partial_u\partial_v\phi&=-\partial_ur\partial_v\phi-\partial_vr\partial_u\phi,\label{wave equation phi intro}\\
    2\partial_u\partial_vr&=\Lambda\Omega^2r,\label{wave equation r intro}\\
    2\partial_u\partial_v\log\Omega^{2}&=-2\partial_u\phi\partial_v\phi+\Lambda\Omega^2,\label{wave equation Omega intro}\\
    \partial_u\big(\Omega^{-2}\partial_ur\big)&=-\Omega^{-2}r(\partial_u\phi)^2,\label{Ray u intro}\\
    \partial_v\big(\Omega^{-2}\partial_vr\big)&=-\Omega^{-2}r(\partial_v\phi)^2\label{Ray v intro}.
\end{align}
An especially important quantity in our argument is the renormalized lapse $\gamma=\frac{\Omega^2}{\partial_vr}.$

\paragraph{Locally naked singularities.} We now explain the ideas behind the construction of the 1-parameter family of locally naked singularity spacetimes in \Cref{main theorem}. Similarly to \cite{RSR23,SR22,CKdss}, this construction is naturally divided into two regions: the interior region, in the causal past of the singularity $b_{\Gamma}$, and the exterior region $\mathcal{R}_{\mathrm{Ext}},$ which is in the exterior of the past light cone $C_0^-$ of the singularity~$b_{\Gamma}$.

\begin{figure}
  \centering
  \begin{tikzpicture}[
    scale=0.9,
    line width=0.4pt,
    line cap=round,
    line join=round,
    every node/.style={inner sep=2pt,outer sep=0pt}
  ]
    \path[use as bounding box] (-1.00,-2.45) rectangle (5.10,5.45);

    \coordinate (G0) at (0,-2);
    \coordinate (bG) at (0,3);
    \coordinate (Cbase) at (1.15,-0.85);
    \coordinate (Czero) at (2.5,0.5);
    \coordinate (Outer) at (4.6,2.6);
    \coordinate (Top) at (2.1,5.1);

    \draw (G0) .. controls (0.2,-0.5) and (0.2,1.5) .. (bG);
    \draw (G0) -- (Outer) -- (Top);
    \draw (bG) -- (Czero);
    \draw (bG) .. controls (0.55,2.45) and (1.00,0.90) .. (Cbase);
    \draw[dashed] (bG) -- (Top);

    \node[anchor=east] at (-0.14,0.55) {$\Gamma$};
    \node[anchor=east] at (-0.14,3.08) {$b_{\Gamma}$};
    \node[anchor=south east] at (0.94,4.08) {$\mathcal B_0$};
    \node[anchor=west] at (0.91,1.38) {$\mathcal C$};
    \node[anchor=south west] at (1.38,1.68) {$C_0^-$};
    \node[anchor=north west] at (1.85,-0.40) {$C_{\mathrm{in}}^+$};
    \node at (0.59,-0.06) {$\mathcal R^I$};
    \node at (1.55,0.58) {$\mathcal R^{II}$};
    \node at (2.80,2.65) {$\mathcal R_{\mathrm{Ext}}$};

    \filldraw[draw=black,fill=white] (bG) circle[radius=2pt];
  \end{tikzpicture}
  \caption{The region near the center $\mathcal R^I$, the region near the cone
    $\mathcal R^{II}$, and the exterior region $\mathcal R_{\mathrm{Ext}}$.}
  \label{fig:idea-of-proof-regions}
\end{figure}
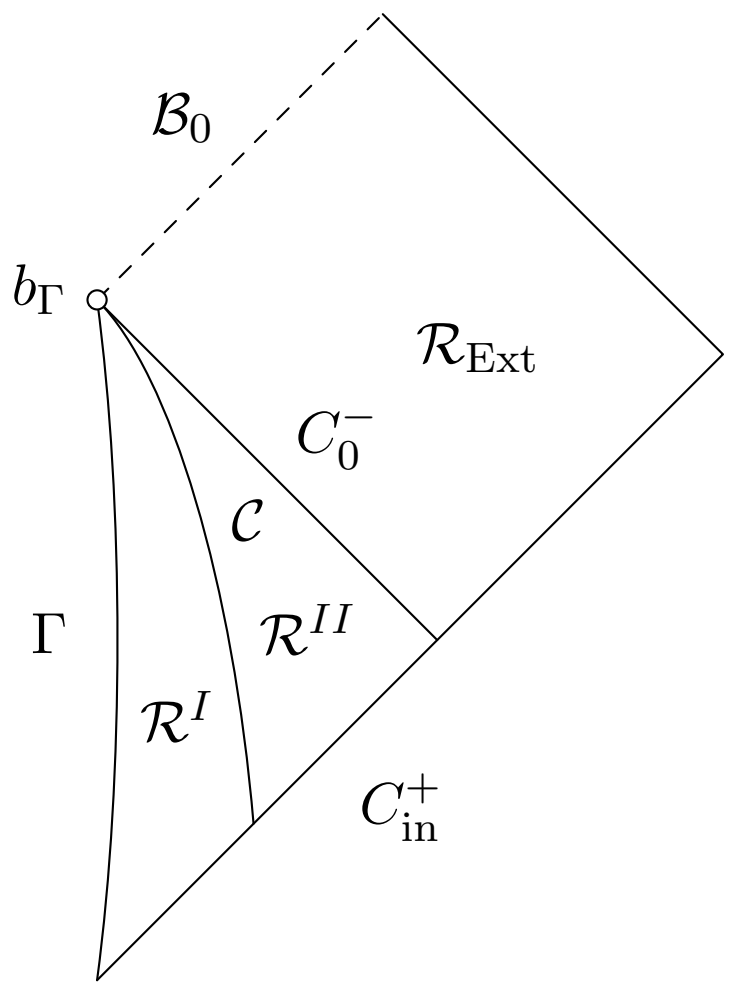

An essential aspect in constructing the solutions in the interior region is the lack of scaling invariance of the equations \eqref{Einstein equations}, broken by the presence of the cosmological constant $\Lambda<0$. As a consequence, we further divide the construction of the interior region into two sub-regions: the region $\mathcal{R}^I$ near the center $\Gamma=\{r=0\}$, where $\Lambda$ plays a negligible role, and the region $\mathcal{R}^{II}$ near the backwards light cone $C_0^-$ of the singularity $b_{\Gamma}$, where $\Lambda$ drives the dynamics. The regions $\mathcal{R}^I$ and $\mathcal{R}^{II}$ are separated by the timelike curve $\mathcal{C}.$ We illustrate these regions in \Cref{fig:idea-of-proof-regions}.

Given the multi-scale strategy of the proof, we will prescribe a 1-parameter family of initial data at the center of symmetry $\Gamma$ given by $\phi_{\Gamma}(u)=-c\log(-u),$ where $c^2\in[3/4,1)$ and we normalize the double null gauge so that $\Gamma=\{u=v\},\ b_{\Gamma}=(0,0),\ \mathcal{B}_0=\{u=0\}.$ We point out that this choice of initial data guarantees that $b_{\Gamma}$ represents a singularity, as the scalar field and scalar curvature become unbounded as $u\rightarrow0^-.$ As explained in \Cref{local existence near center section}, we can solve the system of equations \eqref{wave equation phi  intro}-\eqref{Ray v intro} with initial data at the center $\Gamma$ as a  $(1+1)$-dimensional hyperbolic system. That will then produce the characteristic initial data on $C_{\mathrm{in}}^+$, as required in \Cref{main theorem}.

Region $\mathcal{R}^I$ near the center is treated in \Cref{first region section}. In this region, terms multiplying the cosmological constant formally come with an extra $r^2$ factor and are of lower order in the equations, so the prescribed data on $\Gamma$ force the solution to be self-similar at leading order. More precisely, we set $\Lambda=0$ to obtain the following approximate solution of the equations \eqref{wave equation phi intro}-\eqref{Ray v intro}, which we refer to as the Garfinkle approximation with parameter $c$, motivated by \cite{Garfinkle}:
\begin{align}
    r_{\mathrm{Gar}}(u,v)&=\frac{v-u}{2},\label{r Gar intro}\\
    \phi_{\mathrm{Gar}}(u,v)&=-c\log(-u)-2c\log\bigg(\frac{1}{2}\big(1+\sqrt{v/u}\big)\bigg),\\
    \gamma_{\mathrm{Gar}}(u,v)&=2\bigg(\frac{\big(1+\sqrt{v/u}\big)^2}{4\sqrt{v/u}}\bigg)^{2c^2}.
\end{align}
In particular, we notice that the approximate renormalized lapse $\gamma_{\mathrm{Gar}}$ is unbounded as $v\rightarrow0^-.$ The region near the center $\mathcal{R}^I$ is defined precisely as the region in which the Garfinkle approximation is valid. The key equation which explains when the Garfinkle approximation breaks down is the wave equation \eqref{wave equation r intro} satisfied by the area radius function. Integrating from $\Gamma,$ we have schematically that:
\[\left|\log\partial_vr(u,v)-\log\frac{1}{2}\right|\leq2|\Lambda|\int_u^vr\gamma(u',v)du'\sim\int_u^vr_{\mathrm{Gar}}\gamma_{\mathrm{Gar}}(u',v)du'\lesssim|u|^{c^2+2}|v|^{-c^2}.\]
However, the equation \eqref{r Gar intro} implies that $\partial_vr_{\mathrm{Gar}}(u,v)=\frac{1}{2},$ so the Garfinkle approximation is only valid when $|u|^{c^2+2}|v|^{-c^2}\ll1$. This defines the region $\mathcal{R}^I$. 

Having constructed the approximate solution in $\mathcal{R}^I$, the existence of the actual solution of the full system \eqref{wave equation phi intro}-\eqref{Ray v intro} in this region is obtained by proving energy estimates for the difference between the solution and the Garfinkle approximation. Since we are evolving from the center $\Gamma,$ the estimates are obtained with the help of the (spacelike) multiplier vector field $\partial_v-\partial_u$. The smallness parameter used in our argument is the distance to the singular vertex measured by the range of the null coordinate $u\in[u_{\mathrm{in}},0),$ where $|u_{\mathrm{in}}|$ is sufficiently small in terms of $c$ and $|\Lambda|.$ At this stage, we point out that the main reason for restricting to $C^3$ regularity in \Cref{main theorem} is that the Garfinkle approximation agrees with the actual solution at $\Gamma$ up to third order, according to \Cref{pointwise estimates I section}.

The construction in the region $\mathcal{R}^{II}$ near the cone $C_0^-$ is carried out in \Cref{second region section}. By the argument above, region $\mathcal{R}^{II}$ begins where  terms containing $\Lambda$ are no longer negligible. The main idea here is that the region $\mathcal{R}^{II}$ is thin in the $v$ direction, since it is defined by the condition $0<-v\lesssim|u|^{1+\frac{2}{c^2}}$,
so we expect $\partial_v$ derivatives to be larger than $\partial_u$ derivatives. As a result, we construct a new approximate solution in $\mathcal{R}^{II}$ by dropping the $\partial_u\phi$ terms in the wave equation for the scalar field. We obtain the following closed system of equations, where the subscript $a$ indicates that we are dealing with approximate solutions of the system \eqref{wave equation phi intro}-\eqref{Ray v intro}: 
\begin{align}
    \partial_v\log\gamma_a&=\left(r\frac{(\partial_v\phi)^2}{\partial_vr}\right)_a,\label{dv log gamma intro}\\
    \partial_u\left(r\frac{(\partial_v\phi)^2}{\partial_vr}\right)_a&=\frac{\Lambda}{4}\cdot u\gamma_a\cdot\left(r\frac{(\partial_v\phi)^2}{\partial_vr}\right)_a.\label{du theta2 approx intro}
\end{align}
The system \eqref{dv log gamma intro}-\eqref{du theta2 approx intro} with data on the curve $\mathcal{C}$, separating regions 
$\mathcal{R}^{I}$ and $\mathcal{R}^{II}$, is solved explicitly in \Cref{approximate solution II section}. Miraculously, the approximate solution extends smoothly to $C_0^-$, but only for a discrete set of parameters $c$ satisfying:
\[c^2=\frac{2n-1}{2n},\ n\geq2,\ n\in\mathbb{N}.\]
However, the solution is not regular at $C_0^-$ with respect to the original $v$ coordinate, but only with respect to a new outgoing coordinate $V=-|v|^{\frac{1}{2n}}$. We recall that the choice of null coordinates is a gauge freedom in the Einstein equations and that a single system of such coordinates is not required to cover the whole domain under consideration.
Once again, the existence of the actual solution of the system \eqref{wave equation phi intro}-\eqref{Ray v intro} in the region $\mathcal{R}^{II}$ is obtained by proving energy estimates for the difference between the solution and the approximation described above, where the smallness parameter $|u_{\mathrm{in}}|$ depends on $n$ and $|\Lambda|.$ For simplicity the proof will assume $n\geq4.$

The main strategy for the proof in the exterior region $\mathcal{R}_{\mathrm{Ext}}$ in \Cref{exterior region section} is to use a scattering construction,
by imposing the data inherited from the interior construction on $C_0^-$ and appropriate, free of trapped surfaces, data on a 
late slice $\{u=-\epsilon,\ 0\leq V\leq V_0\}$, where $V_0$ is sufficiently small in terms of $n$ and $|\Lambda|$. We then solve backwards up to $C^+_{\mathrm{in}}$ and take the limit $\epsilon\rightarrow0.$

\begin{figure}[htbp]
  \centering
  \begin{tikzpicture}[
    scale=0.9,
    line width=0.4pt,
    line cap=round,
    line join=round,
    every node/.style={inner sep=2pt,outer sep=0pt}
  ]
    \path[use as bounding box] (-1.00,-2.45) rectangle (5.10,5.45);

    \coordinate (G0) at (0,-2);
    \coordinate (bG) at (0,3);
    \coordinate (Cbase) at (1.15,-0.85);
    \coordinate (Czero) at (2.5,0.5);
    \coordinate (Outer) at (4.6,2.6);
    \coordinate (Top) at (2.1,5.1);

    \fill[gray!20]
      (bG) -- (Czero) -- (Outer) -- (Top) -- cycle;

    \draw (G0) .. controls (0.2,-0.5) and (0.2,1.5) .. (bG);
    \draw (G0) -- (Outer) -- (Top);
    \draw (bG) -- (Czero);
    \draw (bG) .. controls (0.55,2.45) and (1.00,0.90) .. (Cbase);
    \draw[dashed] (bG) -- (Top);

    \draw[densely dotted, line width=0.55pt] (0.50,2.50) -- (2.60,4.60)
      node[pos=0.53,sloped,above] {$u=-\epsilon$};

    \node[anchor=east] at (-0.14,0.55) {$\Gamma$};
    \node[anchor=east] at (-0.14,3.08) {$b_{\Gamma}$};
    \node[anchor=south east] at (0.94,4.08) {$\mathcal B_0$};
    \node[anchor=west] at (3.15,4.22) {$\{V=V_0\}$};
    \node[anchor=west] at (0.91,1.38) {$\mathcal C$};
    \node[anchor=south west] at (1.38,1.68) {$C_0^-$};
    \node[anchor=north west] at (1.85,-0.40) {$C_{\mathrm{in}}^+$};
    \node at (0.59,-0.06) {$\mathcal R^I$};
    \node at (1.55,0.58) {$\mathcal R^{II}$};
    \node at (3.00,2.48) {$\mathcal R_{\mathrm{Ext}}$};

    \filldraw[draw=black,fill=white] (bG) circle[radius=2pt];
  \end{tikzpicture}
  \caption{The scattering construction in $\mathcal R_{\mathrm{Ext}}$.}
  \label{fig:idea-of-proof-exterior}
\end{figure}
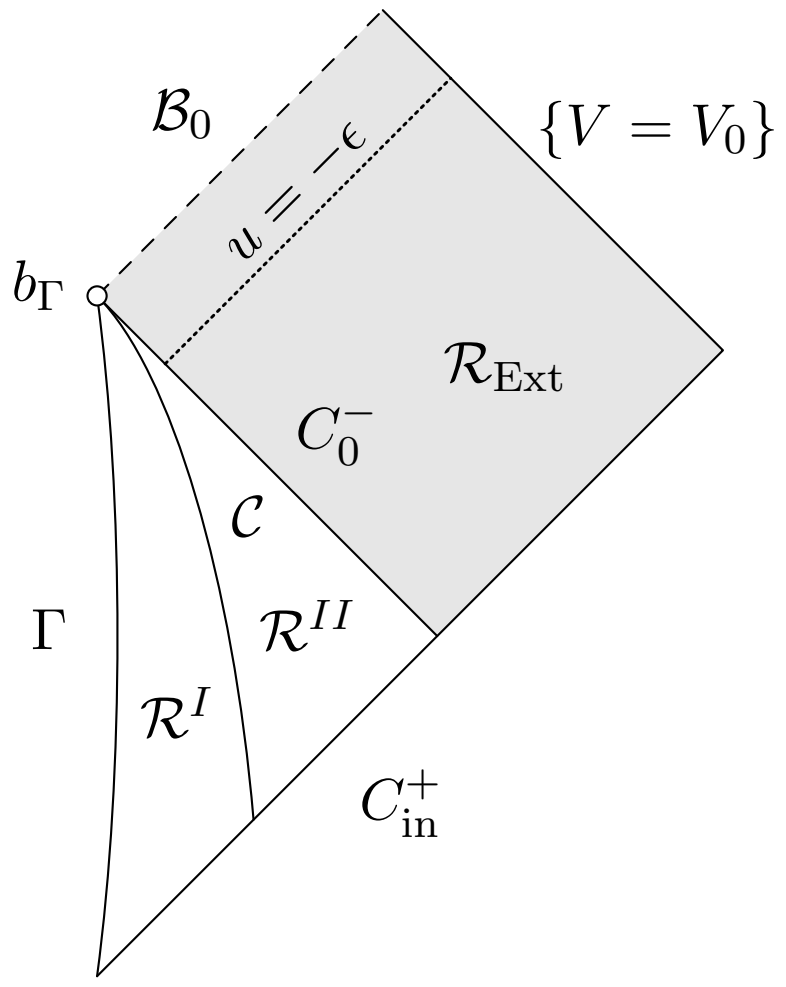

By the results in \cite[Section~5]{WCC2}, the behavior of the solution along $C_0^-$ implies that the future light cone $\mathcal{B}_0$ of the singularity $b_{\Gamma}$ will be a collapsed cone with $r=0$ and unbounded $\phi,$ see \Cref{collapsed cone remark}. As explained below in the context of weak cosmic censorship, this causes a strong blueshift effect in the exterior region, not just along $C_0^-$ but, in fact, every incoming cone in that region,
which would make solving the forward problem with data on $C_0^-$ and $\{u=u_{\mathrm{in}},\ 0\leq V\leq V_0\}$ very difficult. On the other hand, the same effect acts as a redshift effect when solving backwards in time from scattering data on $\{u_{\mathrm{in}}\leq u\leq-\epsilon,\ V=0\}$ and $\{u=-\epsilon,\ 0\leq V\leq V_0\}$. 
This is a key stability mechanism used in our proof. Finally, we note that the equations \eqref{wave equation phi intro}-\eqref{Ray v intro} admit an exact symmetry in the exterior region $\mathcal{R}_{\mathrm{Ext}}$, which provides an alternative way to construct the solution as an approximately time homogeneous solution, see \Cref{time hom solutions II remark}.

\paragraph{Weak cosmic censorship.} The next step in the proof of \Cref{main theorem} is to show that the locally naked singularities constructed above are unstable to formation of spacelike-only singularities. This follows as a particular case of the weak cosmic censorship conjecture established in \cite{WCC2}, which shows that all naked singularities are non-generic and unstable to black hole formation. We state the main result of \cite{WCC2}:
\begin{theorem}[\cite{WCC2}]\label{WCC theorem}
    For any $k\geq 2$, the maximal development of generic circularly symmetric $C^k$ asymptotically AdS characteristic data does not contain naked singularities. Moreover, naked singularity spacetimes are unstable to black hole formation and locally naked singularities are unstable to the formation of spacelike-only singularities.
\end{theorem}

For any integer $n\geq4,$ we consider $(g^n_0,\phi^n_0)$ to be a locally naked singularity spacetime defined in $\mathcal{R}^I\cup\mathcal{R}^{II}\cup\mathcal{R}_{\mathrm{Ext}},$ as constructed above. In the case of this solution, \Cref{WCC theorem} implies the existence of a 1-parameter family of solutions $(g^n_{\lambda},\phi^n_{\lambda})$ with $\lambda>0,$ which terminate at a spacelike-only singularity and converge to $(g^n_0,\phi^n_0)$ on the initial data cone $C^+_{\mathrm{in}}$ as $\lambda\rightarrow0$, as in the statement of \Cref{main theorem}. While the result stated in \Cref{main theorem} suffices for our purposes, we note that the proof of \Cref{WCC theorem} allows for certain technical improvements. Firstly, there is no need to restrict to small $\lambda.$ Secondly, in a suitable initial data gauge, the perturbations are linear in $\lambda.$ Thirdly, the perturbations are supported in the exterior region, and can be considered in a class of arbitrary smoothness. More precisely, for any $k\geq3$ we can choose the 1-parameter family of solutions so that on $C^+_{\mathrm{in}}$ we have $\phi_{\lambda}^n(r)-\phi_{0}^n(r)\in C^{\infty}_{\lambda}\big([0,\infty);C^k_r([0,r_{\mathrm{in}}]\big).$

We briefly outline the proof of \Cref{WCC theorem}. The argument of \cite{WCC2} shows that all locally naked singularity spacetimes exhibit a blueshift effect along $C_0^-.$ In particular, the blueshift can be computed explicitly for the solutions $(g^n_0,\phi^n_0)$. The proof then shows that the blueshift effect causes a linear instability mechanism for the wave equation, which can be activated with arbitrarily smooth perturbations on $C^+_{\mathrm{in}}$. In a neighborhood of $C_0^-$ in the exterior region, the instability causes energy growth and leads to the formation of trapped surfaces arbitrarily close to $b_{\Gamma},$ thus resulting in a spacelike-only singularity. As explained above, the blueshift effect motivates the use of scattering instead of forward evolution in our strategy for the construction of the exterior region $\mathcal{R}_{\mathrm{Ext}}$ and the proof of instability to non-collapse.

\paragraph{Instability to non-collapse.} The final step in the proof of \Cref{main theorem} is showing that each locally naked singularity spacetime $(g^n_0,\phi^n_0)$ is unstable to not forming any singularities. In view of \Cref{WCC theorem}, this represents one of the most difficult steps of our argument. The instability mechanism that we use in our proof is the presence of a mass gap. We define\footnote{We change the notation convention from the physics literature and translate the Hawking mass by 1.} the Hawking mass by:
\begin{equation}\label{Hawking mass}
    m=-g(\nabla r,\nabla r)-\Lambda r^2+1.
\end{equation}

The following mass gap result was proved in \cite{WCC2}:
\begin{theorem}\label{mass gap theorem}
    For any $k\geq 2$, let $\big(\mathcal{M},g,\phi\big)$ be the maximal globally hyperbolic development of $C^k$ characteristic data\footnote{The notion of $C^k$ characteristic data in \cite{WCC2} is slightly different than in the current paper, but this does not play a role in how \Cref{mass gap theorem} is used.} on the outgoing null cone $C_{\mathrm{in}}^+=\{u=u_{\mathrm{in}},\ v_{\Gamma}\leq v\leq v_{\mathrm{fin}}\}$ with $r(u_{\mathrm{in}},v_{\Gamma})=0,\ r(u_{\mathrm{in}},v_{\mathrm{fin}})<\infty.$ If $m(u_{\mathrm{in}},v_{\mathrm{fin}})<1,$ then $\big(\mathcal{M},g,\phi\big)$ does not form singularities.
\end{theorem}

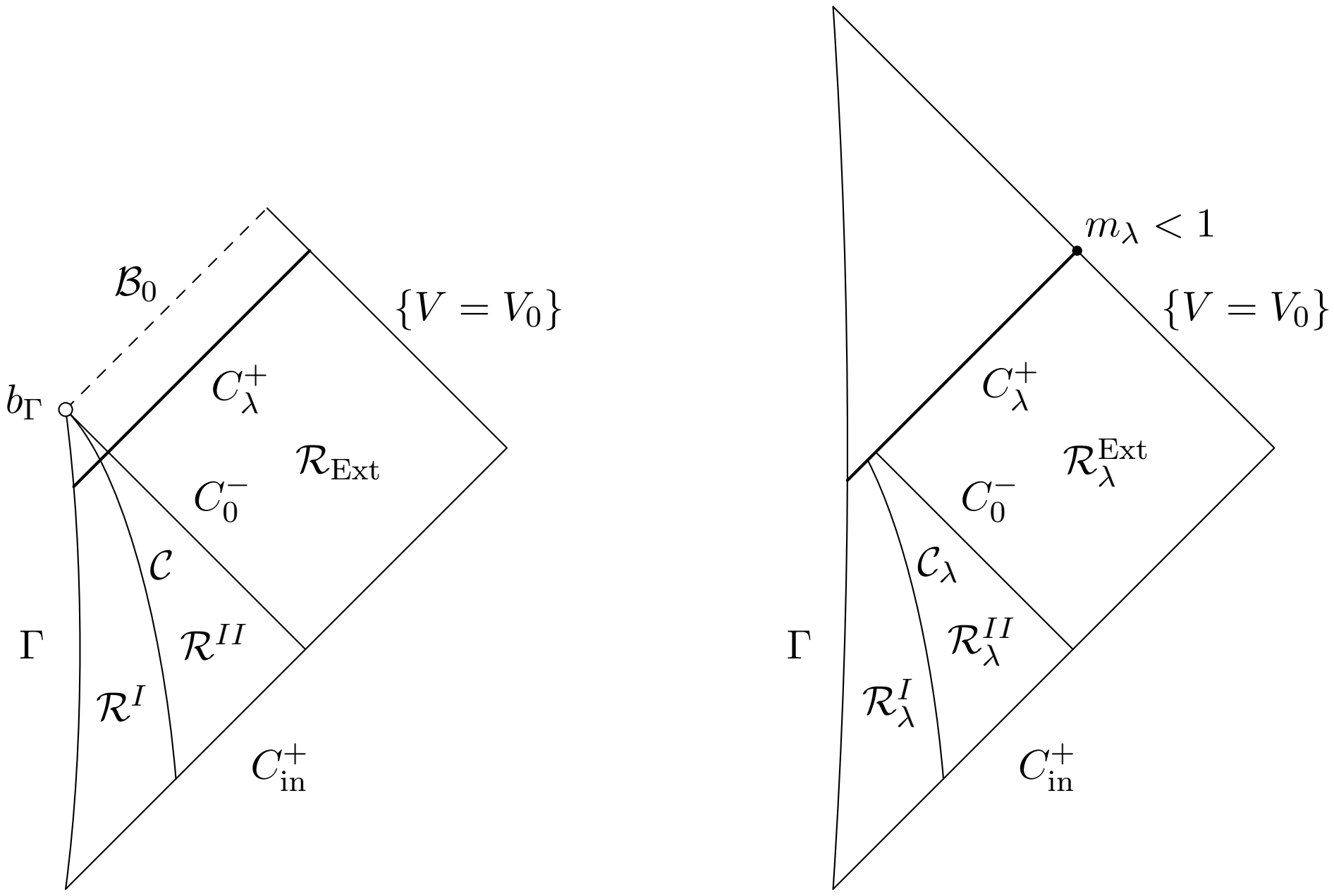
\begin{figure}[!ht]
  \centering
  \begin{tikzpicture}[
    scale=0.9, line width=0.4pt, line cap=round, line join=round,
    every node/.style={inner sep=2pt,outer sep=0pt}
  ]
    \begin{scope}
      \coordinate (G0) at (0,-2);
      \coordinate (bG) at (0,3);
      \coordinate (Cbase) at (1.15,-0.85);
      \coordinate (Czero) at (2.5,0.5);
      \coordinate (Outer) at (4.6,2.6);
      \coordinate (Top) at (2.1,5.1);
      \coordinate (Ecenter) at (0.084660,2.196563);
      \coordinate (Eouter) at (2.544049,4.655952);

      \draw (G0) .. controls (0.2,-0.5) and (0.2,1.5) .. (bG);
      \draw (G0) -- (Outer) -- (Top);
      \draw (bG) -- (Czero) node[midway,above right] {$C_0^-$};
      \draw (bG) .. controls (0.55,2.45) and (1.00,0.90) .. (Cbase);
      \draw[dashed] (bG) -- (Top) node[midway,above left] {$\mathcal B_0$};
      \draw[line width=0.8pt] (Ecenter) -- (Eouter)
        node[pos=0.55,below right] {$C_\lambda^+$};
      \filldraw[draw=black,fill=white] (bG) circle[radius=2pt];

      \node[anchor=east] at (-0.14,0.55) {$\Gamma$};
      \node[anchor=east] at (-0.14,3.08) {$b_\Gamma$};
      \node[anchor=west] at (0.80,1.38) {$\mathcal C$};
      \node[anchor=north west] at (1.85,-0.40) {$C_{\mathrm{in}}^+$};
      \node at (0.59,-0.06) {$\mathcal R^I$};
      \node at (1.55,0.58) {$\mathcal R^{II}$};
      \node at (2.85,2.45) {$\mathcal R_{\mathrm{Ext}}$};
      \node[anchor=west] at (3.34,4.04) {$\{V=V_0\}$};
    \end{scope}

    \begin{scope}[shift={(8,0)}]
      \coordinate (G0) at (0,-2);
      \coordinate (Cbase) at (1.15,-0.85);
      \coordinate (Czero) at (2.5,0.5);
      \coordinate (Outer) at (4.6,2.6);
      \coordinate (Future) at (0,7.2);
      \coordinate (Ecenter) at (0.149186,2.261089);
      \coordinate (Eouter) at (2.544049,4.655952);
      \coordinate (Ezero) at (0.444049,2.555952);
      \coordinate (Ecurve) at (0.360668,2.472571);

      \draw (G0) .. controls (0.20,1.066667) and (0.20,4.133333) .. (Future);
      \draw (G0) -- (Outer) -- (Future);
      \draw (Ezero) -- (Czero);
      \draw (Ecurve) .. controls (0.740858,1.727561) and (1.034446,0.498125) .. (Cbase);
      \draw[line width=0.8pt] (Ecenter) -- (Eouter)
        node[pos=0.55,below right] {$C_\lambda^+$};
      \fill (Eouter) circle[radius=1.5pt] node[above right] {$m_\lambda<1$};

      \node[anchor=east] at (-0.14,0.55) {$\Gamma$};
      \node[anchor=west] at (0.80,1.38) {$\mathcal C_\lambda$};
      \node[anchor=south west] at (1.25,1.75) {$C_0^-$};
      \node[anchor=north west] at (1.85,-0.40) {$C_{\mathrm{in}}^+$};
      \node at (0.59,-0.06) {$\mathcal R^I_\lambda$};
      \node at (1.55,0.58) {$\mathcal R^{II}_\lambda$};
      \node at (2.85,2.45) {$\mathcal R^{\mathrm{Ext}}_\lambda$};
      \node[anchor=west] at (3.34,4.04) {$\{V=V_0\}$};
    \end{scope}
  \end{tikzpicture}
  \caption{The locally naked singularity spacetime $(g_0^n,\phi_0^n)$ (left) and\\
    the perturbed non-collapsing spacetime $(g_\lambda^n,\phi_\lambda^n)$ for $\lambda<0$ (right).}
  \label{fig:non-collapsing-perturbation-intro}
\end{figure}

The proof of instability to non-collapse is given in \Cref{instability to non-collapse section}. Our strategy is to perturb the solution $(g^n_0,\phi^n_0)$ sufficiently close to the singularity $b_{\Gamma},$ and then recover the induced characteristic initial data on $C_{\mathrm{in}}^+.$ We notice that for our solutions $m\rightarrow1^+$ as $u\rightarrow0^-$ along every ingoing cone in the exterior region $\mathcal{R}_{\mathrm{Ext}}$ (in fact, this is a consequence of having a collapsed cone $\mathcal{B}_0$). For $-\lambda>0$ sufficiently small in terms of $n,|\Lambda|,$ we choose a suitable outgoing cone $C_{\lambda}^+=\{u=u_{\lambda}\}$ as in \Cref{fig:non-collapsing-perturbation-intro}, where $|u_{\lambda}|$ is sufficiently small in terms of $|\lambda|.$

The perturbation on $C_{\lambda}^+$ is inspired by the numerical works \cite{Cho93,Pretorius,jalmuzna} and comes from the simple idea that decreasing the amplitude of the scalar field will decrease its energy. More specifically, we show that the perturbation $r_{\lambda}=r$ and $\phi_{\lambda}=(1+\lambda)\phi$ on $C_{\lambda}^+$ leads to $m_{\lambda}<1$ on $C_{\lambda}^+$. By the mass gap property in \Cref{mass gap theorem}, the perturbed solution $(g^n_{\lambda},\phi^n_{\lambda})$ does not form singularities in the domain of dependence of $C_{\lambda}^+$. The final step consists of solving backwards from $C_{\lambda}^+$, using the redshift effect as a stabilizing mechanism, in order to show that the data induced by $(g^n_{\lambda},\phi^n_{\lambda})$ on $C^+_{\mathrm{in}}$ converges to the data of $(g^n_0,\phi^n_0),$ as in the statement of \Cref{main theorem}. This last step is very involved and requires us to adapt the arguments in the construction of the locally naked singularity spacetimes $(g^n_0,\phi^n_0)$ to the current setting.

Finally, we explain how to combine the above steps and complete the proof of \Cref{main theorem} in \Cref{main theorem section}.

\subsection{The critical collapse conjecture}\label{conjecture section}

One remarkable aspect of the numerical relativity works on critical collapse \cite{Pretorius,jalmuzna,Gundlach2007} is that for all the 1-parameter families tested, they observe naked singularities on the threshold between non-collapse and black hole formation. More generally, this suggests the following conjectural picture of the moduli space of asymptotically AdS initial data:
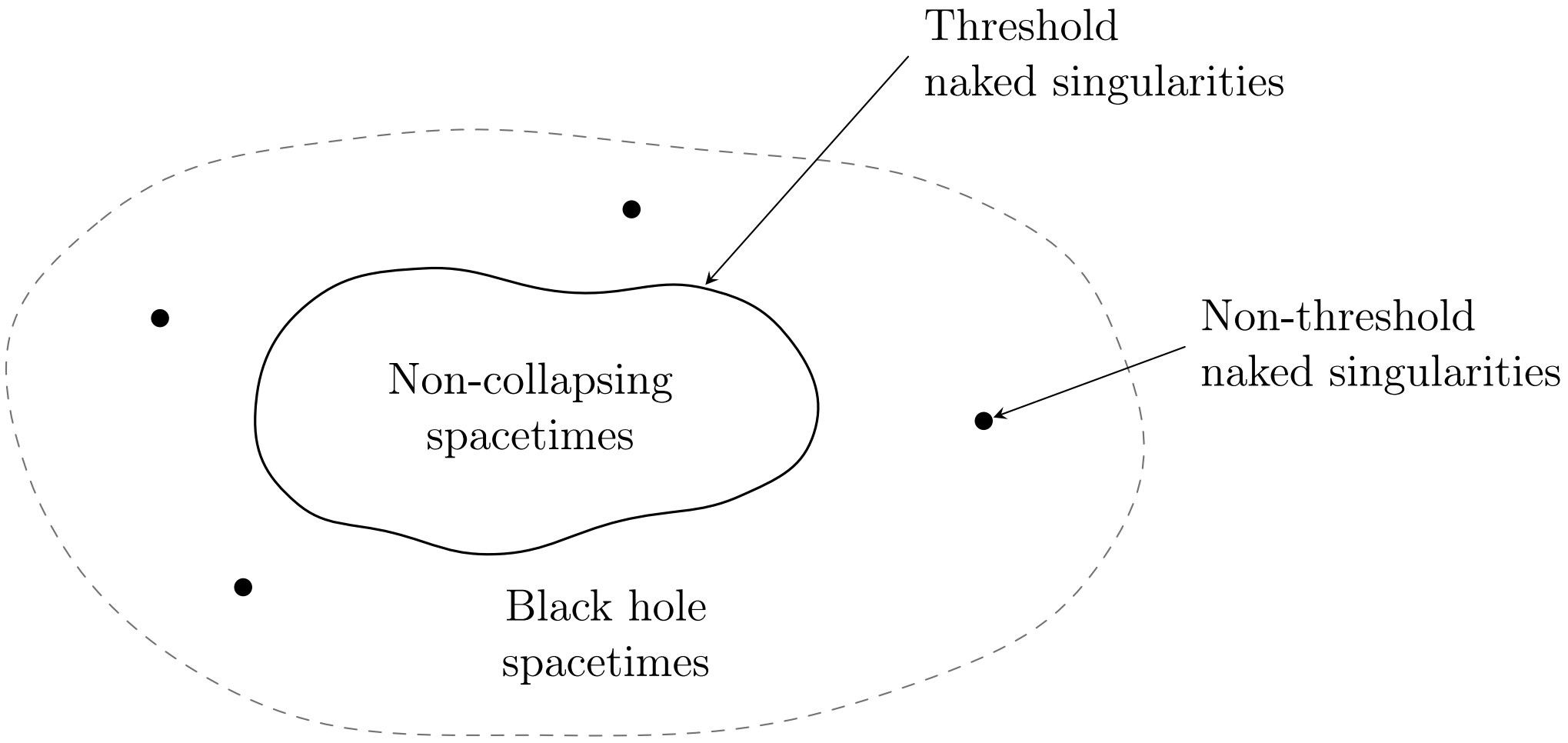
\begin{figure}[!ht]
  \centering
  \begin{tikzpicture}[scale=1.3, line cap=round,line join=round]
    \draw[black!55,dashed] plot[smooth cycle,tension=.78] coordinates {
      (-3.70,0.10) (-3.12,1.46) (-1.35,2.01) (0.70,1.94)
      (2.67,1.59) (3.63,0.60) (3.55,-0.72) (2.17,-1.64)
      (-0.05,-1.95) (-2.40,-1.58)
    };
    \draw[semithick] plot[smooth cycle,tension=.76] coordinates {
      (-2.10,0.18) (-1.77,0.89) (-0.97,1.14) (-0.02,0.98)
      (0.86,1.01) (1.46,0.64) (1.59,0.03) (1.10,-0.37)
      (0.32,-0.53) (-0.48,-0.75) (-1.19,-0.61) (-1.83,-0.41)
    };
    \node[align=center] at (-0.28,0.20) {Non-collapsing\\spacetimes};
    \node[align=center] at (0.22,-1.30) {Black hole\\spacetimes};
    \foreach \p in {(-2.73,0.81),(0.39,1.53),(2.72,0.13),(-2.18,-0.97)}
      \fill \p circle (1.7pt);

    \node[anchor=west,align=left] (threshold) at (2.22,2.54)
      {Threshold\\naked singularities};
    \draw[->,>=stealth,shorten >=1pt] (threshold.west) -- (0.86,1.01);
    \node[anchor=west,align=left] (offthreshold) at (4.05,0.62)
      {Non-threshold\\naked singularities};
    \draw[->,>=stealth,shorten >=2.5pt] (offthreshold.west) -- (2.72,0.13);
  \end{tikzpicture}
  \caption{Conjectural picture of the moduli space of asymptotically AdS initial
    data, \\ based on the global structure of the maximal development.}
  \label{fig:critical-collapse-conjecture}
\end{figure}

In this conjectural picture, naked singularities form a codimension-1 threshold between non-collapse and black hole formation in the moduli space of asymptotically AdS initial data. We note that the conjecture leaves open the possibility for the existence of non-threshold naked singularity spacetimes. According to \Cref{WCC theorem}, any non-threshold naked singularities would necessarily have to be surrounded by black hole spacetimes, as illustrated in \Cref{fig:critical-collapse-conjecture}.

The analogous conjectural picture can also be studied locally, for initial data in a bounded domain. We consider the $C^2$ topology on the moduli space of such initial data. In this setting, the solutions constructed in \Cref{main theorem} represent a $1$-parameter family of curves $\phi_{\lambda}^n$ that cross the threshold between non-collapse and trapped surface formation at $\lambda=0$. A natural next step would be to prove the existence of a codimension-1 threshold consisting of locally naked singularities in a neighborhood of our solutions.

We conclude this section with a brief discussion of the recent results \cite{kehle2024extremalblackholeformation,AKU26} on extremal critical collapse, where the threshold consists of extremal black holes rather than naked singularity spacetimes. These represent the first rigorous results in general relativity on the threshold between non-collapse and black hole formation. First, for the Einstein–Maxwell–Vlasov system, \cite{kehle2024extremalblackholeformation} constructed 1-parameter families of solutions that arise in gravitational collapse, which interpolate between non-collapse and sub-extremal black holes, where the threshold solution is an extremal black hole. Then, for the Einstein–Maxwell-neutral scalar field system, \cite{AKU26} gave a complete description of the codimension-1 threshold in a neighborhood of extremal Reissner–Nordström black holes. On one side of the threshold, solutions form asymptotically sub-extremal black holes. On the other side of the threshold, solutions do not collapse and become super-extremal. This type of critical phenomena is absent in our
conjectural picture since in the (spherically symmetric) Einstein-scalar field models considered in the present paper, extremal black holes cannot form.
\subsection{Other results}\label{other results section}

\paragraph{Threshold behavior in semi-linear models.} The near-threshold behavior of solutions of PDEs in transition 
between different regimes has been 
extensively studied in dispersive semi-linear models. 
Some of the first results in this direction concerned stability/instability of the ground state for the nonlinear focusing Klein-Gordon and Schrödinger equations \cite{PayneSattinger1975},
\cite{Weinst}, and in a more general setting 
\cite{GrillakisShatahStrauss1987}, \cite{GrillakisShatahStrauss1990}.
In fact, in these models the ground state is a threshold between the 
dispersive and finite-time blow-up behavior, but the dynamics in its neighborhood can be quite complicated and depend on the specific model.

An additional complication with these models is that the threshold behavior often refers not to a specific transition between 2 different regimes (dispersion and blow-up) but rather to the behavior near the threshold value of the conserved  mass or energy. This allows for the possibility that the same 
``threshold'' may actually support 
different threshold solutions and behaviors.

For example, \cite{Weinst} showed that 
for a mass critical focusing nonlinear Schr\"odinger equation all $H^1$ solutions are global as long as their mass is below that of the ground state. It was then shown in \cite{Merle1993} that the ground state mass is precisely the threshold at which there exists a finite time blow-up solution. Even though this solution lives at the same threshold value of mass as the ground state, it is not close to the ground state but it is the unique minimal mass blow-up solution. Yet, in the neighborhood of the ground state itself the dynamics are different and above the mass of the ground state are described by the type II $\log\log$ blow-up created by a collapsing ground state \cite{MerleRaphael2005Annals}. Even more, the minimal mass blow-up solution can be embedded in a whole family of solutions, blowing up with a pseudoconformal speed, above the critical mass threshold \cite{BourgainWang1997}. It turns out that they form another threshold between scattering and $\log\log$ blow-up regimes \cite{MerleRaphaelSzeftel2013}.

The closest result similar to the critical collapse picture presented in this paper is \cite{NakanishiSchlag2011} for the nonlinear Klein-Gordon equation. In particular, it shows that in that model the ground state is the (local) threshold between dispersive solutions and solutions that blow-up in (forward) finite time. Moreover, the center-stable manifold of this decomposition is a smooth co-dimension 1 manifold consisting of 
solutions scattering (forward in time) to the ground state.

\paragraph{Multi-scale constructions.} The naked singularity solutions constructed in this paper are multi-scale. This is unlike 
any of the previously exhibited, either numerically or mathematically, naked singularities
which were always self-similar 
(continuously, discretely or asymptotically).
In this work, in the interior of the backward light cone from the singular point, 
the two scales are the self-similar 
scale and another smaller scale of the boundary layer near the cone. 
Multi-scale constructions of singular solutions in semi-linear 
PDE models have appeared numerous times before. In contrast to the construction in this paper, they are typically associated with the type II blow-up phenomenon in which 
the scales are those of the collapsing soliton(s) and a self-similar one. See, for example, \cite{BourgainWang1997},\cite{MerleRaphael2005Annals},\cite{KriegerSchlagTataru2009},\cite{RaphaelRodnianski2012} for a very incomplete list of~references.

In the examples discussed above, again in contrast to this paper,
the smaller soliton scale is the interior one, i.e., living near $\{r=0\}$, which is then matched to a self-similar scale. In the problem 
considered in this paper there are no solitons. The approximate ``self-similar'' (remember, the equations are not scale invariant) scale begins directly at $\{r=0\}$ and then gives place to a new dynamics defined on a smaller scale near the cone.

\paragraph{Naked singularities in $3+1$ dimensions.} We mention some additional results regarding naked singularities in $3+1$ dimensions, which are relevant to this paper. For the spherically symmetric Einstein-scalar field system, Christodoulou constructed examples of naked singularities \cite{C94}, which were recently revisited by \cite{Singh1}. Outside of spherical symmetry, \cite{RSR23,SR22} constructed examples of naked singularities for the Einstein vacuum equations. We note that all these examples arise from low regularity initial data, and are not believed to be on the threshold between non-collapse and black hole formation. 

For certain matter models which are prone to singularity formation even in the absence of gravity, there are known examples of naked singularities arising from smooth initial data. The first examples of naked singularities were constructed in \cite{dust} for the spherically symmetric Einstein-dust system. More recently, \cite{euler} constructed examples of naked singularities for the spherically symmetric Einstein--Euler system. Once again, these examples are not believed to arise in critical collapse.

Finally, we discuss some results for the Einstein-scalar field system regarding the instability of naked singularities to black hole formation. In the remarkable work \cite{ChrWCC}, Christodoulou established weak cosmic censorship in spherical symmetry, proving that all naked singularity spacetimes are unstable to black hole formation under rough perturbations. The instability of naked singularities was revisited in \cite{LiuLi}, and using interior perturbations in \cite{li2025interiorinstabilitynakedsingularities}. Furthermore, \cite{LiuLi2} proves the instability of spherically symmetric naked singularity spacetimes under non-spherically symmetric perturbations, while the recent work \cite{An} uses anisotropic perturbations to construct finitely many unstable directions for the examples of \cite{C94}. We note that unlike the results in the present paper, all the instability results mentioned above rely on low regularity perturbations. In fact, the recent work \cite{Zheng,Zheng2} shows that high regularity perturbations of \cite{C94} still lead to naked singularities. 

\subsection{Acknowledgments}
The authors would like to acknowledge Mihalis Dafermos, Christoph Kehle, and Ryan Unger for the helpful discussions and comments on the paper. S. Cicortas is partially supported by a Simons Investigator Award (V. Vicol). I. Rodnianski is supported by a Simons Investigator Award and NSF grant DMS-2405167.

\textbf{AI methodology.} The majority of the paper was completed by November 2025 without the use of AI, and the authors have given talks about the results since. In the final stages of writing the paper, the authors used ChatGPT Astra and Claude Opus to convert hand-drawn figures to Tikz and to check the proofs for errors, resulting in minor modifications. S. Cicortas was supported in part by access to OpenAI models provided through the ChatGPT for Academic Researchers program.

\newpage

\section{The Einstein-scalar field system in circular symmetry}\label{set up section}

\subsection{Circularly symmetric solutions}
We begin by defining circularly symmetric solutions of the Einstein-scalar field equations \eqref{Einstein equations}. Firstly, we make precise the notion of circular symmetry, following the definition in \cite{WCC2}:
\begin{definition} We say that $\big(\mathcal{M},g,\phi\big)$ is circularly symmetric if the group $U(1)$ acts by isometry on $\mathcal{M}$ and preserves the scalar field $\phi.$ Moreover, we require that:
        \[\mathcal{Q}=\mathcal{M}/U(1)\]
    inherits the structure of a $1+1$ dimensional Lorentzian manifold with boundary. Denoting by $\overline{g}$ the metric induced on $\mathcal{Q},$ we also require that the metric $g$ on $\mathcal{M}$ takes the form:
    \[g=\overline{g}+r^2d\sigma_1^2,\]
    where $d\sigma_1^2$ is the standard metric on $S^1.$ Moreover, $r$ and $\phi$ are functions on $\mathcal{Q},$ and $r$ is nonnegative.
\end{definition}

Next, we define the notion of the center of a circularly symmetric solution:
\begin{definition}
    We denote by $\Gamma$ the portion of the boundary of $\mathcal{Q}$ corresponding to the set of fixed points of the action of $U(1)$, and note that $r=0$ on $\Gamma$. We refer to $\Gamma$ as the "center".
\end{definition}

Finally, we introduce the definition of a $C^k$ circularly symmetric solution of \eqref{Einstein equations}:
\begin{definition}
    For any $k\geq2,$ we say that $\big(\mathcal{M},g,\phi\big)$ is a $C^k$ circularly symmetric solution of \eqref{Einstein equations} if the following conditions hold: 
    \begin{itemize}
        \item The manifold with boundary $\mathcal{Q}$ is smooth;
        \item The Lorentzian metric $\overline{g}$ is $C^k$ regular and the functions $r,\phi$ satisfy $r\in C^{k+1}(\mathcal{Q}),\ \phi\in C^{k}(\mathcal{Q}).$
        \item $\big(\overline{g},r,\phi\big)$ satisfy the system of equations \eqref{Einstein equations} on $\mathcal{Q}$.
    \end{itemize}
\end{definition}
In practice, given a circularly symmetric solution $\big(\mathcal{M},g,\phi\big)$, we refer to the corresponding $\big(\mathcal{Q},\overline{g},r,\phi\big)$ as the solution of \eqref{Einstein equations}, or simply $\big(\overline{g},r,\phi\big)$ when the domain of the solution is clear from the context. Moreover, we note that for the purpose of our paper, the solutions will always be written either with respect to double null coordinates, see \Cref{system of equation section}, or Bondi coordinates, see \Cref{Bondi section}.

\subsection{Double null coordinates}\label{system of equation section}
We introduce double null coordinate systems for circularly symmetric solutions, and we express the the Einstein-scalar field equations \eqref{Einstein equations} with respect to double null coordinates. Throughout our work, we use Penrose diagrams drawn with respect to double null coordinates in order to illustrate the causal properties of the solutions.

Any $(1+1)$-dimensional Lorentzian manifold $\big(\mathcal{Q},\overline{g}\big)$ admits double null coordinate systems $(u,v).$ Thus, the circularly symmetric spacetime $\big(\mathcal{M},g\big)$ can be covered by the coordinate system $(u,v,\theta):$
\begin{equation}\label{metric in double null}
    g(u,v)=-\Omega^2(u,v)dudv+r^2(u,v)d\theta^2,
\end{equation}
where $\Omega$ represents the lapse function, and $r$ represents the area radius function.

In order to express the system \eqref{Einstein equations} with respect to double null coordinates, we first compute the following nontrivial Christoffel symbols of the metric $g$ in \eqref{metric in double null}:
\[\Gamma_{uu}^u=\partial_u\log\Omega^2,\ \Gamma_{vv}^v=\partial_v\log\Omega^2,\ \Gamma_{\theta\theta}^u=\Omega^{-2}\partial_vr^2,\ \Gamma_{\theta\theta}^v=\Omega^{-2}\partial_ur^2,\ \Gamma_{u\theta}^{\theta}=\partial_u\log r,\ \Gamma_{v\theta}^{\theta}=\partial_v\log r.\]
Furthermore, we compute the following nontrivial Ricci curvature components:
\begin{align*}
    R_{\theta\theta}&=4\Omega^{-2}r\partial_u\partial_vr,\ R_{uv}=-\partial_u\partial_v\log\Omega^2-r^{-1}\partial_u\partial_vr,\\
    R_{uu}&=-r^{-1}\big(\partial_u^2r+\partial_ur\partial_u\log\Omega^{-2}\big),\ R_{vv}=-r^{-1}\big(\partial_v^2r+\partial_vr\partial_v\log\Omega^{-2}\big).
\end{align*}
As a result, the Einstein-scalar field system equations \eqref{Einstein equations} takes the following form with respect to double null coordinates:
\begin{align}
    2r\partial_u\partial_v\phi&=-\partial_ur\partial_v\phi-\partial_vr\partial_u\phi,\label{wave equation phi}\\
    2\partial_u\partial_vr&=\Lambda\Omega^2r,\label{wave equation r}\\
    2\partial_u\partial_v\log\Omega^{2}&=-2\partial_u\phi\partial_v\phi+\Lambda\Omega^2,\label{wave equation Omega}\\
    \partial_u\big(\Omega^{-2}\partial_ur\big)&=-\Omega^{-2}r(\partial_u\phi)^2,\label{Ray u}\\
    \partial_v\big(\Omega^{-2}\partial_vr\big)&=-\Omega^{-2}r(\partial_v\phi)^2\label{Ray v}.
\end{align}

Next, we express the Hawking mass \eqref{Hawking mass} in terms of double null coordinates:
\begin{equation}\label{Hawking mass double null}
    m(u,v)=4\Omega^{-2}\partial_ur\partial_vr-\Lambda r^2+1.
\end{equation}
Using \eqref{wave equation r} and \eqref{Ray u}-\eqref{Ray v}, we derive the following propagation equations for the Hawking mass:
\begin{align}
    \partial_vm&=-4\Omega^{-2}\partial_ur\cdot r(\partial_v\phi)^2,\label{dv m} \\
    \partial_um&=-4\Omega^{-2}\partial_vr\cdot r(\partial_u\phi)^2.\label{du m}
\end{align}

Finally, we conclude the section by defining two renormalized quantities that play a key role in our analysis. We define the renormalized outgoing derivative of the scalar field by:
\begin{equation}\label{definition of theta}
    \theta=\sqrt{r}\frac{\partial_v\phi}{\partial_vr}.
\end{equation}
We also define the renormalized lapse $\gamma:$
\begin{equation}\label{definition of gamma}
    \gamma=\frac{\Omega^2}{\partial_vr}.
\end{equation}
Using \eqref{definition of theta}-\eqref{definition of gamma}, the Raychaudhuri equation \eqref{Ray v} is equivalent to:
\begin{equation}\label{dv log gamma}
    \partial_v\log\gamma=\frac{r(\partial_v\phi)^2}{\partial_vr}=\theta^2\partial_vr.
\end{equation}

\subsection{Local existence near the center}\label{local existence near center section}

We regard the system \eqref{wave equation phi}-\eqref{Ray v} as consisting of the wave equations \eqref{wave equation phi}-\eqref{wave equation Omega} and the constraint equations \eqref{Ray u}-\eqref{Ray v}. These represent a hyperbolic system, and it is straightforward to show that if we solve the wave equations \eqref{wave equation phi}-\eqref{wave equation Omega} for initial data satisfying the constraint equations \eqref{Ray u}-\eqref{Ray v}, then the constraints are propagated.

We note that local existence results for the double null system of equations \eqref{wave equation phi}-\eqref{Ray v} are standard, see for example \cite[Proposition~1.1]{Dafermos_extension} and \cite[Proposition~2.1]{WCC2}. In general, one prescribes characteristic initial data consisting of $r,\Omega,$ and $\phi$ satisfying the constraint equations on a bifurcate null hypersurface $\{u=u_{\mathrm{in}}\}\cup\{v=v_{\mathrm{in}}\}.$ Moreover, we note that the $(1+1)$-dimensional system is well-posed in any of the four directions, so a solution exists in a neighborhood of $(u_{\mathrm{in}},v_{\mathrm{in}})$.

As a feature of the $(1+1)$-dimensional problem, we can also prescribe non-characteristic initial data, satisfying the constraint equations on a uniformly spacelike or uniformly timelike hypersurface. A distinguished role in our proof is played by prescribing initial data at the center $\Gamma.$

In this section, we briefly explain the local well-posedness for the initial value problem with data at the center $\Gamma.$ While this result is not entirely standard, we only provide a sketch of the argument and explain the main ideas required to reconstruct the result.

\begin{definition}\label{data at center definition}
    We say that a double null gauge is center normalized if:
    \begin{equation}
        \Gamma=\{u=v\},\ \partial_vr(u,u)=\frac{1}{2}.
    \end{equation}
    As a result, we also get that $\partial_ur(u,u)=-\frac{1}{2}.$

    We say that a smooth function $\phi_{\Gamma}$ represents initial data at the center for the equations \eqref{wave equation phi}-\eqref{Ray v}, if the following equations hold in the center normalized gauge:
    \begin{align}
        \phi(u,u)&=\phi_{\Gamma}(u),\  \partial_u\phi(u,u)=\partial_v\phi(u,u)=\frac{1}{2}\frac{d}{du}\phi_{\Gamma}(u),\label{regularity at center for phi}\\
        \Omega^2(u,u)&=1,\ \partial_u\Omega^2(u,u)=\partial_v\Omega^2(u,u)=0.\label{regularity at center for Omega}
    \end{align}
    We note that \eqref{wave equation r} and \eqref{regularity at center for Omega} imply the following regularity conditions on $\Gamma$ in terms of the Hawking mass:
    \begin{equation}\label{regularity at center for m}
        m(u,u)=0,\ \partial_um(u,u)=\partial_vm(u,u)=0.
    \end{equation}
\end{definition}

We state the following local well-posedness result for the above notion of initial data at the center:
\begin{proposition}\label{local existence at center proposition}
    Let $\phi_{\Gamma}$ be smooth in a neighborhood of $u_{\mathrm{in}}.$ For $v_0-u_{\mathrm{in}}>0$ sufficiently small, there exists a unique smooth solution of \eqref{wave equation phi}-\eqref{Ray v} with initial data at the center given by $\phi_{\Gamma}$, defined in:
    \[D_{u_{\mathrm{in}},v_0}=\big\{(u,v):\ u_{\mathrm{in}}\leq u\leq v\leq v_0\big\}.\]
\end{proposition}
\begin{proof}[Proof sketch.]
    First, we argue that it suffices to work with the wave equations \eqref{wave equation phi}-\eqref{wave equation Omega}. The equation \eqref{wave equation r} implies that $\partial_u\partial_vr=0$ on $\Gamma,$ so the gauge conditions at the center further imply that $\partial_u^2r=\partial_v^2r=0$ on $\Gamma.$ As a result, the constraint equations \eqref{Ray u}-\eqref{Ray v} hold on $\Gamma,$ and they are propagated in evolution as argued above.

    Next, we prove existence and uniqueness for the system of wave equations \eqref{wave equation phi}-\eqref{wave equation Omega}. We note that \eqref{wave equation phi} degenerates at $\Gamma,$ so we cannot simply use standard local existence results. We define the coordinates: \[t=\frac{v+u}{2},\ \rho=\frac{v-u}{2}.\]
    The system \eqref{wave equation phi}-\eqref{wave equation Omega} can be written as follows:
    \begin{align}
        \partial_{\rho}^2\phi-\partial_t^2\phi+\frac{1}{r}\partial_{\rho}r\partial_{\rho}\phi&=\frac{1}{r}\partial_tr\partial_t\phi,\label{rho t 1}\\
        \partial_{\rho}^2r-\partial_t^2r&=2|\Lambda|\Omega^2r,\label{rho t 2}\\
        \partial_{\rho}^2\log\Omega^2-\partial_t^2\log\Omega^2&=(\partial_t\phi)^2-(\partial_{\rho}\phi)^2+2|\Lambda|\Omega^2.\label{rho t 3}
    \end{align}
    According to \Cref{data at center definition}, the initial data at $\Gamma=\{\rho=0\}$ is given by:
\begin{equation}\label{rho t data}
    r(0,t)=0,\ \partial_{\rho}r(0,t)=1,\ \log\Omega^2(0,t)=\partial_{\rho}\log\Omega^2(0,t)=0,\ \phi(0,t)=\phi_{\Gamma}(t),\ \partial_{\rho}\phi(0,t)=0.
\end{equation}

Proving local well-posedness for \eqref{rho t 1}-\eqref{rho t 3} with data given by \eqref{rho t data} is straightforward, using a Picard iteration argument. The key ingredient is the a-priori estimate for any $(u,v)\in D_{u_{\mathrm{in}},v_0},\ 0\leq\rho'\leq\rho:$
\[\int_{u+\rho'}^{v-\rho'}\big((\partial_t\phi)^2+(\partial_{\rho}\phi)^2\big)(\rho',t')dt'+\int_0^{\rho'}\int_{u+\rho''}^{v-\rho''}\frac{\partial_{\rho}r}{r}(\partial_{\rho}\phi)^2(\rho'',t')dt'd\rho''+\int_0^{\rho'}\big(\partial_t\phi+\partial_{\rho}\phi\big)^2(\rho'',u+\rho'')d\rho''\]\[+\int_0^{\rho'}\big(\partial_t\phi-\partial_{\rho}\phi\big)^2(\rho'',v-\rho'')d\rho''\leq\int_u^v\left(\frac{d\phi_{\Gamma}}{dt}\right)^2dt'+\int_0^{\rho'}\int_{u+\rho''}^{v-\rho''}\frac{1}{r\partial_{\rho}r}(\partial_tr)^2(\partial_t\phi)^2(\rho'',t')dt'd\rho''.\]
We note that the wave estimates needed for equations \eqref{rho t 2}-\eqref{rho t 3} are standard. Moreover, similar estimates hold at higher order, when commuting the system \eqref{rho t 1}-\eqref{rho t 3} with any number of $\partial_t$ derivatives. The essential point is that $\partial_t^ir(0,t)=0$ and  $\partial_t^j\partial_{\rho}r(0,t)=0$, for any $i\geq 0,\ j\geq 1$.

One can prove by induction that the solution is smooth in $D_{u_{\mathrm{in}},v_0}.$ For future use, we compute here the higher order $\partial_{\rho}$ derivatives at $\Gamma$. For any $i\geq0$ and $\xi\in\{r,\Omega^2,\phi\},$ we denote $\xi_i(t)=(\partial_{\rho}^i\xi)|_{\Gamma}(t).$ We then obtain for any $l\geq0:$
\begin{align*}
    (l+2)\phi_{l+2}=&(l+1)\frac{d^2\phi_{l}}{dt^2}-\mathbf{1}_{l>0}\sum_{i=0}^{l-1}\binom{l+1}{i}\bigg[r_{l-i+1}\bigg(\phi_{i+2}-\frac{d^2\phi_{i}}{dt^2}\bigg)+r_{l-i+2}\phi_{i+1}-\frac{dr_{l-i+1}}{dt}\cdot\frac{d\phi_{i}}{dt}\bigg],\\
    r_{l+2}=&\frac{d^2r_{l}}{dt^2}+2|\Lambda|\sum_{i=0}^l\binom{l}{i}r_i\Omega^2_{l-i},\\
    \Omega^2_{l+2}=&-\mathbf{1}_{l>0}\sum_{i=0}^{l-1}\binom{l}{i}\Omega^2_{i+2}\Omega^2_{l-i}+\sum_{i=0}^{l}\binom{l}{i}\bigg(\Omega^2_{l-i}\frac{d^2\Omega^2_{i}}{dt^2}+\Omega^2_{i+1}\Omega^2_{l-i+1}-\frac{d\Omega^2_{i}}{dt}\cdot\frac{d\Omega^2_{l-i}}{dt}\bigg)\\
    &+\sum_{|(i_1,i_2,i_3,i_4)|=l}\binom{l}{i_1,i_2,i_3,i_4}\bigg(\Omega^2_{i_1}\Omega^2_{i_2}\frac{d\phi_{i_3}}{dt}\cdot\frac{d\phi_{i_4}}{dt}-\Omega^2_{i_1}\Omega^2_{i_2}\phi_{i_3+1}\phi_{i_4+1}\bigg)\\&+2|\Lambda|\sum_{|(i_1,i_2,i_3)|=l}\binom{l}{i_1,i_2,i_3}\Omega^2_{i_1}\Omega^2_{i_2}\Omega^2_{i_3},
\end{align*}
where we denote by $\mathbf{1}_{l>0}(l)$ the characteristic function of $\{l\in\mathbb{N}: l>0\}.$
\end{proof}

\subsection{Bondi coordinates}\label{Bondi section}
In this section, we introduce Bondi coordinates, which will be useful for proving difference estimates in \Cref{instability to non-collapse section}. We make the change of coordinates from double null coordinates to Bondi coordinates:
\[(u,v)\rightarrow\big(u,r(u,v)\big).\]
With respect to the Bondi coordinates $(u,r)$, the metric \eqref{metric in double null} takes the form:
\begin{equation}\label{metric in Bondi}
    g=-e^{2\nu}du^2-2e^{\nu+\lambda}dudr+r^2d\theta^2.
\end{equation}
In Bondi coordinates, the unknowns in the system \eqref{Einstein equations} are $\big(\nu,\lambda,\phi\big).$ We also define the quantity $\overline{\gamma}=e^{\nu-\lambda}.$ The relation between the double null unknowns $\big(r,\Omega,\phi\big)$ and the Bondi unknowns is:
\begin{equation}\label{gamma gamma bar in Bondi}
    \gamma=2e^{\nu+\lambda},\ -2\partial_ur=\overline{\gamma}=e^{\nu-\lambda},
\end{equation}
It is convenient to consider $\big(\gamma,\overline{\gamma},\phi\big)$ as the unknowns in Bondi coordinates.

Next, we express the Hawking mass \eqref{Hawking mass} in terms of Bondi coordinates:
\begin{equation}\label{Hawking mass Bondi}
    m(u,r)=1-2\cdot\frac{\overline{\gamma}}{\gamma}-\Lambda r^2=1-e^{-2\lambda}-\Lambda r^2.
\end{equation}

We fix the residual gauge freedom to rescale the $u$ coordinate by setting $\nu=0$ on $\Gamma.$ Since $m$ vanishes at the center, we also have that $\lambda=0,\ \gamma=2,\ \overline{\gamma}=1$ on $\Gamma.$

We notice that $\partial_r$ is a future directed outgoing null vector. We then define the future directed ingoing null vector:
\begin{equation}\label{definition of n}
    n=\partial_u-\frac{1}{2}\overline{\gamma}\partial_r.
\end{equation}

The system of equations \eqref{wave equation phi}-\eqref{Ray v} is equivalent to:
\begin{align}
    &2\partial_u\partial_r\phi+\frac{1}{r}\partial_u\phi-\frac{1}{r}\partial_r\big(r\overline{\gamma}\partial_r\phi\big)=0\label{wave eq Bondi}\\
    &\partial_r\log\gamma=r\big(\partial_r\phi\big)^2\label{dr gamma Bondi}\\
    &\partial_r\log\overline{\gamma}=-2r\Lambda e^{2\lambda}\label{dr gamma bar Bondi}\\
    &nm=-4r\gamma^{-1}\big(n\phi\big)^2\label{n m Bondi}\\
    &\partial_rm=re^{-2\lambda}\big(\partial_r\phi\big)^2.\label{dr m Bondi}
\end{align}

For the purpose of \Cref{instability to non-collapse section}, we will need to convert $C^3$ estimates from double null coordinates to Bondi coordinates. For this, we will use the following equations:
\begin{align}
    nf\big(u,r(u,v)\big)&=\partial_uf(u,v),\label{n to double null}\\
    \partial_rf\big(u,r(u,v)\big)&=\frac{\partial_vf}{\partial_vr}(u,v),\label{dr to double null}\\
    \partial_r^2f\big(u,r(u,v)\big)&=\frac{\partial_v^2f}{(\partial_vr)^2}(u,v)-\frac{\partial_v^2r\partial_vf}{(\partial_vr)^3}(u,v),\label{dr2 to double null}\\
    \partial_r^3f\big(u,r(u,v)\big)&=\frac{\partial_v^3f}{(\partial_vr)^3}(u,v)-\frac{3\partial_v^2r\partial_v^2f}{(\partial_vr)^4}(u,v)-\frac{\partial_v^3r\partial_vf}{(\partial_vr)^4}(u,v)+\frac{3\big(\partial_v^2r\big)^2\partial_vf}{(\partial_vr)^5}(u,v).\label{dr3 to double null}
\end{align}
Furthermore, we will need to convert $C^2$ difference estimates from double null coordinates to Bondi coordinates. Let $f$ and $f_{\epsilon}$ be functions of the Bondi coordinates $(u,r)$ and $(u,r_{\epsilon}).$ Assume we have the changes of coordinates $(u,v)\rightarrow\big(u,r(u,v)\big)$ and $(u,v)\rightarrow\big(u,r_{\epsilon}(u,v)\big)$. Then for $0\leq i\leq 2$:
\begin{equation}\label{difference in Bondi}
    \big(\partial_{r_{\epsilon}}^if_{\epsilon}-\partial_{r}^if\big)\big(u,r(u,v)\big)=\partial_{r_{\epsilon}}^if_{\epsilon}\big(u,r_{\epsilon}(u,v)\big)-\partial_{r}^if\big(u,r(u,v)\big)+\int_{r_{\epsilon}(u,v)}^{r(u,v)}\partial_{r_{\epsilon}}^{i+1}f_{\epsilon}(u,r')dr'.
\end{equation}

\section{The region near the center}\label{first region section}

The goal of this section is to construct solutions of the system \eqref{wave equation phi}-\eqref{Ray v} in a region near the center $\Gamma.$ The region is suitably chosen, so that the solutions are self-similar at leading order. Moreover, the solutions constructed become singular at the point $b_{\Gamma}=\overline{\Gamma}\backslash\Gamma.$ We state the main result of the section:
\begin{proposition}\label{main proposition region I}
    For any $\frac{3}{4}\leq c^2<1,$ we fix the constants $\alpha=c^2(c^2+1)$ and $z=-2-\frac{1}{2c^2}.$ For any $u_{\mathrm{in}}<0,$ we define the region:
    \begin{equation}\label{definition of RI}
        \mathcal{R}^I:=\Big\{(u,v):\ u_{\mathrm{in}}\leq u<0,\ u\leq v\leq -4^{z}|\Lambda|^{\frac{1}{c^2}}|u|^{1+\frac{\alpha}{c^2}}\Big\},
    \end{equation}
    referred to as the "region near the center". We denote by $\big(\overline{g},r,\phi)$ the solution of \eqref{wave equation phi}-\eqref{Ray v} in a center normalized double null gauge $(u,v)$, with initial data at the center $\Gamma=\big\{(u,u):\ u_{\mathrm{in}}\leq u<0\big\}$ given by:
    \begin{equation}\label{data phi at center}
    \phi_{\Gamma}(u)=-c\log(-u),
    \end{equation}
    and we denote by $\Omega$ the lapse of the metric $\overline{g}.$

    Then, for $|u_{\mathrm{in}}|$ sufficiently small in terms of $c$ and $\Lambda,$ the solution $\big(\overline{g},r,\phi)$ exists in the region $\mathcal{R}^I,$ is $C^{\infty}_{u,v}$ smooth, and satisfies quantitative $C^3_{u,v}$ estimates, as made precise in \Cref{pointwise estimates I section}. Moreover, the solution becomes singular at the point $b_{\Gamma}=\overline{\Gamma}\backslash\Gamma=(0,0).$
\end{proposition}

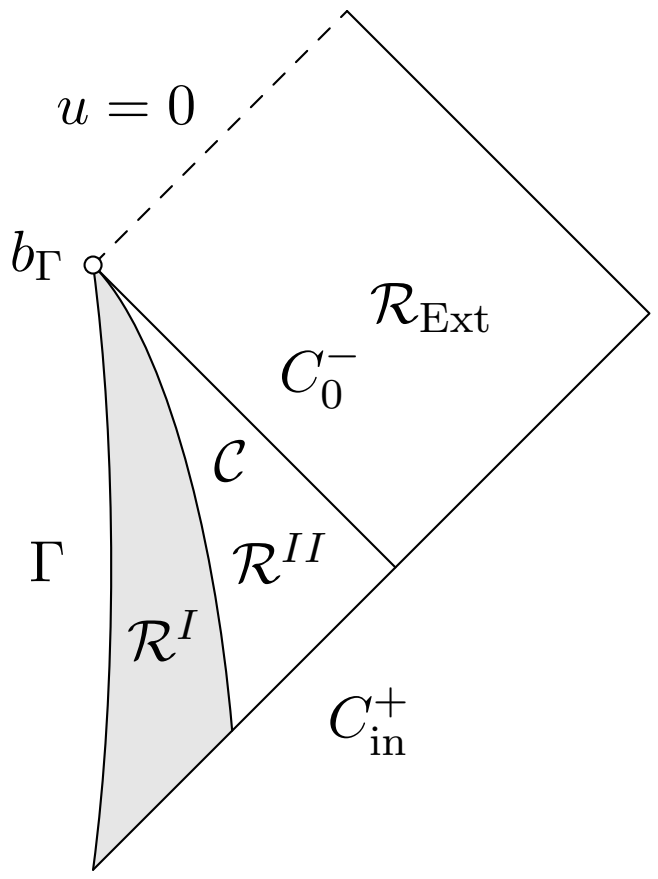
\begin{figure}[H]
  \centering
  \begin{tikzpicture}[
   scale=0.8,
    line width=0.4pt,
    line cap=round,
    line join=round,
    every node/.style={inner sep=2pt,outer sep=0pt}
  ]
    \path[use as bounding box] (-1.00,-2.45) rectangle (5.10,5.45);

    \coordinate (G0) at (0,-2);
    \coordinate (bG) at (0,3);
    \coordinate (Cbase) at (1.15,-0.85);
    \coordinate (Czero) at (2.5,0.5);
    \coordinate (Outer) at (4.6,2.6);
    \coordinate (Top) at (2.1,5.1);

    \fill[gray!20]
      (bG) .. controls (0.55,2.45) and (1.00,0.90) .. (Cbase)
      -- (G0)
      .. controls (0.2,-0.5) and (0.2,1.5) .. (bG)
      -- cycle;

    \draw (G0) .. controls (0.2,-0.5) and (0.2,1.5) .. (bG);
    \draw (G0) -- (Outer) -- (Top);
    \draw (bG) -- (Czero);
    \draw (bG) .. controls (0.55,2.45) and (1.00,0.90) .. (Cbase);
    \draw[dashed] (bG) -- (Top);

    \node[anchor=east] at (-0.14,0.55) {$\Gamma$};
    \node[anchor=east] at (-0.14,3.08) {$b_{\Gamma}$};
    \node[anchor=south east] at (0.94,4.08) {$u=0$};
    \node[anchor=west] at (0.91,1.38) {$\mathcal C$};
    \node[anchor=south west] at (1.45,1.73) {$C_0^-$};
    \node[anchor=north west] at (1.85,-0.40) {$C_{\mathrm{in}}^+$};
    \node at (0.59,-0.06) {$\mathcal R^I$};
    \node at (1.55,0.58) {$\mathcal R^{II}$};
    \node at (2.80,2.65) {$\mathcal R_{\mathrm{Ext}}$};

    \filldraw[draw=black,fill=white] (bG) circle[radius=2pt];
  \end{tikzpicture}
  \caption{The region near the center $\mathcal R^I$.
    The solutions in $\mathcal R^{II}$ \\ and $\mathcal R_{\mathrm{Ext}}$ 
    are constructed in ~\Cref{second region section}
    and~\Cref{exterior region section}.}
  \label{fig:region-near-center}
\end{figure}

We remark that the restriction $c^2\geq\frac{3}{4}$ is not sharp, but it simplifies computations in view of \Cref{second region section}. Additionally, the argument of the current section can be carried out for any $\frac{5}{4}<\alpha<2$ and $z<0.$ The choices made in \Cref{main proposition region I} will also simplify our computations in \Cref{second region section}.

The main idea of the proof of \Cref{main proposition region I} is that the solution $\big(\overline{g},r,\phi)$ is approximately self-similar in the region $\mathcal{R}^I.$ Indeed, the initial data in \eqref{data phi at center} is consistent with self-similarity at $\Gamma.$ We recall that the system \eqref{wave equation phi}-\eqref{Ray v} does not admit scaling symmetry, due to the cosmological constant. However, the terms containing $\Lambda$ are negligible near $\Gamma,$ see for example the RHS of \eqref{wave equation r}. In \Cref{Garfinkle section}, we drop the terms containing $\Lambda$ to construct a self-similar approximate solution, referred to as the Garfinkle approximation. In \Cref{proof of proposition I section}, we carry out the proof of \Cref{main proposition region I} in two steps. Firstly, we use a bootstrap argument in \Cref{bootstrap argument I section} to show that the solution $\big(\overline{g},r,\phi)$ indeed exists in the region $\mathcal{R}^I$ and agrees at leading order with the Garfinkle approximation. We note that $\mathcal{R}^I$ is defined to be precisely the region where this approximation holds. We then prove quantitative pointwise estimates for the solution in \Cref{pointwise estimates I section}.

\subsection{The Garfinkle approximation}\label{Garfinkle section}
We follow the idea of Garfinkle \cite{Garfinkle} to construct an approximate solution for \eqref{wave equation phi}-\eqref{Ray v} in the region near the center, where the presence of the cosmological constant is negligible. We set $\Lambda=0$ in the system \eqref{wave equation phi}-\eqref{Ray v}, to get the new system of equations:
\begin{align}
    2r\partial_u\partial_v\phi&=-\partial_ur\partial_v\phi-\partial_vr\partial_u\phi,\label{wave equation phi L=0}\\
    \partial_u\partial_vr&=0,\label{wave equation r L=0}\\
    \partial_u\partial_v\log\Omega^{2}&=-\partial_u\phi\partial_v\phi,\label{wave equation Omega L=0}\\
    \partial_u\big(\Omega^{-2}\partial_ur\big)&=-\Omega^{-2}r(\partial_u\phi)^2,\label{Ray u L=0}\\
    \partial_v\big(\Omega^{-2}\partial_vr\big)&=-\Omega^{-2}r(\partial_v\phi)^2\label{Ray v L=0}.
\end{align} 

For any $\frac{3}{4}\leq c^2<1,$ we solve the system \eqref{wave equation phi L=0}-\eqref{Ray v L=0} in a center normalized double null gauge $(u,v)$, with initial data at $\Gamma=\big\{(u,u):\ u<0\big\}$ given by:
\begin{equation}\label{ansatz phi 0 at center}
    \phi_{\mathrm{Gar},\Gamma}(u)=-c\log(-u).
\end{equation}

We denote the resulting solution by $\big(\overline{g}_{\mathrm{Gar}},r_{\mathrm{Gar}},\phi_{\mathrm{Gar}}),$ with lapse function $\Omega_{\mathrm{Gar}}$. For the rest of the section, we construct the solution explicitly in its maximal domain of existence and establish quantitative estimates, which are summarized below in \Cref{Garfinkle approximation proposition}. Since the initial data becomes singular at $b_{\Gamma}=(0,0),$ the maximal domain of existence for the solution $\big(\overline{g}_{\mathrm{Gar}},r_{\mathrm{Gar}},\phi_{\mathrm{Gar}})$ is a subset of:
\[D_{0}=\big\{(u,v):\ u\leq v< 0\big\}.\]

The gauge condition $\partial_vr_{\mathrm{Gar}}|_{\Gamma}=-\partial_ur_{\mathrm{Gar}}|_{\Gamma}=\frac{1}{2}$ and equation \eqref{wave equation r L=0} imply that for all $(u,v)\in D_0$:
\begin{equation}\label{r0 formula}
    r_{\mathrm{Gar}}(u,v)=\frac{v-u}{2}.
\end{equation}

Next, there exists a unique solution of \eqref{wave equation phi L=0} with data \eqref{ansatz phi 0 at center} at $\Gamma$, which satisfies the regularity condition $\partial_u\phi_{\mathrm{Gar}}|_{\Gamma}=\partial_v\phi_{\mathrm{Gar}}|_{\Gamma}$. Moreover, in view of \eqref{r0 formula}, the equation \eqref{wave equation phi L=0} is linear and decouples from the rest of the system, so $\phi_{\mathrm{Gar}}$ exists everywhere in $D_0.$ To find $\phi_{\mathrm{Gar}}$, we consider the self-similar ansatz:
\begin{equation}\label{ansatz phi 0}
    \phi_{\mathrm{Gar}}(u,v)=-c\log(-u)+\psi\bigg(\frac{v}{u}\bigg).
\end{equation}
Equation \eqref{wave equation phi L=0} implies that $\psi$ satisfies the following ODE with respect to the self-similar variable $x=\frac{v}{u}$:
\begin{equation}\label{ODE Garfinkle}
    2(x^2-x)\psi''(x)+(3x-1)\psi'(x)+c=0.
\end{equation}
We note that \eqref{ODE Garfinkle} is equivalent to the ODE obtained by Garfinkle, where \cite{Garfinkle} uses the notation $x=1-2R.$ The unique solution which is regular at $x=1$ and satisfies $\psi(1)=0$ is given by $\psi:[0,1]\rightarrow\mathbb{R}$:
\[\psi(x)=-2c\log\bigg(\frac{1}{2}\big(1+\sqrt{x}\big)\bigg).\]
We substitute this formula in \eqref{ansatz phi 0}, to get that $\phi_{\mathrm{Gar}}:D_0\rightarrow\mathbb{R}$ is given by:
\begin{equation}\label{phi0 formula}
    \phi_{\mathrm{Gar}}(u,v)=-c\log(-u)-2c\log\bigg(\frac{1}{2}\big(1+\sqrt{v/u}\big)\bigg).
\end{equation}

In order to compute $\Omega_{\mathrm{Gar}}$ and $\gamma_{\mathrm{Gar}}$, we use \eqref{Ray v L=0} (or equivalently \eqref{dv log gamma} with $\Lambda=0$). In the center normalized gauge, we have that  $\Omega_{\mathrm{Gar}}=1$ at $\Gamma.$ Thus, we obtain for all $(u,v)\in D_0$:
\begin{equation}\label{gamma0 formula}
    \gamma_{\mathrm{Gar}}(u,v)=\frac{\Omega^2_{\mathrm{Gar}}}{\partial_vr_{\mathrm{Gar}}}(u,v)=2\bigg(\frac{\big(1+\sqrt{v/u}\big)^2}{4\sqrt{v/u}}\bigg)^{2c^2}.
\end{equation}

We conclude this section by summarizing the results proved above. We also record here some quantitative bounds for the solution $\big(\overline{g}_{\mathrm{Gar}},r_{\mathrm{Gar}},\phi_{\mathrm{Gar}}),$ which follow directly from the formulas provided.
\begin{proposition}\label{Garfinkle approximation proposition}
    For any $\frac{3}{4}\leq c^2<1,$ the triple $\big(r_{\mathrm{Gar}},\Omega_{\mathrm{Gar}},\phi_{\mathrm{Gar}})$ defined in $D_0$ by \eqref{r0 formula}, \eqref{phi0 formula}, and \eqref{gamma0 formula} is the unique solution in center normalized double null gauge of the system \eqref{wave equation phi L=0}-\eqref{Ray v L=0}, with initial data at $\Gamma=\big\{(u,u):\ u<0\big\}$ given by \eqref{ansatz phi 0 at center}. Moreover, the following bounds hold for all $(u,v)\in D_0$:
    \begin{align}
        &\big|\partial_u\phi_{\mathrm{Gar}}\big|\leq|u|^{-1},\ \big|\partial_v\phi_{\mathrm{Gar}}\big|\leq|uv|^{-1/2},\ \big|\partial_u\partial_v\phi_{\mathrm{Gar}}\big|\leq|u|^{-3/2}|v|^{-1/2},\label{bounds for phi0 up to 2 der} \\
        &\big|\partial_v^2\phi_{\mathrm{Gar}}\big|\leq|u|^{-1/2}|v|^{-3/2},\ \big|\partial_u\partial_v^2\phi_{\mathrm{Gar}}\big|\leq|uv|^{-3/2},\ \big|\partial_v^3\phi_{\mathrm{Gar}}\big|\leq|u|^{-1/2}|v|^{-5/2},\label{bounds for phi0 3 der} \\
        &\big|\partial_v\log\Omega^2_{\mathrm{Gar}}\big|\leq|v|^{-1},\ \big|\partial_v^2\log\Omega^2_{\mathrm{Gar}}\big|\leq|v|^{-2}.\label{bounds for Omega0}
    \end{align}
\end{proposition}
\begin{remark}
    The argument of this section can be carried out for any $c\in\mathbb{R},$ but in view of \Cref{main proposition region I}, we restrict to $\frac{3}{4}\leq c^2<1.$ For general $c\in\mathbb{R},$ the corresponding constants in the estimates \eqref{bounds for phi0 up to 2 der}-\eqref{bounds for phi0 3 der} and \eqref{bounds for Omega0} are $|c|,$ respectively $c^2.$
\end{remark}
For the rest of the paper, we refer to $\big(\overline{g}_{\mathrm{Gar}},r_{\mathrm{Gar}},\phi_{\mathrm{Gar}})$ as the \textit{Garfinkle approximation with parameter~$c.$} At this stage, this is simply an exact solution of \eqref{wave equation phi L=0}-\eqref{Ray v L=0}. However, in the next section we will show that in the region near the center $\mathcal{R}^I$, $\big(\overline{g}_{\mathrm{Gar}},r_{\mathrm{Gar}},\phi_{\mathrm{Gar}}),$ represents an approximation for the solution of \eqref{wave equation phi}-\eqref{Ray v} that we aim to construct in \Cref{main proposition region I}.

\subsection{The proof of \Cref{main proposition region I}}\label{proof of proposition I section}
The goal of this section is to prove \Cref{main proposition region I}. The essential part of the proof is showing that the Garfinkle approximation with parameter $c$, as constructed in \Cref{Garfinkle section}, represents an approximation for the solution $\big(\overline{g},r,\phi)$ in the region $\mathcal{R}^I.$ For this purpose, we prove estimates for the difference of $\big(\overline{g},r,\phi)$ and $\big(\overline{g}_{\mathrm{Gar}},r_{\mathrm{Gar}},\phi_{\mathrm{Gar}}),$ which show that the two agree at leading order. We note that the region $\mathcal{R}^I$ itself is defined precisely so that the approximation is valid here. We first carry out a bootstrap argument in \Cref{bootstrap argument I section}, then establish $C^3_{u,v}$ pointwise bounds in \Cref{pointwise estimates I section}.

We make the notation convention for the rest of this section that we write $x\lesssim y$ for any quantities $x,y\geq0$ if there is a constant $C\big(c,|\Lambda|\big)>0$ such that $x\leq Cy.$ Similarly,  we write $x\sim y$ if there exist constants $C_1\big(c,|\Lambda|\big),C_2\big(c,|\Lambda|\big)>0$ such that $C_1y\leq x\leq C_2y.$ Additionally, for any quantity $\xi$ we denote $\widetilde{\xi}=\xi-\xi_{\mathrm{Gar}}.$

\subsubsection{The bootstrap argument}\label{bootstrap argument I section}
In this section, we use a bootstrap argument to prove that the solution $\big(\overline{g},r,\phi)$ exists in the region $\mathcal{R}^I$. For any $(\widetilde{u},\widetilde{v})\in \mathcal{R}^I,$ we define the triangular region:
\[\mathcal{R}^I_{\widetilde{u},\widetilde{v}}:=\mathcal{R}^I\cap\Big\{(u,v):\ \widetilde{u}\leq u\leq\widetilde{v},\ u\leq v\leq\widetilde{v}\Big\}.\]

For some $\delta_1,\delta_2,\delta_3\in(0,1)$ to be determined in the course of the proof, we make the following bootstrap assumptions for any $(u,v)\in \mathcal{R}^I_{\widetilde{u},\widetilde{v}}:$
\begin{equation}\label{A1 I}
    \int_{u}^v\big(\widetilde{\partial_v\phi}\big)^2(u,v')dv'+\int_u^v\big(\widetilde{\partial_u\phi}\big)^2(u',v)du'\leq r\cdot|u|^{\delta_1},
\end{equation}
\begin{equation}\label{A2 I}
    \big|\widetilde{\log\gamma}\big|\leq|u|^{\delta_2},
\end{equation}
\begin{equation}\label{A3 I}
    \big|\widetilde{\partial_vr}\big|\leq|u|^{\delta_3}.
\end{equation}

In the first step of the proof, we show that we can improve the bootstrap assumptions, so \eqref{A1 I}-\eqref{A3 I} actually hold with better constants in $\mathcal{R}^I_{\widetilde{u},\widetilde{v}}$. At first, we note that the choice of initial data \eqref{data phi at center}, \eqref{ansatz phi 0 at center}, and the center normalized double null gauge choice imply that $\big(\overline{g},r,\phi)$ agrees to first order with $\big(\overline{g}_{\mathrm{Gar}},r_{\mathrm{Gar}},\phi_{\mathrm{Gar}})$ at the center, so the bootstrap assumptions hold initially.

As a consequence of the bootstrap assumptions \eqref{A2 I}-\eqref{A3 I} and \eqref{r0 formula}, we get the preliminary estimates for any $(u,v)\in \mathcal{R}^I_{\widetilde{u},\widetilde{v}}:$
\begin{equation}\label{prelim est I}
    \big|\widetilde{\gamma}\big|\lesssim|u|^{\delta_2}|\gamma_{\mathrm{Gar}}|,\ |\gamma|\sim|\gamma_{\mathrm{Gar}}|,\ \big|\widetilde{r}\big|\lesssim|u|^{\delta_3}|v-u|,\ r\sim|u|-|v|.
\end{equation}

We first improve the bootstrap assumption \eqref{A3 I}, which also justifies our definition of $\mathcal{R}^I$ in \eqref{definition of RI}. Taking the difference of the equations \eqref{wave equation r} and \eqref{wave equation r L=0} implies that for any $(u,v)\in \mathcal{R}^I_{\widetilde{u},\widetilde{v}}:$
\[\big|\widetilde{\log\partial_vr}\big|(u,v)\lesssim\int_u^v|r\cdot\gamma|(u',v)du'\lesssim r^2(u,v)\bigg|\frac{u}{v}\bigg|^{c^2},\]
where we also used \eqref{prelim est I} and \eqref{gamma0 formula}. We point out that $\mathcal{R}^I$ was defined precisely so that the RHS is small for $|u_{\mathrm{in}}|$ small enough, which then implies that for any $(u,v)\in \mathcal{R}^I_{\widetilde{u},\widetilde{v}}:$
\begin{equation}\label{improved bound for dv r I}
    \big|\widetilde{\partial_vr}\big|(u,v)\lesssim r^2\bigg|\frac{u}{v}\bigg|^{c^2}\lesssim|u|^{2-\alpha},
\end{equation}
which improves \eqref{A3 I} once we set $\delta_3=\frac{2-\alpha}{2}<2-\alpha$, provided that $|u_{\mathrm{in}}|$ is sufficiently small in terms of $c,\Lambda.$ At this point, we can also establish the following estimates for any $(u,v)\in \mathcal{R}^I_{\widetilde{u},\widetilde{v}}:$
\begin{align}
    \big|\widetilde{\partial_ur}\big|(u,v)&\lesssim\int_u^v|r\cdot\gamma|(u,v')dv'\lesssim \min\bigg(r^2\bigg|\frac{u}{v}\bigg|^{c^2},r|u|\bigg),\label{bound for du r I}\\
    |\widetilde{r}|(u,v)&\lesssim\min\bigg(r^3\bigg|\frac{u}{v}\bigg|^{c^2},r^2|u|\bigg).\label{bound for r I}
\end{align}

Next, we improve the bootstrap assumption \eqref{A2 I}. Using \eqref{dv log gamma}, we get for any $(u,v)\in \mathcal{R}^I_{\widetilde{u},\widetilde{v}}:$
\[\big|\partial_v\widetilde{\log\gamma}\big|\lesssim r_{\mathrm{Gar}}(\partial_v\phi_{\mathrm{Gar}})^2\big|\widetilde{\partial_vr}\big|+(\partial_v\phi_{\mathrm{Gar}})^2|\widetilde{r}|+|u|\cdot\big|\widetilde{\partial_v\phi}\big|^2+|u|\cdot\big|\partial_v\phi_{\mathrm{Gar}}\big|\cdot\big|\widetilde{\partial_v\phi}\big|.\]
We integrate this equation, using \eqref{bounds for phi0 up to 2 der}, \eqref{A1 I}, \eqref{improved bound for dv r I}, and \eqref{bound for r I}, to get for any $(u,v)\in \mathcal{R}^I_{\widetilde{u},\widetilde{v}}:$
\begin{align*}
    \big|\widetilde{\log\gamma}\big|(u,v)&\lesssim\int_u^v\bigg(r^3|u|^{c^2-1}|v'|^{-c^2-1}+|u|\cdot\big|\widetilde{\partial_v\phi}\big|^2+|u|^{\frac{1}{2}}|v'|^{-\frac{1}{2}}\big|\widetilde{\partial_v\phi}\big|\bigg)(u,v')dv'\\
    &\lesssim |u|^{2-\alpha}+|u|^{2+\delta_1}+\sqrt{|\log|u||}\cdot|u|.
\end{align*}
We recall that our choice of $\alpha$ implies that $0<2-\alpha<1.$ We improve the assumption \eqref{A2 I} once we set $\delta_2=\frac{2-\alpha}{2}<2-\alpha$, provided that $|u_{\mathrm{in}}|$ is sufficiently small in terms of $c$ and $\Lambda.$

In order to improve the bootstrap assumption \eqref{A1 I}, we need to use energy estimates. The estimate used is similar \Cref{local existence near center section}, but in the current case we work in double null coordinates and we also subtract the Garfinkle approximation. Using \eqref{wave equation phi} and \eqref{wave equation phi L=0}, we derive the energy identity:
\begin{equation}\label{energy identity I}
    \partial_v\big(\widetilde{\partial_u\phi}\big)^2-\partial_u\big(\widetilde{\partial_v\phi}\big)^2+\frac{1}{2r}\big(\widetilde{\partial_u\phi}-\widetilde{\partial_v\phi}\big)^2=I+II,
\end{equation}
where the error terms on the RHS satisfy the bounds:
\begin{align}
    |I|&\leq\frac{1}{r}\big|\widetilde{\partial_vr}\cdot\widetilde{\partial_u\phi}\cdot\widetilde{\partial_v\phi}\big|+\frac{1}{r}\big|\widetilde{\partial_ur}\cdot(\widetilde{\partial_v\phi})^2\big|+\frac{1}{r}\big|\widetilde{\partial_ur}\cdot\widetilde{\partial_u\phi}\cdot\widetilde{\partial_v\phi}\big|+\frac{1}{r}\big|\widetilde{\partial_vr}\cdot(\widetilde{\partial_u\phi})^2\big|,\label{error I in I}\\
    |II|&\leq\big|\partial_u\phi_{\mathrm{Gar}}\widetilde{\partial_v\log r}\widetilde{\partial_v\phi}\big|+\big|\partial_v\phi_{\mathrm{Gar}}\widetilde{\partial_u\log r}\widetilde{\partial_v\phi}\big|+\big|\partial_u\phi_{\mathrm{Gar}}\widetilde{\partial_v\log r}\widetilde{\partial_u\phi}\big|+\big|\partial_v\phi_{\mathrm{Gar}}\widetilde{\partial_u\log r}\widetilde{\partial_u\phi}\big|.\label{error II in I}
\end{align}
Using the fact that $\widetilde{\partial_u\phi}|_{\Gamma}=\widetilde{\partial_v\phi}|_{\Gamma}=0,$ we integrate the energy identity \eqref{energy identity I} to obtain the following energy estimate:
\begin{equation}\label{prelim energy estimate I}
    \int_u^v\big(\widetilde{\partial_u\phi}\big)^2(u',v)du'+\int_u^v\big(\widetilde{\partial_v\phi}\big)^2(u,v')dv'\leq\int_u^v\int_{u'}^v|I|+|II|dv'du'.
\end{equation}
In order to improve the bootstrap assumption \eqref{A1 I}, we simply need to bound every term on the RHS of \eqref{prelim energy estimate I}. For the cubic error terms in $|I|$, we have by \eqref{A1 I}, \eqref{improved bound for dv r I}, and \eqref{bound for du r I} that for any $(u,v)\in \mathcal{R}^I_{\widetilde{u},\widetilde{v}}:$
\[\int_u^v\int_{u'}^v|I|dv'du'\lesssim\int_u^v\int_{u'}^vr\bigg|\frac{u'}{v'}\bigg|^{c^2}\Big(\big(\widetilde{\partial_u\phi}\big)^2+\big(\widetilde{\partial_v\phi}\big)^2\Big)dv'du'\lesssim r^3|u|^{\delta_1}\bigg|\frac{u}{v}\bigg|^{c^2}\lesssim r|u|^{\delta_1+2-\alpha}.\]
For the error terms arising from the last two terms in \eqref{error II in I}, we have by \eqref{bounds for phi0 up to 2 der}, \eqref{A1 I} and \eqref{improved bound for dv r I}-\eqref{bound for r I} that for any $(u,v)\in \mathcal{R}^I_{\widetilde{u},\widetilde{v}}:$
\[\int_u^v\int_{u'}^v\big|\widetilde{\partial_u\phi}\big|\Big(\big|\partial_u\phi_{\mathrm{Gar}}\widetilde{\partial_v\log r}\big|+\big|\partial_v\phi_{\mathrm{Gar}}\widetilde{\partial_u\log r}\big|\Big)dv'du'\lesssim\int_u^v\int_{u'}^vr\bigg|\frac{u'}{v'}\bigg|^{c^2}\big|\widetilde{\partial_u\phi}\big|\big(|\partial_u\phi_{\mathrm{Gar}}|+|\partial_v\phi_{\mathrm{Gar}}|\big)dv'du'\]
\[\lesssim\int_u^v\int_{u}^{v'}\frac{r}{\sqrt{u'v'}}\bigg|\frac{u'}{v'}\bigg|^{c^2}\big|\widetilde{\partial_u\phi}\big|du'dv'\lesssim\int_u^v\frac{r^{1/2}|u|^{\delta_1/2}}{|v'|^{c^2+1/2}}\bigg(\int_{u}^{v'}r^2|u'|^{2c^2-1}du'\bigg)^{1/2}dv'\lesssim r^2|u|^{\delta_1/2}\bigg|\frac{u}{v}\bigg|^{c^2-\frac{1}{2}}.\]
Similarly, for the error terms arising from the first two terms in \eqref{error II in I} we have that:
\begin{align*}
    \int_u^v\int_{u'}^v\big|\widetilde{\partial_v\phi}\cdot\partial_u\phi_{\mathrm{Gar}}\cdot\widetilde{\partial_v\log r}\big|dv'du'&\lesssim\int_u^v\int_{u'}^v\frac{r}{|u'|}\cdot\bigg|\frac{u'}{v'}\bigg|^{c^2}\big|\widetilde{\partial_v\phi}\big|dv'du'\lesssim r^2|u|^{\delta_1/2}\bigg|\frac{u}{v}\bigg|^{c^2-\frac{1}{2}},\\
    \int_u^v\int_{u'}^v\big|\widetilde{\partial_v\phi}\cdot\partial_v\phi_{\mathrm{Gar}}\cdot\widetilde{\partial_u\log r}\big|dv'du'&\lesssim\int_u^v\int_{u'}^v\bigg|\frac{u'}{v'}\bigg|^{1/2}\big|\widetilde{\partial_v\phi}\big|dv'du'\lesssim r|u|^{1+\delta_1/2}\sqrt{|\log|u||}.
\end{align*}
Using the definition of $\mathcal{R}^I$ in \eqref{definition of RI}, we set $\delta_1=1+\frac{\alpha}{2c^2}-\alpha<2\big(1+\frac{\alpha}{2c^2}-\alpha\big),$ which allows us to improve the bootstrap assumption \eqref{A1 I}, provided that $|u_{\mathrm{in}}|$ is sufficiently small in terms of $c$ and $\Lambda.$

In conclusion, we proved that for $|u_{\mathrm{in}}|$ sufficiently small in terms of $c$ and $\Lambda,$ the assumptions \eqref{A1 I}-\eqref{A3 I} can be improved. As a result, we get that the solution $\big(\overline{g},r,\phi)$ exists in region near the center $\mathcal{R}^I$. Once we completed the bootstrap argument, we notice that the above proof further implies that for all $(u,v)\in \mathcal{R}^I$ we have:
\begin{equation}\label{energy estimate phi I}
    \int_{u}^v\big(\widetilde{\partial_v\phi}\big)^2(u,v')dv'+\int_u^v\big(\widetilde{\partial_u\phi}\big)^2(u',v)du'\lesssim r\cdot|u|^{2-\alpha+\alpha\cdot\frac{1-c^2}{c^2}},
\end{equation}
\begin{equation}\label{estimates for gamma I}
    \big|\widetilde{\log\gamma}\big|\lesssim|u|^{2-\alpha},\ \Omega^2(u,v)\sim\gamma(u,v)\sim\bigg|\frac{u}{v}\bigg|^{c^2}.
\end{equation}

\subsubsection{Pointwise estimates}\label{pointwise estimates I section}
Having established the existence of the solution in the region $\mathcal{R}^I,$ the remaining step in the proof of \Cref{main proposition region I} consists of proving $C^3_{u,v}$ estimates for the solution. We note that in view of \Cref{local existence at center proposition}, the fact that the initial data \eqref{data phi at center} is smooth implies that the solution is smooth in $\mathcal{R}^I.$ However, establishing quantitative $C^3_{u,v}$ estimates for the solution will later play an essential role in the proof of \Cref{main theorem}.

We remark that in the proof of \Cref{local existence at center proposition}, we also provided formulas for the higher order derivatives of the solution at the center. In particular, we get that:
\[\partial_u^i\partial_v^j\widetilde{r}\big|_{\Gamma}=0,\ 0\leq i+j\leq 2,\ \partial_u^i\partial_v^j\widetilde{\phi}\big|_{\Gamma}=0,\ 0\leq i+j\leq 3.\]
We restrict our analysis to $C^3_{u,v}$ estimates, for the convenient reason that $\phi$ agrees with $\phi_{\mathrm{Gar}}$ at the center for up to 3 derivatives. Nevertheless, we expect that our approach can be extended to any order by subtracting off higher order $\Lambda$ corrections.

\paragraph{$C^1_{u,v}$ estimates.} We begin by establishing $C^1_{u,v}$ estimates for the solution $\big(\overline{g},r,\phi)$ in the region $\mathcal{R}^I.$ Using Cauchy-Schwarz and \eqref{energy estimate phi I}, we get the pointwise bound for $\widetilde{\phi}$ for any $(u,v)\in \mathcal{R}^I:$
\begin{equation}\label{C0 phi I}
    \big|\widetilde{\phi}\big|(u,v)\lesssim\int_u^v\big|\widetilde{\partial_v\phi}\big|(u,v')dv'\lesssim r|u|^{1+\frac{\alpha}{2c^2}-\alpha}.
\end{equation}
Next, we want to derive a wave equation for $\sqrt{r}\widetilde{\phi}.$ We first use \eqref{wave equation phi} and \eqref{wave equation phi L=0} to compute:
\begin{equation}\label{eq for du dv tilde phi}
    2r\partial_u\partial_v\widetilde{\phi}+\partial_ur\widetilde{\partial_v\phi}+\partial_vr\widetilde{\partial_u\phi}=F:=-\bigg(\frac{\widetilde{r}}{2r_{\mathrm{Gar}}}+\widetilde{\partial_ur}\bigg)\partial_v\phi_{\mathrm{Gar}}+\bigg(\frac{\widetilde{r}}{2r_{\mathrm{Gar}}}-\widetilde{\partial_vr}\bigg)\partial_u\phi_{\mathrm{Gar}},
\end{equation}
where $F$ satisfies the bound $|F|\lesssim r|u/v|^{c^2},$ because of \eqref{bounds for phi0 up to 2 der} and \eqref{improved bound for dv r I}-\eqref{bound for r I}. Thus, we obtain the following wave equation for $\sqrt{r}\widetilde{\phi}:$
\begin{equation}\label{eq for du dv tilde sqrt r phi}
    \partial_u\partial_v\big(\sqrt{r}\widetilde{\phi}\big)=\frac{F}{2\sqrt{r}}+\frac{\Lambda}{4}\widetilde{\phi}\sqrt{r}\Omega^2-\frac{1}{4}\widetilde{\phi}r^{-3/2}\partial_ur\partial_vr.
\end{equation}
Using \eqref{estimates for gamma I}, \eqref{C0 phi I}, and \eqref{eq for du dv tilde sqrt r phi}, we get the following bounds for the scalar field, for any $(u,v)\in \mathcal{R}^I:$
\begin{align}
    \big|\partial_u\partial_v\big(\sqrt{r}\widetilde{\phi}\big)\big|&\lesssim\sqrt{r}|u|^{c^2}|v|^{-c^2}+r^{-\frac{1}{2}}|u|^{1+\frac{\alpha}{2c^2}-\alpha},\notag\\
    \big|\partial_u\big(\sqrt{r}\widetilde{\phi}\big)\big|&\lesssim \sqrt{r}|u|^{1+\frac{\alpha}{2c^2}-\alpha},\ \big|\partial_v\big(\sqrt{r}\widetilde{\phi}\big)\big|\lesssim\sqrt{r}|u|^{c^2+1}|v|^{-c^2}+\sqrt{r}|u|^{1+\frac{\alpha}{2c^2}-\alpha},\notag\\
    \big|\partial_u\widetilde{\phi}\big|&\lesssim|u|^{1+\frac{\alpha}{2c^2}-\alpha},\ \big|\partial_v\widetilde{\phi}\big|\lesssim|u|^{c^2+1}|v|^{-c^2}+|u|^{1+\frac{\alpha}{2c^2}-\alpha}.\label{C1 phi I}
\end{align}
We subtract the equations \eqref{wave equation Omega} and \eqref{wave equation Omega L=0}. Using \eqref{definition of RI}, \eqref{bounds for phi0 up to 2 der}, and \eqref{C1 phi I}, we obtain the following bounds for the lapse for any $(u,v)\in \mathcal{R}^I:$
\begin{align}
    \big|\partial_v\log\Omega^2-\partial_v\log\Omega^2_{\mathrm{Gar}}\big|(u,v)&\lesssim\int_u^v\bigg[\big|\partial_u\phi\widetilde{\partial_v\phi}\big|+\big|\partial_v\phi_{\mathrm{Gar}}\widetilde{\partial_u\phi}\big|+\frac{|\Lambda|}{2}\Omega^2\bigg](u',v)du'\lesssim\frac{|u|^{\frac{3}{2}+\frac{\alpha}{2c^2}-\alpha}}{|v|^{\frac{1}{2}}},\label{C1 v lapse I}\\
    \big|\partial_u\log\Omega^2-\partial_u\log\Omega^2_{\mathrm{Gar}}\big|(u,v)&\lesssim\int_u^v\bigg[\big|\partial_u\phi\widetilde{\partial_v\phi}\big|+\big|\partial_v\phi_{\mathrm{Gar}}\widetilde{\partial_u\phi}\big|+\frac{|\Lambda|}{2}\Omega^2\bigg](u,v')dv'\lesssim|u|^{1+\frac{\alpha}{2c^2}-\alpha}.\label{C1 u lapse I}
\end{align}
In particular, we obtain that $\big|\partial_v\Omega^2\big|\lesssim|u|^{c^2}|v|^{-c^2-1}.$ We recall that $\partial_v^2r|_{\Gamma}=\partial_u^2r|_{\Gamma}=0$, according to the proof of \Cref{local existence at center proposition}, so \eqref{wave equation r} implies that for any $(u,v)\in \mathcal{R}^I:$
\begin{equation}\label{C1 r I}
    \big|\partial_u\partial_v^2r\big|\lesssim\bigg|\frac{u}{v}\bigg|^{c^2+1},\ \big|\partial_u^2\partial_vr\big|\lesssim\bigg|\frac{u}{v}\bigg|^{c^2},\ \big|\partial_v^2r\big|\lesssim r\bigg|\frac{u}{v}\bigg|^{c^2+1},\ \big|\partial_u^2r\big|\lesssim |u|.
\end{equation}

\paragraph{$C^1_{u,v}$ estimates with improved $r$-weights.} In \Cref{bootstrap argument I section}, it was essential to prove estimates with good $v$-weights, in order to be able to close the bootstrap argument. On the other hand, to prove higher order estimates, we need to have good $r$-weights that capture the vanishing at the center. We briefly outline the suitable first order estimates for the solution. 

For the wave equation \eqref{eq for du dv tilde phi}, we can use \eqref{bounds for phi0 up to 2 der} and \eqref{improved bound for dv r I}-\eqref{bound for r I} to show that the inhomogeneous term $F$ also satisfies the bound $|F|\lesssim r^2|u|^{c^2-\frac{1}{2}}|v|^{-c^2-\frac{1}{2}}$. Using this bound in \eqref{energy identity I}, we obtain the energy estimate:
\begin{equation}
    \int_u^v\big(\widetilde{\partial_u\phi}\big)^2(u',v)du'+\int_u^v\big(\widetilde{\partial_v\phi}\big)^2(u,v')dv'\lesssim\int_u^v\int_{u'}^v\frac{|F|^2}{r}(u',v')dv'du'\lesssim r^5|u|^{2c^2-1}|v|^{-2c^2-1},
\end{equation}
where as before it is straightforward to absorb the cubic error terms in $|I|$ by using $r^2|u|^{c^2}|v|^{-c^2}\lesssim|u|^{2-\alpha}.$ At this point, the argument follows similarly to the proof of \eqref{C0 phi I}-\eqref{C1 u lapse I}, where at each step we keep good $r$-weights at the cost of worse $v$-weights. We simply record here the obtained bounds, for any $(u,v)\in \mathcal{R}^I:$
\begin{align}
    \big|\widetilde{\phi}\big|&\lesssim\min\Big(r^3|u|^{c^2-\frac{1}{2}}|v|^{-c^2-\frac{1}{2}},r^2|u|^{c^2-\frac{1}{2}}|v|^{-c^2+\frac{1}{2}}\Big),\label{C0 phi I improved r}\\
    \big|\partial_u\widetilde{\phi}\big|&\lesssim\min\Big(r^2|u|^{c^2-\frac{1}{2}}|v|^{-c^2-\frac{1}{2}},r|u|^{c^2-\frac{1}{2}}|v|^{-c^2+\frac{1}{2}}\Big),\label{C1 u phi I improved r}\\
    \big|\partial_v\widetilde{\phi}\big|&\lesssim r^{2}|u|^{c^2-\frac{1}{2}}|v|^{-c^2-\frac{1}{2}},\ \big|\partial_u\partial_v\widetilde{\phi}\big|\lesssim r|u|^{c^2-\frac{1}{2}}|v|^{-c^2-\frac{1}{2}},\label{C1 v phi I improved r}\\
    \big|\partial_v\log\Omega^2&-\partial_v\log\Omega^2_{\mathrm{Gar}}\big|(u,v)\lesssim r|u|^{c^2+\frac{1}{2}}|v|^{-c^2-\frac{1}{2}},\ \big|\widetilde{\Omega^2}\big|\lesssim r|u|^{2c^2+\frac{1}{2}}|v|^{-2c^2+\frac{1}{2}}.\label{C1 lapse I improved r}
\end{align}

\paragraph{$C^2_{u,v}$ estimates.} For this step of the proof, we commute \eqref{eq for du dv tilde sqrt r phi} with $\partial_v.$ We point out that the last term in \eqref{eq for du dv tilde sqrt r phi} contains potentially dangerous negative powers of $r$, which emphasizes the importance of using the $C^1$ estimates with improved $r$-weights established above. Using \eqref{bounds for phi0 up to 2 der}-\eqref{bounds for phi0 3 der}, \eqref{improved bound for dv r I}-\eqref{bound for r I}, and \eqref{C1 r I}, we get that $|\partial_vF|\lesssim r|u|^{c^2}|v|^{-c^2-1}$. As a result, we get from \eqref{eq for du dv tilde sqrt r phi} that for any $(u,v)\in \mathcal{R}^I:$
\[\big|\partial_u\partial_v^2\big(\sqrt{r}\widetilde{\phi}\big)\big|\lesssim r^{1/2}|u|^{c^2}|v|^{-c^2-1},\]
where we also used \eqref{C0 phi I}, \eqref{C1 phi I}, \eqref{C0 phi I improved r}, and \eqref{C1 v phi I improved r}. We get the estimates for $\widetilde{\phi}$, for any $(u,v)\in \mathcal{R}^I:$
\begin{equation}\label{C2 phi I}
    \big|\partial_v^2\widetilde{\phi}\big|\lesssim r|u|^{c^2}|v|^{-c^2-1},\ \big|\partial_u\partial_v^2\widetilde{\phi}\big|\lesssim |u|^{c^2}|v|^{-c^2-1},
\end{equation}
where the second estimate is derived by commuting \eqref{eq for du dv tilde phi}.

Next, we prove estimates for two derivatives of the lapse. We commute \eqref{wave equation Omega} and \eqref{wave equation Omega L=0} with $\partial_v,$ then use \Cref{Garfinkle approximation proposition} and \eqref{C1 u phi I improved r}-\eqref{C1 v phi I improved r} to get for any $(u,v)\in \mathcal{R}^I:$
\begin{equation}\label{C1 u C2 v lapse I}
    \big|\partial_u\partial_v^2\log\Omega^2-\partial_u\partial_v^2\log\Omega^2_{\mathrm{Gar}}\big|\lesssim|u|^{c^2}|v|^{-c^2-1}.
\end{equation}
At the center, we can compute from \eqref{wave equation Omega} and \eqref{wave equation Omega L=0} that:
\begin{equation}\label{dv^2 Omega at center}
    \partial_v^2\log\Omega^2\big|_{\Gamma}(v)=\frac{|\Lambda|}{2}+\partial_u\phi\big|_{\Gamma}\partial_v\phi\big|_{\Gamma}=\frac{|\Lambda|}{2}+\partial_v^2\log\Omega^2_{\mathrm{Gar}}\big|_{\Gamma}(v).
\end{equation}
As a result, \eqref{C1 u C2 v lapse I} and \eqref{dv^2 Omega at center} imply that for any $(u,v)\in \mathcal{R}^I:$
\begin{equation}\label{C2v lapse I}
    \bigg|\partial_v^2\log\Omega^2(u,v)-\partial_v^2\log\Omega_{\mathrm{Gar}}^2(u,v)+\frac{\Lambda}{2}\bigg|\lesssim\bigg|\frac{u}{v}\bigg|^{c^2+1},\ \Big|\partial_v^2\Omega^2(u,v)-\partial_v^2\Omega_{\mathrm{Gar}}^2(u,v)\Big|\lesssim\bigg|\frac{u}{v}\bigg|^{2c^2+\frac{3}{2}}.
\end{equation}

In order to bound $\partial_v^3r,$ we rewrite \eqref{Ray v} as:
\begin{equation}\label{Ray v rewritten}
    \partial_v^2r=-r(\partial_v\phi)^2+\partial_vr\partial_v\log\Omega^2.
\end{equation}
We note that the RHS of \eqref{Ray v rewritten} vanishes for the Garfinkle approximation. We get for any $(u,v)\in \mathcal{R}^I:$
\begin{equation}\label{C3 r I}
    \big|\partial_v^3r\big|\lesssim\big|\partial_v^2r\partial_v\log\Omega^2\big|+\ldots+\big|r\partial_v\phi\partial_v^2\widetilde{\phi}\big|\lesssim|u|^{c^2+2}|v|^{-c^2-2},
\end{equation}
where we omitted writing all the terms on the RHS, as it is straightforward to bound these one by one.

We note that one can continue our argument to also derive quantitative estimates for $\partial_u^2\phi,\ \partial_u^2\log\Omega^2,$ and $\partial_u^3r,$ but these bounds are not necessary for the rest of the paper.

\paragraph{$C^3_{u,v}$ estimates.} To complete the proof of \Cref{main proposition region I}, we establish $C^3_{u,v}$ estimates for the solution $\big(\overline{g},r,\phi)$ in the region $\mathcal{R}^I.$ We commute the equations with an additional $\partial_v$ derivative. Firstly, we use our previous bounds to compute that $|\partial_v^2F|\lesssim|u|^{c^2+1}|v|^{-c^2-2},$ which further implies that for any $(u,v)\in \mathcal{R}^I:$
\begin{equation}\label{C3 phi I}
    \big|\partial_u\partial_v^3\big(\sqrt{r}\widetilde{\phi}\big)\big|\lesssim r^{-1/2}|u|^{c^2+1}|v|^{-c^2-2},\ \big|\partial_v^3\widetilde{\phi}\big|\lesssim|u|^{c^2+1}|v|^{-c^2-2}.
\end{equation}

As before, we use \eqref{wave equation Omega} and \eqref{wave equation Omega L=0} to obtain that for any $(u,v)\in \mathcal{R}^I:$
\[\big|\partial_u\partial_v^3\log\Omega^2(u,v)-\partial_u\partial_v^3\log\Omega_{\mathrm{Gar}}^2(u,v)\big|\lesssim|u|^{c^2}|v|^{-c^2-2}.\]
We notice that \eqref{wave equation Omega} and \eqref{wave equation Omega L=0} imply that $\partial_u\partial_v^2\log\Omega^2\big|_{\Gamma}=\partial_u\partial_v^2\log\Omega_{\mathrm{Gar}}^2\big|_{\Gamma},$ so \eqref{dv^2 Omega at center} further implies that $\partial_v^3\log\Omega^2\big|_{\Gamma}=\partial_v^3\log\Omega_{\mathrm{Gar}}^2\big|_{\Gamma}.$ Thus, we get that for any $(u,v)\in \mathcal{R}^I:$
\begin{equation}\label{C3 lapse I}
    \big|\partial_v^3\log\Omega^2(u,v)-\partial_v^3\log\Omega_{\mathrm{Gar}}^2(u,v)\big|\lesssim|u|^{c^2+1}|v|^{-c^2-2}.
\end{equation}

We note that one can use a similar argument to prove the remaining $C^3_{u,v}$ estimates, by deriving bounds for $\partial_v^4r,\ldots,\partial_u^3\phi,$ but these will not be used for the rest of the paper. In conclusion, we established $C^3_{u,v}$ estimates for the solution $\big(\overline{g},r,\phi)$, so we completed the proof of \Cref{main proposition region I}.\qed

\section{The region near the cone}\label{second region section}

In this section, we extend the solutions of \Cref{main proposition region I} to the rest of the causal past of the singular point $b_{\Gamma}=\overline{\Gamma}\backslash\Gamma.$ More precisely, we construct solutions of the system \eqref{wave equation phi}-\eqref{Ray v} in the region:
\begin{equation}\label{definition of RII}
        \mathcal{R}^{II}:=\Big\{(u,v):\ u_{\mathrm{in}}\leq u<0,\ -4^{z}|\Lambda|^{\frac{1}{c^2}}|u|^{1+\frac{\alpha}{c^2}}\leq v<0\Big\},
\end{equation}
which we refer to as the "region near the cone", and we recall that $\alpha=c^2(c^2+1)$ and $z=-2-\frac{1}{2c^2}.$ The solutions in the region $\mathcal{R}^{II}$ will agree with the solutions of \Cref{main proposition region I} on the curve:
\begin{equation}\label{definition of C}
    \mathcal{C}:=\Big\{(u,v):\ u_{\mathrm{in}}\leq u<0,\ v=-4^z|\Lambda|^{\frac{1}{c^2}}|u|^{1+\frac{\alpha}{c^2}}\Big\},
\end{equation}
which represents the intersection of $\mathcal{R}^I$ and $\mathcal{R}^{II}.$ 

Remarkably, for a discrete set of values of the parameter $c,$ the solutions will extend as $C^3$ solutions to the backward light cone of $b_{\Gamma}:$
\begin{equation}\label{definition of C0- in section}
    C_0^-:=\Big\{(u,0):\ u_{\mathrm{in}}\leq u<0\Big\}.
\end{equation}

We state the main result of \Cref{second region section} in detail:
\begin{proposition}\label{main proposition region II}
    For any integer $n\geq 4,$ we set the parameter $c$ to be:
    \begin{equation}\label{definition of c}
        c^2=\frac{2n-1}{2n}.
    \end{equation}
    We denote by $\big(\overline{g},r,\phi)$ the solution of the system \eqref{wave equation phi}-\eqref{Ray v} in double null coordinates $(u,v)$, with initial data on the curve $\mathcal{C}$ given by the solution of \Cref{main proposition region I}, and we denote by $\Omega$ the lapse of the metric $\overline{g}.$
    
    Then, for $|u_{\mathrm{in}}|$ sufficiently small in terms of $n$ and $\Lambda,$ the solution $\big(\overline{g},r,\phi)$ exists in the region $\mathcal{R}^{II}$ and is $C^{\infty}_{u,v}$ smooth. Moreover, we consider the coordinates $(u,V)$ in $\mathcal{R}^{II}$, where $V=-|v|^{\frac{1}{2n}},$ and we denote the lapse of the metric $\overline{g}$ with respect to the new coordinates by $\overline{\Omega}.$ With respect to the coordinates $(u,V)$, the solution $\big(\overline{g},r,\phi)$ satisfies quantitative $C^3_{u,V}$ estimates in $\mathcal{R}^{II}$ and extends as a $C^3_{u,V}$ solution to $C_0^-$, as made precise in \Cref{pointwise estimates II section}.
\end{proposition}

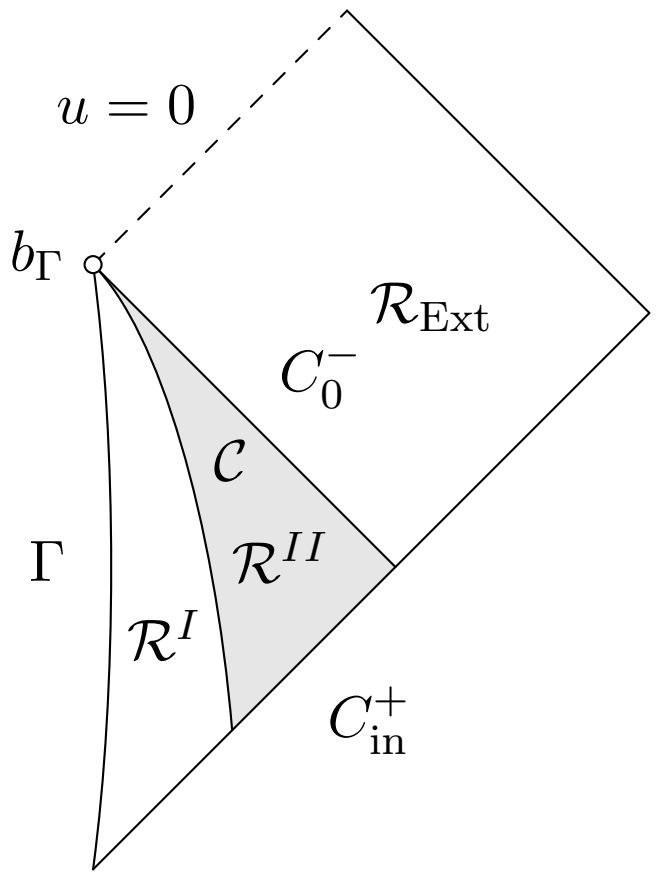
\begin{figure}[H]
  \centering
  \begin{tikzpicture}[
   scale=0.8,
    line width=0.4pt,
    line cap=round,
    line join=round,
    every node/.style={inner sep=2pt,outer sep=0pt}
  ]
    \path[use as bounding box] (-1.00,-2.45) rectangle (5.10,5.45);

    \coordinate (G0) at (0,-2);
    \coordinate (bG) at (0,3);
    \coordinate (Cbase) at (1.15,-0.85);
    \coordinate (Czero) at (2.5,0.5);
    \coordinate (Outer) at (4.6,2.6);
    \coordinate (Top) at (2.1,5.1);

    \fill[gray!20]
      (bG) .. controls (0.55,2.45) and (1.00,0.90) .. (Cbase)
      -- (Czero) -- cycle;

    \draw (G0) .. controls (0.2,-0.5) and (0.2,1.5) .. (bG);
    \draw (G0) -- (Outer) -- (Top);
    \draw (bG) -- (Czero);
    \draw (bG) .. controls (0.55,2.45) and (1.00,0.90) .. (Cbase);
    \draw[dashed] (bG) -- (Top);

    \node[anchor=east] at (-0.14,0.55) {$\Gamma$};
    \node[anchor=east] at (-0.14,3.08) {$b_{\Gamma}$};
    \node[anchor=south east] at (0.94,4.08) {$u=0$};
    \node[anchor=west] at (0.91,1.38) {$\mathcal C$};
    \node[anchor=south west] at (1.45,1.73) {$C_0^-$};
    \node[anchor=north west] at (1.85,-0.40) {$C_{\mathrm{in}}^+$};
    \node at (0.59,-0.06) {$\mathcal R^I$};
    \node at (1.55,0.58) {$\mathcal R^{II}$};
    \node at (2.80,2.65) {$\mathcal R_{\mathrm{Ext}}$};

    \filldraw[draw=black,fill=white] (bG) circle[radius=2pt];
  \end{tikzpicture}
  \caption{The region near the cone $\mathcal R^{II}$. \\
    The solution in $\mathcal R_{\mathrm{Ext}}$
    is constructed in \Cref{exterior region section}.}
  \label{fig:region-near-cone}
\end{figure}

\begin{remark}
    The proof of \Cref{main proposition region II} also shows that for any $\frac{3}{4}\leq c^2<1,$ the solutions of \eqref{wave equation phi}-\eqref{Ray v} with initial data on $\mathcal{C}$ given by \Cref{main proposition region I} exist in $\mathcal{R}^{II}$. However, it is only for parameters $c$ satisfying \eqref{definition of c} that the solutions can be extended as $C^3_{u,V}$ solutions to $C_0^-.$ Moreover, our proof assumes $n\geq4$ for convenience, but we expect that with more effort one  can extend our argument to the cases $n=2,3,$ see already \Cref{remark about small n}. Finally, we only obtain that the solutions extend as $C^3_{u,V}$ solutions to $C_0^-$ since in \Cref{main proposition region I} we only established quantitative $C^3_{u,V}$ estimates. Once again, we expect that our approach can be continued to any order, and that the solutions extend smoothly to $C_0^-$.
\end{remark}

The structure of the proof follows the template of \Cref{first region section}. We first construct an approximation for the solution $\big(\overline{g},r,\phi)$ in the region $\mathcal{R}^{II}$ in \Cref{approximate solution II section}. In \Cref{proof of proposition II section}, we prove \Cref{main proposition region II}. We use a bootstrap argument in \Cref{bootstrap argument II section} to show that the solution $\big(\overline{g},r,\phi)$ exists in the region $\mathcal{R}^{II}$ and agrees at leading order with the approximation constructed in \Cref{approximate solution II section}. We then prove quantitative $C^3_{u,V}$ estimates in \Cref{pointwise estimates II section}.

Since the solutions in \Cref{main proposition region II} are obtained as the evolution of initial data on $\mathcal{C},$ we recall the bounds satisfied by the solutions in \Cref{main proposition region I} on $\mathcal{C}$. Firstly, we parametrize the curve $\mathcal{C}$ as follows:
\begin{align*}
    \mathcal{C}&=\Big\{\big(u,v_{\mathcal{C}}(u)\big):\ u_{\mathrm{in}}\leq u<0,\ v_{\mathcal{C}}(u):=-4^z|\Lambda|^{\frac{1}{c^2}}|u|^{1+\frac{\alpha}{c^2}}\Big\}\\
    &=\Big\{\big(u_{\mathcal{C}}(v),v\big):\ -4^z|\Lambda|^{\frac{1}{c^2}}|u_{\mathrm{in}}|^{1+\frac{\alpha}{c^2}}\leq v<0,\ u_{\mathcal{C}}(v):=-4^{-\frac{c^2z}{c^2+\alpha}}|\Lambda|^{-\frac{1}{c^2+\alpha}}|v|^{\frac{c^2}{c^2+\alpha}}\Big\}.
\end{align*}
According to \Cref{main proposition region I}, we get that on $\mathcal{C}$ we have for any $u_{\mathrm{in}}\leq u<0:$
\begin{align}
    \phi\big|_{\mathcal{C}}(u)&=-c\log(-u)-2c\log\bigg(\frac{1}{2}\big(1+\sqrt{v_{\mathcal{C}}(u)/u}\big)\bigg)+O\bigg(|u|^{2-\alpha+\frac{\alpha}{2c^2}}\bigg),\label{phi on C}\\
    \partial_u\phi\big|_{\mathcal{C}}(u)&=-\frac{c}{u}\Big(1-\sqrt{v_{\mathcal{C}}(u)/u}\Big)+O\bigg(|u|^{1-\alpha+\frac{\alpha}{2c^2}}\bigg),\label{du phi on C}\\
    \partial_v\phi\big|_{\mathcal{C}}(u)&=\frac{c}{|v_{\mathcal{C}}(u)|+\sqrt{u\cdot v_{\mathcal{C}}(u)}}+O\big(|u|^{1-\alpha}\big),\ \theta^2\partial_vr\big|_{\mathcal{C}}(u)=\frac{c^2}{|v_{\mathcal{C}}(u)|}+O\big(|u|^{2-\alpha}|v_{\mathcal{C}}(u)|^{-1}\big),\label{dv phi on C}\\
    r\big|_{\mathcal{C}}(u)&=\frac{v_{\mathcal{C}}(u)-u}{2}+O\big(|u|^{3}\big),\ \partial_ur\big|_{\mathcal{C}}(u)=-\frac{1}{2}+O\big(|u|^{2}\big),\ \partial_vr\big|_{\mathcal{C}}(u)=\frac{1}{2}+O\big(|u|^{2-\alpha}\big),\label{r on C}\\
    \log\gamma\big|_{\mathcal{C}}(u)&=\log2-2c^2\log\Big(4\sqrt{v_{\mathcal{C}}(u)/u}\Big)+O\big(|u|^{2-\alpha}\big),\label{gamma on C}
\end{align}
where we used that our choice of $\alpha$ implies that $\frac{\alpha}{2c^2}>2-\alpha$.

We make the notation convention for the rest of this section that we write $x\lesssim y$ or $x=O(y)$ for any quantities $x,y\geq0,$ if there is a constant $C\big(n,|\Lambda|\big)>0$ such that $x\leq Cy.$ Similarly,  we write $x\sim y$ if there exist constants $C_1\big(n,|\Lambda|\big),C_2\big(n,|\Lambda|\big)>0$ such that $C_1y\leq x\leq C_2y.$ 

\subsection{The approximate solution}\label{approximate solution II section}
The Garfinkle approximation from \Cref{Garfinkle section} is not expected to be a good approximation in the region near the cone, precisely because the terms containing $\Lambda$ are no longer negligible. In fact, it is essential that the Garfinkle approximation blows up at $v=0,$ as this growth pushes the solution into a new regime in the region $\mathcal{R}^{II}$.

Therefore, the first step in proving existence of the solution in the region $\mathcal{R}^{II}$ is to construct a suitable approximate solution. In \Cref{approximate system section}, we derive a system of equations for the approximate solution, which we solve explicitly in \Cref{sol of approx system section}. In \Cref{smoothness conditions section}, we show that the approximate solution extends smoothly to $C_0^-,$ for $c$ satisfying \eqref{definition of c}. Finally, in \Cref{scalar field approx section} we define the approximation for the scalar field and its first order derivatives.

\subsubsection{The approximate system}\label{approximate system section}
We begin by deriving an equation for the RHS of \eqref{dv log gamma}. First, we have that \eqref{wave equation phi} and \eqref{wave equation r} imply:
\begin{equation}\label{du theta}
    \partial_u\theta=\frac{1}{\partial_vr}\partial_u(\sqrt{r}\partial_v\phi)-\sqrt{r}\partial_v\phi\cdot\frac{\partial_u\partial_vr}{(\partial_vr)^2}=-\frac{\Lambda}{2}r\gamma\cdot\theta-\frac{1}{2\sqrt{r}}\partial_u\phi.
\end{equation}
As a result, we obtain the following equation for the RHS of \eqref{dv log gamma}:
\begin{equation}\label{du theta2}
    \partial_u\big(\theta^2\partial_vr\big)=-\frac{\Lambda}{2}\cdot r\gamma\cdot\theta^2\partial_vr-\theta\frac{1}{\sqrt{r}}\partial_u\phi\partial_vr,
\end{equation}
We note that in the region $\mathcal{R}^I,$ the first term on the RHS of \eqref{du theta2} was lower order, and by dropping this term we obtained the Garfinkle approximation in \Cref{Garfinkle section}. On the other hand, it will turn out that in the region $\mathcal{R}^{II},$ it is the \textit{second term} on the RHS of \eqref{du theta2} that is lower order. Intuitively, this can be explained by the fact that the region $\mathcal{R}^{II}$ is very thin in the $v$-direction. Squeezing $\phi$ into such a region should produce a function with a 
large $v$-derivative which is contained in $\theta$ on the RHS 
of \eqref{du theta2}.
The main advantage of the approximate system that we introduce below is that \eqref{dv log gamma} and \eqref{du theta2} form a closed system at top order in $\mathcal{R}^{II}.$

For the rest of \Cref{second region section}, we use the subscript $a$ to indicate approximate solutions, as defined in detail below. Based on \eqref{dv phi on C} and \eqref{gamma on C}, we define the following quantities on the curve $\mathcal{C},$ for any $u_{\mathrm{in}}\leq u<0:$
\begin{align}
    \gamma_{\mathcal{C},a}(u):=\gamma_a\big(u,v_{\mathcal{C}}(u)\big)&:=4|\Lambda|^{-1}|u|^{-\alpha},\label{gamma approx on C}\\
    \big(\theta^2\partial_vr\big)_a\big(u,v_{\mathcal{C}}(u)\big)&:=\frac{c^2+\alpha}{|u|v'_{\mathcal{C}}(u)},\label{theta approx on C}
\end{align}
where in the definition \eqref{gamma approx on C} we used the fact that $z=-2-\frac{1}{2c^2}.$

Motivated by \eqref{r on C}, we define for all $(u,v)\in \mathcal{R}^{II}:$
\begin{equation}\label{r approx in RII}
    r_a(u,v):=-\frac{u}{2},\ \big(\partial_ur\big)_a(u,v):=-\frac{1}{2}.
\end{equation}

Our above discussion indicates that we can obtain a closed system for the unknowns $\gamma_a$ and $(\theta^2\partial_vr)_a.$ We replace the unknown $\gamma_a$ by defining:
\begin{equation}\label{definition of xi}
    \xi_a(u,v):=\frac{\gamma_a(u,v)}{\gamma_{\mathcal{C},a}(u)}.
\end{equation}

We drop the second term on the RHS of \eqref{du theta2} to define the following system for the unknowns $\xi_a$ and $(\theta^2\partial_vr)_a,$ which we refer to as the "approximate system:"
\begin{align}
    \partial_v\log\xi_a&=\big(\theta^2\partial_vr\big)_a,\label{dv log xi}\\
    \partial_u\big(\theta^2\partial_vr\big)_a&=-\frac{\Lambda}{2}\cdot r_a\gamma_a\cdot\big(\theta^2\partial_vr\big)_a=\frac{\Lambda}{4}\cdot u\cdot \gamma_{\mathcal{C},a}\cdot\partial_v\xi_a.\label{du theta2 approx}
\end{align}

\subsubsection{The solution of the approximate system}\label{sol of approx system section}
In this section, we solve the approximate system \eqref{dv log xi}-\eqref{du theta2 approx} with initial data on $\mathcal{C}$ given by \eqref{gamma approx on C}-\eqref{theta approx on C}. For any $(u,v)\in \mathcal{R}^{II},$ we integrate \eqref{dv log xi} from $v_{\mathcal{C}}(u)$ to $v,$ then differentiate with respect to $u:$
\begin{align*}
    \partial_u\xi_a&=\xi_a\bigg(\partial_u\int_{v_{\mathcal{C}}(u)}^v\big(\theta^2\partial_vr\big)_a(u,v')dv'\bigg)=\xi_a\bigg(-v_{\mathcal{C}}'(u)\cdot\big(\theta^2\partial_vr\big)_a\big(u,v_{\mathcal{C}}(u)\big)+\int_{v_{\mathcal{C}}(u)}^v\partial_u\big(\theta^2\partial_vr\big)_a(u,v')dv'\bigg)\\
    &=\xi_a\bigg(-v_{\mathcal{C}}'(u)\cdot\big(\theta^2\partial_vr\big)_a\big(u,v_{\mathcal{C}}(u)\big)+\int_{v_{\mathcal{C}}(u)}^v\frac{\Lambda}{4}\cdot u\cdot \gamma_{\mathcal{C},a}\cdot\partial_v\xi_a(u,v')dv'\bigg)\\
    &=\xi_a\bigg(-v_{\mathcal{C}}'(u)\cdot\big(\theta^2\partial_vr\big)_a\big(u,v_{\mathcal{C}}(u)\big)+\frac{\Lambda}{4}\cdot u\cdot \gamma_{\mathcal{C},a}(u)\cdot\big(\xi_a-1\big)\bigg).
\end{align*}
Using \eqref{gamma approx on C}-\eqref{theta approx on C}, we obtain for any $(u,v)\in \mathcal{R}^{II}$ the following ODE for $\xi_a:$
\begin{equation}\label{ODE for xi a}
    \partial_u\xi_a=\frac{1}{|u|}\cdot\xi_a\cdot\Big((\xi_a-1)\cdot|u|^{2-\alpha}-c^2-\alpha\Big).
\end{equation}
For each $(u,v)\in \mathcal{R}^{II}$, we integrate the ODE satisfied by $\xi_a^{-1}$ from $u_{\mathcal{C}}(v)$ to $u$. An essential step is the computation of the following integrating factor:
\[\exp{\int_{u_{\mathcal{C}}(v)}^u-\frac{c^2+\alpha+|u'|^{2-\alpha}}{|u'|}du'}=4^{-2c^2-\frac{1}{2}}|\Lambda|\cdot\frac{|u|^{c^2+\alpha}}{|v|^{c^2}}\cdot\exp\frac{|u|^{2-\alpha}-|u_{\mathcal{C}}(v)|^{2-\alpha}}{2-\alpha}.\]
In conclusion, we obtain the following formula for $\gamma_a,$ for any $(u,v)\in \mathcal{R}^{II}$:
\begin{equation}\label{formula for gamma a}
    \frac{1}{\gamma_a(u,v)}=4^{2c^2-\frac{1}{2}}\cdot\frac{|v|^{c^2}}{|u|^{c^2}}\cdot\exp\frac{|u_{\mathcal{C}}(v)|^{2-\alpha}-|u|^{2-\alpha}}{2-\alpha}-\frac{|\Lambda|}{4}\int_{u_{\mathcal{C}}(v)}^u\frac{|u'|^{c^2+1}}{|u|^{c^2}}\cdot\exp\frac{|u'|^{2-\alpha}-|u|^{2-\alpha}}{2-\alpha}du'.
\end{equation}

In view of \eqref{definition of xi} and \eqref{dv log xi}, the formula \eqref{formula for gamma a} allows us to compute $\xi_a$ and $(\theta^2\partial_vr)_a,$ so we solved the approximate system \eqref{dv log xi}-\eqref{du theta2 approx}. For future use, we also provide the following approximation for $\gamma_a:$
\begin{equation}\label{estimate for gamma a}
    \gamma_a(u,v)=\frac{1}{4^{2c^2-\frac{1}{2}}|v|^{c^2}|u|^{-c^2}+\frac{|\Lambda|}{4(c^2+2)}|u|^2}\cdot\Big(1+O\big(|u|^{2-\alpha}\big)\Big),
\end{equation}
where we used the fact that $|u_{\mathcal{C}}(v)|^{c^2+2}|v|^{-c^2}\lesssim|u|^{2-\alpha}.$

\subsubsection{Smoothness conditions}\label{smoothness conditions section}

At this point, we show that the formula \eqref{formula for gamma a} implies that the parameter $c$ needs to satisfy \eqref{definition of c} in order for the approximate solution to extend smoothly to $C_0^-.$ At first, we see that \eqref{formula for gamma a} implies the following identity:
\begin{equation}\label{identity g_a = du log}
    \frac{\Lambda}{4}\gamma_a|u|=\frac{\partial}{\partial u}\log\bigg(4^{2c^2-\frac{1}{2}}|v|^{c^2}\exp\bigg[\frac{|u_{\mathcal{C}}(v)|^{2-\alpha}}{2-\alpha}\bigg]-\frac{|\Lambda|}{4}\int_{u_{\mathcal{C}}(v)}^u|u'|^{c^2+1}\exp\bigg[\frac{|u'|^{2-\alpha}}{2-\alpha}\bigg]du'\bigg).
\end{equation}
\begin{remark}\label{computation remark}
    The computations in \eqref{ODE for xi a}-\eqref{identity g_a = du log} hold more generally, which will be useful in \Cref{proof of proposition II section}. We consider a function $f$ which satisfies $f|_{\mathcal{C}}=1$ and for any $(u,v)\in \mathcal{R}^{II}$:
    \begin{equation}\label{general ODE for f}
        \partial_uf=\frac{1}{|u|}\cdot f\cdot\Big((f-1)\cdot|u|^{2-\alpha}-c^2-\alpha-|u|\cdot I\Big),
    \end{equation}
    for some general error term $I(u,v).$ We denote $J(u,v)=\int_u^{u_{\mathcal{C}}(v)}I(u',v)du'.$ A similar computation implies:
    \begin{align}
        \frac{1}{f\gamma_{\mathcal{C},a}}=&4^{2c^2-\frac{1}{2}}\cdot\frac{|v|^{c^2}}{|u|^{c^2}}\cdot\exp\bigg[\frac{|u_{\mathcal{C}}(v)|^{2-\alpha}-|u|^{2-\alpha}}{2-\alpha}-J\big(u,v\big)\bigg]\label{general sol of ODE for f}\\&-\frac{|\Lambda|}{4}\int_{u_{\mathcal{C}}(v)}^u\frac{|u'|^{c^2+1}}{|u|^{c^2}}\cdot\exp\bigg[\frac{|u'|^{2-\alpha}-|u|^{2-\alpha}}{2-\alpha}+J\big(u',v\big)-J\big(u,v\big)\bigg]du',\notag
    \end{align}
    \begin{equation}\label{general formula needer for dv r}
        \frac{\Lambda}{4}f\gamma_{\mathcal{C},a}|u|=\frac{\partial}{\partial u}\log\bigg(4^{2c^2-\frac{1}{2}}|v|^{c^2}\exp\bigg[\frac{|u_{\mathcal{C}}(v)|^{2-\alpha}}{2-\alpha}\bigg]-\frac{|\Lambda|}{4}\int_{u_{\mathcal{C}}(v)}^u|u'|^{c^2+1}\exp\bigg[\frac{|u'|^{2-\alpha}}{2-\alpha}+J\big(u',v\big)\bigg]du'\bigg).
    \end{equation}
\end{remark}

In view of \eqref{wave equation r}, we can use \eqref{identity g_a = du log} to define $(\partial_vr)_a$. We drop the terms $|u_{\mathcal{C}}(v)|^{2-\alpha}$ and $|u|^{2-\alpha}$, which have a lower order contribution, and we define for any $(u,v)\in \mathcal{R}^{II}$:
\begin{equation}\label{formula for dv r a}
    (\partial_vr)_a(u,v):=\frac{1}{2}+\frac{1}{2}4^{-2c^2-\frac{1}{2}}\frac{|\Lambda|}{c^2+2}\cdot|v|^{-c^2}|u|^{c^2+2}.
\end{equation}

According to \eqref{formula for dv r a}, the approximate solution breaks down at $C_0^-$ with respect to the $(u,v)$ coordinates. However, \eqref{formula for gamma a} implies that $\gamma_a$ extends continuously to $C_0^-$, and we show below that $\{v=0\}$ is merely a coordinate singularity. To deal with this issue, we define a new outgoing coordinate $V$ and require regularity at $C_0^-$ with respect to the $(u,V)$ coordinates. As seen below, this will restrict the values of $c$ to a discrete set.

As in \Cref{main proposition region II}, we introduce the coordinate $V=-|v|^{\frac{1}{2n}},$ so that $\partial_V=2n|V|^{2n-1}\partial_v.$ We get that:
\begin{equation}\label{formula for dV r a}
    \big(\partial_Vr\big)_a(u,V)=n|V|^{2n-1}+n\cdot4^{-2c^2-\frac{1}{2}}\frac{|\Lambda|}{c^2+2}\cdot|V|^{2n-1-2nc^2}|u|^{c^2+2}.
\end{equation}
In view of \eqref{formula for gamma a} and \eqref{formula for dV r a}, the regularity at $C_0^-$ of $(\partial_Vr)_a$ and the lapse imply that $2n$ is an integer and that \eqref{definition of c} holds. According to equation \eqref{dv phi a leading asymptotic} in \Cref{scalar field approx section}, the regularity of $\phi_a$ at $C_0^-$ implies that $n$ is an integer as well. Moreover, for the argument in \Cref{proof of proposition II section}, we also need to require that $n\geq4.$ (We note that the argument in \Cref{first region section} already requires that $n\geq2$).

We conclude this section by briefly justifying our choice of $\alpha=c^2(c^2+1).$ Denoting $u_{\mathcal{C}}(V):=u_{\mathcal{C}}\big(v(V)\big)$ and $V_{\mathcal{C}}(u):=V\big(v_{\mathcal{C}}(u)\big)$, we chose $\alpha$ such that:
\begin{equation}\label{equation for uC and VC}
    \big|u_{\mathcal{C}}(V)\big|^{2-\alpha}\sim|V|,\ \big|V_{\mathcal{C}}(u)\big|\sim|u|^{2-\alpha}.
\end{equation}
We also note that $2-\alpha=\frac{6n-1}{4n^2}.$ As a result, $\gamma_a$ extends smoothly to $C_0^-$ with respect to the $(u,V)$ coordinates. This is clear for the first term in \eqref{formula for gamma a}, while for the second term we compute that:
\[\int_u^{u_{\mathcal{C}}(V)}|u'|^{c^2+1}\exp\frac{|u'|^{2-\alpha}}{2-\alpha}du'=(2-\alpha)^{2n-1}\int_{\frac{|u_{\mathcal{C}}(V)|^{2-\alpha}}{2-\alpha}}^{\frac{|u|^{2-\alpha}}{2-\alpha}}x^{\frac{c^2+\alpha}{2-\alpha}}e^xdx=(2-\alpha)^{2n-1}\int_{\frac{|u_{\mathcal{C}}(V)|^{2-\alpha}}{2-\alpha}}^{\frac{|u|^{2-\alpha}}{2-\alpha}}x^{2n-1}e^xdx,\]
which is smooth in $V.$

\subsubsection{The scalar field approximation}\label{scalar field approx section}

We use the approximate quantities constructed so far in order to define approximate values for the scalar field and its first order derivatives. Firstly, we drop the second term on the RHS of \eqref{du theta} and we solve the corresponding transport equation. Thus, we define for any $(u,v)\in \mathcal{R}^{II}:$
\begin{equation}\label{def of theta a}
    \theta_a(u,v):=\theta\big(u_{\mathcal{C}}(v),v\big)\cdot\exp\int_{u_{\mathcal{C}}(v)}^u\frac{|\Lambda|}{4}|u'|\cdot\gamma_a(u',v)du'.
\end{equation}
Next, we define $\phi_a$ to be the solution of:
\begin{equation}\label{def of phi a}
    \partial_v\phi_a=\frac{\theta_a\cdot\big(\partial_vr\big)_a}{\sqrt{r_a}},\ \phi_a\big(u,v_{\mathcal{C}}(u)\big)=\phi\big(u,v_{\mathcal{C}}(u)\big).
\end{equation}
We then define for any $(u,v)\in \mathcal{R}^{II}:$
\begin{equation}\label{def of d phi a}
    \big(\partial_v\phi\big)_a:=\partial_v\phi_a,\ \big(\partial_u\phi\big)_a:=\partial_u\phi_a.
\end{equation}
In particular, the approximate values for the first order derivatives of the scalar field satisfy on $\mathcal{C}$:
\[\big(\partial_v\phi\big)_a\big(u,v_{\mathcal{C}}(u)\big)=\partial_v\phi\big(u,v_{\mathcal{C}}(u)\big)\cdot\big(1+O(|u|^{2-\alpha})\big),\ \big(\partial_u\phi\big)_a\big(u,v_{\mathcal{C}}(u)\big)=\partial_u\phi\big(u,v_{\mathcal{C}}(u)\big)\cdot\big(1+O(|u|^{2-\alpha})\big),\]
where we used \eqref{du phi on C}-\eqref{r on C}, \eqref{def of phi a}, and the fact that $\frac{\alpha}{2c^2}>2-\alpha.$ 

The quantity $\phi_a$ does not solve the wave equation, so we prove estimates for the error terms generated:
\begin{lemma}
    The function $\phi_a$ satisfies the following estimates for any $(u,v)\in \mathcal{R}^{II}:$
    \begin{align}
        \partial_v\phi_a(u,v)&=\frac{c}{\sqrt{uv}}\cdot\big(1+O(|u|^{2-\alpha})\big),\label{dv phi a leading asymptotic}\\
        \phi_a(u,v)&=-c\log(-u)+2c\log2+O(|u|^{2-\alpha}),\label{phi a leading asymptotic}\\
        \partial_u\phi_a(u,v)&=\frac{c}{|u|}\cdot\big(1+O(|u|^{2-\alpha})\big),\label{du phi a leading asymptotic}
    \end{align}
    Moreover, we define the error term $F_a:=2\partial_u\partial_v\phi_a+r_a^{-1}(\partial_ur)_a\partial_v\phi_a+r_a^{-1}(\partial_vr)_a\partial_u\phi_a$. Then, $F_a$ satisfies the following estimate for any $(u,v)\in \mathcal{R}^{II}:$
    \begin{equation}\label{estimate for F a}
       |F_a|(u,V)\lesssim|u|^{\frac{1}{2}-\alpha}|V|^{-n}+|u|^{c^2}|V|^{-2n+1}.
    \end{equation}
\end{lemma}
\begin{proof}
    First, we compute using \eqref{identity g_a = du log}, \eqref{formula for dv r a}, and the fact that $|u_{\mathcal{C}}(v)|^{c^2+2}|v|^{-c^2}\lesssim|u|^{2-\alpha}:$ 
    \[\exp\int_{u_{\mathcal{C}}(v)}^u\frac{|\Lambda|}{4}|u'|\cdot\gamma_a(u',v)du'=\frac{1}{2(\partial_vr)_a}\cdot\big(1+O(|u|^{2-\alpha})\big).\]
    Using this equation in \eqref{def of theta a}-\eqref{def of phi a}, we get that for any $(u,v)\in \mathcal{R}^{II}:$
    \[\partial_v\phi_a(u,v)=\frac{\theta\big(u_{\mathcal{C}}(v),v\big)}{2\sqrt{r_a}}\cdot\big(1+O(|u|^{2-\alpha})\big)=\partial_v\phi\big(u_{\mathcal{C}}(v),v\big)\sqrt{\frac{u_{\mathcal{C}}(v)}{u}}\cdot\big(1+O(|u|^{2-\alpha})\big).\]
    Using \eqref{dv phi on C} in this equation, we obtain that \eqref{dv phi a leading asymptotic} holds. In particular, we get that the leading order contribution in $\partial_V\phi_a$ is $|u|^{-\frac{1}{2}}|V|^{n-1},$ so in order for $\phi_a$ to extend smoothly to $C_0^-$ with respect to the $(u,V)$ coordinates, $n$ must be an integer.

    Integrating \eqref{dv phi a leading asymptotic} and using \eqref{phi on C}, it is immediate to prove \eqref{phi a leading asymptotic}. Next, we compute using \eqref{estimate for gamma a}, \eqref{formula for dv r a}, \eqref{def of theta a}-\eqref{def of phi a}, and \eqref{dv phi a leading asymptotic}:
    \begin{align*}
        2\partial_u&\partial_v\phi_a+r_a^{-1}\big(\partial_ur\big)_a\big(\partial_v\phi\big)_a=2\partial_u\Big(\theta_a\cdot\big(\partial_vr\big)_a\cdot r_a^{-\frac{1}{2}}\Big)+r_a^{-1}\big(\partial_ur\big)_a\big(\partial_v\phi\big)_a\\
        &=\big(\partial_v\phi\big)_a\cdot\bigg(|\Lambda|\gamma_ar_a+2\partial_u\log\big(\partial_vr\big)_a\bigg)=|\Lambda|\gamma_ar_a\big(\partial_v\phi\big)_a\cdot O\left(|u|^{2-\alpha}\right)\lesssim|u|^{1-\alpha}\big|\big(\partial_v\phi\big)_a\big|.
    \end{align*}
    In particular, we obtain that $\big|\partial_v\partial_u\phi_a\big|\lesssim|u|^{-\frac{3}{2}}|v|^{-\frac{1}{2}},$ which implies \eqref{du phi a leading asymptotic} by integration. Finally, we get that:
    \begin{equation*}
        |F_a|(u,v)\lesssim|u|^{1-\alpha}\big|\big(\partial_v\phi\big)_a\big|+|u|^{-1}\big(\partial_vr\big)_a\big|\big(\partial_u\phi\big)_a\big|\lesssim|u|^{\frac{1}{2}-\alpha}|v|^{-\frac{1}{2}}+|u|^{c^2}|v|^{-c^2},
    \end{equation*}
    where we used the fact that $|u|^{-2}\lesssim|u|^{\frac{1}{2}-\alpha}|v|^{-\frac{1}{2}}$ in $\mathcal{R}^{II}.$
\end{proof}

\subsection{The proof of \Cref{main proposition region II}}\label{proof of proposition II section}
In this section, we prove \Cref{main proposition region II}, establishing the existence of the solution $\big(\overline{g},r,\phi)$ and quantitative estimates in the region $\mathcal{R}^{II}$. The main idea of the proof is showing that the approximate solution constructed in \Cref{approximate solution II section} represents an approximation for the solution $\big(\overline{g},r,\phi)$ in the region $\mathcal{R}^{II}.$ We first prove energy estimates for the wave equation in \Cref{energy estimates II section}. We then prove existence in the region $\mathcal{R}^{II}$ using a bootstrap argument in \Cref{bootstrap argument II section}. Finally, we establish quantitative $C^3_{u,V}$ estimates in \Cref{pointwise estimates II section}.

\subsubsection{Energy estimates in the region near the cone}\label{energy estimates II section}
We note that the approximate geometry in the region $\mathcal{R}^{II}$ is very different from the region $\mathcal{R}^I,$ so we need to establish suitable energy estimates for the wave equation in the region near the cone. For the rest of \Cref{second region section}, we use the notation $\psi:=\phi-\phi_a.$ We can rewrite the wave equation \eqref{wave equation phi} as:
\begin{equation}\label{wave eq for difference II}
    2\partial_u\partial_v\psi+r_a^{-1}\big(\partial_ur\big)_a\partial_v\psi+r_a^{-1}\big(\partial_vr\big)_a\partial_u\psi=Err,
\end{equation}
where the error term on the RHS of \eqref{wave eq for difference II} is defined as:
\begin{equation}\label{definition of Err}
    Err:=-F_a-\Big(r^{-1}\partial_ur-r_a^{-1}\big(\partial_ur\big)_a\Big)\partial_v\phi-\Big(r^{-1}\partial_vr-r_a^{-1}\big(\partial_vr\big)_a\Big)\partial_u\phi.
\end{equation}
We denote the constant $\kappa_{\Lambda,n}=n4^{-2c^2}|\Lambda|(c^2+2)^{-1}.$ Using \eqref{r approx in RII} and \eqref{formula for dv r a}, we rewrite \eqref{wave eq for difference II} with respect to $(u,V)$ coordinates as follows:
\begin{equation}\label{wave eq for psi II}
    2\partial_u\partial_V\psi-\frac{1}{|u|}\partial_V\psi+\Big(2n|u|^{-1}|V|^{2n-1}+\kappa_{\Lambda,n}|u|^{c^2+1}\Big)\partial_u\psi=2n|V|^{2n-1}Err.
\end{equation}

Next, we define the domains of integration used in the energy estimates. For any $(u,V)\in \mathcal{R}^{II},$ we define:
\[\mathcal{R}^{II}_{u,V}=\bigg\{(u',V')\in \mathcal{R}^{II}:\ u\leq u'\leq u_{\mathcal{C}}(V),\ V_{\mathcal{C}}(u')\leq V'\leq V\bigg\}.\]
We also abuse notation and often write $\mathcal{R}^{II}_{u,v}$ instead of $\mathcal{R}^{II}_{u,V(v)},$ which will be clear from the context. Additionally, for any quantity $E$ in $\mathcal{R}^{II}_{u,V},$ we denote its integral by:
\[\iint_{\mathcal{R}^{II}_{u,V}}Edu'dV'=\int_{u}^{u_{\mathcal{C}}(V)}\int_{V_{\mathcal{C}}(u')}^{V}E(u',V')dV'du'=\int_{V_{\mathcal{C}}(u)}^{V}\int_{u}^{u_{\mathcal{C}}(V')}E(u',V')du'dV'.\]

We state the main a-priori estimate for the solution of \eqref{wave eq for psi II}:
\begin{proposition}\label{energy estimates II proposition}
    For any $(u,V)\in \mathcal{R}^{II},$ the solution of \eqref{wave eq for psi II} satisfies the a-priori estimates:
    \begin{align}\label{a priori estimate dV psi}
        &\int_{V_{\mathcal{C}}(u)}^V\big(\partial_V\psi\big)^2(u,V')dV'+\iint_{\mathcal{R}^{II}_{u,V}}\frac{1}{|u'|}\big(\partial_V\psi\big)^2du'dV'\lesssim\\
        \lesssim|u|^{2+\frac{4n-1}{4n^2}}+&\iint_{\mathcal{R}^{II}_{u,V}}\bigg(\kappa_{\Lambda,n}|u'|^{c^2+1}\big|\partial_u\psi\partial_V\psi\big|+n|u'|^{-1}|V'|^{2n-1}\big|\partial_u\psi\partial_V\psi\big|+n|V'|^{2n-1}\big|Err\cdot\partial_V\psi\big|\bigg)du'dV',\notag
    \end{align}
    \begin{equation}\label{a priori estimate du psi}
        \int_u^{u_{\mathcal{C}}(V)}|u'|^{c^2}\big(\partial_u\psi\big)^2(u',V)du'\lesssim|u|^{\frac{5n-1}{2n^2}}+\iint_{\mathcal{R}^{II}_{u,V}}\bigg(|u'|^{c^2-1}\big|\partial_u\psi\partial_V\psi\big|+|u'|^{c^2}|V'|^{2n-1}\big|Err\cdot\partial_u\psi\big|\bigg)du'dV'.
    \end{equation}
\end{proposition}
\begin{proof}
    Multiplying \eqref{wave eq for psi II} by $-\partial_V\psi$ implies:
    \[-\partial_u\big(\partial_V\psi\big)^2+\frac{1}{|u|}\big(\partial_V\psi\big)^2-\kappa_{\Lambda,n}|u|^{c^2+1}\partial_u\psi\partial_V\psi-2n|u|^{-1}|V|^{2n-1}\partial_u\psi\partial_V\psi=-2n|V|^{2n-1}Err\cdot\partial_V\psi.\]
    The estimate \eqref{a priori estimate dV psi} follows by integration, once we control the boundary term on $\mathcal{C}.$ According to \Cref{scalar field approx section}, we have the estimate:
    \[\big|\partial_v\psi\big(u_{\mathcal{C}}(v),v\big)\big|\lesssim\big|u_{\mathcal{C}}(v)\big|^{2-\alpha}\big|\partial_v\phi\big(u_{\mathcal{C}}(v),v\big)\big|\lesssim|v|^{\frac{3/2-\alpha}{c^2+2}-\frac{1}{2}}.\]
    In terms of the $V$ coordinate, we then obtain:
    \begin{equation}\label{dV psi on C}
        \big|\partial_V\psi\big|\big(u_{\mathcal{C}}(V),V\big)\lesssim|V|^{n\cdot\frac{4n-1}{6n-1}}.
    \end{equation}
    We use \eqref{dV psi on C} and \eqref{equation for uC and VC} to get that:
    \[\int_{V_{\mathcal{C}}(u)}^V\big(\partial_V\psi\big)^2\big(u_{\mathcal{C}}(V'),V'\big)dV'\lesssim|u|^{2+\frac{4n-1}{4n^2}},\]
    which completes the proof of \eqref{a priori estimate dV psi}. Next, we multiply \eqref{wave eq for psi II} by $|u|^{c^2}\partial_u\psi:$
    \[\partial_V\Big(|u|^{c^2}\big(\partial_u\psi\big)^2\Big)+\big(\kappa_{\Lambda,n}|u|^{2c^2+1}+2n|u|^{c^2-1}|V|^{2n-1}\big)\big(\partial_u\psi\big)^2-|u|^{c^2-1}\partial_u\psi\partial_V\psi=2n|u|^{c^2}|V|^{2n-1}Err\cdot\partial_u\psi.\]
    The second term on the LHS leads to a non-negative bulk term, which we discard. As before, the estimate \eqref{a priori estimate du psi} follows by integration, once we control the boundary term on $\mathcal{C}.$ According to \Cref{scalar field approx section}, we have the estimate:
    \begin{equation}\label{du psi on C}
        \big|\partial_u\psi\big|\big(u,V_{\mathcal{C}}(u)\big)\lesssim|u|^{1-\alpha}.
    \end{equation}
    As a result, we get that:
    \[\int_u^{u_{\mathcal{C}}(V)}|u'|^{c^2}\big(\partial_u\psi\big)^2\big(u',V_{\mathcal{C}}(u')\big)du'\lesssim|u|^{3+c^2-2\alpha}=|u|^{\frac{5n-1}{2n^2}},\]
    which completes the proof of \eqref{a priori estimate du psi}.
\end{proof}

\subsubsection{The bootstrap argument}\label{bootstrap argument II section}
We use a bootstrap argument to show that the solution $\big(\overline{g},r,\phi)$ exists in the region $\mathcal{R}^{II}$. We consider $\delta_1>2-\alpha,\ \delta_2>0$ to be suitable constants to be determined in the course of the proof. For $(\widetilde{u},\widetilde{V})\in \mathcal{R}^{II}$, we make the following bootstrap assumptions in $\mathcal{R}^{II}_{\widetilde{u},\widetilde{V}}:$
\begin{align}
    \int_{V_{\mathcal{C}}(u)}^V\big(\partial_V\psi\big)^2(u,V')dV'&+\iint_{\mathcal{R}^{II}_{u,V}}\frac{1}{|u'|}\big(\partial_V\psi\big)^2(u',V')du'dV'\leq|u|^{\delta_1},\label{A1 II}\\
    \int_u^{u_{\mathcal{C}}(V)}|u'|^{c^2}\big(\partial_u\psi\big)^2(u',V)du'&\leq|u|^{\delta_2},\label{A2 II}\\
    \big|\gamma-\gamma_a\big|&\leq|u|^{\frac{2-\alpha}{2}}\cdot\frac{1}{|v|^{c^2}|u|^{-c^2}+|u|^2},\label{A3 II}\\
    \Big|\partial_vr-\big(\partial_vr\big)_a\Big|&\leq|u|^{\frac{2-\alpha}{2}}\cdot\big(1+|u|^{c^2+2}|v|^{-c^2}\big).\label{A4 II}
\end{align}

We first show that the bootstrap assumptions hold initially on $\mathcal{C}$ with significantly improved constants. According to \eqref{r on C}-\eqref{gamma on C}, \eqref{estimate for gamma a}, and \eqref{formula for dv r a}, we have that on $\mathcal{C}$:
\[\big|\gamma-\gamma_a\big|\lesssim|u|^{c^2+2-\alpha}\big|v_{\mathcal{C}}(u)\big|^{-c^2},\ \Big|\partial_vr-\big(\partial_vr\big)_a\Big|\lesssim|u|^{2-\alpha},\]
so for $|u_{\mathrm{in}}|$ sufficiently small in terms of $n$ and $\Lambda,$ the bootstrap assumptions hold initially with better constants.

Next, we prove some preliminary estimates. Using \eqref{estimate for gamma a}, \eqref{formula for dv r a}, and \eqref{A3 II}-\eqref{A4 II}, we obtain the bounds for all $(u,v)\in \mathcal{R}^{II}_{\widetilde{u},\widetilde{v}}$:
\begin{equation}\label{preliminary bounds II}
    \gamma\sim\frac{1}{|v|^{c^2}|u|^{-c^2}+|u|^2},\ \partial_vr\sim1+|u|^{c^2+2}|v|^{-c^2},\ \Omega^2=\gamma\partial_vr\sim|u|^{c^2}|v|^{-c^2}.
\end{equation}
Moreover, \eqref{r on C} and \eqref{preliminary bounds II} also imply that for all $(u,v)\in \mathcal{R}^{II}_{\widetilde{u},\widetilde{v}}$:
\begin{equation}\label{preliminary bounds r II}
    r(u,v)=-\frac{u}{2}+O\big(|u|^{c^2+2}\big).
\end{equation}
Additionally, \eqref{wave equation r}, \eqref{r on C}, and \eqref{preliminary bounds II}-\eqref{preliminary bounds r II} imply that for all $(u,v)\in \mathcal{R}^{II}_{\widetilde{u},\widetilde{v}}$:
\begin{equation}\label{preliminary bounds du r II}
    \bigg|\partial_ur(u,v)+\frac{1}{2}\bigg|\lesssim|u|^2+\int_{v_{\mathcal{C}}(u)}^v\Omega^2\cdot r(u,v')dv'\lesssim|u|^2.
\end{equation}

Our goal for the rest of the section is to improve the bootstrap assumptions \eqref{A1 II}-\eqref{A4 II}, which will complete the bootstrap argument and show that the solution $\big(\overline{g},r,\phi)$ exists in the region $\mathcal{R}^{II}$.

\paragraph{The third bootstrap assumption.} We show that the bootstrap assumption \eqref{A3 II} can be improved. Motivated by the derivation of the approximate solution in \Cref{approximate solution II section}, we define:
\[r_{\mathcal{C}}(u):=r\big(u,v_{\mathcal{C}}(u)\big),\ \gamma_{\mathcal{C}}(u):=\gamma\big(u,v_{\mathcal{C}}(u)\big),\ \xi(u,v):=\frac{\gamma(u,v)}{\gamma_{\mathcal{C}}(u)}.\]
According to \eqref{dv log gamma} and \eqref{du theta2}, we have the following equations:
\begin{align}
    \partial_v\log\xi&=\theta^2\partial_vr,\\
    \partial_u\big(\theta^2\partial_vr\big)&=-\frac{\Lambda}{2}\cdot r \gamma_{\mathcal{C}}\cdot \xi\cdot\theta^2\partial_vr-\partial_u\phi\partial_v\phi.
\end{align}
An analogous computation to that in \Cref{sol of approx system section} shows that for all $(u,v)\in \mathcal{R}^{II}_{\widetilde{u},\widetilde{v}}$:
\[\partial_u\xi=\xi\bigg(-v_{\mathcal{C}}'(u)\big(\theta^2\partial_vr\big)\big(u,v_{\mathcal{C}}(u)\big)+\frac{|\Lambda|}{2}\gamma_{\mathcal{C}}\big(r\xi(u,v)-r_{\mathcal{C}}(u)\big)+\int_{v_{\mathcal{C}}(u)}^v\bigg[\frac{\Lambda}{2}\gamma\partial_vr-\partial_u\phi\partial_v\phi\bigg](u,v')dv'\bigg).\]
We recall that \eqref{dv phi on C} and \eqref{gamma on C} imply that:
\begin{equation}\label{nice eqts on curve C}
    \frac{|\Lambda|}{4}\gamma_{\mathcal{C}}(u)=|u|^{-\alpha}\big(1+O(|u|^{2-\alpha})\big),\ \big(\theta^2\partial_vr\big)\big(u,v_{\mathcal{C}}(u)\big)=\frac{c^2}{|v_{\mathcal{C}}(u)|}+O\big(|u|^{2-\alpha}|v_{\mathcal{C}}(u)|^{-1}\big).
\end{equation}
As a result, we obtain the equation:
\begin{equation}\label{ODE for xi}
    \partial_u\xi=\frac{1}{|u|}\cdot \xi\cdot\Big((\xi-1)\cdot|u|^{2-\alpha}-c^2-\alpha-|u|\cdot I\Big),
\end{equation}
where the error term $I$ satisfies the following bound:
\begin{align*}
    |I|&\lesssim\big|v_{\mathcal{C}}'(u)\big|\cdot|u|^{2-\alpha}|v_{\mathcal{C}}(u)|^{-1}+(\xi+1)\cdot\Big[\big|\gamma_{\mathcal{C}}(u)\big|\cdot|u|^{c^2+2}+|u|^{3-2\alpha}\Big]+\int_{v_{\mathcal{C}}(u)}^v\bigg[\gamma\partial_vr+\big|\partial_u\phi\partial_v\phi\big|\bigg](u,v')dv'\\
    &\lesssim|u|^{1-\alpha}+\int_{v_{\mathcal{C}}(u)}^v\bigg[\gamma\partial_vr+\big|\partial_u\phi\partial_v\phi\big|\bigg](u,v')dv'.
\end{align*}
Similarly to \Cref{computation remark}, we denote:
\begin{equation}\label{definition of J}
    J(u,v):=\int_{u_{\mathcal{C}}(v)}^u-I(u',v)du'.
\end{equation}
Thus, according to \Cref{computation remark}, the equation \eqref{ODE for xi} can be integrated to show that for all $(u,v)\in \mathcal{R}^{II}_{\widetilde{u},\widetilde{v}}$:
\begin{align}
        \frac{1+O\big(|u|^{2-\alpha}\big)}{\gamma}=\frac{1}{\xi\gamma_{\mathcal{C},a}}=&4^{2c^2-\frac{1}{2}}\cdot\frac{|v|^{c^2}}{|u|^{c^2}}\cdot\exp\bigg[\frac{|u_{\mathcal{C}}(v)|^{2-\alpha}-|u|^{2-\alpha}}{2-\alpha}-J\big(u,v\big)\bigg]\label{expression for gamma II}\\&-\frac{|\Lambda|}{4}\int_{u_{\mathcal{C}}(v)}^u\frac{|u'|^{c^2+1}}{|u|^{c^2}}\cdot\exp\bigg[\frac{|u'|^{2-\alpha}-|u|^{2-\alpha}}{2-\alpha}+J\big(u',v\big)-J\big(u,v\big)\bigg]du',\notag
    \end{align}

It will be useful to derive separately a bound for the error term $J$ defined in \eqref{definition of J}:
\begin{lemma}\label{bound on J lemma}
    For $(u,v)\in \mathcal{R}^{II}_{\widetilde{u},\widetilde{v}}$, the error term $J$ defined in \eqref{definition of J} satisfies the bound: $|J(u,v)|\lesssim|u|^{2-\alpha}.$
\end{lemma}
\begin{proof}
    We use the above bound on $|I|.$ For the first integral we have by \eqref{preliminary bounds II}:
    \[\iint_{\mathcal{R}^{II}_{u,v}}\gamma\partial_vr(u',v')du'dv'\lesssim\int_{u}^{u_{\mathcal{C}}(v)}\int_{v_{\mathcal{C}}(u')}^v|u'|^{c^2}|v'|^{-c^2}dv'du'\lesssim|u|^{2}.\]
    For the second integral, we have by \eqref{equation for uC and VC}, \eqref{dv phi a leading asymptotic}, \eqref{du phi a leading asymptotic}, and \eqref{A1 II}-\eqref{A2 II}:
    \begin{align*}
        \iint_{\mathcal{R}^{II}_{u,v}}\big|\partial_u\phi\partial_v\phi\big|du'dv'&\lesssim\int_{u}^{u_{\mathcal{C}}(v)}\int_{v_{\mathcal{C}}(u')}^v|u'|^{-\frac{3}{2}}|v'|^{-\frac{1}{2}}+|u'|^{-\frac{1}{2}}|v'|^{-\frac{1}{2}}|\partial_u\psi|dv'du'\\
        & \ +\int_{u}^{u_{\mathcal{C}}(v)}\int_{v_{\mathcal{C}}(u')}^v|u'|^{-1}|\partial_v\psi|+|\partial_u\psi\partial_v\psi|dv'du'\\
        &\lesssim|u|^{\frac{\alpha}{2c^2}}+|u|^{1+\frac{1}{2}\delta_2}+|u|^{\frac{1}{2}(\delta_1+2-\alpha)}+|u|^{\frac{1}{2}(\delta_1+\delta_2+1-c^2+2-\alpha)}.
    \end{align*}
        Using the fact that $\delta_1>2-\alpha,$ we conclude that $|J(u,v)|\lesssim|u|^{2-\alpha}.$
\end{proof}

In conclusion, using \Cref{bound on J lemma} in \eqref{expression for gamma II}, we get that for all $(u,v)\in \mathcal{R}^{II}_{\widetilde{u},\widetilde{v}}$:
\begin{equation}\label{approx formula for gamma in RII}
    \gamma=\frac{1}{4^{2c^2-\frac{1}{2}}|v|^{c^2}|u|^{-c^2}+\frac{|\Lambda|}{4(c^2+2)}|u|^2}\cdot\Big(1+O\big(|u|^{2-\alpha}\big)\Big)=\gamma_a\cdot\Big(1+O\big(|u|^{2-\alpha}\big)\Big),
\end{equation}
so for $|u_{\mathrm{in}}|$ sufficiently small in terms of $n$ and $\Lambda,$ we improved the bootstrap assumption \eqref{A3 II}.

\paragraph{The fourth bootstrap assumption.} We show that the bootstrap assumption \eqref{A4 II} can be improved. According to \Cref{computation remark} and \eqref{gamma approx on C}, we have that for all $(u,v)\in \mathcal{R}^{II}_{\widetilde{u},\widetilde{v}}$:
\[\frac{\partial}{\partial u}\log\bigg(4^{2c^2-\frac{1}{2}}|v|^{c^2}\exp\bigg[\frac{|u_{\mathcal{C}}(v)|^{2-\alpha}}{2-\alpha}\bigg]-\frac{|\Lambda|}{4}\int_{u_{\mathcal{C}}(v)}^u|u'|^{c^2+1}\exp\bigg[\frac{|u'|^{2-\alpha}}{2-\alpha}+J\big(u',v\big)\bigg]du'\bigg)=-|u|^{1-\alpha}\xi.\]
Moreover, using \eqref{wave equation r}, \eqref{gamma on C}, \eqref{A3 II} and \eqref{preliminary bounds r II}, we have that for all $(u,v)\in \mathcal{R}^{II}_{\widetilde{u},\widetilde{v}}$:
\begin{equation}\label{du log dv r using xi approx}
    \partial_u\log\partial_vr=-|u|^{1-\alpha}\xi\Big(1+O\big(|u|^{2-\alpha}\big)\Big)=-|u|^{1-\alpha}\xi+O\big(|u|^{1-\alpha}\big).
\end{equation}
Integrating \eqref{du log dv r using xi approx} from $u$ to $u_{\mathcal{C}}(v)$ and using the above equation, we get that for all $(u,v)\in \mathcal{R}^{II}_{\widetilde{u},\widetilde{v}}$:
\begin{align*}
    \partial_vr(u,v)&=\partial_vr\big(u_{\mathcal{C}}(v),v\big)\cdot\exp\bigg(\int_{u_{\mathcal{C}}(v)}^u-|u'|^{1-\alpha}\xi(u',v)du'\bigg)\cdot\exp\Big(O\big(|u|^{2-\alpha}\big)\Big)\\
    &=\frac{1}{2}\exp\bigg(\int_{u_{\mathcal{C}}(v)}^u-|u'|^{1-\alpha}\xi(u',v)du'\bigg)\cdot\Big(1+O\big(|u|^{2-\alpha}\big)\Big)\\
    &=\bigg(\frac{1}{2}+\frac{|\Lambda|}{2}4^{-2c^2-\frac{1}{2}}\int_u^{u_{\mathcal{C}}(v)}\frac{|u'|^{c^2+1}}{|v|^{c^2}}\exp\bigg[\frac{|u'|^{2-\alpha}-|u_{\mathcal{C}}(v)|^{2-\alpha}}{2-\alpha}+J\big(u',v\big)\bigg]du'\bigg)\Big(1+O\big(|u|^{2-\alpha}\big)\Big).
\end{align*}
We use \eqref{formula for dv r a} and \Cref{bound on J lemma} to conclude that for all $(u,v)\in \mathcal{R}^{II}_{\widetilde{u},\widetilde{v}}$:
\begin{equation}\label{improved A4 II}
    \partial_vr(u,v)=\big(\partial_vr\big)_a(u,v)\cdot\Big(1+O\big(|u|^{2-\alpha}\big)\Big),
\end{equation}
so for $|u_{\mathrm{in}}|$ sufficiently small in terms of $n$ and $\Lambda,$ we improved the bootstrap assumption \eqref{A4 II}.

\paragraph{The first bootstrap assumption.} We show that the bootstrap assumption \eqref{A1 II} can be improved by using the energy estimates in \Cref{energy estimates II proposition}. Since \eqref{a priori estimate dV psi} and \eqref{A1 II} have the same LHS, we simply need to bound the terms on the RHS of \eqref{a priori estimate dV psi}. The first term on the RHS of \eqref{a priori estimate dV psi} implies that we must require that $\delta_1<2+\frac{4n-1}{4n^2}.$ For all $(u,v)\in \mathcal{R}^{II}_{\widetilde{u},\widetilde{v}}$, the first bulk term on the RHS of \eqref{a priori estimate dV psi} is bounded by:
\[\iint_{\mathcal{R}^{II}_{u,V}}|u'|^{c^2+1}|\partial_u\psi\partial_V\psi|du'dV'\lesssim|u|^{\frac{\delta_1}{2}}\bigg(\iint_{\mathcal{R}^{II}_{u,V}}|u'|^{2c^2+3}|\partial_u\psi|^2du'dV'\bigg)^{1/2}\lesssim|u|^{\frac{1}{2}(\delta_1+\delta_2+c^2+5-\alpha)},\]
where we used \eqref{equation for uC and VC} and \eqref{A1 II}-\eqref{A2 II}. Similarly, the second bulk term on the RHS of \eqref{a priori estimate dV psi} satisfies:
\[\iint_{\mathcal{R}^{II}_{u,V}}|u'|^{-1}|V'|^{2n-1}|\partial_u\psi\partial_V\psi|du'dV'\lesssim|u|^{\frac{\delta_1}{2}}\bigg(\int_{V_{\mathcal{C}}(u)}^V|V'|^{4n-2}\int_{u}^{u_{\mathcal{C}}(V')}|u'|^{-1}|\partial_u\psi|^2du'dV'\bigg)^{1/2}\]
\[\lesssim|u|^{\frac{\delta_1}{2}}\bigg(\int_{V_{\mathcal{C}}(u)}^V|V'|^{4n-2}|u_{\mathcal{C}}(V')|^{-1-c^2}\int_{u}^{u_{\mathcal{C}}(V')}|u'|^{c^2}|\partial_u\psi|^2du'dV'\bigg)^{1/2}\lesssim|u|^{\frac{1}{2}(\delta_1+\delta_2+c^2+1+\alpha)}.\]
We now bound the third bulk term on the RHS of \eqref{a priori estimate dV psi}:
\begin{equation}\label{bulk term in A1 II}
    \iint_{\mathcal{R}^{II}_{u,V}}|V'|^{2n-1}\big|Err\cdot\partial_V\psi\big|du'dV',
\end{equation}
where we recall that the error term $Err$ was defined in \eqref{definition of Err}. Firstly, we have by \eqref{estimate for F a} and \eqref{A1 II}:
\begin{align*}
    \iint_{\mathcal{R}^{II}_{u,V}}|V'|^{2n-1}\big|&F_a\cdot\partial_V\psi\big|du'dV'\lesssim|u|^{\frac{\delta_1}{2}}\bigg(\iint_{\mathcal{R}^{II}_{u,V}}|u'|\cdot|V'|^{4n-2}\big|F_a\big|^2du'dV'\bigg)^{1/2}\\
    &\lesssim|u|^{\frac{\delta_1}{2}}\bigg(\iint_{\mathcal{R}^{II}_{u,V}}|u'|^{2-2\alpha}\cdot|V'|^{2n-2}+|u'|^{2c^2+1}du'dV'\bigg)^{1/2}\lesssim|u|^{\frac{\delta_1}{2}+1+\frac{4n-1}{8n^2}}.
\end{align*}
Next, we consider the term arising in \eqref{bulk term in A1 II} from the second term in \eqref{definition of Err}. We use $\partial_v\phi=\partial_v\psi+\partial_v\phi_a$ and the fact that $\big|r^{-1}\partial_ur-r_a^{-1}\partial_ur_a\big|\lesssim|u|^{c^2}$ (which follows from \eqref{preliminary bounds r II}-\eqref{preliminary bounds du r II}). We bound the resulting two error terms as follows, for all $(u,v)\in \mathcal{R}^{II}_{\widetilde{u},\widetilde{v}}$:
\[\iint_{\mathcal{R}^{II}_{u,V}}|u'|^{c^2}\cdot\big|\partial_V\psi\big|^2du'dV'\lesssim|u|^{\delta_1+c^2+1},\]
\[\iint_{\mathcal{R}^{II}_{u,V}}|u'|^{c^2}|V'|^{2n-1}\big|\partial_v\phi_a\big|\cdot\big|\partial_V\psi\big|du'dV'\lesssim\iint_{\mathcal{R}^{II}_{u,V}}|u'|^{c^2-\frac{1}{2}}|V'|^{n-1}\cdot\big|\partial_V\psi\big|du'dV'\lesssim|u|^{\frac{1}{2}(\delta_1+3c^2+\alpha+1)}.\]
Finally, we consider the term arising in \eqref{bulk term in A1 II} from the last term in \eqref{definition of Err}. We use $\partial_u\phi=\partial_u\psi+\partial_u\phi_a$ and the fact that $\big|r^{-1}\partial_vr-r_a^{-1}(\partial_vr)_a\big|\lesssim|u|^{1-\alpha}(1+|u|^{c^2+2}|v|^{-c^2})$ (which follows from \eqref{preliminary bounds II}-\eqref{preliminary bounds r II} and \eqref{improved A4 II}). We bound the resulting two error terms as follows, for all $(u,v)\in \mathcal{R}^{II}_{\widetilde{u},\widetilde{v}}$:
\begin{align*}
    \iint_{\mathcal{R}^{II}_{u,V}}&|u'|^{1-\alpha}\big(|V'|^{2n-1}+|u'|^{c^2+2}\big)\big|\partial_u\psi\big|\cdot\big|\partial_V\psi\big|du'dV'\\
    &\lesssim|u|^{\frac{\delta_1}{2}}\bigg(\iint_{\mathcal{R}^{II}_{u,V}}\big|\partial_u\psi\big|^2\big(|V'|^{4n-2}|u'|^{3-2\alpha}+|u'|^{2c^2+7-2\alpha}\big)du'dV'\bigg)^{1/2}\lesssim|u|^{\frac{1}{2}(\delta_1+\delta_2+c^2+5-\alpha)},\\
    \iint_{\mathcal{R}^{II}_{u,V}}&|u'|^{1-\alpha}\big(|V'|^{2n-1}+|u'|^{c^2+2}\big)\big|\partial_u\phi_a\big|\cdot\big|\partial_V\psi\big|du'dV'\lesssim|u|^{\frac{1}{2}(\delta_1+2+2c^2+2-\alpha)}.
\end{align*}
In conclusion, by taking $\delta_1=2+\frac{4n-1}{8n^2},$ we improved the bootstrap assumption \eqref{A1 II}, provided that $|u_{\mathrm{in}}|$ is sufficiently small in terms of $n$ and $\Lambda.$ We also note that $\delta_1$ is determined by the first term on the RHS of \eqref{a priori estimate dV psi}, as the other terms are significantly better.

\paragraph{The second bootstrap assumption.} We use a similar argument to the one for the first bootstrap assumption, in order to show that the bootstrap assumption \eqref{A2 II} can be improved. Using the energy estimate in \Cref{energy estimates II proposition}, it suffices to bound the RHS of \eqref{a priori estimate du psi}. The first term on the RHS of \eqref{a priori estimate du psi} implies that we must require that $\delta_2<\frac{5n-1}{2n^2}.$ For all $(u,v)\in \mathcal{R}^{II}_{\widetilde{u},\widetilde{v}}$, the first bulk term on the RHS of \eqref{a priori estimate du psi} is bounded by:
\[\iint_{\mathcal{R}^{II}_{u,V}}|u'|^{c^2-1}|\partial_u\psi\partial_V\psi|du'dV'\lesssim|u|^{\frac{\delta_1}{2}}\bigg(\iint_{\mathcal{R}^{II}_{u,V}}|u'|^{2c^2-1}|\partial_u\psi|^2du'dV'\bigg)^{1/2}\lesssim|u|^{\frac{1}{2}(\delta_1+\delta_2+c^2+1-\alpha)}.\]
The remaining step is to bound the last bulk term on the RHS of \eqref{a priori estimate du psi}:
\begin{equation}\label{bulk term in A2 II}
    \iint_{\mathcal{R}^{II}_{u,V}}|u'|^{c^2}|V'|^{2n-1}\big|Err\cdot\partial_u\psi\big|du'dV'.
\end{equation}
We use \eqref{definition of Err} in \eqref{bulk term in A2 II}, and we bound the obtained error terms below. Firstly, we have by \eqref{estimate for F a} and \eqref{A2 II}:
\begin{align*}
    \iint_{\mathcal{R}^{II}_{u,V}}&|u'|^{c^2}|V'|^{2n-1}\big|F_a\cdot\partial_u\psi\big|du'dV'\lesssim|u|^{\frac{\delta_2}{2}}\int_{V_{\mathcal{C}}(u)}^V|V'|^{2n-1}\bigg(\int_{u}^{u_{\mathcal{C}}(V')}|u'|^{c^2}\big|F_a\big|^2du'\bigg)^{1/2}dV'\\
    &\lesssim|u|^{\frac{\delta_2}{2}}\int_{V_{\mathcal{C}}(u)}^V|V'|^{2n-1}\bigg(\int_{u}^{u_{\mathcal{C}}(V')}|u'|^{c^2+1-2\alpha}|V'|^{-2n}+|u'|^{3c^2}|V'|^{-4n+2}du'\bigg)^{1/2}dV'\lesssim|u|^{\frac{\delta_2}{2}+c^2+2-\alpha}.
\end{align*}
Next, we consider the term arising in \eqref{bulk term in A2 II} from the second term in \eqref{definition of Err}. As before, we use $\partial_v\phi=\partial_v\psi+\partial_v\phi_a$ and the fact that $\big|r^{-1}\partial_ur-r_a^{-1}\partial_ur_a\big|\lesssim|u|^{c^2}.$ We bound the resulting two error terms for all $(u,v)\in \mathcal{R}^{II}_{\widetilde{u},\widetilde{v}}$:
\begin{align*}
    \iint_{\mathcal{R}^{II}_{u,V}}&|u'|^{2c^2}|V'|^{2n-1}\big|\partial_v\phi_a\big|\cdot\big|\partial_u\psi\big|du'dV'\lesssim\iint_{\mathcal{R}^{II}_{u,V}}|u'|^{2c^2-\frac{1}{2}}|V'|^{n-1}\big|\partial_u\psi\big|du'dV'\lesssim|u|^{\frac{\delta_2}{2}+2c^2+1},\\
    \iint_{\mathcal{R}^{II}_{u,V}}&|u'|^{2c^2}\big|\partial_V\psi\big|\cdot\big|\partial_u\psi\big|du'dV'\lesssim|u|^{\frac{\delta_1}{2}}\bigg(\iint_{\mathcal{R}^{II}_{u,V}}|u'|^{4c^2+1}\big|\partial_u\psi\big|^2du'dV'\bigg)^{1/2}\lesssim|u|^{\frac{1}{2}(\delta_1+\delta_2+3c^2+3-\alpha)}.
\end{align*}
Finally, we consider the term arising in \eqref{bulk term in A2 II} from the last term in \eqref{definition of Err}. As before, we use $\partial_u\phi=\partial_u\psi+\partial_u\phi_a$ and the fact that $\big|r^{-1}\partial_vr-r_a^{-1}(\partial_vr)_a\big|\lesssim|u|^{1-\alpha}(1+|u|^{c^2+2}|v|^{-c^2})$. We bound the resulting two error terms as follows, for all $(u,v)\in \mathcal{R}^{II}_{\widetilde{u},\widetilde{v}}$:
\begin{align*}
    \iint_{\mathcal{R}^{II}_{u,V}}&|u'|^{c^2+1-\alpha}\big(|V'|^{2n-1}+|u'|^{c^2+2}\big)\big|\partial_u\psi\big|^2du'dV'\lesssim|u|^{\delta_2+3-\alpha+c^2},\\
    \iint_{\mathcal{R}^{II}_{u,V}}&|u'|^{c^2+1-\alpha}\big(|V'|^{2n-1}+|u'|^{c^2+2}\big)\big|\partial_u\phi_a\big|\cdot\big|\partial_u\psi\big|du'dV'\lesssim|u|^{\frac{1}{2}(\delta_2+3c^2+5-2\alpha)}.
\end{align*}
By taking $\delta_2=\frac{5n-1}{4n^2},$ we improved \eqref{A2 II}, provided that $|u_{\mathrm{in}}|$ is sufficiently small in terms of $n$ and $\Lambda.$ Once again, we note that $\delta_2$ is determined by the first term on the RHS of \eqref{a priori estimate du psi}, as the other terms are significantly better.

In conclusion, we proved that for $|u_{\mathrm{in}}|$ sufficiently small in terms of $n$ and $\Lambda,$ the bootstrap assumptions \eqref{A1 II}-\eqref{A4 II} can be improved. As a result, we get that the solution $\big(\overline{g},r,\phi)$ exists in the second region $\mathcal{R}^{II}$ and satisfies the quantitative estimates established in \Cref{bootstrap argument II section}. Moreover, by propagation of regularity, we get that the solution is smooth in $\mathcal{R}^{II}$.

\subsubsection{Pointwise estimates}\label{pointwise estimates II section}
The remaining step in the proof of \Cref{main proposition region II} consists of establishing $C^3_{u,V}$ estimates for the solution $\big(\overline{g},r,\phi)$ in the region $\mathcal{R}^{II}$ and proving that it extends as a $C^3_{u,V}$ solution to $C_0^-.$ We recall that we denote the lapse function of the metric $\overline{g}$ with respect to the $(u,V)$ coordinates by $\overline{\Omega}.$ We caution the reader that the differentiated equations generate a large number of terms, so we often omit writing out explicitly standard intermediate computations.

\paragraph{$C^1_{u,V}$ estimates.} We begin by establishing $C^1_{u,V}$ estimates for the solution $\big(\overline{g},r,\phi)$ in the region $\mathcal{R}^{II}$. We first note that in \Cref{bootstrap argument II section} we established the following pointwise estimates in $\mathcal{R}^{II}$:
\begin{equation}\label{C0 estimates II}
    r\sim|u|,\ \gamma(u,V)\sim\Big(|u|^{2}+|V|^{2n-1}|u|^{-c^2}\Big)^{-1},\ \partial_Vr\sim|u|^{c^2+2}+|V|^{2n-1},\ \overline{\Omega}^2\sim|u|^{c^2},
\end{equation}
where we used the fact that $\overline{\Omega}^2=\gamma\partial_Vr.$ In particular, we get that $r$ and $\partial_ur$ extend continuously to $C_0^-.$ We note that \eqref{dv phi a leading asymptotic} implies that $|\partial_V\phi_a|\lesssim|V|^{n-1}|u|^{-1/2}$. As a result, the equation \eqref{dv log gamma}, together with the bounds \eqref{A1 II} and \eqref{C0 estimates II}, implies that $\gamma$ extends continuously to $C_0^-.$ The computations used in \Cref{bootstrap argument II section} when improving the bootstrap assumption \eqref{A4 II} can be further used to show that $\partial_Vr$ extends continuously to $C_0^-,$ so $\overline{\Omega}$ and $\partial_u\partial_Vr$ extend continuously to $C_0^-$ as well. It is then straightforward to use the equation for $\partial_V(\sqrt{r}\partial_u\phi)$, together with the bounds \eqref{du phi on C}, \eqref{A1 II}, and \eqref{C0 estimates II}, to show that $\partial_u\phi$ extends continuously to $C_0^-$ and it satisfies the estimate:
\begin{equation}\label{du phi leading asymptotic}
    \partial_u\phi(u,V)=\frac{c}{|u|}+O\big(|u|^{1-\alpha}\big).
\end{equation}

We integrate \eqref{wave equation phi}, to obtain the following formula for $\partial_V\phi$ for any $(u,V)\in \mathcal{R}^{II}:$
\begin{equation}\label{integral formula for dV phi II}
    \sqrt{r}\partial_V\phi(u,V)=\sqrt{r}\partial_V\phi\big(u_{\mathcal{C}}(V),V\big)-\int_{u_{\mathcal{C}}(V)}^{u}\frac{1}{2\sqrt{r}}\partial_Vr\partial_u\phi(u',V)du'.
\end{equation}
Thus, we get that $\partial_V\phi$ and $\partial_u\partial_V\phi$ extend continuously to $C_0^-$, where we use the fact that the first term on the RHS of \eqref{integral formula for dV phi II} converges to zero. Moreover, \eqref{dv phi on C}, \eqref{C0 estimates II}, and \eqref{du phi leading asymptotic} imply that for any $(u,V)\in \mathcal{R}^{II}:$
\begin{equation}\label{bound for dV phi II}
    \big|\partial_V\phi\big|(u,V)\lesssim |V|^{n-1}|u|^{-\frac{1}{2}}+|u|^{c^2+1},\ \big|\partial_u\partial_V\phi\big|(u,V)\lesssim |V|^{n-1}|u|^{-\frac{3}{2}}+|u|^{c^2}.
\end{equation}

Next, we prove bounds for the first derivatives of the lapse. Firstly, \eqref{wave equation Omega} implies that for any $(u,V)\in \mathcal{R}^{II}:$
\begin{equation}\label{integral formula for du Omega II}
    \partial_u\log\overline{\Omega}^2(u,V)=\partial_u\log\overline{\Omega}^2\big(u,V_{\mathcal{C}}(u)\big)+\int_{V_{\mathcal{C}}(u)}^V\bigg(\frac{\Lambda}{2}\overline{\Omega}^2-\partial_u\phi\partial_V\phi\bigg)(u,V')dV',
\end{equation}
so $\partial_u\log\overline{\Omega}^2$ extends continuously to $C_0^-$. Since $\overline{\Omega}^2=2n|V|^{2n-1}\Omega^2,$ we can use \eqref{C1 u lapse I} to bound the first term on the RHS of \eqref{integral formula for du Omega II}. Using \eqref{C0 estimates II}, \eqref{du phi leading asymptotic}, and \eqref{bound for dV phi II} in \eqref{integral formula for du Omega II}, we get for any $(u,V)\in \mathcal{R}^{II}:$
\begin{equation}\label{bound for du Omega II}
    \big|\partial_u\log\overline{\Omega}^2\big|(u,V)\lesssim|u|^{-1}.
\end{equation}
We can also integrate \eqref{wave equation Omega} to obtain the following formula for $\partial_V\log\overline{\Omega}^2:$
\begin{equation}\label{integral formula for dV Omega II}
    \partial_V\log\overline{\Omega}^2(u,V)=\partial_V\log\overline{\Omega}^2\big(u_{\mathcal{C}}(V),V\big)+\int_{u_{\mathcal{C}}(V)}^u\bigg(\frac{\Lambda}{2}\overline{\Omega}^2-\partial_u\phi\partial_V\phi\bigg)(u',V)du'.
\end{equation}
The second term in \eqref{integral formula for dV Omega II} extends continuously to $C_0^-$ and is bounded by $|u|^{c^2+1}+|V|^{n-1}|u_{\mathcal{C}}(V)|^{-\frac{1}{2}}$. We compute the first term on the RHS of \eqref{integral formula for dV Omega II} in detail. With respect to $(u,v)$ coordinates, we have that $\overline{\Omega}^2=2n|v|^{c^2}\Omega^2,$ so \eqref{gamma0 formula} implies the following relation in the region $\mathcal{R}^I$:
\begin{align}\label{equation for Omega bar in terms of Omega}
    \log\overline{\Omega}^2(u,v)&=c^2\log|v|+\log\Omega^2_{\mathrm{Gar}}(u,v)+\big(\log\Omega^2-\log\Omega^2_{\mathrm{Gar}}\big)+\log(2n)\notag\\
    &=4c^2\log\bigg(1+\sqrt{\frac{v}{u}}\bigg)+\big(\log\Omega^2-\log\Omega^2_{\mathrm{Gar}}\big)+\log\big(2n\cdot4^{-2c^2}|u|^{c^2}\big).
\end{align}
Differentiating this equation, we get that \eqref{C1 v lapse I} implies $\big|\partial_v\log\overline{\Omega}^2\big|\lesssim|u|^{-1/2}|v|^{-1/2}$ in $\mathcal{R}^I$. As a result, $\partial_V\log\overline{\Omega}^2$ extends continuously to $C_0^-$ and it satisfies the estimate:
\begin{equation}\label{bound for dV Omega II}
    \big|\partial_V\log\overline{\Omega}^2\big|(u,V)+\big|\partial_V\log\overline{\Omega}^2\big|\big(u_{\mathcal{C}}(V),V\big)\lesssim|u|^{c^2+1}+|V|^{n-1}|u_{\mathcal{C}}(V)|^{-\frac{1}{2}}.
\end{equation}

We prove estimates for two derivatives of $r.$ Using \eqref{Ray v}, we get the following equation for $\partial_V^2r:$
\begin{equation}\label{equation for dV2 r}
    \partial_V^2r=\partial_V\log\overline{\Omega}^2\partial_Vr-r(\partial_V\phi)^2.
\end{equation}
As a result, $\partial_V^2r$ extends continuously to $C_0^-$ and satisfies the following estimate in $\mathcal{R}^{II}$:
\begin{equation}\label{bound for dV2 r II}
    \big|\partial_V^2r\big|(u,V)\lesssim|u|^{2c^2+3}+|u|^{c^2+2}|V|^{n-1}\big|u_{\mathcal{C}}(V)\big|^{-\frac{1}{2}}+|V|^{2n-2}.
\end{equation}
Using \eqref{wave equation r}, \eqref{C0 estimates II}, and \eqref{bound for du Omega II}, it is immediate to show that $\partial_u^2r$ extends continuously to $C_0^-$ and $\big|\partial_u^2r\big|\lesssim|u|.$

\paragraph{$C^2_{u,V}$ estimates.} Next, we prove $C^2_{u,V}$ estimates for the solution $\big(\overline{g},r,\phi)$ in the region $\mathcal{R}^{II}$. We first prove estimates for $\partial_V^2\phi.$ We differentiate equation \eqref{integral formula for dV phi II}:
\begin{equation}\label{integral formula for dV2 phi II}
    \partial_V\big(\sqrt{r}\partial_V\phi\big)(u,V)=\partial_V\big(\sqrt{r}\partial_V\phi\big)\big(u_{\mathcal{C}}(V),V\big)-\int_{u_{\mathcal{C}}(V)}^{u}\partial_V\bigg(\frac{1}{2\sqrt{r}}\partial_Vr\partial_u\phi\bigg)(u',V)du'.
\end{equation}
Using the estimates \eqref{C0 estimates II}, \eqref{du phi leading asymptotic}, \eqref{bound for dV phi II}, and \eqref{bound for dV2 r II}, one can show that the second term on the RHS of \eqref{integral formula for dV2 phi II} extends continuously to $C_0^-$ and is bounded by $|u|^{2c^2+5/2}+|V|^{2n-2}\big|u_{\mathcal{C}}(V)\big|^{-1}.$ As before, the first term  on the RHS of \eqref{integral formula for dV2 phi II} converges to zero. To see this, we use \eqref{bounds for phi0 up to 2 der}-\eqref{bounds for phi0 3 der}, \eqref{C1 phi I}, and \eqref{C2 phi I} to compute that:
\[\big|\partial_V\big(\sqrt{r}\partial_V\phi\big)\big|\big(u_{\mathcal{C}}(V),V\big)\lesssim|V|^{4n-2}\sqrt{r}\big|\partial_v^2\phi\big|\big(u_{\mathcal{C}}(v),v\big)+|V|^{2n-2}\sqrt{r}\big|\partial_v\phi\big|\big(u_{\mathcal{C}}(v),v\big)\lesssim|V|^{n-2}.\]
In particular, $\partial_V^2\phi$ and $\partial_u\partial_V^2\phi$ extend continuously to $C_0^-$. Using the fact that $|V|^n\lesssim\big|u_{\mathcal{C}}(V)\big|,$ together with \eqref{C0 estimates II} and \eqref{bound for dV phi II}, we get that \eqref{integral formula for dV2 phi II} implies that for any $(u,V)\in\mathcal{R}^{II}$:
\begin{equation}\label{bound for dV2 phi II}
    \big|\sqrt{r}\partial^2_V\phi\big|(u,V)\lesssim|V|^{n-2}+|u|^{2c^2+\frac{5}{2}},\ \big|\partial_u\partial^2_V\phi\big|(u,V)\lesssim|u|^{-\frac{3}{2}}|V|^{n-2}+|u|^{2c^2+1},
\end{equation}
where for the second bound we differentiated \eqref{wave equation phi} and used \eqref{C0 estimates II}, \eqref{bound for dV phi II}, and \eqref{bound for dV2 r II}.

Next, we prove estimates for two derivatives of the lapse. Using \eqref{C0 estimates II}, \eqref{du phi leading asymptotic}, and \eqref{bound for dV phi II} in \eqref{wave equation Omega}, we get that $\partial_u\partial_V\log\overline{\Omega}^2$ extends continuously to $C_0^-$ and for any $(u,V)\in\mathcal{R}^{II}$:
\begin{equation}\label{bound for dudV Omega II}
    \big|\partial_u\partial_V\log\overline{\Omega}^2\big|(u,V)\lesssim|u|^{c^2}+|V|^{n-1}|u|^{-\frac{3}{2}}.
\end{equation}
Differentiating \eqref{integral formula for dV Omega II} with respect to $V,$ we obtain the following formula for $\partial_V^2\log\overline{\Omega}^2:$
\begin{equation}\label{integral formula for dV2 Omega II}
    \partial_V^2\log\overline{\Omega}^2(u,V)=\partial_V^2\log\overline{\Omega}^2\big(u_{\mathcal{C}}(V),V\big)+\int_{u_{\mathcal{C}}(V)}^u\bigg(\frac{\Lambda}{2}\partial_V\overline{\Omega}^2-\partial_u\partial_V\phi\partial_V\phi-\partial_u\phi\partial_V^2\phi\bigg)(u',V)du'.
\end{equation}
Using the estimates \eqref{C0 estimates II}, \eqref{du phi leading asymptotic}, \eqref{bound for dV phi II}, and \eqref{bound for dV2 phi II}, we get that the second term on the RHS of \eqref{integral formula for dV2 Omega II} extends continuously to $C_0^-$ and is bounded by $|u|^{2c^2+2}+|V|^{n-2}\big|u_{\mathcal{C}}(V)\big|^{-1/2}.$ Once again, the first term on the RHS of \eqref{integral formula for dV2 Omega II} converges to zero. We differentiate \eqref{equation for Omega bar in terms of Omega} and use \eqref{C1 v lapse I}, \eqref{C2v lapse I}:
\begin{align*}
    \partial_V^2\log\overline{\Omega}^2\big(u_{\mathcal{C}}(V),V\big)\lesssim&|V|^{n-2}\big|u_{\mathcal{C}}(V)\big|^{-\frac{1}{2}}+
    |V|^{4n-2}\big|\partial_v^2\log\Omega^2-\partial_v^2\log\Omega^2_{\mathrm{Gar}}\big|\big(u_{\mathcal{C}}(V),V\big)\\&+|V|^{2n-2}\big|\partial_v\log\Omega^2-\partial_v\log\Omega^2_{\mathrm{Gar}}\big|\big(u_{\mathcal{C}}(V),V\big)\\
    \lesssim&|V|^{n-2}\big|u_{\mathcal{C}}(V)\big|^{-\frac{1}{2}}+|V|^{-1}\big|u_{\mathcal{C}}(V)\big|^{c^2+1}\lesssim|V|^{n-2}\big|u_{\mathcal{C}}(V)\big|^{-\frac{1}{2}}.
\end{align*}
Thus, we get that for all $(u,V)\in\mathcal{R}^{II}$:
\begin{equation}\label{bound for dV2 Omega II}
    \big|\partial_V^2\log\overline{\Omega}^2\big|(u,V)\lesssim|u|^{2c^2+2}+|V|^{n-2}\big|u_{\mathcal{C}}(V)\big|^{-\frac{1}{2}}.
\end{equation}

We now prove estimates for three derivatives of $r.$ Differentiating \eqref{wave equation r} with respect to $u$ and $V,$ it is straightforward to use our previous estimates to show that $\partial_u^2\partial_Vr$ and $\partial_u\partial_V^2r$ extend continuously to $C_0^-$ and satisfy the bounds:
\begin{equation}\label{bound for 3 der of r II}
    \big|\partial_u^2\partial_Vr\big|(u,V)\lesssim|u|^{c^2},\ \big|\partial_u\partial_V^2r\big|(u,V)\lesssim|u|^{2c^2+2}+|V|^{n-1}\big|u_{\mathcal{C}}(V)\big|^{-\frac{1}{2}}|u|^{c^2+1}.
\end{equation}
We differentiate \eqref{equation for dV2 r} to get that $\partial_V^3r$ extends continuously to $C_0^-$. Moreover, for any $(u,V)\in\mathcal{R}^{II}$:
\begin{equation}\label{bound for dV3 r II}
    \big|\partial_V^3r\big|(u,V)\lesssim|u|^{3c^2+4}+|u|^{c^2+2}|V|^{n-2}\big|u_{\mathcal{C}}(V)\big|^{-\frac{1}{2}}+|V|^{2n-3},
\end{equation}
where we used \eqref{C0 estimates II}, \eqref{bound for dV phi II}, \eqref{bound for dV Omega II}, \eqref{bound for dV2 r II}, \eqref{bound for dV2 phi II}, \eqref{bound for dV2 Omega II}, and the fact that $|V|^n\lesssim\big|u_{\mathcal{C}}(V)\big|.$

We note that one can use a similar argument to show that $\partial_u^2\phi,\ \partial_u^2\log\overline{\Omega}^2,$ and $\partial_u^3r$ satisfy quantitative bounds and extend continuously to $C_0^-,$ but these bounds are not necessary for the rest of the paper.

\paragraph{$C^3_{u,V}$ estimates.} Finally, we establish $C^3_{u,V}$ estimates for the solution $\big(\overline{g},r,\phi)$ in the region $\mathcal{R}^{II}$. We use a similar strategy as above, in order to prove estimates for $\partial_V^3\phi.$ We differentiate equation \eqref{integral formula for dV2 phi II} to get:
\begin{equation}\label{integral formula for dV3 phi II}
    \partial_V^2\big(\sqrt{r}\partial_V\phi\big)(u,V)=\partial_V^2\big(\sqrt{r}\partial_V\phi\big)\big(u_{\mathcal{C}}(V),V\big)-\int_{u_{\mathcal{C}}(V)}^{u}\partial_V^2\bigg(\frac{1}{2\sqrt{r}}\partial_Vr\partial_u\phi\bigg)(u',V)du'.
\end{equation}
Using the previous $C^1_{u,V}$ and $C^2_{u,V}$ estimates, one can show that the second term on the RHS of \eqref{integral formula for dV3 phi II} extends continuously to $C_0^-$ and is bounded by $|u|^{3c^2+7/2}+|V|^{2n-3}\big|u_{\mathcal{C}}(V)\big|^{-1}+|V|^{n-2}\big|u_{\mathcal{C}}(V)\big|^{-1/2}|u|^{c^2+3/2}$ (note that according to \eqref{equation for uC and VC}, the last two terms converge to zero as $V\rightarrow0$ for $n\geq4$). We show that the first term on the RHS of \eqref{integral formula for dV3 phi II} converges to zero as $V\rightarrow0$. We use the bounds proved in the region $\mathcal{R}^I$ in \Cref{Garfinkle approximation proposition} and the equations \eqref{C1 phi I}, \eqref{C1 r I}, \eqref{C2 phi I}, and \eqref{C3 phi I}:
\[\big|\partial_V^2\big(\sqrt{r}\partial_V\phi\big)\big|\big(u_{\mathcal{C}}(V),V\big)\lesssim\bigg(|V|^{6n-3}\sqrt{r}\big|\partial_v^3\phi\big|+|V|^{4n-3}\sqrt{r}\big|\partial_v^2\phi\big|+|V|^{2n-3}\sqrt{r}\big|\partial_v\phi\big|\bigg)\big(u_{\mathcal{C}}(V),V\big)\lesssim|V|^{n-3}.\]
As a result, we also use \eqref{C0 estimates II}, \eqref{bound for dV phi II}, \eqref{bound for dV2 r II}, and \eqref{bound for dV2 phi II} to get that for any $(u,V)\in\mathcal{R}^{II}:$
\begin{equation}\label{bound for dV3 phi II}
    \big|\sqrt{r}\partial^3_V\phi\big|(u,V)\lesssim|u|^{3c^2+\frac{7}{2}}+|V|^{n-3}+|V|^{n-2}\big|u_{\mathcal{C}}(V)\big|^{-\frac{1}{2}}|u|^{c^2+\frac{3}{2}}.
\end{equation}

Next, we prove estimates for three derivatives of the lapse. Differentiating \eqref{wave equation Omega}, it is immediate to prove that $\partial_u\partial_V^2\log\overline{\Omega}^2$ extends continuously to $C_0^-$. However, the argument for $\partial_V^3\log\overline{\Omega}^2$ relies on an essential cancellation. Differentiating \eqref{integral formula for dV2 Omega II} with respect to $V,$ we obtain the following formula for $\partial_V^3\log\overline{\Omega}^2:$
\begin{align}\label{integral formula for dV3 Omega II}
    \partial_V^3\log\overline{\Omega}^2(u,V)=&\partial_V^3\log\overline{\Omega}^2\big(u_{\mathcal{C}}(V),V\big)+\int^{u_{\mathcal{C}}(V)}_u\frac{1}{\sqrt{r}}\partial_u\phi\cdot\sqrt{r}\partial_V^3\phi(u',V)du'\\&+\int_{u_{\mathcal{C}}(V)}^u\bigg(\frac{\Lambda}{2}\partial_V^2\overline{\Omega}^2-\partial_u\partial_V^2\phi\partial_V\phi-2\partial_u\partial_V\phi\partial_V^2\phi\bigg)(u',V)du'.\notag
\end{align}
According to \eqref{bound for dV phi II}, \eqref{bound for dV2 phi II}, and \eqref{bound for dV2 Omega II}, we get that the last term on the RHS of \eqref{integral formula for dV3 Omega II} extends continuously to $C_0^-$ and is bounded by $|u|^{3c^2+3}+|V|^{2n-3}\big|u_{\mathcal{C}}(V)\big|^{-1}+|V|^{n-2}\big|u_{\mathcal{C}}(V)\big|^{-1/2}|u|^{c^2+1}.$ In order to deal with the second term on the RHS of \eqref{integral formula for dV3 Omega II}, we notice that a similar computation to the one for \eqref{integral formula for dV3 phi II} shows:
\begin{align*}
    \sqrt{r}\partial_V^3\phi(u,V)=&\sqrt{r}\partial_V^3\phi\big(u_{\mathcal{C}}(V),V\big)+Err(u,V)=\sqrt{r}\partial_V^3\phi_{\mathrm{Gar}}\big(u_{\mathcal{C}}(V),V\big)+Err(u,V),\\
    Err(u,V):=&O\Big(|u|^{3c^2+\frac{7}{2}}+|V|^{2n-3}\big|u_{\mathcal{C}}(V)\big|^{-1}+|V|^{n-2}\big|u_{\mathcal{C}}(V)\big|^{-\frac{1}{2}}|u|^{c^2+\frac{3}{2}}\Big),
\end{align*}
where in the second equality we used \eqref{C1 phi I}, \eqref{C2 phi I}, and \eqref{C3 phi I} to replace $\phi$ by the Garfinkle approximation $\phi_{\mathrm{Gar}},$ up to the admissible error terms denoted by $Err(u,V)$. Therefore, we can write the second term on the RHS of \eqref{integral formula for dV3 Omega II} as follows:
\begin{align*}
    \int^{u_{\mathcal{C}}(V)}_u&\frac{1}{\sqrt{r}}\partial_u\phi\sqrt{r}\partial_V^3\phi(u',V)du'=\int^{u_{\mathcal{C}}(V)}_u\bigg[\frac{c\sqrt{2}}{|u'|^{3/2}}+O\big(|u'|^{\frac{1}{2}-\alpha}\big)\bigg]\cdot\Big[\sqrt{r}\partial_V^3\phi_{\mathrm{Gar}}\big(u_{\mathcal{C}}(V),V\big)+Err(u',V)\Big]\\
    &=2c\partial_V^3\phi_{\mathrm{Gar}}\big(u_{\mathcal{C}}(V),V\big)+O\Big(|u|^{3c^2+3}+|V|^{n-2}\big|u_{\mathcal{C}}(V)\big|^{-\frac{1}{2}}+|V|^{n-3}|u|^{-\frac{1}{2}}\Big).
\end{align*}
The term $\partial_V^3\phi_{\mathrm{Gar}}\big(u_{\mathcal{C}}(V),V\big)$ is of size $|V|^{n-3}\big|u_{\mathcal{C}}(V)\big|^{-\frac{1}{2}}\sim|V|^{n-3-\frac{2n^2}{6n-1}}$, so for $n\geq5$ it converges to zero as $V\rightarrow0$, but it blows up for $n=4!$ Nevertheless, this term will cancel the first term on the RHS of \eqref{integral formula for dV3 Omega II}. To see this, we differentiate \eqref{equation for Omega bar in terms of Omega} and use \eqref{C1 v lapse I}, \eqref{C2v lapse I}, \eqref{C3 lapse I}:
\begin{align*}
    \partial_V^3\log\overline{\Omega}^2\big(u_{\mathcal{C}}(V),V\big)&=4c^2\partial_V^3\log\bigg(1+\frac{|V|^{n}}{\sqrt{|u|}}\bigg)\big(u_{\mathcal{C}}(V),V\big)+\partial_V^3\big(\log\Omega^2-\log\Omega^2_{\mathrm{Gar}}\big)\big(u_{\mathcal{C}}(V),V\big)\\
    &=4c^2\partial_V^3\log\bigg(1+\frac{|V|^{n}}{\sqrt{|u|}}\bigg)\big(u_{\mathcal{C}}(V),V\big)+O\big(|V|^{n-2}\big).
\end{align*}
Using the formula \eqref{ansatz phi 0} for the Garfinkle approximation $\phi_{\mathrm{Gar}},$ we obtain an exact cancellation between the first two terms on the RHS of \eqref{integral formula for dV3 Omega II}, up to the admissible error terms. As a result, we proved that $\partial_V^3\log\overline{\Omega}^2$ extends continuously to $C_0^-$ and satisfies the estimate for all $(u,V)\in\mathcal{R}^{II}:$
\begin{equation}\label{bound for dV3 Omega II}
    \big|\partial_V^3\log\overline{\Omega}^2\big|(u,V)\lesssim|u|^{3c^2+3}+|V|^{n-2}\big|u_{\mathcal{C}}(V)\big|^{-\frac{1}{2}}+|V|^{n-3}|u|^{-\frac{1}{2}}.
\end{equation}

Finally, we conclude this section by proving estimates for four derivatives of $r.$ As before, it is straightforward to show that $\partial_u^2\partial_V^2r$ and $\partial_u\partial_V^3r$ extend continuously to $C_0^-$. We differentiate \eqref{equation for dV2 r} twice to obtain that $\partial_V^4r$ also extends continuously to $C_0^-$ and satisfies the following estimate for all $(u,V)\in\mathcal{R}^{II}:$
\begin{equation}\label{bound for dV4 r II}
    \big|\partial_V^4r\big|\lesssim|u|^{4c^2+5}+|u|^{c^2+2}|V|^{n-2}\big|u_{\mathcal{C}}(V)\big|^{-\frac{1}{2}}+|V|^{n-3}.
\end{equation}
It is clear at this point that one can use a similar argument to also show that $\partial_u^3\phi,\ldots,\partial_u^3\log\overline{\Omega}^2,\ldots,\partial_u^4r$ extend continuously to $C_0^-$ and satisfy quantitative estimates.

In conclusion, we showed that the solution $\big(\overline{g},r,\phi)$ extends in the $(u,V)$ coordinates as a $C^3_{u,V}$ solution to $C_0^-$ and satisfies quantitative $C^3_{u,V}$ estimates in $\mathcal{R}^{II}$, completing the proof of \Cref{main proposition region II}.

\begin{remark}\label{remark about small n}
    Above proof of \Cref{main proposition region II} relied on the fact that $n\geq4,$ which in particular implies that $|V|^{n-2}\big|u_{\mathcal{C}}(V)\big|^{-\frac{1}{2}}\rightarrow0$ as $V\rightarrow0,$ simplifying computations. We expect that our result extends to the cases $n=2,3,$ but one would have to compute the leading order contribution of the relevant quantities explicitly, in order to exploit top order cancellations. (We note that it was necessary to carry out such a computation above, in order to prove estimates for $\partial_V^3\log\overline{\Omega}^2$ for $n=4$). Moreover, we expect that our argument can be continued to any order beyond $C^3_{u,V},$ but once again this would rely on computing top order contributions explicitly and using exact cancellations in the solution.
\end{remark}

\section{The exterior region}\label{exterior region section}
Combining the results in \Cref{first region section} and \Cref{second region section}, we constructed a family of solutions $\big(\overline{g},r,\phi)$ of \eqref{Einstein equations} in the causal past of the singular point $b_{\Gamma}$. The goal of this section is to extend these solutions to the region outside the causal past of $b_{\Gamma}$, referred to as the \textit{exterior region}. Moreover, we want to extend the solutions as \textit{locally naked singularity} spacetimes, defined by the fact that the solution contains no trapped surfaces and it exists up to the future null cone arising from $b_{\Gamma}$.

For the purpose of this section, we take a more general approach and for any $k\geq2$, we carry out in \Cref{main proposition exterior region} the construction of the exterior region under general assumptions satisfied on the ingoing cone $C_0^-$ up to order $k.$

Before stating the main result, we make the notation convention for the rest of this section that we write $x\lesssim y$ or $x=O(y)$ for any quantities $x,y\geq0,$ if there is a constant $C\big(n,|\Lambda|,k\big)>0$ such that $x\leq Cy.$ Similarly,  we write $x\sim y$ if there exist constants $C_1\big(n,|\Lambda|,k\big),C_2\big(n,|\Lambda|,k\big)>0$ such that $C_1y\leq x\leq C_2y.$ 

We state the main result of \Cref{exterior region section}:
\begin{proposition}\label{main proposition exterior region}
    Let $k\geq2$ and $n\geq4$ be integers. Let $\big(\overline{g},r,\phi)$ be a solution of the system \eqref{wave equation phi}-\eqref{Ray v}, defined in the causal past of a first singularity at the center $b_{\Gamma}$. We assume that in the region near the cone $\mathcal{R}^{II}$, the solution is given in double null coordinates $(u,V)$, and we denote the lapse function of the metric $\overline{g}$ in these coordinates by $\overline{\Omega}.$ Moreover, we assume that the solution $\big(\overline{g},r,\phi)$ extends as a $C^k_{u,V}$ solution to the ingoing null cone $C_0^-=\big\{(u,0):\ u_{\mathrm{in}}\leq u<0\},$ and that it satisfies the following estimates on $C_0^-$ for $0\leq i\leq k+1,\ 1\leq j\leq k$ and some constant $\kappa_{\Lambda,n}>0:$
    \begin{align}
        &\big|\phi\big|\sim|\log(-u)|,\ \big|\partial_u\phi\big|\sim|u|^{-1},\ \big|\partial_V^j\phi\big|\lesssim|u|^{j(c^2+1)},\ \big|\partial_u\partial_V^j\phi\big|\lesssim|u|^{j(c^2+1)-1},\label{phi on C0-}\\
        &r=-\frac{u}{2}+O\big(|u|^{c^2+2}\big),\ \partial_ur=-\frac{1}{2}+O\big(|u|^{c^2+1}\big),\ \partial_Vr=\frac{\kappa_{\Lambda,n}}{2}|u|^{c^2+2}\bigg(1+O\big(|u|^{2-\alpha}\big)\bigg),\label{r on C0-}\\
        &\big|\partial_V^{i}r\big|\lesssim|u|^{i(c^2+1)+1},\ \big|\partial_u\partial_V^ir\big|\lesssim|u|^{i(c^2+1)},\label{der r on C0-}\\
        &\overline{\Omega}^2\sim|u|^{c^2},\ \big|\partial_u\overline{\Omega}^2\big|\lesssim |u|^{c^2-1},\ \big|\partial_V^j\log\overline{\Omega}^2\big|\lesssim |u|^{j(c^2+1)},\ \big|\partial_u\partial_V^j\log\overline{\Omega}^2\big|\lesssim |u|^{j(c^2+1)-1}.\label{Omega on C0-}
    \end{align}
    
    Then, for $|u_{\mathrm{in}}|,V_0>0$ sufficiently small in terms of $n,|\Lambda|,$ and $k,$ the solution $\big(\overline{g},r,\phi)$ can be extended as a $C^k_{u,V}$ solution to the exterior region:
    \begin{equation}\label{def of R ext}
        \mathcal{R}_{\mathrm{Ext}}:=\bigg\{(u,V):\ u_{\mathrm{in}}\leq u<0,\ 0\leq V\leq V_0\bigg\},
    \end{equation}
    and it satisfies the quantitative estimates \eqref{phi on C0-}-\eqref{Omega on C0-} for all $(u,V)\in\mathcal{R}_{\mathrm{Ext}}$. In particular, the solution  $\big(\overline{g},r,\phi)$ does not have any trapped surfaces in the exterior region $\mathcal{R}_{\mathrm{Ext}}$ and it represents a locally naked singularity spacetime.
\end{proposition}

In particular, \Cref{main proposition exterior region} implies that for $|u_{\mathrm{in}}|,V_0>0$ sufficiently small in terms of $n$ and $|\Lambda|,$ the solutions constructed in \Cref{main proposition region II} can be extended as $C^3_{u,V}$ solutions to the exterior region $\mathcal{R}_{\mathrm{Ext}}$, and they represent locally naked singularity spacetimes. Therefore, at this stage we constructed the family of locally naked singularities in \Cref{main theorem}, which we explain in more detail in \Cref{main theorem section}.

\begin{figure}[htbp]
  \centering
  \begin{tikzpicture}[
    scale=0.8,
    line width=0.4pt,
    line cap=round,
    line join=round,
    every node/.style={inner sep=2pt,outer sep=0pt}
  ]
    \path[use as bounding box] (-1.00,-2.45) rectangle (5.10,5.45);

    \coordinate (G0) at (0,-2);
    \coordinate (bG) at (0,3);
    \coordinate (Cbase) at (1.15,-0.85);
    \coordinate (Czero) at (2.5,0.5);
    \coordinate (Outer) at (4.6,2.6);
    \coordinate (Top) at (2.1,5.1);

    \fill[gray!20]
      (bG) -- (Czero) -- (Outer) -- (Top) -- cycle;

    \draw (G0) .. controls (0.2,-0.5) and (0.2,1.5) .. (bG);
    \draw (G0) -- (Outer) -- (Top);
    \draw (bG) -- (Czero);
    \draw (bG) .. controls (0.55,2.45) and (1.00,0.90) .. (Cbase);
    \draw[dashed] (bG) -- (Top);

    \node[anchor=east] at (-0.14,0.55) {$\Gamma$};
    \node[anchor=east] at (-0.14,3.08) {$b_{\Gamma}$};
    \node[anchor=south east] at (0.94,4.08) {$u=0$};
    \node[anchor=west] at (3.20,4.25) {$\{V=V_0\}$};
    \node[anchor=west] at (0.91,1.38) {$\mathcal C$};
    \node[anchor=south west] at (1.45,1.73) {$C_0^-$};
    \node[anchor=north west] at (1.85,-0.40) {$C_{\mathrm{in}}^+$};
    \node at (0.59,-0.06) {$\mathcal R^I$};
    \node at (1.55,0.58) {$\mathcal R^{II}$};
    \node at (2.80,2.65) {$\mathcal R_{\mathrm{Ext}}$};

    \filldraw[draw=black,fill=white] (bG) circle[radius=2pt];
  \end{tikzpicture}
  \caption{The exterior region $\mathcal R_{\mathrm{Ext}}$.}
  \label{fig:exterior-region}
\end{figure}

\begin{remark}\label{collapsed cone remark}
An interesting aspect of our construction is that all solutions obtained by \Cref{main proposition exterior region} satisfy $r\sim|u|$ in $\mathcal{R}_{\mathrm{Ext}}.$ Thus, $r$ vanishes on the outgoing null cone $\big\{(0,V): 0\leq V\leq V_0\big\}$ arising from $b_{\Gamma},$ so we say that this represents a \textit{collapsed cone}. Moreover, we note that the solutions are singular on $\big\{(0,V): 0\leq V\leq V_0\big\},$ since the scalar field blows up as $u\rightarrow0^-,$ in view of \eqref{phi on C0-}.

It is reasonable to ask if the presence of the collapsed cone is merely an artifact of our construction in the exterior region. In contrast, in the naked singularity constructions of \cite{C94,Singh1,CKdss} for the spherically symmetric Einstein-scalar field system in $3+1$ dimensions, $r$ is strictly increasing on the outgoing null cone arising from the singularity $b_{\Gamma}.$ However, it turns out that in the present setting, any extension of the solution on $C_0^-$ to $\mathcal{R}_{\mathrm{Ext}}$  must have a collapsed cone. According to \cite[Section~5]{WCC2}, this follows due to the rates satisfied by the solution on $C_0^-$ (more precisely, the exact asymptotic behavior of $\gamma$) and the requirement that there are no trapped surfaces in $\mathcal{R}_{\mathrm{Ext}}$.
\end{remark}

We now discuss some of the main ideas of the proof of \Cref{main proposition exterior region}. A natural method that was successful in \cite{RSR23}, \cite{CKdss} is to prescribe data on $\big\{(u_{\mathrm{in}},V):\ 0\leq V\leq V_0\big\}$ compatible at first order with the solution on $C_0^-,$ then use smallness to prove existence in $\mathcal{R}_{\mathrm{Ext}}$. However, in the present setting the argument of \cite{WCC2} shows that the blueshift instability can be excited at any order, so the data on $\big\{(u_{\mathrm{in}},V):\ 0\leq V\leq V_0\big\}$ would need to be infinitely fine tuned. 

Instead, we take a different approach from \cite{CKdss}, and construct the solution in $\mathcal{R}_{\mathrm{Ext}}$ from the data on $C_0^-$ and scattering data on the outgoing null cone $\big\{(0,V): 0\leq V\leq V_0\big\}$ arising from the singularity $b_{\Gamma}.$ Since there is no standard existence result for scattering data on a collapsed cone, we first construct in \Cref{auxiliary solutions section} a family of auxiliary solutions $\big(\overline{g}_{\mathrm{aux},\epsilon},r_{\mathrm{aux},\epsilon},\phi_{\mathrm{aux},\epsilon})$ determined by characteristic data on $C_0^-$ and $\big\{(-\epsilon,V): 0\leq V\leq V_0\big\}.$ We impose that the data on $\big\{(-\epsilon,V): 0\leq V\leq V_0\big\}$ satisfies the expected decay rates \eqref{phi on C0-}-\eqref{Omega on C0-}, which we justify further in \Cref{time homogeneous remark 1}. An essential ingredient, which allows us to prove that the auxiliary solutions exist in $[u_{\mathrm{in}},-\epsilon]\times[0,V_0]$, is the fact that the scalar field satisfies favorable energy estimates. The reason for this is that the blueshift effect along $C_0^-$ acts as a stabilizing mechanism when evolving away from the singularity. Finally, we prove in \Cref{convergence exterior section} that the auxiliary solutions converge to a solution $\big(\overline{g},r,\phi)$ in $\mathcal{R}_{\mathrm{Ext}}$, completing the proof of \Cref{main proposition exterior region}.

In the following remarks, we explain a surprising connection to time homogeneous solutions, which provides heuristics for the rates \eqref{phi on C0-}-\eqref{Omega on C0-} and suggests an alternative construction in $\mathcal{R}_{\mathrm{Ext}}$:
\begin{remark}[Connection to time homogeneous solutions I]\label{time homogeneous remark 1}
The motivation for the rates \eqref{phi on C0-}-\eqref{Omega on C0-} assumed on the solution on the ingoing cone $C_0^-$ is given by the construction of the interior solution in \Cref{first region section} and \Cref{second region section}. We explain how the scaling present in the equations suggests that the solution will satisfy the same rates in the exterior region, which also inspires our choice of data for the auxiliary solutions in \Cref{auxiliary solutions section}.

For any $\lambda>0$, we can rescale $\big(\overline{g},r,\phi)$ to get another solution of \eqref{wave equation phi}-\eqref{Ray v}:
\begin{equation}\label{scaling in exterior region}
    r_{\lambda}(u,V)=\lambda r\bigg(\frac{u}{\lambda},\lambda^{c^2+1} V\bigg),\ \overline{\Omega}_{\lambda}^2(u,V)=\lambda^{c^2}\overline{\Omega}^2\bigg(\frac{u}{\lambda},\lambda^{c^2+1} V\bigg),\ \phi_{\lambda}(u,V)=\phi\bigg(\frac{u}{\lambda},\lambda^{c^2+1} V\bigg)-c\log\lambda.
\end{equation}
In view of \eqref{phi on C0-}-\eqref{Omega on C0-}, the scaling \eqref{scaling in exterior region} represents an approximate symmetry of the solutions $\big(\overline{g},r,\phi)$, so these are approximately time homogeneous on $C_0^-$. Thus, the scaling \eqref{scaling in exterior region} suggests the following behavior on any ingoing cone $\big\{(u,V):\ u_{\mathrm{in}}\leq u<0\big\}$ in the exterior region, as $u\rightarrow0^-:$
\begin{equation}\label{expected rates in exterior region}
    r\sim|u|,\ -\partial_ur\sim1,\ \partial_Vr\sim|u|^{c^2+2},\ \overline{\Omega}^2\sim|u|^{c^2},\ \partial_u\phi\sim|u|^{-1},\ \partial_V\phi\sim|u|^{c^2+1}.
\end{equation}
The underlying scaling vector field is $-u\partial_u+(c^2+1)V\partial_V,$ which is timelike in the exterior region. At higher order, this implies that each $\partial_u$ derivative scales as $|u|^{-1}$ and each $\partial_V$ derivative scales as $|u|^{c^2+1}.$ As explained above, the strategy of the proof of \Cref{main proposition exterior region} is to construct solutions in the exterior region which satisfy the decay rates in \eqref{expected rates in exterior region} as $u\rightarrow0^-.$ We point out that for our proof we only require the rates in \eqref{expected rates in exterior region}, and we do not need to prove the solution has the approximate symmetry given by \eqref{scaling in exterior region}.
\end{remark}
\begin{remark}[Connection to time homogeneous solutions II]\label{time hom solutions II remark}
An alternative approach that we do not pursue in the paper is to use as an ansatz in the exterior region a time homogeneous solution $\big(\overline{g}_{\mathrm{hom}},r_{\mathrm{hom}},\phi_{\mathrm{hom}})$, which satisfies $r_{\mathrm{hom},\lambda}(u,V)=r_{\mathrm{hom}}(u,V),\ \overline{\Omega}_{\mathrm{hom},\lambda}(u,V)=\overline{\Omega}_{\mathrm{hom}}(u,V),\ \phi_{\mathrm{hom},\lambda}(u,V)=\phi_{\mathrm{hom}}(u,V)$ for all $\lambda>0,$ where $r_{\mathrm{hom},\lambda},\overline{\Omega}_{\mathrm{hom},\lambda},\phi_{\mathrm{hom},\lambda}$ are defined according to \eqref{scaling in exterior region}. Note that the orbits of the scaling action are timelike curves in the exterior region.

This approach was partially explored in \cite{jalmuzna}. In view of \eqref{phi on C0-}-\eqref{Omega on C0-}, the time homogeneous solution $\big(\overline{g}_{\mathrm{hom}},r_{\mathrm{hom}},\phi_{\mathrm{hom}}\big)$ would represent a suitable approximation for $\big(\overline{g},r,\phi\big)$ in the exterior region.

In order to construct the time homogeneous solution $\big(\overline{g}_{\mathrm{hom}},r_{\mathrm{hom}},\phi_{\mathrm{hom}}\big)$, we note that the system \eqref{wave equation phi}-\eqref{Ray v} reduces to a system of ODEs in the variable $s=\log\big(V|u|^{c^2+1}\big).$ Moreover, the quantities $\mathfrak{r}(s)=\frac{d}{ds}\log\big(|u|^{-1}r\big)$ and $\varphi(s)=\frac{d}{ds}\big(\phi+c\log|u|\big)$ satisfy the following system of autonomous ODEs:
\begin{equation}\label{autonomous system}
    \begin{cases}
        \mathfrak{r}'=\mathfrak{r}+\mathfrak{r}^2-2c\mathfrak{r}\varphi-\varphi^2,\\
        \varphi'=-\mathfrak{r}\varphi+\frac{1}{2(c^2+1)}\big(c\mathfrak{r}-\varphi\big).
    \end{cases}
\end{equation}

One can check that there exists a unique orbit of \eqref{autonomous system} that corresponds to the time homogeneous solution, i.e. independent of the time variable $V/|u|^{c^2+1}$. While this is beyond the purpose of this work, one can also show that $\big(\overline{g}_{\mathrm{hom}},r_{\mathrm{hom}},\phi_{\mathrm{hom}}\big)$ exists up to the timelike boundary at infinity given by $\mathcal{I}.$ However, the time homogeneous solution is not asymptotically AdS (as defined in \cite{WCC2}), since the Hawking mass $m_{\mathrm{hom}}$ diverges at $\mathcal{I}.$ Thus, one cannot use the time homogeneous solution as an approximation for $\big(\overline{g},r,\phi\big)$ all the way to $\mathcal{I},$ and would need to introduce an asymptotically AdS cut-off. However, since the outgoing null cone arising from $b_{\Gamma}$ is a collapsed cone, it is unclear how to carry out this procedure without creating trapped surfaces at late times. (We note that a similar issue occurred in \cite{HP}).
\end{remark}

We briefly outline the structure of the rest of the section. In \Cref{auxiliary solutions section}, we define the auxiliary solutions and we prove in \Cref{main proposition auxiliary exterior region} that they exist in $[u_{\mathrm{in}},-\epsilon]\times[0,V_0]$, satisfying $C^k_{u,V}$ quantitative estimates. In \Cref{convergence exterior section}, we prove \Cref{main proposition exterior region} by showing that the auxiliary solutions converge in the exterior region.

\subsection{The auxiliary solutions}\label{auxiliary solutions section}

In this section, we introduce the family of auxiliary solutions $\big(\overline{g}_{\mathrm{aux},\epsilon},r_{\mathrm{aux},\epsilon},\phi_{\mathrm{aux},\epsilon})$, where we denote the lapse of the metric  by $\overline{\Omega}_{\mathrm{aux},\epsilon}$. The main result of the section is \Cref{main proposition auxiliary exterior region}, which proves that the auxiliary solutions exist in $\mathcal{R}_{\mathrm{Ext},\epsilon}:=[u_{\mathrm{in}},-\epsilon]\times[0,V_0]$ and satisfy $C^k_{u,V}$ quantitative estimates.

\begin{definition}[Auxiliary solutions]
    For any $\epsilon\in(0,-u_{\mathrm{in}}),$ we consider the following $C^k$ characteristic data on the ingoing null cone $\big\{(u,0):\ u_{\mathrm{in}}\leq u\leq-\epsilon\big\}:$
    \begin{equation}\label{data on V=0 ext}
        r_{\mathrm{aux},\epsilon}(u,0)=r(u,0),\ \overline{\Omega}_{\mathrm{aux},\epsilon}(u,0)=\overline{\Omega}(u,0),\ \phi_{\mathrm{aux},\epsilon}(u,0)=\phi(u,0).
    \end{equation}
    We consider the $C^k$ characteristic data on the outgoing null cone $\big\{(-\epsilon,V):\ 0\leq V\leq V_0\big\}$:
    \begin{align}
        \phi_{\mathrm{aux},\epsilon}(-\epsilon,V)&=\phi(-\epsilon,0)+V\partial_V\phi(-\epsilon,0)+\ldots+\frac{V^k}{k!}\partial_V^k\phi(-\epsilon,0)\label{data phi on u=-epsilon ext}\\
        \log\overline{\Omega}^2_{\mathrm{aux},\epsilon}(-\epsilon,V)&=\log\overline{\Omega}^2(-\epsilon,0)+V\partial_V\log\overline{\Omega}^2(-\epsilon,0)+\ldots+\frac{V^k}{k!}\partial_V^k\log\overline{\Omega}^2(-\epsilon,0),\label{data lapse on u=-epsilon ext}
    \end{align}
    and we let $r_{\mathrm{aux},\epsilon}(-\epsilon,\cdot)\in C^{k+1}\big([0,V_0]\big)$ be the unique solution of:
    \begin{equation}\label{data r on u=-epsilon ext}
        \begin{cases}
            \partial_V^2r_{\mathrm{aux},\epsilon}(-\epsilon,V)=\partial_V\log\overline{\Omega}_{\mathrm{aux},\epsilon}^2(-\epsilon,V)\partial_Vr_{\mathrm{aux},\epsilon}(-\epsilon,V)-r_{\mathrm{aux},\epsilon}(-\epsilon,V)\big(\partial_V\phi_{\mathrm{aux},\epsilon}(-\epsilon,V)\big)^2,\\
            r_{\mathrm{aux},\epsilon}(-\epsilon,0)=r(-\epsilon,0),\ \partial_Vr_{\mathrm{aux},\epsilon}(-\epsilon,0)=\partial_Vr(-\epsilon,0).
        \end{cases}
    \end{equation}  

    We define the auxiliary solution $\big(\overline{g}_{\mathrm{aux},\epsilon},r_{\mathrm{aux},\epsilon},\phi_{\mathrm{aux},\epsilon})$ with lapse $\overline{\Omega}_{\mathrm{aux},\epsilon}$ to be the unique $C^k_{u,V}$ solution of the system \eqref{wave equation phi}-\eqref{Ray v} determined by the characteristic data defined in \eqref{data on V=0 ext}-\eqref{data r on u=-epsilon ext}.
\end{definition}
Prior to stating the main result of the section, we first prove the following result regarding the characteristic data of the auxiliary solutions:
\begin{lemma}
    The auxiliary solutions $\big(\overline{g}_{\mathrm{aux},\epsilon},r_{\mathrm{aux},\epsilon},\phi_{\mathrm{aux},\epsilon}\big)$ satisfy the following equations on the ingoing null cone $\big\{(u,0):\ u_{\mathrm{in}}\leq u\leq-\epsilon\big\}$ for $0\leq i\leq k+1$ and $0\leq j\leq k:$
    \begin{equation}\label{auxiliary solutions vanishing on V=0}
        \partial_V^ir_{\mathrm{aux},\epsilon}(u,0)=\partial_V^ir(u,0),\partial_V^j\log\overline{\Omega}^2_{\mathrm{aux},\epsilon}(u,0)=\partial_V^j\log\overline{\Omega}^2(u,0),\partial_V^j\phi_{\mathrm{aux},\epsilon}(u,0)=\partial_V^j\phi(u,0).
    \end{equation}
    Moreover, the following estimates hold on the outgoing null cone $\big\{(-\epsilon,V):\ 0\leq V\leq V_0\big\}$, for $0\leq i\leq k+1$:
    \begin{align}
        &r_{\mathrm{aux},\epsilon}(-\epsilon,V)=\frac{\epsilon}{2}+O\big(\epsilon^{c^2+2}\big),\ \partial_Vr_{\mathrm{aux},\epsilon}(-\epsilon,V)=\frac{\kappa_{\Lambda,n}}{2}\epsilon^{c^2+2}\Big(1+O\big(\epsilon^{2-\alpha}\big)\Big),\label{auxiliary r estimates on u=-epsilon}\\
        &\big|\partial_V^ir_{\mathrm{aux},\epsilon}\big|(-\epsilon,V)\lesssim\epsilon^{i(c^2+1)+1}.\label{auxiliary der r estimates on u=-epsilon}
    \end{align}
\end{lemma}
\begin{proof}
    According to \eqref{data phi on u=-epsilon ext}-\eqref{data r on u=-epsilon ext}, we have that \eqref{auxiliary solutions vanishing on V=0} holds at $u=-\epsilon,$ so \eqref{data on V=0 ext} and the transport equations along $\{V=0\}$ imply that \eqref{auxiliary solutions vanishing on V=0} holds for all $u\in[u_{\mathrm{in}},-\epsilon].$ For the proof of \eqref{auxiliary r estimates on u=-epsilon}, we make the bootstrap assumption $0<\partial_Vr_{\mathrm{aux},\epsilon}(-\epsilon,V)<\epsilon^2$ for $V\in[0,V_1].$ As a consequence, we get that $r_{\mathrm{aux},\epsilon}(-\epsilon,V)<\epsilon$ and $\big|\partial_V^2r_{\mathrm{aux},\epsilon}\big|(-\epsilon,V)<2\epsilon^{c^2+3}$ for $V\in[0,V_1].$ Using \eqref{r on C0-}, it is then immediate to show that we can improve the bootstrap assumption and that \eqref{auxiliary r estimates on u=-epsilon} holds. Finally, an induction argument using \eqref{r on C0-} implies that \eqref{auxiliary der r estimates on u=-epsilon} holds.
\end{proof}

By finite speed of propagation, the domain of existence of the auxiliary solutions $\big(\overline{g}_{\mathrm{aux},\epsilon},r_{\mathrm{aux},\epsilon},\phi_{\mathrm{aux},\epsilon})$ is a subset of $\mathcal{R}_{\mathrm{Ext},\epsilon}$. We prove that the auxiliary solutions exist in the whole domain $\mathcal{R}_{\mathrm{Ext},\epsilon}$:
\begin{proposition}\label{main proposition auxiliary exterior region}
     For $|u_{\mathrm{in}}|,V_0>0$ sufficiently small in terms of $n,|\Lambda|,k,$ and for any $\epsilon\in(0,-u_{\mathrm{in}}),$
     the auxiliary solution $\big(\overline{g}_{\mathrm{aux},\epsilon},r_{\mathrm{aux},\epsilon},\phi_{\mathrm{aux},\epsilon})$ exists in the exterior region $\mathcal{R}_{\mathrm{Ext},\epsilon}=[u_{\mathrm{in}},-\epsilon]\times[0,V_0]$, and satisfies $C^k_{u,V}$ quantitative estimates uniform in $\epsilon$, as made precise in \Cref{bootstrap exterior section} and \Cref{pointwise estimates exterior section}. 
\end{proposition}

We outline the structure of the rest of \Cref{auxiliary solutions section}. We first introduce the renormalized scalar field in \Cref{renormalized scalar field section}, and derive the wave equation satisfied by it. In \Cref{bootstrap exterior section},  we use a bootstrap argument to prove that the auxiliary solutions exist in the exterior region $\mathcal{R}_{\mathrm{Ext},\epsilon}$. Finally, in \Cref{pointwise estimates exterior section} we prove the $C^k_{u,V}$ quantitative estimates for the auxiliary solutions, completing the proof of \Cref{main proposition auxiliary exterior region}.

\subsubsection{The renormalized scalar field}\label{renormalized scalar field section}

An essential step in the proof of \Cref{main proposition auxiliary exterior region} requires renormalizing the scalar field, by subtracting the leading order contributions coming from the characteristic data. In this section, we define the renormalized scalar field and compute the wave equation satisfied by it.

We define $\psi_{\mathrm{aux},\epsilon}$ by:
\begin{equation}\label{definition of psi ext}
    \psi_{\mathrm{aux},\epsilon}(u,V):=\phi_{\mathrm{aux},\epsilon}(u,V)-\phi(u,0)-\sum_{i=1}^k\frac{V^i}{i!}\partial_V^i\phi(u,0).
\end{equation}
In particular, \eqref{data on V=0 ext}, \eqref{auxiliary solutions vanishing on V=0} imply that $\psi_{\mathrm{aux},\epsilon}$ vanishes on $\big\{(u,0):\ u_{\mathrm{in}}\leq u\leq-\epsilon\big\}\cup\big\{(-\epsilon,V):\ 0\leq V\leq V_0\big\}$:
\begin{equation}\label{vanishing for psi ext}
    \psi_{\mathrm{aux},\epsilon}(-\epsilon,V)=0,\ \psi_{\mathrm{aux},\epsilon}(u,0)=\partial_V\psi_{\mathrm{aux},\epsilon}(u,0)=\ldots=\partial_V^k\psi_{\mathrm{aux},\epsilon}(u,0)=0.
\end{equation}

The renormalized scalar field $\psi_{\mathrm{aux},\epsilon}$ satisfies a wave equation with an inhomogeneous term on the RHS. We quantify this in detail in the following result:
\begin{lemma}\label{renormalized phi lemma}
    For any $0\leq i\leq k-1,$ the renormalized scalar field $\psi_{\mathrm{aux},\epsilon}$ satisfies the commuted equation:
    \begin{align*}
        2\partial_u\partial_V^{i+1}&\psi_{\mathrm{aux},\epsilon}+\frac{1}{r_{\mathrm{aux},\epsilon}}\partial_ur_{\mathrm{aux},\epsilon}\partial_V^{i+1}\psi_{\mathrm{aux},\epsilon}+\frac{1}{r_{\mathrm{aux},\epsilon}}\partial_Vr_{\mathrm{aux},\epsilon}\partial_u\partial_V^{i}\psi_{\mathrm{aux},\epsilon}\\
        &=-\sum_{j=1}^i\binom{i}{j}\Big(\partial_u\partial_V^j\log r_{\mathrm{aux},\epsilon}\partial_V^{i-j+1}\psi_{\mathrm{aux},\epsilon}+\partial_V^{j+1}\log r_{\mathrm{aux},\epsilon}\partial_u\partial_V^{i-j}\psi_{\mathrm{aux},\epsilon}\Big)+F_{\mathrm{aux},\epsilon}^i,
    \end{align*}
    where the inhomogeneous term $F_{\mathrm{aux},\epsilon}^i$ satisfies the following bound:
    \begin{align*}
        \big|F_{\mathrm{aux},\epsilon}^i\big|(u,V)\lesssim &V|u|^{(i+2)(c^2+1)-1}+\sum_{l=0}^i|u|^{(i-l)(c^2+1)-1}\big|\partial_V^{l+1}\log r(u,0)-\partial_V^{l+1}\log r_{\mathrm{aux},\epsilon}\big|\\
        &+\sum_{l=0}^i|u|^{(i+1-l)(c^2+1)}\big|\partial_u\partial_V^{l}\log r(u,0)-\partial_u\partial_V^{l}\log r_{\mathrm{aux},\epsilon}\big|.
    \end{align*}
\end{lemma}
\begin{proof}
    We commute the wave equation \eqref{wave equation phi} satisfied by $\phi_{\mathrm{aux},\epsilon}$ by $\partial_V^i:$ 
    \begin{align*}
        2\partial_u\partial_V^{i+1}&\phi_{\mathrm{aux},\epsilon}+\frac{1}{r_{\mathrm{aux},\epsilon}}\partial_ur_{\mathrm{aux},\epsilon}\partial_V^{i+1}\phi_{\mathrm{aux},\epsilon}+\frac{1}{r_{\mathrm{aux},\epsilon}}\partial_Vr_{\mathrm{aux},\epsilon}\partial_u\partial_V^{i}\phi_{\mathrm{aux},\epsilon}\\
        &=-\sum_{j=1}^i\binom{i}{j}\Big(\partial_u\partial_V^j\log r_{\mathrm{aux},\epsilon}\partial_V^{i-j+1}\phi_{\mathrm{aux},\epsilon}+\partial_V^{j+1}\log r_{\mathrm{aux},\epsilon}\partial_u\partial_V^{i-j}\phi_{\mathrm{aux},\epsilon}\Big).
    \end{align*}
    In this equation, we substitute $\phi_{\mathrm{aux},\epsilon}$ according to \eqref{definition of psi ext}. We also use the restriction to $\{V=0\}$ of the commuted wave equation satisfied by $\phi.$ As a result, we compute the inhomogeneous term $F_{\mathrm{aux},\epsilon}^i$ to be:
    \begin{align*}
        F_{\mathrm{aux},\epsilon}^i&(u,V)=\sum_{j=0}^{k-i-1}\sum_{l=0}^i\binom{i+j}{l}\frac{V^j}{j!}\bigg[\partial_u\partial_V^{i+j-l}\phi(u,0)\Big(\partial_V^{l+1}\log r(u,0)-\partial_V^{l+1}\log r_{\mathrm{aux},\epsilon}\Big)\bigg]\\
        &+\sum_{j=0}^{k-i-1}\sum_{l=0}^i\binom{i+j}{l}\frac{V^j}{j!}\bigg[\partial_V^{i+j+1-l}\phi(u,0)\Big(\partial_u\partial_V^{l}\log r(u,0)-\partial_u\partial_V^{l}\log r_{\mathrm{aux},\epsilon}\Big)\bigg]\\
        &+\sum_{j=1}^{k-i-1}\sum_{l=i+1}^{i+j}\binom{i+j}{l}\frac{V^j}{j!}\bigg[\partial_u\partial_V^{i+j-l}\phi(u,0)\partial_V^{l+1}\log r(u,0)+\partial_V^{i+j+1-l}\phi(u,0)\partial_u\partial_V^{l}\log r(u,0)\bigg]\\
        &-\frac{V^{k-i}}{(k-i)!}\partial_u\partial_V^k\phi(u,0)\partial_V\log r_{\mathrm{aux},\epsilon}-\sum_{j=k-i}^{k}\sum_{l=\max(1,i+j-k)}^{i}\binom{i}{l}\frac{V^j}{j!}\partial_u\partial_V^{i+j-l}\phi(u,0)\partial_V^{l+1}\log r_{\mathrm{aux},\epsilon}\\
        &-\sum_{j=k-i}^{k-1}\sum_{l=i+j+1-k}^{i}\binom{i}{l}\frac{V^j}{j!}\partial_V^{i+j+1-l}\phi(u,0)\partial_u\partial_V^{l}\log r_{\mathrm{aux},\epsilon}\\
        &+\sum_{j=1}^{k-i-1}\sum_{l=1}^i\frac{V^j}{j!}\bigg[\binom{i+j}{l}-\binom{i}{l}\bigg]\cdot\bigg[\partial_u\partial_V^{i+j-l}\phi(u,0)\partial_V^{l+1}\log r_{\mathrm{aux},\epsilon}+\partial_V^{i+j+1-l}\phi(u,0)\partial_u\partial_V^{l}\log r_{\mathrm{aux},\epsilon}\bigg].
    \end{align*}
    Using the estimates \eqref{phi on C0-}-\eqref{der r on C0-} for the terms at $\{V=0\}$, we bound $F_{\mathrm{aux},\epsilon}^i$ term by term to obtain: 
    \begin{align*}
        \big|F_{\mathrm{aux},\epsilon}^i&\big|(u,V)\lesssim V|u|^{(i+2)(c^2+1)-1}+\sum_{l=0}^i|u|^{(i-l)(c^2+1)-1}\big|\partial_V^{l+1}\log r(u,0)-\partial_V^{l+1}\log r_{\mathrm{aux},\epsilon}\big|\\
        &+\sum_{l=0}^i|u|^{(i+1-l)(c^2+1)}\big|\partial_u\partial_V^{l}\log r(u,0)-\partial_u\partial_V^{l}\log r_{\mathrm{aux},\epsilon}\big|+V^{k-i}|u|^{k(c^2+1)-1}\big|\partial_V\log r_{\mathrm{aux},\epsilon}\big|\\
        &+V\sum_{l=1}^i\bigg(|u|^{(i+1-l)(c^2+1)-1}\big|\partial_V^{l+1}\log r_{\mathrm{aux},\epsilon}\big|+|u|^{(i+2-l)(c^2+1)}\big|\partial_u\partial_V^{l}\log r_{\mathrm{aux},\epsilon}\big|\bigg).
    \end{align*}
    Finally, we use \eqref{der r on C0-} to bound the last three terms by the first three terms, concluding the proof.
\end{proof}

\subsubsection{The bootstrap argument}\label{bootstrap exterior section}

In this section, we use a bootstrap argument to show that for $|u_{\mathrm{in}}|,V_0>0$ sufficiently small in terms of $n,|\Lambda|,$ and $k,$ the auxiliary solution $\big(\overline{g}_{\mathrm{aux},\epsilon},r_{\mathrm{aux},\epsilon},\phi_{\mathrm{aux},\epsilon}\big)$ exists in the exterior region $\mathcal{R}_{\mathrm{Ext},\epsilon}.$ Thus, we establish the proof of the existence statement in \Cref{main proposition auxiliary exterior region}. 

Let $1<\delta_1<\delta_2<c^2+1$ be suitable constants to be determined in the course of the proof. For $(\Tilde{u},\Tilde{V})\in\mathcal{R}_{\mathrm{Ext},\epsilon},$ we make the following bootstrap assumptions in $[\Tilde{u},-\epsilon]\times[0,\Tilde{V}]$ for every $0\leq i\leq k-1:$
\begin{align}
    \big|\partial_V^{i+1}r_{\mathrm{aux},\epsilon}(u,V)-\partial_V^{i+1}r(u,0)\big|&\leq V|u|^{(i+1)(c^2+1)+1+\delta_1},\label{A1 exterior}\\
    \big|\partial_V^i\log\overline{\Omega}^2_{\mathrm{aux},\epsilon}(u,V)-\partial_V^i\log\overline{\Omega}^2(u,0)\big|&\leq V|u|^{i(c^2+1)+\delta_2},\label{A2 exterior}\\
    \int_u^{-\epsilon}|u'|\big(\partial_u\partial_V^i\psi_{\mathrm{aux},\epsilon}\big)^2(u',V)du'&\leq V^2|u|^{2(i+1)(c^2+1)},\label{A3 exterior}\\
    \int_0^V\big(\partial_V^{i+1}\psi_{\mathrm{aux},\epsilon}\big)^2(u,V')dV'+\int_u^{-\epsilon}\int_0^V&\frac{1}{|u'|}\big(\partial_V^{i+1}\psi_{\mathrm{aux},\epsilon}\big)^2(u',V')dV'du'\leq V^2|u|^{2(i+1)(c^2+1)}.\label{A4 exterior}
\end{align}

We first argue that the bootstrap assumptions hold initially with better constants. According to \eqref{vanishing for psi ext}, the LHS of \eqref{A3 exterior}-\eqref{A4 exterior} vanishes on $\big\{(u,0):\ u_{\mathrm{in}}\leq u\leq-\epsilon\big\}\cup\big\{(-\epsilon,V):\ 0\leq V\leq V_0\big\}$, so \eqref{A3 exterior}-\eqref{A4 exterior} hold initially. Next, we note that according to \eqref{auxiliary solutions vanishing on V=0}, the LHS of \eqref{A1 exterior}-\eqref{A2 exterior} vanishes on $\big\{(u,0):\ u_{\mathrm{in}}\leq u\leq-\epsilon\big\}.$ We use \eqref{Omega on C0-}, \eqref{data lapse on u=-epsilon ext} and \eqref{der r on C0-}, \eqref{auxiliary der r estimates on u=-epsilon} to get that for $V\in[0,V_0]:$
\begin{align*}
    \big|\partial_V^i\log\overline{\Omega}^2_{\mathrm{aux},\epsilon}(-\epsilon,V)-\partial_V^i\log\overline{\Omega}^2(-\epsilon,0)\big|&\lesssim V\epsilon^{(i+1)(c^2+1)},\\
    \big|\partial_V^{i+1}r_{\mathrm{aux},\epsilon}(-\epsilon,V)-\partial_V^{i+1}r(-\epsilon,0)\big|&\lesssim V\epsilon^{(i+2)(c^2+1)+1},
\end{align*}
so \eqref{A1 exterior}-\eqref{A2 exterior} hold initially.

Next, we prove some preliminary estimates. Using \eqref{wave equation r}, \eqref{r on C0-}-\eqref{Omega on C0-}, and the bootstrap assumptions \eqref{A1 exterior}-\eqref{A2 exterior}, we get that for any $(u,V)\in[\Tilde{u},-\epsilon]\times[0,\Tilde{V}]$ and $0\leq i\leq k-1,\ 1\leq j\leq k-1$:
\begin{align}
    \partial_Vr_{\mathrm{aux},\epsilon}(u,V)&=\frac{\kappa_{\Lambda,n}}{2}|u|^{c^2+2}\bigg(1+O\big(|u|^{2-\alpha}\big)\bigg),\ r_{\mathrm{aux},\epsilon}(u,V)=-\frac{u}{2}+O\big(|u|^{c^2+2}\big),\label{preliminary aux 1}\\  
    \big|\partial_V^{i+1}r_{\mathrm{aux},\epsilon}\big|(u,V)&\lesssim|u|^{(i+1)(c^2+1)+1},\ \big|\partial_V^ir_{\mathrm{aux},\epsilon}(u,V)-\partial_V^ir(u,0)\big|\lesssim V|u|^{(i+1)(c^2+1)+1},\label{preliminary aux 2}\\
    \overline{\Omega}^2_{\mathrm{aux},\epsilon}(u,V)&\sim|u|^{c^2},\ \big|\partial_V^j\log\overline{\Omega}^2_{\mathrm{aux},\epsilon}\big|\lesssim |u|^{j(c^2+1)},\label{preliminary aux 3}\\
    \partial_ur_{\mathrm{aux},\epsilon}(u,V)&=-\frac{1}{2}+O\big(|u|^{c^2+1}\big),\ \big|\partial_u\partial_V^ir_{\mathrm{aux},\epsilon}(u,V)-\partial_u\partial_V^ir(u,0)\big|\lesssim V|u|^{(i+1)(c^2+1)}.\label{preliminary aux 4}
\end{align}
As a consequence, we can also bound the inhomogeneous term in \Cref{renormalized phi lemma} for any $(u,V)\in[\Tilde{u},-\epsilon]\times[0,\Tilde{V}]$ and $0\leq i\leq k-1$:
\begin{equation}\label{bound for F aux epsilon}
    \big|F_{\mathrm{aux},\epsilon}^i\big|\lesssim V|u|^{(i+1)(c^2+1)+\delta_1-1}.
\end{equation}

A key part of the proof is using energy estimates for the wave equation on the $\big(\overline{g}_{\mathrm{aux},\epsilon},r_{\mathrm{aux},\epsilon}\big)$ background. We state this as a general result, which we will apply to the equations derived in \Cref{renormalized phi lemma}. We point out that the energy estimates have a favorable structure, due to the presence of the second term on the LHS of \eqref{energy estimate dV ext}, which is a manifestation of the fact that the blueshift effect along $C_0^-$ acts as a stabilizing mechanism when evolving backwards in the $u$ variable (i.e. away from the singularity). We omit the proof of this result, which follows immediately from \eqref{preliminary aux 1} and \eqref{preliminary aux 4}, similarly to \Cref{energy estimates II section}.

\begin{lemma}
    Let $\psi$ be a solution of the following inhomogeneous wave equation on $[\Tilde{u},-\epsilon]\times[0,\Tilde{V}]:$
    \[2\partial_u\partial_V\psi+\partial_u\log r_{\mathrm{aux},\epsilon}\partial_V\psi+\partial_V\log r_{\mathrm{aux},\epsilon}\partial_u\psi=F.\]
    Then $\psi$ satisfies the following estimates for any $(u,V)\in[\Tilde{u},-\epsilon]\times[0,\Tilde{V}]:$
    \begin{align}
        \int_0^V\big(\partial_V\psi\big)^2&(u,V')dV'+\int_u^{-\epsilon}\int_0^V\frac{1}{|u'|}\big(\partial_V\psi\big)^2(u',V')dV'du'\label{energy estimate dV ext}\\
        &\lesssim\int_0^V\big(\partial_V\psi\big)^2(-\epsilon,V')dV'+\int_u^{-\epsilon}\int_0^V|u'|^{2c^2+3}\big|\partial_u\psi\big|^2+|u'|\cdot\big|F\big|^2dV'du',\notag\\
        \int_u^{-\epsilon}|u'|\big(\partial_u\psi\big)^2&(u',V)du'\lesssim\int_u^{-\epsilon}|u'|\big(\partial_u\psi\big)^2(u',0)du'+\int_u^{-\epsilon}\int_0^V\big|\partial_u\psi\cdot\partial_V\psi\big|+|u'|\cdot\big|F\cdot\partial_u\psi\big|dV'du'.\label{energy estimate du ext}
    \end{align}
\end{lemma}

We show that we can improve the bootstrap assumptions \eqref{A1 exterior}-\eqref{A4 exterior}. In order to improve \eqref{A4 exterior}, we use \eqref{energy estimate dV ext} for the wave equation in \Cref{renormalized phi lemma}, where we bound the RHS using \eqref{A1 exterior}, \eqref{preliminary aux 2}, \eqref{preliminary aux 4}, and \eqref{bound for F aux epsilon}. We also note that there is no initial data contribution, in view of \eqref{vanishing for psi ext}. Thus, we get that for any $(u,V)\in[\Tilde{u},-\epsilon]\times[0,\Tilde{V}]$ and $0\leq i\leq k-1$:
\begin{align*}
        \int_0^V\big(\partial_V^{i+1}&\psi_{\mathrm{aux},\epsilon}\big)^2(u,V')dV'+\int_u^{-\epsilon}\int_0^V\frac{1}{|u'|}\big(\partial_V^{i+1}\psi_{\mathrm{aux},\epsilon}\big)^2(u',V')dV'du'\\
        &\lesssim\int_u^{-\epsilon}\int_0^V|u'|^{2c^2+3}\big|\partial_u\partial_V^i\psi_{\mathrm{aux},\epsilon}\big|^2+V'^2|u'|^{2(i+1)(c^2+1)+2\delta_1-1}dV'du'\\
        & \ \ \ +\sum_{j=1}^i\int_u^{-\epsilon}\int_0^V|u'|^{2(j+1)(c^2+1)+1}\big|\partial_u\partial_V^{i-j}\psi_{\mathrm{aux},\epsilon}\big|^2+|u'|^{2j(c^2+1)-1}\big|\partial_V^{i-j+1}\psi_{\mathrm{aux},\epsilon}\big|^2dV'du'.
    \end{align*}
Using \eqref{A3 exterior}, we obtain that for any $(u,V)\in[\Tilde{u},-\epsilon]\times[0,\Tilde{V}]$ and $0\leq i\leq k-1$:
\begin{align*}
        \int_0^V\big(\partial_V^{i+1}&\psi_{\mathrm{aux},\epsilon}\big)^2(u,V')dV'+\int_u^{-\epsilon}\int_0^V\frac{1}{|u'|}\big(\partial_V^{i+1}\psi_{\mathrm{aux},\epsilon}\big)^2(u',V')dV'du'\\
        &\lesssim V^3|u|^{2(i+1)(c^2+1)+2\delta_1}+\sum_{j=1}^i|u|^{2j(c^2+1)}\int_u^{-\epsilon}\int_0^V\frac{1}{|u'|}\big|\partial_V^{i-j+1}\psi_{\mathrm{aux},\epsilon}\big|^2dV'du'.
    \end{align*}
A simple induction argument shows that the LHS is bounded up to a constant by $V^3|u|^{2(i+1)(c^2+1)+2\delta_1},$ which allows us to improve \eqref{A4 exterior} for all $0\leq i\leq k-1$, provided that $|u_{\mathrm{in}}|,V_0$ are sufficiently small in terms of $n,|\Lambda|,k.$

Similarly, to improve \eqref{A3 exterior}, we use \eqref{energy estimate du ext} for the wave equation in \Cref{renormalized phi lemma}, where we bound the RHS using \eqref{A1 exterior}, \eqref{preliminary aux 2}, \eqref{preliminary aux 4}, and \eqref{bound for F aux epsilon}. We get that for any $(u,V)\in[\Tilde{u},-\epsilon]\times[0,\Tilde{V}]$ and $0\leq i\leq k-1$:
\begin{align*}
    \int_u^{-\epsilon}|u'|\big(\partial_u\partial_V^i\psi_{\mathrm{aux},\epsilon}\big)^2(u',V)du'\lesssim\int_u^{-\epsilon}\int_0^V\big|\partial_u\partial_V^i\psi_{\mathrm{aux},\epsilon}\cdot\partial_V^{i+1}\psi_{\mathrm{aux},\epsilon}\big|+V'|u'|^{(i+1)(c^2+1)+\delta_1}\big|\partial_u\partial_V^i\psi_{\mathrm{aux},\epsilon}\big|\\+\sum_{j=1}^i\int_u^{-\epsilon}\int_0^V|u'|^{(j+1)(c^2+1)+1}\big|\partial_u\partial_V^{i-j}\psi_{\mathrm{aux},\epsilon}\cdot\partial_u\partial_V^i\psi_{\mathrm{aux},\epsilon}\big|+|u'|^{j(c^2+1)}\big|\partial_V^{i-j+1}\psi_{\mathrm{aux},\epsilon}\cdot\partial_u\partial_V^i\psi_{\mathrm{aux},\epsilon}\big|dV'du'.
\end{align*}
Using the Cauchy-Schwarz inequality and \eqref{A3 exterior}-\eqref{A4 exterior}, we obtain that for any $(u,V)\in[\Tilde{u},-\epsilon]\times[0,\Tilde{V}]$ and $0\leq i\leq k-1$:
\begin{align*}
    \int_u^{-\epsilon}|u'|\big(\partial_u\partial_V^i&\psi_{\mathrm{aux},\epsilon}\big)^2(u',V)du'\lesssim V^{\frac{5}{2}}|u|^{2(i+1)(c^2+1)}+\\
    &+\sum_{j=1}^i|u|^{(j+1)(c^2+1)}\int_0^V\bigg[\int_u^{-\epsilon}|u'|\big(\partial_u\partial_V^{i-j}\psi_{\mathrm{aux},\epsilon}\big)^2du'\bigg]^{\frac{1}{2}}\bigg[\int_u^{-\epsilon}|u'|\big(\partial_u\partial_V^i\psi_{\mathrm{aux},\epsilon}\big)^2du'\bigg]^{\frac{1}{2}}dV'.
\end{align*}
Once again, we can show by induction that the LHS is bounded up to a constant by $V^{5/2}|u|^{2(i+1)(c^2+1)},$ which allows us to improve \eqref{A3 exterior} for all $0\leq i\leq k-1$, provided that $|u_{\mathrm{in}}|,V_0$ are sufficiently small in terms of $n,|\Lambda|,k.$

Next, we improve the bootstrap assumption \eqref{A2 exterior}. Commuting the wave equation for the lapse \eqref{wave equation Omega} with $\partial_V^i,$ we get for any $(u,V)\in[\Tilde{u},-\epsilon]\times[0,\Tilde{V}]$ and $0\leq i\leq k-1$:
\begin{align*}
    \big|\partial_V^i&\log\overline{\Omega}^2_{\mathrm{aux},\epsilon}(u,V)-\partial_V^i\log\overline{\Omega}^2_{\mathrm{aux},\epsilon}(u,0)\big|\lesssim\\
    &\lesssim\big|\partial_V^i\log\overline{\Omega}^2_{\mathrm{aux},\epsilon}(-\epsilon,V)-\partial_V^i\log\overline{\Omega}^2(-\epsilon,0)\big|+\int_u^{-\epsilon}\int_0^V\big|\partial_V^i\overline{\Omega}^2_{\mathrm{aux},\epsilon}\big|+\sum_{j=0}^i\big|\partial_u\partial_V^j\phi_{\mathrm{aux},\epsilon}\big|\cdot\big|\partial_V^{i-j+1}\phi_{\mathrm{aux},\epsilon}\big|\\
    &\lesssim V\epsilon^{(i+1)(c^2+1)}+V|u|^{(i+1)(c^2+1)},
\end{align*}
where we used the estimates for the lapse on $\big\{(-\epsilon,V'):\ 0\leq V'\leq V_0\big\},$ together with \eqref{phi on C0-}, \eqref{A3 exterior}-\eqref{A4 exterior}, and \eqref{preliminary aux 3}. Since $\delta_2<c^2+1,$ we improved the bootstrap assumption \eqref{A2 exterior}, provided that $|u_{\mathrm{in}}|,V_0$ are sufficiently small in terms of $n,|\Lambda|,k.$

Finally, we improve the bootstrap assumption \eqref{A1 exterior}. Integrating the equation \eqref{equation for dV2 r}, we get from \eqref{A4 exterior} and \eqref{preliminary aux 2}-\eqref{preliminary aux 3} that for any $(u,V)\in[\Tilde{u},-\epsilon]\times[0,\Tilde{V}]$:
\[\big|\partial_Vr_{\mathrm{aux},\epsilon}(u,V)-\partial_Vr(u,0)\big|\lesssim V|u|^{2(c^2+1)+1},\]
which improves \eqref{A1 exterior} for $i=0,$ since $\delta_1<c^2+1.$ For $1\leq i\leq k-1,$ we commute \eqref{equation for dV2 r} with $\partial_V^{i-1}$ and use \eqref{phi on C0-}, \eqref{A2 exterior}, \eqref{A4 exterior}, and \eqref{preliminary aux 2}-\eqref{preliminary aux 3} to get that for any $(u,V)\in[\Tilde{u},-\epsilon]\times[0,\Tilde{V}]$:
\[\big|\partial_V^{i+1}r_{\mathrm{aux},\epsilon}(u,V)-\partial_V^{i+1}r(u,0)\big|\lesssim V|u|^{(i+1)(c^2+1)+\delta_2+1}+\sum_{j=1}^i|u|^{(i-j+1)(c^2+1)}\big|\partial_V^{j}r_{\mathrm{aux},\epsilon}-\partial_V^{j}r(u,0)\big|.\]
Since $\delta_2<c^2+1,$ we can show by induction the LHS is bounded up to a constant by $V|u|^{(i+1)(c^2+1)+\delta_2+1}.$ Moreover, $\delta_1<\delta_2$ implies that we improved \eqref{A1 exterior}, provided that $|u_{\mathrm{in}}|,V_0$ are sufficiently small in terms of $n,|\Lambda|,k.$

In conclusion, we proved that for $|u_{\mathrm{in}}|$ and $V_0$ sufficiently small in terms of $n,|\Lambda|,$ and $k$, the bootstrap assumptions \eqref{A1 exterior}-\eqref{A4 exterior} can be improved. As a result, the solution $\big(\overline{g}_{\mathrm{aux},\epsilon},r_{\mathrm{aux},\epsilon},\phi_{\mathrm{aux},\epsilon}\big)$ exists in the exterior region $\mathcal{R}_{\mathrm{Ext},\epsilon}$ and is a $C^k$ solution by propagation of regularity, with respect to the double null coordinates $(u,V)$. Moreover, our argument shows that the estimates established in \Cref{bootstrap exterior section} hold for $\delta_1=\delta_2=c^2+1$ as well.

\subsubsection{Pointwise estimates}\label{pointwise estimates exterior section}
In \Cref{bootstrap exterior section} we showed that the $C^k$ solution $\big(\overline{g}_{\mathrm{aux},\epsilon},r_{\mathrm{aux},\epsilon},\phi_{\mathrm{aux},\epsilon}\big)$ exists in the exterior region $\mathcal{R}_{\mathrm{Ext},\epsilon}$. We now complete the proof of \Cref{main proposition auxiliary exterior region} by establishing some further pointwise bounds for the auxiliary solutions, which will be useful in the convergence argument in \Cref{convergence exterior section}.

Firstly, we have that \eqref{phi on C0-} and \eqref{A4 exterior} imply that for any $0\leq i\leq k-1$ and $(u,V)\in\mathcal{R}_{\mathrm{Ext},\epsilon}$:
\begin{equation}\label{pointwise dV phi low exterior}
    \partial_V^i\phi_{\mathrm{aux},\epsilon}(u,V)=\partial_V^i\phi(u,0)+O\big(V|u|^{(i+1)(c^2+1)}\big).
\end{equation}
Next, we want to prove estimates for $\partial_V^k\phi_{\mathrm{aux},\epsilon}.$ For this purpose, we first establish estimates for $\partial_u\partial_V^i\phi_{\mathrm{aux},\epsilon},$ for any $0\leq i\leq k-1$. We integrate the commuted wave equation for $\phi_{\mathrm{aux},\epsilon}$ from the proof of \Cref{renormalized phi lemma}, and use \eqref{phi on C0-}, \eqref{A1 exterior}, \eqref{A4 exterior}, \eqref{preliminary aux 2}, and \eqref{preliminary aux 4} to get that for any $0\leq i\leq k-1$ and $(u,V)\in\mathcal{R}_{\mathrm{Ext},\epsilon}$:
\begin{align*}
    \big|\partial_u\partial_V^i\phi_{\mathrm{aux},\epsilon}(u,V)-\partial_u\partial_V^i\phi(u,0)\big|\lesssim &V|u|^{(i+1)(c^2+1)-1}+\sum_{j=0}^i\int_0^V|u|^{j(c^2+1)-1}\big|\partial_V^{i-j+1}\phi_{\mathrm{aux},\epsilon}\big|(u,V')dV'\\
    &+\sum_{j=0}^i\int_0^V|u|^{(j+1)(c^2+1)}\big|\partial_u\partial_V^{i-j}\phi_{\mathrm{aux},\epsilon}(u,V')-\partial_u\partial_V^{i-j}\phi(u,0)\big|dV'\\
    \lesssim V|u|^{(i+1)(c^2+1)-1}&+\sum_{j=0}^i\int_0^V|u|^{(j+1)(c^2+1)}\big|\partial_u\partial_V^{i-j}\phi_{\mathrm{aux},\epsilon}(u,V')-\partial_u\partial_V^{i-j}\phi(u,0)\big|dV'.
\end{align*}
Using Grönwall's inequality and an induction argument, we get for any $0\leq i\leq k-1$ and $(u,V)\in\mathcal{R}_{\mathrm{Ext},\epsilon}$:
\begin{equation}\label{pointwise du phi exterior}
    \partial_u\partial_V^i\phi_{\mathrm{aux},\epsilon}(u,V)=\partial_u\partial_V^i\phi(u,0)+O\big(V|u|^{(i+1)(c^2+1)-1}\big).
\end{equation}
We now consider the $i=k-1$ commuted wave equation for $\phi_{\mathrm{aux},\epsilon}$ from the proof of \Cref{renormalized phi lemma}. We use \eqref{phi on C0-}, \eqref{A1 exterior}, \eqref{preliminary aux 2}, \eqref{preliminary aux 4} as above, together with \eqref{pointwise dV phi low exterior}-\eqref{pointwise du phi exterior}, in order to obtain that:
\[2\partial_u\partial_V^k\phi_{\mathrm{aux},\epsilon}+\partial_u\log r_{\mathrm{aux},\epsilon}\partial_V^k\phi_{\mathrm{aux},\epsilon}=O\big(|u|^{k(c^2+1)-1}\big).\]
Integrating this equation and using \eqref{phi on C0-}, \eqref{data phi on u=-epsilon ext}, we proved that for any $(u,V)\in\mathcal{R}_{\mathrm{Ext},\epsilon}$:
\begin{equation}\label{pointwise dVk phi exterior}
    \big|\partial_V^k\phi_{\mathrm{aux},\epsilon}\big|(u,V)\lesssim|u|^{k(c^2+1)}.
\end{equation}

For the lapse, we use \eqref{Omega on C0-}, \eqref{data lapse on u=-epsilon ext}, \eqref{preliminary aux 3}, and \eqref{pointwise dV phi low exterior}-\eqref{pointwise dVk phi exterior} to get for any $(u,V)\in\mathcal{R}_{\mathrm{Ext},\epsilon}$:
\begin{align}\label{pointwise dVk lapse exterior}
    \big|\partial_V^k\log\overline{\Omega}_{\mathrm{aux},\epsilon}^2\big|(u,V)&\lesssim\big|\partial_V^k\log\overline{\Omega}_{\mathrm{aux},\epsilon}^2\big|(-\epsilon,V)+\int_u^{-\epsilon}\bigg[\big|\partial_V^{k-1}\overline{\Omega}^2_{\mathrm{aux},\epsilon}\big|+\sum_{j=0}^{k-1}\big|\partial_u\partial_V^j\phi_{\mathrm{aux},\epsilon}\partial_V^{k-j}\phi_{\mathrm{aux},\epsilon}\big|\bigg](u',V)du'\notag\\
    &\lesssim\epsilon^{k(c^2+1)}+|u|^{k(c^2+1)}\lesssim|u|^{k(c^2+1)}.
\end{align}

Finally, we commute \eqref{equation for dV2 r} by $\partial_V^{k-1}$ and use the pointwise estimates established so far to show that for any $(u,V)\in\mathcal{R}_{\mathrm{Ext},\epsilon}$:
\begin{equation}\label{pointwise dVk r exterior}
    \big|\partial_V^{k+1}r_{\mathrm{aux},\epsilon}\big|(u,V)\lesssim|u|^{(k+1)(c^2+1)+1}.
\end{equation}

In conclusion, we proved $C^k_{u,V}$ estimates uniform in $\epsilon$ for the auxiliary solutions $\big(\overline{g}_{\mathrm{aux},\epsilon},r_{\mathrm{aux},\epsilon},\phi_{\mathrm{aux},\epsilon}\big)$ in the exterior region $\mathcal{R}_{\mathrm{Ext},\epsilon}$, completing the proof of \Cref{main proposition auxiliary exterior region}.

\subsection{Convergence in the exterior region}\label{convergence exterior section}

In \Cref{main proposition auxiliary exterior region}, we constructed a family of auxiliary solutions $\big(\overline{g}_{\mathrm{aux},\epsilon},r_{\mathrm{aux},\epsilon},\phi_{\mathrm{aux},\epsilon}\big)$ defined on $\mathcal{R}_{\mathrm{Ext},\epsilon}$, which satisfy quantitative $C^k_{u,V}$ bounds uniformly in $\epsilon$. The goal of this section is to prove \Cref{main proposition exterior region}, by showing that the auxiliary solutions converge to a solution $\big(\overline{g},r,\phi\big),$ which extends the solution on $C_0^-$ to the exterior region $\mathcal{R}_{\mathrm{Ext}}$ as a $C^k_{u,V}$ solution.

The main idea of the proof is to establish $C^k_{u,V}$ estimates for the difference quantities introduced in \eqref{definition of difference quantities exterior}, which will then imply convergence to $\big(\overline{g},r,\phi\big)$. The argument follows the overall strategy of \Cref{auxiliary solutions section}. We first use a bootstrap argument in \Cref{bootstrap exterior difference section} to establish some preliminary quantitative estimates for the difference quantities in $\mathcal{R}_{\mathrm{Ext},\epsilon}$. We then use these in \Cref{convergence exterior subsubsection} to prove the desired $C^k_{u,V}$ estimates and prove \Cref{main proposition exterior region}.

For any $0<\delta<\epsilon$ small enough (as determined in the course of the proof), we define for the purpose of this section the following difference quantities on $\mathcal{R}_{\mathrm{Ext},\epsilon}$:
\begin{equation}\label{definition of difference quantities exterior}
    \Phi(u,V)=\big(\phi_{\mathrm{aux},\delta}-\phi_{\mathrm{aux},\epsilon}\big)(u,V),\ R(u,V)=\big(r_{\mathrm{aux},\delta}-r_{\mathrm{aux},\epsilon}\big)(u,V),\ L(u,V)=\big(\overline{\Omega}^2_{\mathrm{aux},\delta}-\overline{\Omega}^2_{\mathrm{aux},\epsilon}\big)(u,V).
\end{equation}
According to \eqref{auxiliary solutions vanishing on V=0}, we have the following vanishing properties on $\big\{(u,0):\ u_{\mathrm{in}}\leq u\leq -\epsilon\big\}:$
\begin{equation}\label{differences vanishing on V=0}
    \Phi(u,0)=\ldots=\partial_V^k\Phi(u,0)=0,\ R(u,0)=\ldots=\partial_V^{k+1}R(u,0)=0,\ L(u,0)=\ldots=\partial_V^kL(u,0)=0.
\end{equation}
According to \eqref{data phi on u=-epsilon ext} and \eqref{definition of psi ext}, we have that on $\big\{(-\epsilon,V):\ 0\leq V\leq V_0\big\}:$
\begin{equation}\label{differences on u=-epsilon}
    \Phi(-\epsilon,V)=\psi_{\mathrm{aux},\delta}(-\epsilon,V).
\end{equation}

As our argument below will rely on energy estimates, it is essential to compute that $\Phi$ satisfies the following commuted wave equation for any $0\leq i\leq k-1:$
\begin{align}\label{commuted wave equation difference exterior}
    2\partial_u\partial_V^{i+1}\Phi+&\frac{1}{r_{\mathrm{aux},\delta}}\partial_ur_{\mathrm{aux},\delta}\partial_V^{i+1}\Phi+\frac{1}{r_{\mathrm{aux},\delta}}\partial_Vr_{\mathrm{aux},\delta}\partial_u\partial_V^i\Phi=\\
    &=\partial_V^iF_{\epsilon,\delta}-\sum_{j=1}^i\binom{i}{j}\bigg(\partial_u\partial_V^j\log r_{\mathrm{aux},\delta}\partial_V^{i-j+1}\Phi+\partial_V^{j+1}\log r_{\mathrm{aux},\delta}\partial_u\partial_V^{i-j}\Phi\bigg),\notag
\end{align}
where we introduce the notation:
\begin{equation}\label{definition of F epsilon delta}
    F_{\epsilon,\delta}=\partial_V\phi_{\mathrm{aux},\epsilon}\bigg(\frac{\partial_ur_{\mathrm{aux},\epsilon}}{r_{\mathrm{aux},\epsilon}}-\frac{\partial_ur_{\mathrm{aux},\delta}}{r_{\mathrm{aux},\delta}}\bigg)+\partial_u\phi_{\mathrm{aux},\epsilon}\bigg(\frac{\partial_Vr_{\mathrm{aux},\epsilon}}{r_{\mathrm{aux},\epsilon}}-\frac{\partial_Vr_{\mathrm{aux},\delta}}{r_{\mathrm{aux},\delta}}\bigg).
\end{equation}

\subsubsection{The bootstrap argument}\label{bootstrap exterior difference section}
We use a bootstrap argument to show that for $|u_{\mathrm{in}}|, V_0>0$ sufficiently small in terms of $n,|\Lambda|,$ and $k,$ the difference quantities $\big(\Phi,R,L\big)$ satisfy quantitative estimates in the exterior region $\mathcal{R}_{\mathrm{Ext},\epsilon},$ which will play a key role in the proof of \Cref{main proposition exterior region}. Let $\eta_1,\ldots,\eta_4,\chi>0$ be suitable constants to be determined in the course of the proof. For $(\Tilde{u},\Tilde{V})\in\mathcal{R}_{\mathrm{Ext},\epsilon},$ we make the following bootstrap assumptions in $[\Tilde{u},-\epsilon]\times[0,\Tilde{V}]$ for every $0\leq i\leq k-1:$
\begin{align}
    \big|\partial_V^{i+1}R\big|(u,V)&\leq \epsilon^{\chi}V|u|^{(i+1)(c^2+1)+1+\eta_1},\label{A1 difference}\\ 
    \big|\partial_V^i\log\overline{\Omega}_{\mathrm{aux},\delta}^2(u,V)-\partial_V^i\log\overline{\Omega}_{\mathrm{aux},\epsilon}^2(u,V)\big|&\leq \epsilon^{\chi}V|u|^{i(c^2+1)+\eta_2},\label{A2 difference}\\
    \int_u^{-\epsilon}|u'|\big(\partial_u\partial_V^i\Phi\big)^2(u',V)du'&\leq \epsilon^{2\chi}V^2|u|^{2i(c^2+1)+2\eta_3},\label{A3 difference}\\
    \int_0^V\big(\partial_V^{i+1}\Phi\big)^2(u,V')dV'+\int_u^{-\epsilon}\int_0^V\frac{1}{|u'|}\big(\partial_V^{i+1}&\Phi\big)^2(u',V')dV'du'\leq \epsilon^{2\chi}V^2|u|^{2i(c^2+1)+2\eta_4}.\label{A4 difference}
\end{align}

We first argue that the bootstrap assumptions hold initially with significantly improved constants. In view of the vanishing properties in \eqref{differences vanishing on V=0}, the bootstrap assumptions hold on $\big\{(u,0):\ u_{\mathrm{in}}\leq u\leq-\epsilon\big\}.$ Using \eqref{A1 exterior}-\eqref{A2 exterior}, we get that \eqref{A1 difference}-\eqref{A2 difference} hold on $\big\{(-\epsilon,V):\ 0\leq V\leq V_0\big\},$ provided that $\chi+\eta_1<c^2+1$ and $\chi+\eta_2<c^2+1$. Finally, \eqref{A4 exterior} and \eqref{differences on u=-epsilon} imply that \eqref{A4 difference} holds initially, provided that $\chi+\eta_4<c^2+1.$

Next, we prove some preliminary estimates. Using \eqref{wave equation r}, \eqref{preliminary aux 2}-\eqref{preliminary aux 3}, \eqref{differences vanishing on V=0}, and \eqref{A1 difference}-\eqref{A2 difference}, we get for any $0\leq i\leq k-1$ and $(u,V)\in[\Tilde{u},-\epsilon]\times[0,\Tilde{V}]:$
\begin{align}
    \big|\partial_V^iR(u,V)\big|&\lesssim\epsilon^{\chi}V^2|u|^{(i+1)(c^2+1)+1+\eta_1},\label{preliminary difference 1}\\
    \big|\partial_V^iL(u,V)\big|&\lesssim\epsilon^{\chi}V|u|^{i(c^2+1)+c^2+\eta_2},\label{preliminary difference 2}\\
    \big|\partial_u\partial_V^iR(u,V)\big|&\lesssim\epsilon^{\chi}V^2|u|^{(i+1)(c^2+1)+\eta_2}.\label{preliminary difference 3}
\end{align}
As a consequence, by also using the bounds in \Cref{auxiliary solutions section} and assuming $\eta_1<\eta_2$, we can bound the first inhomogeneous term on the RHS of \eqref{commuted wave equation difference exterior} for any $0\leq i\leq k-1$ and $(u,V)\in[\Tilde{u},-\epsilon]\times[0,\Tilde{V}]:$
\begin{equation}\label{bound for F epsilon delta}
    \big|\partial_V^iF_{\epsilon,\delta}(u,V)\big|\lesssim\epsilon^{\chi}V|u|^{(i+1)(c^2+1)+\eta_1-1}.
\end{equation}

We show that we can improve the bootstrap assumptions \eqref{A1 difference}-\eqref{A4 difference}. In order to improve \eqref{A4 difference}, we use the energy estimate \eqref{energy estimate dV ext} for the wave equation \eqref{commuted wave equation difference exterior}, and we use \eqref{A1 exterior}, \eqref{preliminary aux 2}, \eqref{preliminary aux 4} for the RHS, similarly to \Cref{bootstrap exterior section}. We get for any $0\leq i\leq k-1$ and $(u,V)\in[\Tilde{u},-\epsilon]\times[0,\Tilde{V}]:$
\begin{align*}
    \int_0^V\big(\partial_V^{i+1}\Phi&\big)^2(u,V')dV'+\int_u^{-\epsilon}\int_0^V\frac{1}{|u'|}\big(\partial_V^{i+1}\Phi\big)^2(u',V')dV'du'\\
    \lesssim&\int_0^V\big(\partial_V^{i+1}\Phi\big)^2(-\epsilon,V')dV'+\int_u^{-\epsilon}\int_0^V\bigg[|u'|^{2c^2+3}\big|\partial_u\partial_V^i\Phi\big|^2+|u'|\cdot\big|\partial_V^iF_{\epsilon,\delta}\big|^2\bigg](u',V')dV'du'\\
    &+\sum_{j=1}^i\int_u^{-\epsilon}\int_0^V\bigg[|u'|^{2j(c^2+1)-1}\big|\partial_V^{i-j+1}\Phi\big|^2+|u'|^{2(j+1)(c^2+1)+1}\big|\partial_u\partial_V^{i-j}\Phi\big|^2\bigg](u',V')dV'du'.
\end{align*}
Using \eqref{A4 exterior}, \eqref{differences on u=-epsilon}, \eqref{A3 difference}, and \eqref{bound for F epsilon delta}, we obtain for any $0\leq i\leq k-1$ and $(u,V)\in[\Tilde{u},-\epsilon]\times[0,\Tilde{V}]:$
\begin{align*}
    &\int_0^V\big(\partial_V^{i+1}\Phi\big)^2(u,V')dV'+\int_u^{-\epsilon}\int_0^V\frac{1}{|u'|}\big(\partial_V^{i+1}\Phi\big)^2(u',V')dV'du'\\
    &\lesssim\epsilon^{2(i+1)(c^2+1)}V^2+\epsilon^{2\chi}V^3|u|^{2(i+1)(c^2+1)}\big(|u|^{2\eta_1}+|u|^{2\eta_3}\big)+\sum_{j=1}^i|u|^{2j(c^2+1)}\int_u^{-\epsilon}\int_0^V\frac{1}{|u'|}\big|\partial_V^{i-j+1}\Phi\big|^2dV'du'.
\end{align*}
Similarly to \Cref{bootstrap exterior section}, we can use an induction argument to show that the LHS is bounded up to a constant by $\epsilon^{2\chi}V^2|u|^{2(i+1)(c^2+1)-2\chi},$ which allows us to improve \eqref{A4 difference} for all $0\leq i\leq k-1$, provided that $\chi+\eta_4<c^2+1$ and $|u_{\mathrm{in}}|,V_0$ are sufficiently small in terms of $n,|\Lambda|,k.$

In order to improve \eqref{A3 difference}, we use the energy estimate \eqref{energy estimate du ext} for the wave equation \eqref{commuted wave equation difference exterior}, and we use \eqref{A1 exterior}, \eqref{preliminary aux 2}, \eqref{preliminary aux 4} for the RHS, similarly to \Cref{bootstrap exterior section}. In view of \eqref{differences vanishing on V=0}, there is no initial data contribution. We get for any $0\leq i\leq k-1$ and $(u,V)\in[\Tilde{u},-\epsilon]\times[0,\Tilde{V}]:$
\begin{align*}
    \int_u^{-\epsilon}&|u'|\big(\partial_u\partial_V^i\Phi\big)^2(u',V)du'\lesssim\int_u^{-\epsilon}\int_0^V\big|\partial_u\partial_V^i\Phi\cdot\partial_V^{i+1}\Phi\big|+|u'|\cdot\big|\partial_V^iF_{\epsilon,\delta}\cdot\partial_u\partial_V^i\Phi\big|dV'du'\\
    &+\sum_{j=1}^i\int_u^{-\epsilon}\int_0^V|u'|^{j(c^2+1)}\big|\partial_V^{i-j+1}\Phi\cdot\partial_u\partial_V^i\Phi\big|+|u'|^{(j+1)(c^2+1)+1}\big|\partial_u\partial_V^{i-j}\Phi\cdot\partial_u\partial_V^i\Phi\big|dV'du'.
\end{align*}
Using the Cauchy-Schwarz inequality and \eqref{A3 difference}-\eqref{A4 difference}, \eqref{bound for F epsilon delta}, we obtain for any $0\leq i\leq k-1$ and $(u,V)\in[\Tilde{u},-\epsilon]\times[0,\Tilde{V}]:$
\[\int_u^{-\epsilon}|u'|\big(\partial_u\partial_V^i\Phi\big)^2(u',V)du'\lesssim\epsilon^{2\chi}V^{5/2}|u|^{2i(c^2+1)+\eta_3}\big(|u|^{\eta_4}+|u|^{c^2+1}\big),\]
so we improve the bootstrap assumption \eqref{A3 difference} provided that $\eta_3<\eta_4<c^2+1$ and $|u_{\mathrm{in}}|,V_0$ are sufficiently small in terms of $n,|\Lambda|,k.$
 
Next, we improve the bootstrap assumption \eqref{A2 difference}. We differentiate \eqref{wave equation Omega}, and we use \eqref{A3 difference}-\eqref{A4 difference}, \eqref{preliminary difference 2}, together with the estimates in \Cref{auxiliary solutions section}:
\begin{align*}
    \big|\partial_V^i\log\overline{\Omega}_{\mathrm{aux},\delta}^2-\partial_V^i\log\overline{\Omega}_{\mathrm{aux},\epsilon}^2\big|(u,V)&\lesssim\big|\partial_V^i\log\overline{\Omega}_{\mathrm{aux},\delta}^2-\partial_V^i\log\overline{\Omega}_{\mathrm{aux},\epsilon}^2\big|(-\epsilon,V)\\
    +\int_u^{-\epsilon}\int_0^V\bigg[\big|\partial_V^iL\big|&+\Big|\partial_V^i\big(\partial_u\phi_{\mathrm{aux},\delta}\partial_V\Phi\big)\Big|+\Big|\partial_V^i\big(\partial_u\Phi\partial_V\phi_{\mathrm{aux},\epsilon}\big)\Big|\bigg](u',V')dV'du'\\
    &\lesssim V\epsilon^{(i+1)(c^2+1)}+\epsilon^{\chi}V^2|u|^{(i+1)(c^2+1)}+\epsilon^{\chi}V^{3/2}|u|^{i(c^2+1)+\eta_4},
\end{align*}
so we improve the bootstrap assumption \eqref{A2 difference} provided that $\eta_2<\eta_4$ and $|u_{\mathrm{in}}|,V_0$ are sufficiently small in terms of $n,|\Lambda|,k.$

Finally, we improve the bootstrap assumption \eqref{A1 difference}, similarly to \Cref{auxiliary solutions section}. We use \eqref{equation for dV2 r}, the bootstrap assumptions \eqref{A1 difference}-\eqref{A4 difference}, and the estimates in \Cref{auxiliary solutions section} to get for any $(u,V)\in[\Tilde{u},-\epsilon]\times[0,\Tilde{V}]:$
\begin{align*}
    \big|\partial_VR\big|&\lesssim\int_0^V\bigg[\big|\partial_V\log\overline{\Omega}_{\mathrm{aux},\delta}^2\partial_Vr_{\mathrm{aux},\delta}-\partial_V\log\overline{\Omega}_{\mathrm{aux},\epsilon}^2\partial_Vr_{\mathrm{aux},\epsilon}\big|+\big|r_{\mathrm{aux},\delta}\big(\partial_V\phi_{\mathrm{aux},\delta}\big)^2-r_{\mathrm{aux},\epsilon}\big(\partial_V\phi_{\mathrm{aux},\epsilon}\big)^2\big|\bigg]dV'\\
    &\lesssim\epsilon^{\chi}V^{3/2}|u|^{c^2+2}\big(|u|^{\eta_4}+|u|^{c^2+1}\big),
\end{align*}
so we improve the bootstrap assumption \eqref{A1 difference} for $i=0,$ provided that $\eta_1<\eta_4.$ For $1\leq i\leq k-1,$ we commute \eqref{equation for dV2 r} with $\partial_V^{i-1}$ and use \eqref{A2 difference}-\eqref{preliminary difference 1} and the estimates in \Cref{auxiliary solutions section}:
\[\big|\partial_V^{i+1}R\big|\lesssim\epsilon^{\chi}V|u|^{(i+1)(c^2+1)+1}\big(|u|^{\eta_4}+|u|^{\eta_2}\big)+\sum_{j=1}^i|u|^{j(c^2+1)}\big|\partial_V^{i+1-j}R\big|.\]
Since $\eta_2<\eta_4$, we get by induction that the LHS is bounded up to a constant by $\epsilon^{\chi}V|u|^{(i+1)(c^2+1)+1+\eta_2},$ which improves the bootstrap assumption \eqref{A1 difference}, provided that $\eta_1<\eta_2$ and $|u_{\mathrm{in}}|,V_0$ are sufficiently small in terms of $n,|\Lambda|,k.$

In conclusion, we showed that with the choice of constants $0<\eta_3<\eta_1<\eta_2<\eta_4<c^2+1-\chi$, the bootstrap assumptions \eqref{A1 difference}-\eqref{A4 difference} can be improved provided that $|u_{\mathrm{in}}|$ and $V_0$ are sufficiently small in terms of $n,|\Lambda|,$ and $k,$ so the bounds \eqref{A1 difference}-\eqref{bound for F epsilon delta} established in this section hold for all $(u,V)\in\mathcal{R}_{\mathrm{Ext},\epsilon}.$ 

\subsubsection{The proof of \Cref{main proposition exterior region}}\label{convergence exterior subsubsection} 

Using a similar argument to \Cref{pointwise estimates exterior section}, we use the bounds obtained from the bootstrap argument in \Cref{bootstrap exterior difference section} to prove pointwise estimates for up to $k$ derivatives of the difference quantities in \eqref{definition of difference quantities exterior}. As a result, we show that the auxiliary solutions converge to a $C^k_{u,V}$ solution $\big(\overline{g},r,\phi\big)$ in $\mathcal{R}_{\mathrm{Ext}}$, completing the proof of \Cref{main proposition exterior region}.

\begin{proof}[Proof of \Cref{main proposition exterior region}]
Firstly, we have that \eqref{differences vanishing on V=0} and \eqref{A4 difference} imply that for any $0\leq i\leq k-1$ and $(u,V)\in\mathcal{R}_{\mathrm{Ext},\epsilon}:$
\begin{equation}\label{dV Phi exterior low}
    \partial_V^i\Phi(u,V)=O\big(\epsilon^{\chi}V^{3/2}|u|^{i(c^2+1)+\eta_4}\big).
\end{equation}
Next, we prove estimates for $\partial_u\partial_V^i\Phi,$ for any $0\leq i\leq k-1.$ Similarly to \Cref{pointwise estimates exterior section}, we integrate the commuted wave equation \eqref{commuted wave equation difference exterior}, using \eqref{A4 difference}, \eqref{bound for F epsilon delta}, and the bounds in \Cref{auxiliary solutions section}, to get that for any $0\leq i\leq k-1$ and $(u,V)\in\mathcal{R}_{\mathrm{Ext},\epsilon}:$
\begin{align*}
    \big|\partial_u\partial_V^i\Phi\big|(u,V)&\lesssim\epsilon^{\chi}V^2|u|^{(i+1)(c^2+1)+\eta_1-1}+\sum_{j=0}^i\int_0^V\bigg[|u|^{j(c^2+1)-1}\big|\partial_V^{i-j+1}\Phi\big|+|u|^{(j+1)(c^2+1)}\big|\partial_u\partial_V^{i-j}\Phi\big|\bigg]dV'\\
    &\lesssim \epsilon^{\chi}V^{3/2}|u|^{i(c^2+1)+\eta_4-1}+\sum_{j=0}^i\int_0^V|u|^{(j+1)(c^2+1)}\big|\partial_u\partial_V^{i-j}\Phi\big|(u,V')dV'.
\end{align*}
Using Grönwall's inequality and an induction argument, we get for any $0\leq i\leq k-1$ and $(u,V)\in\mathcal{R}_{\mathrm{Ext},\epsilon}$:
\begin{equation}\label{pointwise du Phi exterior}
    \partial_u\partial_V^i\Phi(u,V)=O\big(\epsilon^{\chi}V^{3/2}|u|^{i(c^2+1)+\eta_4-1}\big).
\end{equation}

We consider the commuted wave equation \eqref{commuted wave equation difference exterior} for $i=k-1.$ Using \eqref{bound for F epsilon delta}, \eqref{dV Phi exterior low}-\eqref{pointwise du Phi exterior}, and the bounds in \Cref{auxiliary solutions section}, we get that for any $(u,V)\in\mathcal{R}_{\mathrm{Ext},\epsilon}$:
\[2\partial_u\partial_V^k\Phi+\partial_u\log r_{\mathrm{aux},\delta}\partial_V^k\Phi=O\big(\epsilon^{\chi}V|u|^{k(c^2+1)+\eta_1-1}\big).\]
Integrating this equation and using \eqref{differences on u=-epsilon}, we obtain that for any $(u,V)\in\mathcal{R}_{\mathrm{Ext},\epsilon}$:
\begin{equation}\label{pointwise dVk Phi exterior}
    \big|\partial_V^k\Phi\big|(u,V)\lesssim\big|\partial_V^k\psi_{\mathrm{aux},\delta}\big|(-\epsilon,V)+\epsilon^{\chi}V|u|^{k(c^2+1)+\eta_1}\lesssim\epsilon^{\chi}V|u|^{k(c^2+1)+\eta_1},
\end{equation}
where for the second inequality we also used the fact that a similar argument to that in \Cref{pointwise estimates exterior section} shows that in $\mathcal{R}_{\mathrm{Ext},\delta}$ we have $\big|\partial_V^k\psi_{\mathrm{aux},\delta}\big|(u,V)\lesssim V|u|^{(k+1)(c^2+1)}$.

At this point, it is clear that one can use a similar argument to that in  \Cref{pointwise estimates exterior section}, in order to prove pointwise estimates for $\partial_V^kL$ and $\partial_V^{k+1}R,$ with the $\epsilon^{\chi}$ weight on the RHS, as for \eqref{dV Phi exterior low}-\eqref{pointwise dVk Phi exterior}. One can then commute the equations \eqref{wave equation phi}-\eqref{Ray v}, in order to prove $C^k_{u,V}$ estimates for $\Phi, L$ and $C^{k+1}_{u,V}$ estimates for $R,$ once again with the $\epsilon^{\chi}$ weight on the RHS. 

In conclusion, the $C^k_{u,V}$ difference estimates imply that the auxiliary solutions $\big(\overline{g}_{\mathrm{aux},\epsilon},r_{\mathrm{aux},\epsilon},\phi_{\mathrm{aux},\epsilon}\big)$ converge locally in $\mathcal{R}_{\mathrm{Ext}}$ with respect to the double null coordinates $(u,V)$ to a $C^k_{u,V}$ solution $\big(\overline{g},r,\phi\big)$, which extends the solution on $C_0^-$ to the exterior region $\mathcal{R}_{\mathrm{Ext}}$. Furthermore, the limiting solution $\big(\overline{g},r,\phi\big)$ satisfies the same $C^k_{u,V}$ quantitative estimates as the auxiliary solutions, so \eqref{phi on C0-}-\eqref{Omega on C0-} hold in $\mathcal{R}_{\mathrm{Ext}}$. Finally, \eqref{r on C0-} implies that $\partial_Vr>0$ in $\mathcal{R}_{\mathrm{Ext}}$, so there are no trapped surfaces and the extended solution $\big(\overline{g},r,\phi\big)$ represents a locally naked singularity spacetime, completing the proof of \Cref{main proposition exterior region}.
\end{proof}

\section{Instability to non-collapse}\label{instability to non-collapse section}

For any $n\geq 4,$ we consider $\big(\overline{g},r,\phi\big)$ to be a locally naked singularity spacetime defined in $\mathcal{R}^I\cup\mathcal{R}^{II}\cup\mathcal{R}_{\mathrm{Ext}},$ as constructed in \Cref{first region section}-\Cref{exterior region section}. For any such solution, we consider the initial data induced on the initial outgoing cone $C^+_{\mathrm{in}}.$ In this section, we construct in \Cref{main noncollapsing proposition} a $1$-parameter family of arbitrarily small perturbations of the initial data, which evolve to non-collapsing solutions. Thus, at this stage we construct the family of non-collapsing solutions in \Cref{main theorem}.

We explain some of the main ideas of the proof and the outline of the section. The main challenge that we face is trying to perturb away the singularity at $b_{\Gamma}.$ Similarly to \Cref{exterior region section}, it is very difficult to construct the desired perturbation directly on $C^+_{\mathrm{in}},$ in view of the blueshift instability argument of \cite{WCC2}. Once again, we take a different approach and in \Cref{noncollapse definition section} we construct the perturbation from initial data on an outgoing null cone $C_{\epsilon}^+,$ which is quantitatively close to $\{u=0\}.$ The main observation is that for the locally naked singularity spacetime $\big(\overline{g},r,\phi\big)$, we have $m\rightarrow1^+$ as $u\rightarrow0^-$ in the exterior region. Thus, by decreasing the amplitude of the scalar field on $C_{\epsilon}^+,$ as inspired by the numerical works on critical collapse \cite{Cho93,Pretorius,jalmuzna}, we show in \Cref{future non collapsing proposition} that the mass of the perturbed solution on $C_{\epsilon}^+$ is strictly less than 1, so the mass gap property in \Cref{mass gap theorem} implies that the future evolution of the data on $C_{\epsilon}^+$ does not collapse. The bulk of the work for the proof of our main result in \Cref{main noncollapsing proposition} is showing that we can solve backwards from $C_{\epsilon}^+$ to the initial outgoing cone $C^+_{\mathrm{in}},$ which represents a long time stability result. Similarly to \Cref{exterior region section}, the key ingredient is that the blueshift effect along $C_0^-$ is a stabilizing mechanism when evolving backwards in time. The added difficulty in the present setting is that we also need to construct the solution in the interior region, requiring us to adapt several arguments from \Cref{first region section} and \Cref{second region section}.

\subsection{The non-collapsing family}\label{noncollapse definition section}

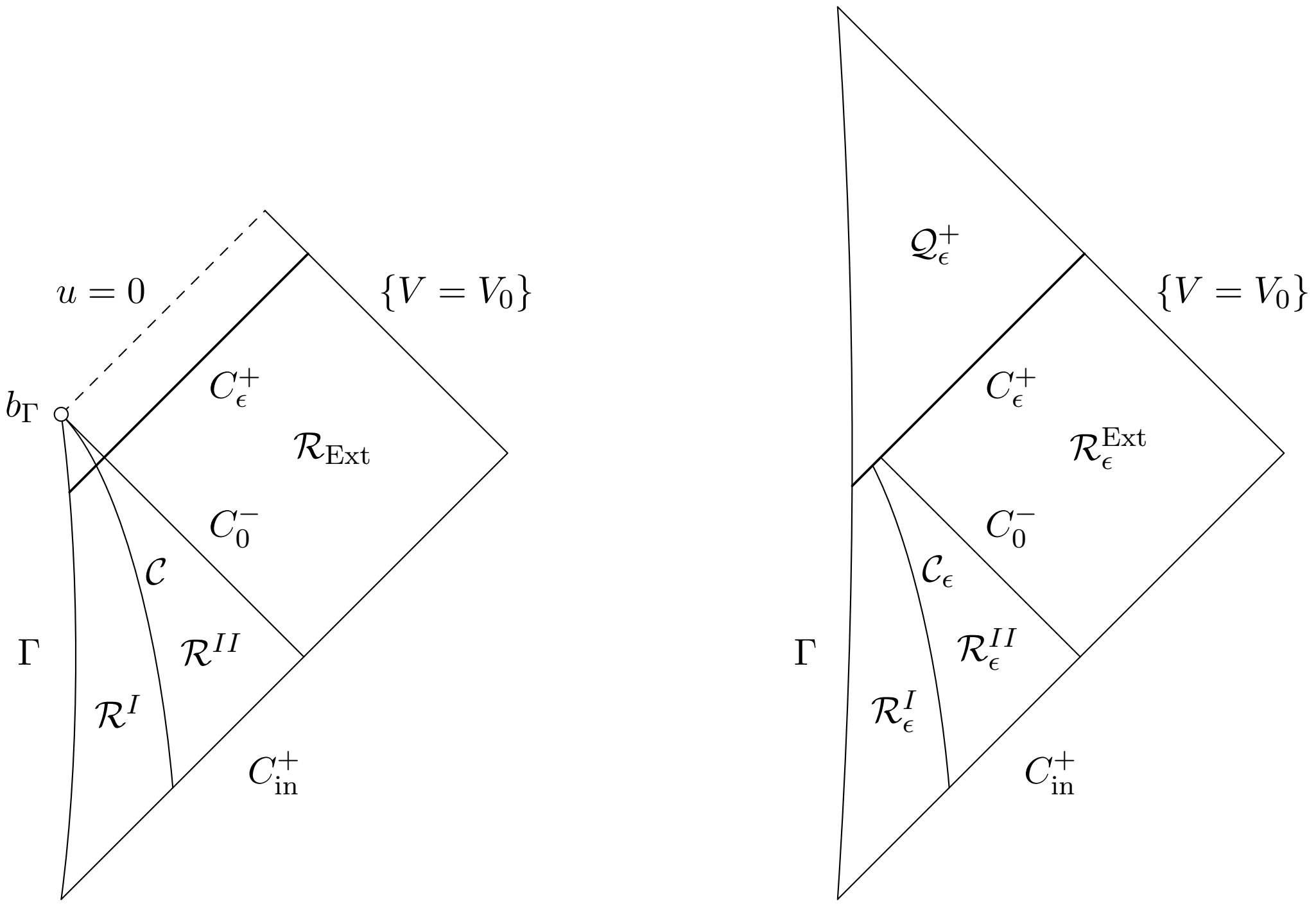
\begin{figure}[H]
  \centering
  \begin{tikzpicture}[
    line width=0.4pt,
    line cap=round,
    line join=round,
    every node/.style={inner sep=2pt,outer sep=0pt}
  ]
    \path[use as bounding box] (-1.00,-2.45) rectangle (13.10,7.55);

    \begin{scope}
      \coordinate (G0) at (0,-2);
      \coordinate (bG) at (0,3);
      \coordinate (Cbase) at (1.15,-0.85);
      \coordinate (Czero) at (2.5,0.5);
      \coordinate (Outer) at (4.6,2.6);
      \coordinate (Top) at (2.1,5.1);
      \coordinate (Ecenter) at (0.084660,2.196563);
      \coordinate (Eouter) at (2.544049,4.655952);

      \draw (G0) .. controls (0.2,-0.5) and (0.2,1.5) .. (bG);
      \draw (G0) -- (Outer) -- (Top);
      \draw (bG) -- (Czero);
      \draw (bG) .. controls (0.55,2.45) and (1.00,0.90) .. (Cbase);
      \draw[dashed] (bG) -- (Top);
      \draw[line width=0.7pt] (Ecenter) -- (Eouter);

      \node[anchor=east] at (-0.14,0.55) {$\Gamma$};
      \node[anchor=east] at (-0.14,3.08) {$b_{\Gamma}$};
      \node[anchor=south east] at (0.94,4.08) {$u=0$};
      \node[anchor=west] at (0.80,1.38) {$\mathcal C$};
      \node[anchor=south west] at (1.45,1.56) {$C_0^-$};
      \node[anchor=north west] at (1.85,-0.40) {$C_{\mathrm{in}}^+$};
      \node at (0.59,-0.06) {$\mathcal R^I$};
      \node at (1.55,0.58) {$\mathcal R^{II}$};
      \node at (2.80,2.65) {$\mathcal R_{\mathrm{Ext}}$};
      \node[anchor=north west] at (1.45,3.55) {$C_{\epsilon}^+$};
      \node[anchor=west] at (3.20,4.25) {$\{V=V_0\}$};

      \filldraw[draw=black,fill=white] (bG) circle[radius=2pt];
    \end{scope}

    \begin{scope}[shift={(8,0)}]
      \coordinate (G0) at (0,-2);
      \coordinate (bG) at (0,3);
      \coordinate (Cbase) at (1.15,-0.85);
      \coordinate (Czero) at (2.5,0.5);
      \coordinate (Outer) at (4.6,2.6);
      \coordinate (Future) at (0,7.2);
      \coordinate (Ecenter) at (0.149186,2.261089);
      \coordinate (Eouter) at (2.544049,4.655952);
      \coordinate (Ezero) at (0.444049,2.555952);
      \coordinate (Ecurve) at (0.360668,2.472571);

      \draw (G0)
        .. controls (0.20,1.066667) and (0.20,4.133333) .. (Future);
      \draw (G0) -- (Outer) -- (Future);

      \draw (Ezero) -- (Czero);
      \draw (Ecurve)
        .. controls (0.740858,1.727561) and (1.034446,0.498125)
        .. (Cbase);
      \draw[line width=0.7pt] (Ecenter) -- (Eouter);

      \node[anchor=east] at (-0.14,0.55) {$\Gamma$};
      \node[anchor=west] at (0.80,1.38) {$\mathcal C_{\epsilon}$};
      \node[anchor=south west] at (1.45,1.56) {$C_0^-$};
      \node[anchor=north west] at (1.85,-0.40) {$C_{\mathrm{in}}^+$};
      \node at (0.59,-0.06) {$\mathcal R^I_{\epsilon}$};
      \node at (1.55,0.58) {$\mathcal R^{II}_{\epsilon}$};
      \node at (2.80,2.65) {$\mathcal R^{\mathrm{Ext}}_{\epsilon}$};
      \node[anchor=north west] at (1.45,3.55) {$C_{\epsilon}^+$};
      \node[anchor=west] at (3.20,4.25) {$\{V=V_0\}$};
      \node at (1.00,4.75) {$\mathcal Q_{\epsilon}^+$};
    \end{scope}
  \end{tikzpicture}
  \caption{Left: locally naked singularity spacetime $\big(\overline{g},r,\phi\big)$.\\
    Right: perturbed non-collapsing spacetime $\big(\overline{g}_{\epsilon},r_{\epsilon},\phi_{\epsilon}\big)$.}
  \label{fig:non-collapsing-perturbation}
\end{figure}

In this section, we prescribe initial data for the perturbed family $\big(\overline{g}_{\epsilon},r_{\epsilon},\phi_{\epsilon}\big)$ on a suitable outgoing null cone $C_{\epsilon}^+$. Using the mass gap property in \Cref{mass gap theorem}, which represents the non-collapse mechanism, we show in \Cref{future non collapsing proposition} that the solution $\big(\overline{g}_{\epsilon},r_{\epsilon},\phi_{\epsilon}\big)$ does not form singularities in the future of $C_{\epsilon}^+$, see \Cref{fig:non-collapsing-perturbation}. We then set up the problem for solving backwards from $C_{\epsilon}^+$ to the initial outgoing cone $C^+_{\mathrm{in}}.$ We state the main result of \Cref{instability to non-collapse section} in \Cref{main noncollapsing proposition}.

We fix $|u_{\mathrm{in}}|, V_0>0$ to be sufficiently small in terms of $n$ and $|\Lambda|,$ as required by \Cref{main proposition exterior region}. We define characteristic data for the perturbed family as follows:
\begin{definition}\label{non collapsing data on uepsilon definition}
    For any $\epsilon>0$ small enough, we set $u_{\epsilon}<0$ such that $|u_{\epsilon}|^{-2\epsilon}=4.$ We consider the outgoing null cone $C_{\epsilon}^+,$ parametrized by $(u_{\epsilon},v)$ for $u_{\epsilon}\leq v<0$ and $(u_{\epsilon},V)$ for $V_{\mathcal{C}}(u_{\epsilon})\leq V\leq V_0,$ where $V=-|v|^{\frac{1}{2n}}$. We prescribe $C^3$ characteristic data for the system \eqref{wave equation phi}-\eqref{Ray v} on $C_{\epsilon}^+$ as follows:

    \begin{enumerate}
        \item We consider the smooth characteristic data on $C_{\epsilon}^+\cap\{v<0\}:$
            \begin{equation}\label{non collapsing data interior}
                \phi_{\epsilon}(u_{\epsilon},v)=(1-\epsilon)\phi(u_{\epsilon},v),\ r_{\epsilon}(u_{\epsilon},v)=r(u_{\epsilon},v),
            \end{equation}
        and we let $\Omega_{\epsilon}(u_{\epsilon},\cdot)\in C^{\infty}\big([u_{\epsilon},0)\big)$ be the unique solution of:
            \begin{equation}\label{data Omegaepsilon on uepsilon 1}
                \begin{cases}
                    \partial_v\log\Omega_{\epsilon}^2(u_{\epsilon},v)\partial_vr_{\epsilon}(u_{\epsilon},v)=\partial_v^2r_{\epsilon}(u_{\epsilon},v)+r_{\epsilon}(u_{\epsilon},v)\big(\partial_v\phi_{\epsilon}(u_{\epsilon},v)\big)^2,\\
                    \Omega_{\epsilon}(u_{\epsilon},u_{\epsilon})=1.
                \end{cases}
             \end{equation}
        \item We consider the $C^3$ characteristic data on $C_{\epsilon}^+\cap\big\{V\geq V_{\mathcal{C}}(u_{\epsilon})\big\}:$
            \begin{equation}\label{non collapsing data exterior}
                \phi_{\epsilon}(u_{\epsilon},V)=(1-\epsilon)\phi(u_{\epsilon},V),\ r_{\epsilon}(u_{\epsilon},V)=r(u_{\epsilon},V),
            \end{equation}
        and we let $\overline{\Omega}_{\epsilon}(u_{\epsilon},\cdot)\in C^{3}\left(\left[V_{\mathcal{C}}(u_{\epsilon}),V_0\right]\right)$ be the unique solution of:
            \begin{equation}\label{data Omegaepsilon on uepsilon 2}
                \begin{cases}
                    \partial_V\log\overline{\Omega}_{\epsilon}^2(u_{\epsilon},V)\partial_Vr_{\epsilon}(u_{\epsilon},V)=\partial_V^2r_{\epsilon}(u_{\epsilon},V)+r_{\epsilon}(u_{\epsilon},V)\big(\partial_V\phi_{\epsilon}(u_{\epsilon},V)\big)^2,\\
                    \overline{\Omega}_{\epsilon}^2\big(u_{\epsilon},V_{\mathcal{C}}(u_{\epsilon})\big)=2n\big|V_{\mathcal{C}}(u_{\epsilon})\big|^{2n-1}\Omega_{\epsilon}^2\big(u_{\epsilon},v_{\mathcal{C}}(u_{\epsilon})\big).
                \end{cases}
            \end{equation}
    \end{enumerate}
    Finally, we denote by $\big(\mathcal{Q}^+_{\epsilon},\overline{g}_{\epsilon},r_{\epsilon},\phi_{\epsilon}\big)$ the maximal globally hyperbolic future development of the above characteristic data on $C_{\epsilon}^+,$ see \Cref{fig:non-collapsing-perturbation}.
\end{definition}

We make the notation convention for the rest of this section that we write $x\lesssim y$ or $x=O(y)$ for any quantities $x,y\geq0,$ if there is a constant $C\big(n,|\Lambda|\big)>0$ such that $x\leq Cy.$ Similarly,  we write $x\sim y$ if there exist constants $C_1\big(n,|\Lambda|\big),C_2\big(n,|\Lambda|\big)>0$ such that $C_1y\leq x\leq C_2y.$ 

The first result of the section is that the solution $\big(\mathcal{Q}^+_{\epsilon},\overline{g}_{\epsilon},r_{\epsilon},\phi_{\epsilon}\big)$ is non-collapsing:
\begin{proposition}\label{future non collapsing proposition}
    For any $\epsilon>0$ small enough, the solution $\big(\mathcal{Q}^+_{\epsilon},\overline{g}_{\epsilon},r_{\epsilon},\phi_{\epsilon}\big)$ does not form singularities.
\end{proposition}
\begin{proof}
    The idea of the proof is that the perturbation on $C_{\epsilon}^+$ decreases the energy of the scalar field to the point that $m_{\epsilon}(u_{\epsilon},V_0)<1.$ Thus, the mass gap property in \Cref{mass gap theorem} applies, and the solution does not form singularities in $\mathcal{Q}^+_{\epsilon}$. In the course of this proof, we will also establish certain results for quantities on $C_{\epsilon}^+$, which will be used for the rest of \Cref{instability to non-collapse section}.

    Firstly, we compute $\gamma_{\epsilon}$ on $C_{\epsilon}^+.$ We note that \eqref{data Omegaepsilon on uepsilon 1} implies that $\gamma_{\epsilon}(u_{\epsilon},u_{\epsilon})=2.$ Thus, integrating \eqref{dv log gamma} and using \eqref{non collapsing data interior}, we obtain the following formula for $\gamma_{\epsilon}$ on $C_{\epsilon}^+:$
    \begin{equation}\label{formula for gamma epsilon on uepsilon}
        \log\gamma_{\epsilon}(u_{\epsilon},\cdot)=(1-\epsilon)^2\log\gamma(u_{\epsilon},\cdot)+\epsilon(2-\epsilon)\log2.
    \end{equation}

    Next, we show that $\partial_ur_{\epsilon}$ satisfies the following estimate on $C_{\epsilon}^+:$
    \begin{equation}\label{du r epsilon on uepsilon}
        \partial_ur_{\epsilon}(u_{\epsilon},\cdot)=-\frac{1}{2}+O\big(|u_{\epsilon}|^{c^2+1}\big).
    \end{equation}
    We first prove this result for $u_{\epsilon}\leq v\leq v_{\mathcal{C}}(u_{\epsilon}).$ Integrating \eqref{wave equation r}, we use the bounds \eqref{prelim est I}-\eqref{improved bound for dv r I} and equation \eqref{formula for gamma epsilon on uepsilon} to show that for any $v\in\big[u_{\epsilon},v_{\mathcal{C}}(u_{\epsilon})\big]:$
    \[\partial_ur_{\epsilon}(u_{\epsilon},v)=-\frac{1}{2}+\int_{u_{\epsilon}}^v\frac{\Lambda}{2}\cdot2^{\epsilon(2-\epsilon)}\cdot \gamma^{(1-\epsilon)^2}r\partial_vr(u_{\epsilon},v')dv'=-\frac{1}{2}+O\big(|u_{\epsilon}|^{2}\big).\]
    In order to prove \eqref{du r epsilon on uepsilon} for $V\in\big[V_{\mathcal{C}}(u_{\epsilon}),V_0\big],$ we also use \eqref{preliminary bounds II} to get that for $\epsilon>0$ sufficiently small:
    \[\partial_ur_{\epsilon}(u_{\epsilon},V)=-\frac{1}{2}+\int_{V_{\mathcal{C}}(u_{\epsilon})}^V\frac{\Lambda}{2}\cdot2^{\epsilon(2-\epsilon)}\cdot \gamma^{(1-\epsilon)^2}r\partial_Vr(u_{\epsilon},V')dV'+O\big(|u_{\epsilon}|^{2}\big)=-\frac{1}{2}+O\big(|u_{\epsilon}|^{c^2+1}\big).\]

    As a result, we use \eqref{formula for gamma epsilon on uepsilon} and \eqref{du r epsilon on uepsilon} in the definition of the Hawking mass to obtain that:
    \[m_{\epsilon}(u_{\epsilon},\cdot)=\frac{-2+O(|u_{\epsilon}|^{c^2+1})}{\gamma(u_{\epsilon},\cdot)}\cdot2^{-\epsilon(2-\epsilon)}\cdot\gamma^{\epsilon(2-\epsilon)}(u_{\epsilon},\cdot)-\Lambda r^2(u_{\epsilon},\cdot)+1.\]
    Moreover, we have by \Cref{main proposition exterior region} and \eqref{approx formula for gamma in RII} that for all $V\in[0,V_0]:$
    \[\gamma(u,V)=\gamma(u,0)\Big(1+O\big(V|u|^{c^2+1}\big)\Big)=\frac{4(c^2+2)}{|\Lambda|}|u|^{-2}\Big(1+O\big(|u|^{2-\alpha}\big)\Big).\]
    We note that our choice of $u_{\epsilon}$ implies in particular that $|u_{\epsilon}|^{2-\alpha}=O(\epsilon)$ and $|u_{\epsilon}|^{\epsilon^2}=1+O(\epsilon).$ Thus, combining the previous two equations, we get that for any $V\in[0,V_0]:$
    \begin{equation}\label{m < 1}
        m_{\epsilon}(u_{\epsilon},V)=\big(-2+O(\epsilon)\big)\cdot\frac{|\Lambda|}{4(c^2+2)}|u_{\epsilon}|^2\cdot|u_{\epsilon}|^{-4\epsilon}+\frac{|\Lambda|}{4}|u_{\epsilon}|^2\cdot\big(1+O(\epsilon)\big)+1<1,
    \end{equation}
    where we point out that $u_{\epsilon}$ was chosen on purpose in \Cref{non collapsing data on uepsilon definition} so that \eqref{m < 1} holds. In particular, $m_{\epsilon}(u_{\epsilon},V_0)<1$, so we conclude by \Cref{mass gap theorem} that there are no singularities in $\mathcal{Q}^+_{\epsilon}$. We note that in order to obtain a $C^3$ solution in $\mathcal{Q}^+_{\epsilon}$ by \Cref{mass gap theorem}, we also need to show that as a function of the area radius, $\phi_{\epsilon}(u_{\epsilon},\cdot)$ is in $H^4,$ as defined in \cite{WCC2}. Using \eqref{non collapsing data interior} and \eqref{non collapsing data exterior}, it suffices to check this for $\phi$ on $C_{\epsilon}^+.$ This follows by commuting with an extra $\partial_V$ derivative in the argument in \Cref{second region section} and using the estimates in \Cref{first region section} and \Cref{exterior region section}.
\end{proof}

We set up the problem of extending the solution $\big(\overline{g}_{\epsilon},r_{\epsilon},\phi_{\epsilon}\big)$ backwards to the initial outgoing cone $C^+_{\mathrm{in}}.$ For this purpose, we also prescribe initial data at the center $\Gamma:$
\begin{definition}\label{non collapsing data definition}
    For any $\epsilon>0$ small enough, we denote by $\big(\mathcal{Q}_{\epsilon},\overline{g}_{\epsilon},r_{\epsilon},\phi_{\epsilon}\big)$ the maximal globally hyperbolic development of the following initial data:
    \begin{enumerate}
        \item On the outgoing null cone $C_{\epsilon}^+,$ we consider the $C^3$ characteristic data in \Cref{non collapsing data on uepsilon definition}.
        \item At the center $\Gamma_{\epsilon}:=\big\{(u,u):\ u\in[u_{\mathrm{in}},u_{\epsilon}]\big\}$, we prescribe the following initial data in the center normalized double null gauge:
        \begin{equation}
            \phi_{\epsilon}(u,u)=-c_{\epsilon}\log(-u),\ c_{\epsilon}=(1-\epsilon)c.
        \end{equation}
    \end{enumerate}
    In particular, $\big(\mathcal{Q}_{\epsilon},\overline{g}_{\epsilon},r_{\epsilon},\phi_{\epsilon}\big)$ agrees with $\big(\mathcal{Q}_{\epsilon}^+,\overline{g}_{\epsilon},r_{\epsilon},\phi_{\epsilon}\big)$ in $\mathcal{Q}_{\epsilon}^+.$
\end{definition}

Using \eqref{wave equation phi}-\eqref{Ray v} and the proof of \Cref{local existence at center proposition} to compute the jet of the solution on $C_{\epsilon}^+\cup\Gamma_{\epsilon}$, we can check that the data in \Cref{non collapsing data definition} satisfy the compatibility conditions of a $C^3$ solution\footnote{One can also check that the data in \Cref{non collapsing data definition} does \underline{not} satisfy the compatibility conditions of a $C^4$ solution at $(u_{\epsilon},u_{\epsilon})$, but we expect that \eqref{non collapsing data interior} can be modified to even obtain smoothness at $(u_{\epsilon},u_{\epsilon})$. However, in the present paper we only deal with $C^3$ solutions, so \Cref{non collapsing data definition} suffices for our purposes.} at $(u_{\epsilon},u_{\epsilon})$, in the sense that:
\[\lim_{v\rightarrow u_{\epsilon}}\partial_u^i\partial_v^j\phi_{\epsilon}(u_{\epsilon},v)=\lim_{u\rightarrow u_{\epsilon}}\partial_u^i\partial_v^j\phi_{\epsilon}(u,u),\ \lim_{v\rightarrow u_{\epsilon}}\partial_u^i\partial_v^j\Omega_{\epsilon}(u_{\epsilon},v)=\lim_{u\rightarrow u_{\epsilon}}\partial_u^i\partial_v^j\Omega_{\epsilon}(u,u),\text{ for }0\leq i+j\leq 3,\]
\[\lim_{v\rightarrow u_{\epsilon}}\partial_u^i\partial_v^jr_{\epsilon}(u_{\epsilon},v)=\lim_{u\rightarrow u_{\epsilon}}\partial_u^i\partial_v^jr_{\epsilon}(u,u),\text{ for }0\leq i+j\leq 4.\]
Moreover, a similar argument to the proof of \Cref{local existence at center proposition} can be used for the data in \Cref{non collapsing data definition}, in order to obtain local existence of the solution $\big(\mathcal{Q}_{\epsilon},\overline{g}_{\epsilon},r_{\epsilon},\phi_{\epsilon}\big)$ in a neighborhood of $C_{\epsilon}^+\cup\Gamma_{\epsilon}$.

The remaining goal of the current section is to extend the solution $\big(\mathcal{Q}_{\epsilon},\overline{g}_{\epsilon},r_{\epsilon},\phi_{\epsilon}\big)$ up to the initial outgoing cone $C^+_{\mathrm{in}}.$ For this purpose, we follow the overall strategy in \Cref{first region section}-\Cref{exterior region section}, by treating separately the interior region in \Cref{noncollapsing interior region section} and the exterior region in \Cref{noncollapsing exterior region section}. We note that the terminology ``interior'' and ``exterior'' is not accurate in the current setting, since the solution is non-collapsing in the future of $C_{\epsilon}^+$, but we keep these terms since the behavior of the perturbed solution in these regions is similar to that of $\big(\overline{g},r\phi\big).$

Similarly to \Cref{first region section} and \Cref{second region section}, we divide the interior region into the following two subregions:
\begin{align*}
    \mathcal{R}^I_{\epsilon}&=\Big\{(u,v):\ u_{\mathrm{in}}\leq u\leq u_{\epsilon},\ u\leq v\leq v_{\mathcal{C}_{\epsilon}}(u):=-4^{z_{\epsilon}}|\Lambda|^{\frac{1}{c^2_{\epsilon}}}|u|^{1+\frac{\alpha_{\epsilon}}{c^2_{\epsilon}}} \Big\},\\
    \mathcal{R}^{II}_{\epsilon}&=\Big\{(u,v):\ u_{\mathrm{in}}\leq u\leq u_{\epsilon},\ v_{\mathcal{C}_{\epsilon}}(u)\leq v\leq 0 \Big\},
\end{align*}
where we denote $z_{\epsilon}=-2-\frac{1}{2c_{\epsilon}^2}$ and $\alpha_{\epsilon}=c_{\epsilon}^2(c_{\epsilon}^2+1).$ We refer the reader to \Cref{fig:non-collapsing-perturbation} for an illustration of these regions. We denote the timelike curve that separates the two subregions by: \[\mathcal{C}_{\epsilon}=\Big\{\big(u,v_{\mathcal{C}_{\epsilon}}(u)\big):\ u_{\mathrm{in}}\leq u\leq u_{\epsilon}\Big\}.\]
We also define the exterior region:
\[\mathcal{R}^{\mathrm{Ext}}_{\epsilon}=\Big\{(u,V):\ u_{\mathrm{in}}\leq u\leq u_{\epsilon},\ 0\leq V\leq V_0\Big\}.\]

We now state the main result of \Cref{instability to non-collapse section}. We refer the reader to \Cref{Bondi section} for an introduction to Bondi coordinates.

\begin{proposition}\label{main noncollapsing proposition}
    For any $\epsilon>0$ sufficiently small, the solution $\big(\mathcal{Q}_{\epsilon},\overline{g}_{\epsilon},r_{\epsilon},\phi_{\epsilon}\big)$ exists in $\mathcal{R}^I_{\epsilon}\cup\mathcal{R}^{II}_{\epsilon}\cup\mathcal{R}^{\mathrm{Ext}}_{\epsilon}$ and satisfies the weighted $C^3$ estimates established below, both with respect to double null coordinates and Bondi coordinates. Moreover, the difference between the solutions $\big(\overline{g}_{\epsilon},r_{\epsilon},\phi_{\epsilon}\big)$ and $\big(\overline{g},r,\phi\big)$ satisfies weighted $C^2$ estimates with respect to Bondi coordinates. Finally, on $C_{\mathrm{in}}^+=\{u=u_{\mathrm{in}}\}$, the characteristic data induced by the solution $\big(\overline{g}_{\epsilon},r_{\epsilon},\phi_{\epsilon}\big)$ converges in $C^2$ to the characteristic data induced by the solution $\big(\overline{g},r,\phi\big)$. In particular, we obtain a $1$-parameter family of arbitrarily small $C^2$ perturbations of the initial data on $C_{\mathrm{in}}^+,$ which evolve to non-collapsing solutions.
\end{proposition}

The proof of \Cref{main noncollapsing proposition} consists of \Cref{region I epsilon proposition}, \Cref{region II epsilon part 1 proposition}, \Cref{region II epsilon part 2 proposition}, and \Cref{exterior region epsilon proposition}, which also make precise the exact weighted estimates satisfied by the solutions. The proofs adapt the arguments used in the previous three section. We note that we must establish both the existence of the perturbed solution in the region $\mathcal{R}^I_{\epsilon}\cup\mathcal{R}^{II}_{\epsilon}\cup\mathcal{R}^{\mathrm{Ext}}_{\epsilon}$ and the difference estimates required for proving convergence at the level of the initial data on $C_{\mathrm{in}}^+.$ We caution the reader that to avoid repeating the earlier arguments in full detail, we often omit writing out standard intermediate steps and simply state the results. We also point out that Bondi coordinates are very convenient for dealing with differences of solutions, as they provide a common gauge. We also use the fact that the differences of solutions satisfy a linear system. Finally, we point out that in the arguments below, $\eta>0$ is fixed to be a sufficiently small constant, which depends on $n$ and $|\Lambda|.$

\subsection{The interior region}\label{noncollapsing interior region section}

In this section, we prove that the perturbed solution exists in the interior region and satisfies suitable difference estimates. This represents the most involved part of the proof of \Cref{main noncollapsing proposition}, as it repeats the argument in \Cref{first region section} and \Cref{second region section}.

We denote $v_{\epsilon}:=v_{\mathcal{C}_{\epsilon}}(u_{\epsilon}),$ and we consider the following sub-regions: 
\[\mathcal{R}^I_{\epsilon},\ \mathcal{R}^{II}_{\epsilon}\cap\{v\leq v_{\epsilon}\},\ \mathcal{R}^{II}_{\epsilon}\cap\{v\geq v_{\epsilon}\}.\] 
In \Cref{region I epsilon section}, we carry out the argument in the region $\mathcal{R}^I_{\epsilon}$, which adapts the methods of \Cref{first region section}. In \Cref{region II epsilon part 1 section}, we deal with the region $\mathcal{R}^{II}_{\epsilon}\cap\{v\leq v_{\epsilon}\},$ adapting the argument in \Cref{second region section}. We note that in the first two sub-regions, we use the approximate solutions that we already constructed in \Cref{Garfinkle section} and \Cref{approximate solution II section}, with $c$ replaced by $c_{\epsilon}=(1-\epsilon)c$. On the other hand, to deal with the region $\mathcal{R}^{II}_{\epsilon}\cap\{v\geq v_{\epsilon}\}$ in \Cref{region II epsilon part 2 section}, we must construct a new approximate solution, and then adapt the argument in \Cref{second region section}.

\subsubsection{The region $\mathcal{R}^I_{\epsilon}$}\label{region I epsilon section}

We prove existence and quantitative estimates for the perturbed solution $\big(\overline{g}_{\epsilon},r_{\epsilon},\phi_{\epsilon}\big)$ in the region $\mathcal{R}^I_{\epsilon}$:
\begin{proposition}\label{region I epsilon proposition}
    The solution $\big(\mathcal{Q}_{\epsilon},\overline{g}_{\epsilon},r_{\epsilon},\phi_{\epsilon}\big)$ exists in the region $\mathcal{R}^I_{\epsilon}$ and satisfies weighted $C^3$ estimates, both with respect to the double null coordinates $(u,v)$ and the Bondi coordinates $(u,r_{\epsilon})$. Moreover, the difference between the solutions $\big(\overline{g}_{\epsilon},r_{\epsilon},\phi_{\epsilon}\big)$ and $\big(\overline{g},r,\phi\big)$ satisfies weighted $C^2$ estimates, both with respect to the double null coordinates $(u,v)$ and Bondi coordinates. Finally, on $C_{\mathrm{in}}^+\cap\mathcal{R}^I_{\epsilon}$, the characteristic data induced by the solution $\big(\overline{g}_{\epsilon},r_{\epsilon},\phi_{\epsilon}\big)$ converges in $C^2$ to the characteristic data induced by $\big(\overline{g},r,\phi\big)$.
\end{proposition}
\begin{proof}
We first carry out the argument in terms of the double null coordinates $(u,v)$, and then explain how to obtain the corresponding results in Bondi coordinates. We denote by $\big(r_{\mathrm{Gar},\epsilon},\Omega_{\mathrm{Gar},\epsilon},\phi_{\mathrm{Gar},\epsilon}\big)$ the Garfinkle approximation with parameter $c_{\epsilon},$ defined as in \Cref{Garfinkle section}. In particular, we note that:
\begin{equation}\label{Garfinkle c scaling}
    r_{\mathrm{Gar},\epsilon}=r_{\mathrm{Gar}},\ \gamma_{\mathrm{Gar},\epsilon}=2^{\epsilon(2-\epsilon)}\gamma_{\mathrm{Gar}}^{(1-\epsilon)^2},\ \phi_{\mathrm{Gar},\epsilon}=(1-\epsilon)\phi_{\mathrm{Gar}}.
\end{equation}
Therefore, \eqref{non collapsing data interior}, \eqref{formula for gamma epsilon on uepsilon}, and \eqref{Garfinkle c scaling} imply on $C_{\epsilon}^+\cap\mathcal{R}^I_{\epsilon}:$
\begin{equation}\label{difference with Gar on uepsilon}
    r_{\epsilon}-r_{\mathrm{Gar},\epsilon}=r-r_{\mathrm{Gar}},\ \log\gamma_{\epsilon}-\log\gamma_{\mathrm{Gar},\epsilon}=(1-\epsilon)^2\big(\log\gamma-\log\gamma_{\mathrm{Gar}}\big),\ \phi_{\epsilon}-\phi_{\mathrm{Gar},\epsilon}=(1-\epsilon)\big(\phi-\phi_{\mathrm{Gar}}\big).
\end{equation}
A similar argument to that in \Cref{first region section} shows that the $C^3_{u,v}$ solution $\big(\mathcal{Q}_{\epsilon},\overline{g}_{\epsilon},r_{\epsilon},\phi_{\epsilon}\big)$ exists in the region $\mathcal{R}^I_{\epsilon}$ and is well-approximated in $C^3_{u,v}$ by the Garfinkle approximation $\big(r_{\mathrm{Gar},\epsilon},\Omega_{\mathrm{Gar},\epsilon},\phi_{\mathrm{Gar},\epsilon}\big)$, in the sense that it satisfies analogous weighted estimates as in \Cref{first region section}, with $c$ replaced by $c_{\epsilon}$. In order to deal with the boundary terms on $C_{\epsilon}^+\cap\mathcal{R}^I_{\epsilon},$ this argument uses \eqref{difference with Gar on uepsilon}, together with the corresponding estimates for the transversal derivatives of the quantities in \eqref{difference with Gar on uepsilon}.

Additionally, it is straightforward to obtain $C^2_{u,v}$ quantitative difference estimates in the region $\mathcal{R}^I_{\epsilon}$. We briefly sketch how a similar argument to that in \Cref{first region section} can be used for the differences $\phi_{\epsilon}-(1-\epsilon)\phi,\ r_{\epsilon}-r,$ $\log\gamma_{\epsilon}-\log2^{\epsilon(2-\epsilon)}\gamma^{(1-\epsilon)^2}.$ We note that these quantities vanish at $\Gamma_{\epsilon}$ up to second order. Moreover, in view of \eqref{non collapsing data interior}, \eqref{formula for gamma epsilon on uepsilon}, these quantities vanish on $C_{\epsilon}^+\cap\mathcal{R}^I_{\epsilon},$ and one can also estimate their transversal derivatives. Firstly, one can adapt the bootstrap argument in \Cref{bootstrap argument I section} to show that for all $(u,v)\in\mathcal{R}^I_{\epsilon}$:
\begin{align*}
    \int_{u}^v&\big(\partial_v\phi_{\epsilon}-(1-\epsilon)\partial_v\phi\big)^2(u,v')dv'+\int_u^{\min(v,u_{\epsilon})}\big(\partial_u\phi_{\epsilon}-(1-\epsilon)\partial_u\phi\big)^2(u',v)du'\lesssim\epsilon^2r|u|^{2-\alpha+\alpha\cdot\frac{1-c^2}{c^2}-\frac{\eta}{10n}},\\
    &\Big|\log\gamma_{\epsilon}-\log\big(2^{\epsilon(2-\epsilon)}\gamma^{(1-\epsilon)^2}\big)\Big|\lesssim\epsilon|u|^{2-\alpha-\frac{\eta}{10n}},\ \big|\partial_vr_{\epsilon}-\partial_vr\big|\lesssim\epsilon r^2\bigg|\frac{u}{v}\bigg|^{c^2+\frac{\eta}{10n}},
\end{align*}
where $\eta>0$ is a fixed small constant, depending only on $n$ and $\Lambda$, which was introduced to account for the losses caused by the presence of the different exponents $c^2,c^2_{\epsilon},$ and $\alpha,\alpha_{\epsilon}.$

Next, one can repeat the argument of \Cref{pointwise estimates I section} to establish $C^2_{u,v}$ difference estimates. 
For the sake of brevity, we simply explain the changes that one makes in \Cref{pointwise estimates I section} to obtain these estimates. For $\phi_{\epsilon}-(1-\epsilon)\phi$ and $r_{\epsilon}-r,$ the estimates are almost identical to the ones in \Cref{first region section}, up to the following minor changes:
\begin{enumerate}
    \item The difference estimates bound $\phi_{\epsilon}-(1-\epsilon)\phi,\ r_{\epsilon}-r,$ instead of $\phi-\phi_{\mathrm{Gar}},\ r-r_{\mathrm{Gar}}.$
    \item The difference estimates have a factor of $\epsilon$ on the RHS.
    \item We allow losses of the form $|u/v|^{\frac{\eta}{10n}}$ or $|u|^{-\frac{\eta}{10n}}$ on the RHS of the estimates, caused by the presence of the different exponents $c^2,c^2_{\epsilon},$ and $\alpha,\alpha_{\epsilon}.$
    \item Unlike \Cref{pointwise estimates I section}, it suffices for our purposes to only prove $C^2_{u,v}$ difference estimates.
\end{enumerate}
However, instead of proving estimates for the difference of the lapse functions, one can show that:
\begin{equation}\label{gamma difference RI estimate}
    \big|\partial_v^i(\gamma_{\epsilon}-\gamma)\big|\lesssim\epsilon|v|^{-i}\bigg|\frac{u}{v}\bigg|^{c^2+\frac{\eta}{10n}},\text{ for }0\leq i\leq2.
\end{equation}
In order to prove this, one can use the wave equation satisfied by $\log\gamma$ to estimate $\log\gamma_{\epsilon}-\log2^{\epsilon(2-\epsilon)}\gamma^{(1-\epsilon)^2}$ up to second order, which then implies \eqref{gamma difference RI estimate}. As usual, one can also derive the corresponding estimates for $\partial_u$ derivatives, but we omit them for brevity.

We now explain how to convert the results proved so far from double null coordinates to Bondi coordinates. According to \Cref{Bondi section}, the weighted $C^3_{u,v}$ estimates satisfied by the solution $\big(\overline{g}_{\epsilon},r_{\epsilon},\phi_{\epsilon}\big)$ imply that the solution also satisfies weighted $C^3$ estimates with respect to the Bondi coordinates $(u,r_{\epsilon}).$ Furthermore, using \eqref{n to double null}-\eqref{dr2 to double null} and the $C^2_{u,v}$ difference estimates outlined above, one can compute that the solutions satisfy the following $C^2$ difference estimates with respect to Bondi coordinates, for any $0\leq i\leq 2,\ 1\leq j\leq 2$:
\begin{align}
\Big|\partial_{r_{\epsilon}}^i\gamma_{\epsilon}\big(u,r_{\epsilon}(u,v)\big)-\partial_r^i\gamma\big(u,r(u,v)\big)\Big|
&\lesssim\epsilon|v|^{-i}\left|\frac{u}{v}\right|^{c^2+\frac{\eta}{10n}},\label{Bondi gamma diff RI}\\
\Big|\overline{\gamma}_{\epsilon}\big(u,r_{\epsilon}(u,v)\big)-\overline{\gamma}\big(u,r(u,v)\big)\Big|
&\lesssim\epsilon r|u|^{1-\frac{\eta}{10n}},\label{Bondi gamma bar diff RI}\\
\Big|\partial_{r_{\epsilon}}^j\overline{\gamma}_{\epsilon}\big(u,r_{\epsilon}(u,v)\big)-\partial_r^j\overline{\gamma}\big(u,r(u,v)\big)\Big|
&\lesssim\epsilon r^{2-j}\left|\frac{u}{v}\right|^{c^2+j-1+\frac{\eta}{10n}},\label{Bondi dr gamma bar diff RI}\\
\Big|\partial_{r_{\epsilon}}^j\phi_{\epsilon}\big(u,r_{\epsilon}(u,v)\big)-(1-\epsilon)\partial_r^j\phi\big(u,r(u,v)\big)\Big|
&\lesssim\epsilon r|v|^{1-j}\left|\frac{u}{v}\right|^{c^2+\frac{1}{2}+\frac{\eta}{10n}},\label{Bondi dr phi diff RI}\\
\Big|n\phi_{\epsilon}\big(u,r_{\epsilon}(u,v)\big)-(1-\epsilon)n\phi\big(u,r(u,v)\big)\Big|
&\lesssim\epsilon|u|^{1+\frac{\alpha}{2c^2}-\alpha-\frac{\eta}{10n}},\label{Bondi n phi diff RI}\\
\Big|\partial_{r_{\epsilon}}n\phi_{\epsilon}\big(u,r_{\epsilon}(u,v)\big)-(1-\epsilon)\partial_rn\phi\big(u,r(u,v)\big)\Big|
&\lesssim\epsilon\left|\frac{u}{v}\right|^{c^2+\frac{1}{2}+\frac{\eta}{10n}}.\label{Bondi drn phi diff RI}
\end{align}

Finally, we show that the characteristic data induced by $\big(\overline{g}_{\epsilon},r_{\epsilon},\phi_{\epsilon}\big)$ on $C_{\mathrm{in}}^+\cap\mathcal{R}^I_{\epsilon}$ converges to the characteristic data induced by $\big(\overline{g},r,\phi\big)$. In the equation \eqref{difference in Bondi}, we use \eqref{Bondi dr phi diff RI}, the $C^3$ estimates for $\phi_{\epsilon}$, and the difference estimate for $r_{\epsilon}(u,v)-r(u,v)$, to get that there exists a constant $C(n,|\Lambda|,|u_{\mathrm{in}}|)>0,$ such that for any $(u_{\mathrm{in}},r)\in\mathcal{R}^I_{\epsilon}$ and $0\leq i\leq2:$
\begin{equation}\label{C_in RI difference}
    \left|\partial_{r_{\epsilon}}^i\phi_{\epsilon}(u_{\mathrm{in}},r)-\partial_r^i\phi(u_{\mathrm{in}},r)\right|\leq C(n,|\Lambda|,|u_{\mathrm{in}}|)\epsilon.
\end{equation}
Since the scalar field (as a function of $r$) determines the characteristic data on $C_{\mathrm{in}}^+\cap\mathcal{R}^I_{\epsilon}$, the estimate \eqref{C_in RI difference} establishes the desired convergence claim.
\end{proof}

\subsubsection{The region $\mathcal{R}^{II}_{\epsilon}\cap\{v\leq v_{\epsilon}\}$}\label{region II epsilon part 1 section}
We prove existence and quantitative estimates for the perturbed solution $\big(\overline{g}_{\epsilon},r_{\epsilon},\phi_{\epsilon}\big)$ in the region $\mathcal{R}^{II}_{\epsilon}$ for $v\leq v_{\epsilon}$:
\begin{proposition}\label{region II epsilon part 1 proposition}
    The solution $\big(\mathcal{Q}_{\epsilon},\overline{g}_{\epsilon},r_{\epsilon},\phi_{\epsilon}\big)$ exists in the region $\mathcal{R}^{II}_{\epsilon}\cap\{v\leq v_{\epsilon}\}$ and satisfies $C^3$ quantitative estimates, both with respect to the double null coordinates $(u,V^{\epsilon})$ and the Bondi coordinates $(u,r_{\epsilon})$, where $V^{\epsilon}=-|v|^{\frac{1}{2n_{\epsilon}}}$ and $c^2_{\epsilon}=1-\frac{1}{2n_{\epsilon}}$. Moreover, the difference between the solutions $\big(\overline{g}_{\epsilon},r_{\epsilon},\phi_{\epsilon}\big)$ and $\big(\overline{g},r,\phi\big)$ satisfies the weighted $C^2$ estimates \eqref{Bondi gamma diff RII}-\eqref{Bondi drn phi diff RII} with respect to Bondi coordinates. Finally, on $C_{\mathrm{in}}^+\cap\mathcal{R}^{II}_{\epsilon}\cap\{v\leq v_{\epsilon}\},$ the characteristic data induced by the solution $\big(\overline{g}_{\epsilon},r_{\epsilon},\phi_{\epsilon}\big)$ converges in $C^2$ to the characteristic data induced by the solution $\big(\overline{g},r,\phi\big)$.
\end{proposition}
\begin{proof}
    We denote by $\big(r_{a,\epsilon},(\partial_vr)_{a,\epsilon},\gamma_{a,\epsilon},\phi_{a,\epsilon}\big)$ the approximate solution constructed in \Cref{approximate solution II section}, starting from the constant $c_{\epsilon}$ (instead of $c$). The argument in \Cref{second region section} implies that the solution $\big(\overline{g}_{\epsilon},r_{\epsilon},\phi_{\epsilon}\big)$ exists in the region $\mathcal{R}^{II}_{\epsilon}\cap\{v\leq v_{\epsilon}\},$ is well-approximated by $\big(r_{a,\epsilon},(\partial_vr)_{a,\epsilon},\gamma_{a,\epsilon},\phi_{a,\epsilon}\big)$, and satisfies $C^3_{u,V^{\epsilon}}$ estimates, where in the proof of \Cref{main proposition region II} one simply replaces $c,\alpha,n,$ and $z$ by $c_{\epsilon},\alpha_{\epsilon},n_{\epsilon},$ and $z_{\epsilon}.$ In particular, we note that the fact that $n_{\epsilon}$ is not an integer does not affect our argument in the region $\mathcal{R}^{II}_{\epsilon}\cap\{v\leq v_{\epsilon}\}$.

    Next, we briefly explain how to establish $C^2$ quantitative difference estimates with respect to the Bondi coordinates $(u,r)$ in the region $\mathcal{R}^{II}_{\epsilon}\cap\{v\leq v_{\epsilon}\}$, which will imply the convergence of the solution restricted to $C_{\mathrm{in}}^+\cap\mathcal{R}^{II}_{\epsilon}\cap\{v\leq v_{\epsilon}\}.$ We first work in double null coordinates to prove $C^1$ difference estimates, then convert to Bondi coordinates and prove $C^2$ difference estimates.

    When proving $C^1$ difference estimates in double null coordinates, it is clear that we must differentiate the quantities $r,\gamma,\phi$ with respect to the vector field $\partial_V$, but we must use the vector field $\partial_{V^{\epsilon}}=2n_{\epsilon}|v|^{c^2_{\epsilon}}\partial_v=\frac{n_{\epsilon}}{n}|v|^{c^2\epsilon(\epsilon-2)}\partial_V$ for the quantities $r_{\epsilon},\gamma_{\epsilon},\phi_{\epsilon}$. This issue can be seen already at the level of the approximate solutions, since $(\partial_{V^{\epsilon}}r)_{a,\epsilon}-(\partial_{V}r)_{a}$ is bounded uniformly in $V,$ whereas $(\partial_{V^{\epsilon}}r\big)_{a,\epsilon}-(\partial_{V^{\epsilon}}r)_{a}$ grows like $|V|^{-\epsilon(2-\epsilon)(2n-1)}.$ This discussion motivates us to introduce the following difference operators:
    \begin{equation}\label{difference operator definition}
        D_u(\psi_{\epsilon},\psi)(u,V)=\partial_u\psi_{\epsilon}(u,V)-\partial_u\psi(u,V),\ D_V(\psi_{\epsilon},\psi)(u,V)=\partial_{V^{\epsilon}}\psi_{\epsilon}(u,V)-\partial_V\psi(u,V).
    \end{equation}

    One can adapt the bootstrap argument of \Cref{bootstrap argument II section} to prove the following estimates:
    \begin{align}
        \int_{V_{\mathcal{C}_{\epsilon}}(u)}^V\big|D_V(\phi_{\epsilon},(1-\epsilon)&\phi)\big|^2dV'+\int_u^{u_{\mathcal{C}_{\epsilon}}(V)}\int_{V_{\mathcal{C}_{\epsilon}}(u')}^V\frac{1}{|u'|}\big|D_V(\phi_{\epsilon},(1-\epsilon)\phi)\big|^2dV'du'\lesssim\epsilon^2|u|^{2-\frac{8n-1}{2n^2}-2\eta},\label{A1 II diffference}\\
        \int_u^{u_{\mathcal{C}_{\epsilon}}(V)}|u'|^{c^2}\big|&D_u(\phi_{\epsilon},(1-\epsilon)\phi)\big|^2(u',V)du'\lesssim\epsilon^2|u|^{\frac{5n-1}{4n^2}-2\eta},\label{A2 II diffference}\\
        \bigg|\frac{1}{\gamma_{\epsilon}}-\frac{1}{\gamma}\bigg|&\lesssim\epsilon\cdot\Big(|v/u|^{c^2-\eta}+|u|^{2-\eta}\Big),\label{A3 II diffference}\\
        \big|D_V(r_{\epsilon},r)\big|&\lesssim\epsilon\cdot\big(|V|^{2n-1-\eta}+|u|^{c^2+2-\eta}\big).\label{A4 II diffference}
    \end{align}
    The argument is very similar to the one in \Cref{bootstrap argument II section}, so we only highlight the main steps. Firstly, we explain the overall structure of the estimates \eqref{A1 II diffference}-\eqref{A4 II diffference} in comparison to \eqref{A1 II}-\eqref{A4 II}. On the LHS of the estimates, we replaced the differences $\partial_V(\phi-\phi_a),\ \partial_u(\phi-\phi_a),\ \gamma-\gamma_a,\ \partial_vr-(\partial_vr)_a$ in \eqref{A1 II}-\eqref{A4 II} by the differences $D_V(\phi_{\epsilon},(1-\epsilon)\phi),\ D_u(\phi_{\epsilon},(1-\epsilon)\phi),\ \gamma_{\epsilon}-\gamma,\ D_V(r_{\epsilon},r)$. On the RHS of the estimates, we now have $\epsilon$ factors and we allow for $\eta$ losses in the exponents, similarly to \Cref{region I epsilon section}. We note that it is not necessary to have a factor $|u|^{\frac{2-\alpha}{2}}$ on the RHS of \eqref{A3 II diffference}-\eqref{A4 II diffference}, unlike \eqref{A3 II}-\eqref{A4 II} in \Cref{bootstrap argument II section}, where this factor was essential for \eqref{preliminary bounds II}. The reason for this is that we are proving estimates for difference quantities which satisfy linear equations, so we already control the coefficients present in these equations.
    
    The first two bootstrap assumptions can be improved using energy estimates for the wave equation satisfied by $\phi_{\epsilon}-(1-\epsilon)\phi,$ similarly to \Cref{energy estimates II section}. As before, the powers of $|u|$ present on the RHS of \eqref{A1 II diffference}-\eqref{A2 II diffference} are determined by the bounds satisfied on $\mathcal{C}_{\epsilon},$ according to \Cref{region I epsilon section}. In particular, we note that while the power of $|u|$ on the RHS of \eqref{A1 II diffference} is smaller than in \eqref{A1 II}, it is still greater than $2-\alpha,$ so the argument in \Cref{bootstrap argument II section} works in this case as well.

    In order to improve \eqref{A3 II diffference}, we integrate the equation satisfied by $\partial_u\xi_{\epsilon},$ where \[\xi_{\epsilon}(u,v)=\frac{\gamma_{\epsilon}(u,v)}{\gamma_{\epsilon}\big(u,v_{\mathcal{C}_{\epsilon}}(u)\big)}.\] 
    An identical computation to \Cref{bootstrap argument II section} and \Cref{computation remark} shows that:
    \begin{align*}
        \frac{1}{\gamma_{\epsilon}(u,v)}=&4^{2c^2_{\epsilon}-\frac{1}{2}}\frac{4}{|\Lambda|}\cdot\frac{|v|^{c^2_{\epsilon}}}{|u|^{c^2_{\epsilon}+\alpha_{\epsilon}}}\cdot\frac{1}{\gamma_{\epsilon}\big(u,v_{\mathcal{C}_{\epsilon}}(u)\big)}\exp\bigg[\int_{u_{\mathcal{C}_{\epsilon}}(v)}^u-I'_{\epsilon}(u',v)+\frac{|\Lambda|}{4}|u'|\gamma_{\epsilon}\big(u',v_{\mathcal{C}_{\epsilon}}\big)du'\bigg]\\&-\int_{u_{\mathcal{C}_{\epsilon}}(v)}^u\frac{\frac{|\Lambda|}{4}|u'|\gamma_{\epsilon}\big(u',v_{\mathcal{C}_{\epsilon}}\big)}{\gamma_{\epsilon}\big(u,v_{\mathcal{C}_{\epsilon}}(u)\big)}\cdot\frac{|u'|^{c^2_{\epsilon}+\alpha_{\epsilon}}}{|u|^{c^2_{\epsilon}+\alpha_{\epsilon}}}\exp\bigg[\int_{u'}^u-I'_{\epsilon}(u'',v)+\frac{|\Lambda|}{4}|u''|\gamma_{\epsilon}\big(u'',v_{\mathcal{C}_{\epsilon}}\big)du''\bigg]du',\\
        I'_{\epsilon}(u,v)=&\frac{|\Lambda|}{2}\gamma_{\epsilon}\big(u,v_{\mathcal{C}_{\epsilon}}\big)\bigg[\bigg(r_{\epsilon}(u,v)-\frac{|u|}{2}\bigg)\xi_{\epsilon}-\bigg(r_{\epsilon}(u,v_{\mathcal{C}_{\epsilon}})-\frac{|u|}{2}\bigg)\bigg]\\&-\frac{|v_{\mathcal{C}_{\epsilon}}|}{|u|}(2+c^2_{\epsilon})\bigg[\big(\theta_{\epsilon}^2\partial_vr_{\epsilon}\big)(u,v_{\mathcal{C}_{\epsilon}})-\frac{c^2_{\epsilon}}{|v_{\mathcal{C}_{\epsilon}}|}\bigg]+\int_{v_{\mathcal{C}_{\epsilon}}(u)}^v\bigg(\frac{\Lambda}{2}\gamma_{\epsilon}\partial_vr_{\epsilon}-\partial_u\phi_{\epsilon}\partial_v\phi_{\epsilon}\bigg)(u,v')dv'.
    \end{align*}
    We can carry out a similar computation for $\gamma(u,v)/\gamma\big(u,v_{\mathcal{C}_{\epsilon}}(u)\big)$. However, since the curve $\mathcal{C}_{\epsilon}$ is adapted to the solution $\big(\overline{g}_{\epsilon},r_{\epsilon},\phi_{\epsilon}\big)$, equation \eqref{nice eqts on curve C} does not hold on $\mathcal{C}_{\epsilon}$, which affects the exponents in the equations below compared to \eqref{general sol of ODE for f}. We obtain that:
    \begin{align*}
        \frac{1}{\gamma(u,v)}=&\bigg(4^{2c^2_{\epsilon}-1/2}\frac{4}{|\Lambda|}\cdot\frac{|v|^{c^2_{\epsilon}}}{|u|^{c^2_{\epsilon}+\alpha_{\epsilon}}}\bigg)^{\frac{1}{(1-\epsilon)^2}}\cdot\frac{1}{\gamma\big(u,v_{\mathcal{C}_{\epsilon}}(u)\big)}\exp\bigg[\int_{u_{\mathcal{C}_{\epsilon}}(v)}^u-I'(u',v)+\frac{|\Lambda|}{4}|u'|\gamma\big(u',v_{\mathcal{C}_{\epsilon}}\big)du'\bigg]\\&-\int_{u_{\mathcal{C}_{\epsilon}}(v)}^u\frac{\frac{|\Lambda|}{4}|u'|\gamma\big(u',v_{\mathcal{C}_{\epsilon}}\big)}{\gamma\big(u,v_{\mathcal{C}_{\epsilon}}(u)\big)}\cdot\bigg(\frac{|u'|^{c^2_{\epsilon}+\alpha_{\epsilon}}}{|u|^{c^2_{\epsilon}+\alpha_{\epsilon}}}\bigg)^{\frac{1}{(1-\epsilon)^2}}\exp\bigg[\int_{u'}^u-I'(u'',v)+\frac{|\Lambda|}{4}|u''|\gamma\big(u'',v_{\mathcal{C}_{\epsilon}}\big)du''\bigg]du',\\
        I'(u,v)=&\frac{|\Lambda|}{2}\gamma\big(u,v_{\mathcal{C}_{\epsilon}}\big)\bigg[\bigg(r(u,v)-\frac{|u|}{2}\bigg)\frac{\gamma(u,v)}{\gamma\big(u,v_{\mathcal{C}_{\epsilon}}(u)\big)}-\bigg(r(u,v_{\mathcal{C}_{\epsilon}})-\frac{|u|}{2}\bigg)\bigg]\\&-\frac{|v_{\mathcal{C}_{\epsilon}}|}{|u|}(2+c^2_{\epsilon})\bigg[\big(\theta^2\partial_vr\big)(u,v_{\mathcal{C}_{\epsilon}})-\frac{c^2}{|v_{\mathcal{C}_{\epsilon}}|}\bigg]+\int_{v_{\mathcal{C}_{\epsilon}}(u)}^v\bigg(\frac{\Lambda}{2}\gamma\partial_vr-\partial_u\phi\partial_v\phi\bigg)(u,v')dv'.
    \end{align*}
    Thus, one can improve \eqref{A3 II diffference} by subtracting the formulas provided for $1/\gamma$ and $1/\gamma_{\epsilon}.$

    Once again, by using the formula \eqref{general formula needer for dv r} in \Cref{computation remark}, we show that:
    \begin{align*}
        &\log\partial_vr_{\epsilon}(u,v)=\log\partial_vr_{\epsilon}\big(u_{\mathcal{C}_{\epsilon}},v\big)+\int_u^{u_{\mathcal{C}_{\epsilon}}}\frac{|\Lambda|}{2}\gamma_{\epsilon}\bigg(r_{\epsilon}-\frac{|u'|}{2}\bigg)du'\\
        &+\log\Bigg[1+4^{-2c^2_{\epsilon}-\frac{1}{2}}|\Lambda|\cdot|v|^{-c^2_{\epsilon}}\int_u^{u_{\mathcal{C}_{\epsilon}}}\frac{|\Lambda|}{4}\gamma_{\epsilon}\big(u',v_{\mathcal{C}_{\epsilon}}\big)|u'|^{1+c^2_{\epsilon}+\alpha_{\epsilon}}\exp\bigg[\int_{u'}^{u_{\mathcal{C}_{\epsilon}}}-I'_{\epsilon}(u'',v)+\frac{|\Lambda|}{4}|u''|\gamma_{\epsilon}\big(u'',v_{\mathcal{C}_{\epsilon}}\big)\bigg]\Bigg],\\
        &\log\partial_vr(u,v)=\log\partial_vr\big(u_{\mathcal{C}_{\epsilon}},v\big)+\int_u^{u_{\mathcal{C}_{\epsilon}}}\frac{|\Lambda|}{2}\gamma\bigg(r-\frac{|u'|}{2}\bigg)du'\\
        &+\log\left[1+\big(4^{-2c^2_{\epsilon}-\frac{1}{2}}|\Lambda|\big)^{\frac{1}{(1-\epsilon)^2}}|v|^{-c^2}\int_u^{u_{\mathcal{C}_{\epsilon}}}\frac{|\Lambda|}{4}\gamma\big(u',v_{\mathcal{C}_{\epsilon}}\big)|u'|^{1+\frac{c^2_{\epsilon}+\alpha_{\epsilon}}{(1-\epsilon)^2}}\exp\bigg[\int_{u'}^{u_{\mathcal{C}_{\epsilon}}}-I'+\frac{|\Lambda|}{4}|u''|\gamma\big(u'',v_{\mathcal{C}_{\epsilon}}\big)\bigg]\right].
    \end{align*}
    The presence of the factors $|v|^{-c^2_{\epsilon}}$ and $|v|^{-c^2}$ highlights the need to use the difference operator defined in \eqref{difference operator definition} in equation \eqref{A4 II diffference}. Subtracting the above formulas, one can improve \eqref{A4 II diffference}, completing the bootstrap argument.

    The next step of the proof is to outline the $C^1$ difference estimates in double null coordinates. An entirely similar argument to the proof of the $C^1_{u,V}$ estimates in \Cref{pointwise estimates II section} shows that:
    \begin{align}
        &\big|r_{\epsilon}-r\big|\lesssim\epsilon|u|^{c^2+2-\eta},\ \big|D_u(r_{\epsilon},r)\big|\lesssim\epsilon|u|^{2-\eta},\ \big|D_V(\partial_ur_{\epsilon},\partial_ur)\big|\lesssim\epsilon|u|^{c^2+1-\eta}+\epsilon|V|^{2n-1-\eta}|u|^{-1},\label{C1 r epsilon diff double null}\\
    &\big|D_u(\phi_{\epsilon},(1-\epsilon)\phi)\big|\lesssim\epsilon|u|^{1-\alpha-\eta},\ \big|D_V(\phi_{\epsilon},(1-\epsilon)\phi)\big|\lesssim\epsilon|u|^{c^2+1-\eta}+\epsilon|V|^{n-1-\eta}|u|^{-1/2},\label{C1 phi epsilon diff double null}\\
    &\big|D_V(\gamma_{\epsilon},\gamma)\big|\lesssim\epsilon|u|^{c^2-1-\eta}+\epsilon|V|^{2n-2-\eta}|u|^{-c^2-4}.\label{C1 gamma epsilon diff double null}
    \end{align}

    Similarly to the proof of \Cref{region I epsilon proposition}, we can convert the results proved so far from double null coordinates to Bondi coordinates. According to \Cref{Bondi section}, the weighted $C^3_{u,V^{\epsilon}}$ estimates satisfied by the solution $\big(\overline{g}_{\epsilon},r_{\epsilon},\phi_{\epsilon}\big)$ imply that the solution also satisfies weighted $C^3$ estimates with respect to the Bondi coordinates $(u,r_{\epsilon}).$ Moreover, using \eqref{n to double null}-\eqref{dr2 to double null} and the $C^1$ difference estimates \eqref{C1 r epsilon diff double null}-\eqref{C1 phi epsilon diff double null}, we get that the solution satisfies $C^1$ difference estimates with respect to Bondi coordinates. By also using the estimates \eqref{Bondi gamma diff RI}-\eqref{Bondi drn phi diff RI} on the curve $\mathcal{C}_{\epsilon},$ one can then obtain the following $C^2$ difference estimates with respect to Bondi coordinates, for any $0\leq i\leq 2,\ 1\leq j\leq 2$:
    \begin{align}
        \big|\partial^i_{r_{\epsilon}}\gamma_{\epsilon}\big(u,r_{\epsilon}(u,V)\big)-\partial^i_{r}\gamma\big(u,r(u,V)\big)\big|&\lesssim\epsilon|u|^{-2-i-\eta}+\epsilon|V|\cdot|u|^{-10},\label{Bondi gamma diff RII}\\
        \big|\overline{\gamma}_{\epsilon}\big(u,r_{\epsilon}(u,V)\big)-\overline{\gamma}\big(u,r(u,V)\big)\big|&\lesssim\epsilon|u|^{2-\eta},\label{Bondi gamma bar diff RII}\\
        \big|\partial^j_{r_{\epsilon}}\overline{\gamma}_{\epsilon}\big(u,r_{\epsilon}(u,V)\big)-\partial^j_{r}\overline{\gamma}\big(u,r(u,V)\big)\big|&\lesssim\epsilon|u|^{-j-\eta}+\epsilon|V|\cdot|u|^{-10},\label{Bondi dr gamma bar diff RII}\\
        \big|\partial^j_{r_{\epsilon}}\phi_{\epsilon}\big(u,r_{\epsilon}(u,V)\big)-(1-\epsilon)\partial^j_{r}\phi\big(u,r(u,V)\big)\big|&\lesssim\epsilon|u|^{-j-\eta}+\epsilon|V|\cdot|u|^{-10},\label{Bondi dr phi diff RII}\\
        \big|n\phi_{\epsilon}\big(u,r_{\epsilon}(u,V)\big)-(1-\epsilon)n\phi\big(u,r(u,V)\big)\big|&\lesssim\epsilon|u|^{1-\alpha-\eta},\label{Bondi n phi diff RII}\\
        \big|\partial_{r_{\epsilon}}n\phi_{\epsilon}\big(u,r_{\epsilon}(u,V)\big)-(1-\epsilon)\partial_{r}n\phi\big(u,r(u,V)\big)\big|&\lesssim\epsilon|u|^{-2-\eta}+\epsilon|V|\cdot|u|^{-10}.\label{Bondi drn phi diff RII}
    \end{align}
    The only additional transport estimate needed that does not follow directly from \eqref{C1 r epsilon diff double null}-\eqref{C1 gamma epsilon diff double null} is \eqref{Bondi dr phi diff RII} for $j=2.$ Similarly to the proof of \eqref{C1 phi epsilon diff double null}, the integrating factor present in the transport equation satisfied by $\partial^2_{r_{\epsilon}}\phi_{\epsilon}\big(u,r_{\epsilon}(u,V)\big)-(1-\epsilon)\partial^2_{r}\phi\big(u,r(u,V)\big)$ ensures that the contribution from the boundary term on $\mathcal{C}_{\epsilon}$ carries a positive power of $|V|.$ Moreover, the inhomogeneous terms are dealt with using the already established $C^1$ difference estimates. We also note that throughout \eqref{Bondi gamma bar diff RII}-\eqref{Bondi drn phi diff RII}, the terms with $|V|$ weights can be significantly improved, but they suffice for our purposes, since in a region where $|V|$ is sufficiently small relative to $|u|,$ the rates are at most $|u|^{-\eta}$ worse than the bounds satisfied by $\big(\gamma,\overline{\gamma},\phi\big)$.

    Finally, a similar argument to that in the proof of \Cref{region I epsilon proposition} shows that the characteristic data induced by $\big(\overline{g}_{\epsilon},r_{\epsilon},\phi_{\epsilon}\big)$ on $C_{\mathrm{in}}^+\cap\mathcal{R}^{II}_{\epsilon}\cap\{v\leq v_{\epsilon}\}$ converges to the characteristic data induced by $\big(\overline{g},r,\phi\big)$. More precisely, there exists a constant $C(n,|\Lambda|,|u_{\mathrm{in}}|)>0,$ such that for any $(u_{\mathrm{in}},r)\in\mathcal{R}^{II}_{\epsilon}\cap\{v\leq v_{\epsilon}\}$ and $0\leq i\leq2:$
\begin{equation}\label{C_in RII difference}
    \left|\partial_{r_{\epsilon}}^i\phi_{\epsilon}(u_{\mathrm{in}},r)-\partial_r^i\phi(u_{\mathrm{in}},r)\right|\leq C(n,|\Lambda|,|u_{\mathrm{in}}|)\epsilon.
\end{equation}
The estimate \eqref{C_in RII difference} follows from \eqref{difference in Bondi}, \eqref{Bondi dr phi diff RII}, and the $C^3$ estimates for $\phi_{\epsilon}$.
\end{proof}

\subsubsection{The region $\mathcal{R}^{II}_{\epsilon}\cap\{v\geq v_{\epsilon}\}$}\label{region II epsilon part 2 section}

We write $V_{\epsilon}:=-|v_{\epsilon}|^{\frac{1}{2n}}$, so that the region $\mathcal{R}^{II}_{\epsilon}\cap\{v\geq v_{\epsilon}\}$ is given by $u_{\mathrm{in}}\leq u\leq u_{\epsilon}$ and $V_{\epsilon}\leq V\leq0$. We prove existence and quantitative estimates for the perturbed solution $\big(\overline{g}_{\epsilon},r_{\epsilon},\phi_{\epsilon}\big)$ in this region.

\begin{proposition}\label{region II epsilon part 2 proposition}
    The solution $\big(\mathcal{Q}_{\epsilon},\overline{g}_{\epsilon},r_{\epsilon},\phi_{\epsilon}\big)$ exists in the region $\mathcal{R}^{II}_{\epsilon}\cap\{v\geq v_{\epsilon}\}$ and satisfies $C^3$ quantitative estimates, both with respect to the double null coordinates $(u,\tilde{V})$ and the Bondi coordinates $(u,r_{\epsilon})$, where $\tilde{V}$ is defined in \eqref{definition of tilde V}. Moreover, the difference between the solutions $\big(\overline{g}_{\epsilon},r_{\epsilon},\phi_{\epsilon}\big)$ and $\big(\overline{g},r,\phi\big)$ satisfies the weighted $C^2$ estimates \eqref{Bondi gamma diff RII 2}-\eqref{Bondi drn phi diff RII 2} with respect to Bondi coordinates in the region $\mathcal{R}^{II}_{\epsilon}\cap\{v\geq v_{\epsilon}\}$, and the weighted $C^2$ estimates \eqref{Bondi gamma diff C0-}-\eqref{Bondi drn phi diff C0-} on the ingoing cone $C_{0}^-\cap\mathcal{R}^{II}_{\epsilon}$. Finally, on $C_{\mathrm{in}}^+\cap\mathcal{R}^{II}_{\epsilon}\cap\{v\geq v_{\epsilon}\},$ the characteristic data induced by the solution $\big(\overline{g}_{\epsilon},r_{\epsilon},\phi_{\epsilon}\big)$ converges in $C^2$ to the characteristic data induced by the solution $\big(\overline{g},r,\phi\big)$.
\end{proposition}
\begin{proof}
    We outline the steps of the proof, which adapts the argument of \Cref{second region section}. Firstly, we cannot use the approximate solution in \Cref{approximate solution II section} directly, so we must adapt the construction to the current region. We then use a similar argument to \Cref{bootstrap argument II section} to prove existence of the perturbed solution in the region $\mathcal{R}^{II}_{\epsilon}\cap\{v\geq v_{\epsilon}\}$. As explained below, we introduce a suitable outgoing coordinate $\tilde{V},$ and establish $C^3$ pointwise estimates for the solution $\big(\overline{g}_{\epsilon},r_{\epsilon},\phi_{\epsilon}\big)$. Finally, we prove difference estimates and conclude convergence at the level of the initial data.
    
    We remark that in view of \Cref{non collapsing data on uepsilon definition}, the solution $\big(\overline{g}_{\epsilon},r_{\epsilon},\phi_{\epsilon}\big)$ is regular on $C_{\epsilon}^+$ with respect to the $V$ coordinate. On the other hand, the coordinate $V^\epsilon$ used in the region $\mathcal{R}^{II}_{\epsilon}\cap\{v\leq v_{\epsilon}\}$ becomes singular at $C_0^-.$ This is not surprising in view of \Cref{smoothness conditions section}, since $V^\epsilon$ is adapted to the constant $c_{\epsilon},$ which does not satisfy \eqref{definition of c}. For higher order pointwise estimates, it will be convenient to work with respect to double null coordinates $(u,\tilde{V})$, where $\tilde{V}$ is defined in \eqref{definition of tilde V}.
    
    We note that the choice $|u_{\epsilon}|^{-2\epsilon}=4$ implies:
    \begin{equation}\label{epsilon log u is like 1}
        |V_{\epsilon}|\sim|u_{\epsilon}|^{\frac{c_{\epsilon}^2+2}{2n}},\ \epsilon\big|\log|u|\big|\lesssim1.
    \end{equation}
    In particular, the powers of $|u|$ whose exponents differ by $O(\epsilon)$ are uniformly comparable in the region $\mathcal{R}^{II}_{\epsilon}\cap\{v\geq v_{\epsilon}\}$. We will also use the fact that:
    \begin{equation}\label{sim needed for gamma estimate}
        |u|^{c_{\epsilon}^2+2}+|V|^{(2n-1)(1-\epsilon)^2}\sim |u|^{c^2+2}+|V|^{2n-1}.
    \end{equation}

    {\textit{Step 1. Approximate solution.} Similarly to \Cref{second region section}, the key step in proving estimates on the solution $\big(\overline{g}_{\epsilon},r_{\epsilon},\phi_{\epsilon}\big)$ is the construction of an approximate solution $\big(r_{a,\epsilon},(\partial_Vr)_{a,\epsilon},\gamma_{a,\epsilon},\phi_{a,\epsilon}\big)$. We first set $r_{a,\epsilon}=-u/2.$ By carrying out the same derivation as in \Cref{approximate solution II section}, we define for all $(u,V)\in[u_{\mathrm{in}},u_{\epsilon}]\times[V_{\epsilon},0]:$
    \begin{align}
    \frac{|u|^{c_{\epsilon}^2}}{\gamma_{a,\epsilon}(u,V)}&=\frac{|u_{\epsilon}|^{c_{\epsilon}^2}}{\gamma_{\epsilon}(u_{\epsilon},V)}+\frac{|\Lambda|}{4(c_{\epsilon}^2+2)}\left(|u|^{c_{\epsilon}^2+2}-|u_{\epsilon}|^{c_{\epsilon}^2+2}\right),\label{gamma a,epsilon RII 2}\\
    (\partial_Vr)_{a,\epsilon}(u,V)&=\partial_Vr(u_{\epsilon},V)\frac{\gamma_{\epsilon}(u_{\epsilon},V)}{\gamma_{a,\epsilon}(u,V)}\frac{|u|^{c_{\epsilon}^2}}{|u_{\epsilon}|^{c_{\epsilon}^2}}.
    \label{dVr a,epsilon RII 2}
    \end{align}
    We note that the quantities defined are regular at $V=0$, agree with the prescribed values of $\gamma_{\epsilon}$ and $\partial_Vr_{\epsilon}$ on $C_{\epsilon}^+$, and satisfy the following equations:
    \begin{equation}\label{eqts for approx quantities RII 2}
        \partial_u\gamma_{a,\epsilon}=\frac{1}{|u|}\cdot\gamma_{a,\epsilon}\cdot\left(\frac{|\Lambda|}{4}|u|^2\gamma_{a,\epsilon}-c_\epsilon^2\right),\ \partial_u\log(\partial_Vr)_{a,\epsilon}=-\frac{|\Lambda|}{4}|u|\gamma_{a,\epsilon}.
    \end{equation}
    Using \Cref{non collapsing data on uepsilon definition}, equations \eqref{formula for gamma epsilon on uepsilon}, \eqref{C0 estimates II}, and the choice of $u_{\epsilon}$, we obtain:
    \begin{equation}\label{estimates for approx quantities RII 2}
    \frac{|u|^{c_{\epsilon}^2}}{\gamma_{a,\epsilon}(u,V)}\sim (\partial_Vr)_{a,\epsilon}(u,V)\sim |V|^{(2n-1)(1-\epsilon)^2}+|u|^{c_{\epsilon}^2+2}.
    \end{equation}
    Finally, we define $\phi_{a,\epsilon}$ as the solution of the equation $2\partial_u\partial_V\phi_{a,\epsilon}=|u|^{-1}\partial_V\phi_{a,\epsilon},$ with initial data on $\{V=V_{\epsilon}\}$ and $C_{\epsilon}^+$ given by $\phi_{\epsilon}.$ We compute that:
    \begin{equation}\label{phi a,epsilon RII 2}
        \phi_{a,\epsilon}(u,V)=\phi_\epsilon(u,V_\epsilon)+\sqrt{\frac{|u_\epsilon|}{|u|}}\big(\phi_\epsilon(u_\epsilon,V)-\phi_\epsilon(u_\epsilon,V_\epsilon)\big).
    \end{equation}}
    
    {\textit{Step 2. Bootstrap argument.} Using a similar bootstrap argument to the one in \Cref{bootstrap argument II section}, one can establish the following estimates for any $(u,V)\in[u_{\mathrm{in}},u_{\epsilon}]\times[V_{\epsilon},0]:$
    \begin{align}
        \int_{V_{\epsilon}}^{V}\big(\partial_{V}\phi_{\epsilon}-\partial_{V}\phi_{a,\epsilon}\big)^2(u,{V}')d{V}'+\int_u^{u_{\epsilon}}&\int_{{V}_{\epsilon}}^{V}\frac{1}{|u'|}\big(\partial_{V}\phi_{\epsilon}-\partial_{V}\phi_{a,\epsilon}\big)^2(u',{V}')d{V}'du'\lesssim|u|^{2+\frac{4n-1}{8n^2}-2\eta},\label{A1 dispersion}\\
        \int_u^{u_{\epsilon}}|u'|^{c^2}\big(\partial_u\phi_{\epsilon}-\partial_u\phi_{a,\epsilon}\big)^2(u',{V})du'&\lesssim|u|^{\frac{5n-1}{4n^2}-2\eta},\label{A2 dispersion}\\
        \bigg|\frac{|u|^{c^2_{\epsilon}}}{\gamma_{\epsilon}(u,V)}-\frac{|u|^{c^2_{\epsilon}}}{\gamma_{a,\epsilon}(u,V)}\bigg|&\lesssim|u|^{2-\alpha-\eta}\big(|V|^{(2n-1)(1-\epsilon)^2}+|u|^{c_{\epsilon}^2+2}\big),\label{A3 dispersion}\\
        \Big|\partial_Vr_{\epsilon}-\big(\partial_Vr\big)_{a,\epsilon}\Big|&\lesssim|u|^{2-\alpha-\eta}\big(|V|^{(2n-1)(1-\epsilon)^2}+|u|^{c_{\epsilon}^2+2}\big).\label{A4 dispersion}
    \end{align}
    Once again, the argument is very similar to the bootstrap argument in \Cref{bootstrap argument II section}, so we do not repeat it here. The first two bootstrap assumptions can be improved using energy estimates for the wave equation, as in \Cref{energy estimates II section}. The third bootstrap assumption can be improved by integrating the equation satisfied by $\partial_uf_{\epsilon},$ where $f_{\epsilon}(u,V)=\gamma_{\epsilon}(u,V)/\gamma_{\epsilon}\big(u,V_{\epsilon}\big).$ Finally, the fourth bootstrap assumption can be improved using the $\partial_u$ equation satisfied by $\log\partial_Vr_{\epsilon}.$}

    {\textit{Step 3. Renormalized outgoing coordinate.} In order to obtain the needed pointwise estimates below, we first renormalize the outgoing coordinate, which will be essential for higher derivative estimates. With respect to the original $V$ coordinate, the equation \eqref{formula for gamma epsilon on uepsilon} and the fact that $r_{\epsilon}=r$ on $C_{\epsilon}^+$ imply that:
    \begin{equation}\label{bad relation between lapses on C epsilon}
        \partial_V\log\overline{\Omega}_{\epsilon}^2(u_{\epsilon},V)=\partial_V\log\overline{\Omega}^2(u_{\epsilon},V)-\epsilon(2-\epsilon)\partial_V\log\gamma(u_{\epsilon},V).
    \end{equation}
    It is convenient to remove the last term on the RHS of \eqref{bad relation between lapses on C epsilon} from the data on $C_{\epsilon}^+$ by defining the renormalized outgoing coordinate $\tilde{V}$ for $V\in[V_{\epsilon},0]$:
    \begin{equation}\label{definition of tilde V}
        \tilde{V}(V)=\int_0^V\left[\frac{2|u_{\epsilon}|^{c^2}}{\gamma\big(u_{\epsilon},v(V')\big)}\right]^{\epsilon(2-\epsilon)}dV'.
    \end{equation}
    We also denote $\tilde{V}_{\epsilon}=\tilde{V}(V_{\epsilon}).$ We note that our choice of $u_{\epsilon}$ implies that $\tilde{V}\sim V$ and $\frac{d\tilde{V}}{dV}\sim1,$ uniformly in $\epsilon.$ We denote by $\tilde{\Omega}_{\epsilon}^2$ the lapse function with respect to the $(u,\tilde{V})$ coordinates. On $C_{\epsilon}^+\cap\{V\in[V_{\epsilon},0]\}$ we have by \eqref{formula for gamma epsilon on uepsilon}:
    \begin{equation}\label{relation between lapses on C epsilon}
        \tilde{\Omega}_{\epsilon}^2(u_{\epsilon},\tilde{V})=|u_{\epsilon}|^{-\epsilon c^2(2-\epsilon)}\overline{\Omega}^2\big(u_{\epsilon},V(\tilde{V})\big).
    \end{equation}
    In particular, the first factor on the RHS of \eqref{relation between lapses on C epsilon} is independent of $V,$ so we also get that:
    \[\partial_{\tilde{V}}\log\tilde{\Omega}_{\epsilon}^2(u_{\epsilon},\tilde{V})=\frac{dV}{d\tilde{V}}\cdot\partial_{V}\log\overline{\Omega}^2\big(u_{\epsilon},V(\tilde{V})\big),\]
    which should be contrasted with \eqref{bad relation between lapses on C epsilon}.}

    {\textit{Step 4. Pointwise estimates.} We outline the $C^3$ estimates satisfied by the solution $\big(\overline{g}_{\epsilon},r_{\epsilon},\phi_{\epsilon}\big)$ with respect to the double null coordinates $(u,\tilde{V}),$ then express these estimates with respect to the Bondi coordinates $(u,r_{\epsilon})$ as well. Since $\tilde{V}\sim V,$ the estimates \eqref{A1 dispersion}-\eqref{A4 dispersion} obtained by the bootstrap argument also hold with respect to the new coordinate $\tilde{V}.$ An analogous argument to the proof of the $C^1_{u,V}$ estimates in \Cref{pointwise estimates II section} shows that for all $(u,\tilde{V})\in[u_{\mathrm{in}},u_{\epsilon}]\times[\tilde{V}_{\epsilon},0]:$
    \begin{align}
    \partial_{\tilde V}r_{\epsilon}&\sim |u|^{c^2+2}+|\tilde{V}|^{2n-1},\ \gamma_{\epsilon}\sim\frac{|u|^{c^2}}{|u|^{c^2+2}+|\tilde{V}|^{2n-1}},\ \tilde\Omega_{\epsilon}^2\sim |u|^{c^2},\label{geometry RII 2}\\
    |\partial_{\tilde V}\phi_{\epsilon}|&\lesssim |u|^{c^2+1}+|\tilde{V}|^{n-1}|u|^{-1/2},\label{dV phi RII 2}\\
    |\partial_{\tilde V}\log\tilde\Omega_{\epsilon}^2|&\lesssim |u|^{c^2+1}+|\tilde{V}|^{n-1-\frac{n}{c^2+2}},\label{dV lapse RII 2}\\
    |\partial_{\tilde V}^2r_{\epsilon}|&\lesssim |u|^{2c^2+3}+|u|^{c^2+2}|\tilde{V}|^{n-1-\frac{n}{c^2+2}}+|\tilde{V}|^{2n-2},\label{dV2 r RII 2}
\end{align}
    where we also used the fact that $|V|^{\frac{2n}{c^2+2}}\sim\big|u_{\mathcal{C}}(V)\big|$ for $V(\tilde{V}).$

    In order to prove higher order estimates, we use the fact that for all $\tilde{V}\in[\tilde{V}_{\epsilon},0]$:
    \begin{equation}\label{d2V and d3V}
        \bigg|\frac{d^2V}{d\tilde{V}^2}\bigg|\lesssim\epsilon \partial_{\tilde{V}}\log \gamma(u_{\epsilon},\tilde{V}),\ \bigg|\frac{d^3V}{d\tilde{V}^3}\bigg|\lesssim\epsilon \big|\partial_{\tilde{V}}^2\log \gamma(u_{\epsilon},\tilde{V})\big|+\epsilon^2\big|\partial_{\tilde{V}}\log \gamma(u_{\epsilon},\tilde{V})\big|^2.
    \end{equation}

    Similarly to the proof of the higher order pointwise estimates in \Cref{pointwise estimates II section}, one can show for all $(u,\tilde{V})\in[u_{\mathrm{in}},u_{\epsilon}]\times[\tilde{V}_{\epsilon},0]:$
    \begin{align}
        |\partial_{\tilde V}^2\phi_{\epsilon}|&\lesssim |u|^{2c^2+2}+|V|^{n-2}|u|^{-1/2},\label{dV2 phi RII 2}\\
        |\partial_{\tilde V}^2\log\tilde\Omega_{\epsilon}^2|&\lesssim |u|^{2c^2+2}+|V|^{n-2-\frac{n}{c^2+2}},\label{dV2 lapse RII 2}\\
        |\partial_{\tilde V}^3r_{\epsilon}|&\lesssim |u|^{3c^2+4}+|u|^{c^2+2}|V|^{n-2-\frac{n}{c^2+2}}+|V|^{2n-3},\label{dV3 r RII 2}\\
        |\partial_{\tilde V}^3\phi_{\epsilon}|&\lesssim |u|^{3c^2+3}+|V|^{n-3}|u|^{-1/2}+|V|^{n-2-\frac{n}{c^2+2}}|u|^{c^2+1}.\label{dV3 phi RII 2}
    \end{align}
    Moreover, one can also establish estimates for $\partial_{\tilde V}^3\log\tilde\Omega_{\epsilon}^2$ and $\partial_{\tilde V}^4r_{\epsilon}$, but these do not play a role in the derivation of the Bondi estimates stated below.

    We can now convert the estimates \eqref{geometry RII 2}-\eqref{dV2 r RII 2} and \eqref{dV2 phi RII 2}-\eqref{dV3 phi RII 2} to the Bondi coordinates $(u,r_{\epsilon})$ using \eqref{n to double null}-\eqref{dr3 to double null}. For $1\leq j\leq3$, we have that for any $(u,\tilde{V})\in[u_{\mathrm{in}},u_{\epsilon}]\times[\tilde{V}_{\epsilon},0]:$
    \begin{align}
    \left|\partial_{r_{\epsilon}}^j\gamma_{\epsilon}\big(u,r_{\epsilon}(u,\tilde V)\big)\right|&\lesssim |u|^{-2-j}+|\tilde V|^{1/2}|u|^{-20},\label{Bondi gamma RII 2}\\
    \left|\partial_{r_{\epsilon}}^j\overline\gamma_{\epsilon}\big(u,r_{\epsilon}(u,\tilde V)\big)\right|&\lesssim |u|^{-j}+|\tilde V|^{1/2}|u|^{-20},
    \ \left|\overline\gamma_{\epsilon}\big(u,r_{\epsilon}(u,\tilde V)\big)\right|\lesssim1,\label{Bondi gamma bar RII 2}\\
    \left|\partial_{r_{\epsilon}}^j\phi_{\epsilon}\big(u,r_{\epsilon}(u,\tilde V)\big)\right|&\lesssim |u|^{-j}+|\tilde V|^{1/2}|u|^{-20},\label{Bondi phi RII 2}\\
    \left|\partial_{r_{\epsilon}}^j n\phi_{\epsilon}\big(u,r_{\epsilon}(u,\tilde V)\big)\right|&\lesssim |u|^{-1-j}+|\tilde V|^{1/2}|u|^{-20},
    \ \left|n\phi_{\epsilon}\big(u,r_{\epsilon}(u,\tilde V)\big)\right|\lesssim|u|^{-1}.\label{Bondi nphi RII 2}
    \end{align}
    Similarly to the proof of \Cref{region II epsilon part 1 proposition}, we note that throughout \eqref{Bondi gamma RII 2}-\eqref{Bondi nphi RII 2}, the terms with $|\tilde{V}|^{1/2}$ weights can be significantly improved, but they suffice for our purposes. Moreover, the term $|\tilde{V}|^{1/2}$ is justified by the fact that $n-2-\frac{n}{c^2+2}>\frac{1}{2}$ for $n\geq4$, but it can also be improved.}

    {\textit{Step 5. Difference estimates.} We establish $C^2$ difference estimates with respect to Bondi coordinates. Compared to our argument in the proof of \Cref{region II epsilon part 1 proposition}, the present case is greatly simplified by the fact that the region $\mathcal{R}^{II}_{\epsilon}\cap\{V\geq V_{\epsilon}\}$ is a thin strip of width $|V_{\epsilon}|.$ Thus, we can simply obtain $C^2$ difference estimates by using the $C^3$ bounds \eqref{Bondi gamma RII 2}-\eqref{Bondi nphi RII 2} and the $C^2$ difference estimates \eqref{Bondi gamma diff RII}-\eqref{Bondi drn phi diff RII} for $V=V_{\epsilon}.$ For example, we use the fact that our choice of $u_{\epsilon}$ implies that $|\tilde{V}_{\epsilon}|^{1/2}\lesssim\epsilon,$ together with \eqref{Bondi gamma diff RII}, \eqref{geometry RII 2}, and \eqref{Bondi gamma RII 2}, to get that for any $(u,\tilde{V})\in[u_{\mathrm{in}},u_{\epsilon}]\times[\tilde{V}_{\epsilon},0]:$
\begin{align*}
    \big|\gamma_{\epsilon}\big(u,r_{\epsilon}(u,\tilde{V})\big)-\gamma\big(u,r(u,\tilde{V})\big)\big|
    \lesssim&\big|\gamma_{\epsilon}\big(u,r_{\epsilon}(u,\tilde{V}_{\epsilon})\big)-\gamma\big(u,r(u,\tilde{V}_{\epsilon})\big)\big|\\&+|\tilde{V}_{\epsilon}|\cdot\sup_{\tilde{V}'\in[\tilde{V}_{\epsilon},0]}\Big(\big|\partial_r\gamma_{\epsilon}\partial_{\tilde{V}}r_{\epsilon}(u,\tilde{V}')\big|+\big|\partial_r\gamma\partial_{\tilde{V}}r(u,\tilde{V}')\big|\Big)\\
    \lesssim&\epsilon|u|^{-2-\eta}+\epsilon|\tilde{V}_{\epsilon}|\cdot|u|^{-20}.
\end{align*}
Using a similar argument, we obtain in general that for $0\leq i\leq 2,\ 1\leq j\leq 2$ and $(u,\tilde{V})\in[u_{\mathrm{in}},u_{\epsilon}]\times[\tilde{V}_{\epsilon},0]:$
\begin{align}
    \left|\partial_{r_{\epsilon}}^i\gamma_{\epsilon}\big(u,r_{\epsilon}(u,\tilde{V})\big)-\partial_r^i\gamma\big(u,r(u,\tilde{V})\big)\right|&\lesssim\epsilon|u|^{-2-i-\eta}+\epsilon|\tilde{V}_{\epsilon}|\cdot|u|^{-20},\label{Bondi gamma diff RII 2}\\
    \left|\overline\gamma_{\epsilon}\big(u,r_{\epsilon}(u,\tilde{V})\big)-\overline\gamma\big(u,r(u,\tilde{V})\big)\right|&\lesssim\epsilon|u|^{2-\eta},\label{Bondi gamma bar diff RII 2}\\
    \left|\partial_{r_{\epsilon}}^j\overline\gamma_{\epsilon}\big(u,r_{\epsilon}(u,\tilde{V})\big)-\partial_r^j\overline\gamma\big(u,r(u,\tilde{V})\big)\right|&\lesssim\epsilon|u|^{-j-\eta}+\epsilon|\tilde{V}_{\epsilon}|\cdot|u|^{-20},\label{Bondi dr gamma bar diff RII 2}\\
    \left|\partial_{r_{\epsilon}}^j\phi_{\epsilon}\big(u,r_{\epsilon}(u,\tilde{V})\big)-(1-\epsilon)\partial_r^j\phi\big(u,r(u,\tilde{V})\big)\right|&\lesssim\epsilon|u|^{-j-\eta}+\epsilon|\tilde{V}_{\epsilon}|\cdot|u|^{-20},\label{Bondi dr phi diff RII 2}\\
    \left|n\phi_{\epsilon}\big(u,r_{\epsilon}(u,\tilde{V})\big)-(1-\epsilon)n\phi\big(u,r(u,\tilde{V})\big)\right|&\lesssim\epsilon|u|^{1-\alpha-\eta},\label{Bondi n phi diff RII 2}\\
    \left|\partial_{r_{\epsilon}}n\phi_{\epsilon}\big(u,r_{\epsilon}(u,\tilde{V})\big)-(1-\epsilon)\partial_r n\phi\big(u,r(u,\tilde{V})\big)\right|&\lesssim\epsilon|u|^{-2-\eta}+\epsilon|\tilde{V}_{\epsilon}|\cdot|u|^{-20}.\label{Bondi drn phi diff RII 2}
\end{align}
Furthermore, we can show that on $C_0^-\cap\mathcal{R}_{\epsilon}^{II}$ the second terms on the RHS of \eqref{Bondi gamma diff RII 2}-\eqref{Bondi drn phi diff RII 2} are not necessary. Thus, we show that for $0\leq i\leq 2,\ 1\leq j\leq 2$ and $u\in[u_{\mathrm{in}},u_{\epsilon}]:$ 
\begin{align}
    \left|\partial_{r_{\epsilon}}^i\gamma_{\epsilon}\big(u,r_{\epsilon}(u,0)\big)-\partial_r^i\gamma\big(u,r(u,0)\big)\right|&\lesssim\epsilon|u|^{-2-i-\eta},\label{Bondi gamma diff C0-}\\
    \left|\overline\gamma_{\epsilon}\big(u,r_{\epsilon}(u,0)\big)-\overline\gamma\big(u,r(u,0)\big)\right|&\lesssim\epsilon|u|^{2-\eta},\label{Bondi gamma bar diff C0-}\\
    \left|\partial_{r_{\epsilon}}^j\overline\gamma_{\epsilon}\big(u,r_{\epsilon}(u,0)\big)-\partial_r^j\overline\gamma\big(u,r(u,0)\big)\right|&\lesssim\epsilon|u|^{-j-\eta},\label{Bondi dr gamma bar diff C0-}\\
    \left|\partial_{r_{\epsilon}}^j\phi_{\epsilon}\big(u,r_{\epsilon}(u,0)\big)-(1-\epsilon)\partial_r^j\phi\big(u,r(u,0)\big)\right|&\lesssim\epsilon|u|^{-j-\eta},\label{Bondi dr phi diff C0-}\\
    \left|n\phi_{\epsilon}\big(u,r_{\epsilon}(u,0)\big)-(1-\epsilon)n\phi\big(u,r(u,0)\big)\right|&\lesssim\epsilon|u|^{1-\alpha-\eta},\label{Bondi n phi diff C0-}\\
    \left|\partial_{r_{\epsilon}}n\phi_{\epsilon}\big(u,r_{\epsilon}(u,0)\big)-(1-\epsilon)\partial_r n\phi\big(u,r(u,0)\big)\right|&\lesssim\epsilon|u|^{-2-\eta}.\label{Bondi drn phi diff C0-}
\end{align}
We prove the estimate \eqref{Bondi gamma diff C0-} for $i=0,$ and note that the same argument works for the rest of the estimates. For $|u|^{20-2-\eta}\geq|\tilde{V}_{\epsilon}|,$ the estimate follows directly from \eqref{Bondi gamma diff RII 2} with $i=0$ and $\tilde{V}=0.$ On the other hand, for $|u|^{20-2-\eta}<|\tilde{V}_{\epsilon}|,$ we have by our choice of $u_{\epsilon}$ that $|u|^{\eta}\lesssim\epsilon,$ so \eqref{C0 estimates II} and \eqref{geometry RII 2} imply that:
\[\big|\gamma_{\epsilon}\big(u,r_{\epsilon}(u,0)\big)-\gamma\big(u,r(u,0)\big)\big|\lesssim\big|\gamma_{\epsilon}\big(u,r_{\epsilon}(u,0)\big)\big|+\big|\gamma\big(u,r(u,0)\big)\big|\lesssim|u|^{-2}\lesssim\epsilon|u|^{-2-\eta},\]
which completes the proof of \eqref{Bondi gamma diff C0-} for $i=0.$}

    {\textit{Step 6. Convergence on $C_{\mathrm{in}}^+$.} Once again, a similar argument to that in the proof of \Cref{region I epsilon proposition} and \Cref{region II epsilon part 1 proposition} shows that the characteristic data induced by $\big(\overline{g}_{\epsilon},r_{\epsilon},\phi_{\epsilon}\big)$ on $C_{\mathrm{in}}^+\cap\mathcal{R}^{II}_{\epsilon}\cap\{v\geq v_{\epsilon}\}$ converges to the characteristic data induced by $\big(\overline{g},r,\phi\big)$. This follows because there exists a constant $C(n,|\Lambda|,|u_{\mathrm{in}}|)>0,$ such that for any $(u_{\mathrm{in}},r)\in\mathcal{R}^{II}_{\epsilon}\cap\{v\geq v_{\epsilon}\}$ and $0\leq i\leq2:$
    \begin{equation}\label{C_in RII difference 2}
        \left|\partial_{r_{\epsilon}}^i\phi_{\epsilon}(u_{\mathrm{in}},r)-\partial_r^i\phi(u_{\mathrm{in}},r)\right|\leq C(n,|\Lambda|,|u_{\mathrm{in}}|)\epsilon,
    \end{equation}
    which follows from \eqref{difference in Bondi}, \eqref{Bondi phi RII 2}, and \eqref{Bondi dr phi diff RII 2}.}
\end{proof} 

We conclude this section with a remark regarding $C^1$ difference estimates in double null coordinates on $C_0^-\cap\mathcal{R}_{\epsilon}^{II}$, which will be used below in \Cref{noncollapsing exterior region section}.
\begin{remark}
    Using \eqref{Bondi gamma bar diff C0-} and \eqref{Bondi n phi diff RII 2}, one can obtain $C^1$ difference estimates in double null coordinates as well. Restricted to $C_0^-\cap\mathcal{R}_{\epsilon}^{II}$, we have the following bounds:
\begin{align}
    \big|r_\epsilon(u,0)-r(u,0)\big|&\lesssim\epsilon|u|^{c^2+2-\eta},\ \big|\partial_{\tilde V}r_\epsilon(u,0)-\partial_Vr(u,0)\big|\lesssim\epsilon|u|^{c^2+2-\eta},\label{r double null difference on C0-}\\
    \big|\partial_{\tilde V}\phi_\epsilon(u,0)-(1-\epsilon)\partial_V\phi(u,0)\big|&\lesssim\epsilon|u|^{c^2+1-\eta},\ \big|\partial_{\tilde V}\gamma_\epsilon(u,0)-\partial_V\gamma(u,0)\big|\lesssim\epsilon|u|^{c^2-1-\eta}.\label{phi double null difference on C0-}
\end{align}
    These estimates will be used for proving difference estimates in the exterior region in \Cref{noncollapsing exterior region section}.
\end{remark}

\subsection{The exterior region}\label{noncollapsing exterior region section}
The last step in the proof of \Cref{main noncollapsing proposition} is showing that the perturbed solutions $\big(\overline{g}_{\epsilon},r_{\epsilon},\phi_{\epsilon}\big)$ exist in the exterior region $\mathcal{R}^{\mathrm{Ext}}_{\epsilon}$ and that the characteristic data induced on the outgoing cone $C_{\mathrm{in}}^+\cap\mathcal{R}^{\mathrm{Ext}}_{\epsilon}$ converges to the characteristic data induced by $\big(\overline{g},r,\phi\big)$. We extend the coordinate $\tilde V$ to the exterior region $\mathcal{R}^{\mathrm{Ext}}_{\epsilon}$, so that it satisfies \eqref{definition of tilde V} for $V\in[0,V_0].$ We also denote $\tilde{V}_0=\tilde{V}(V_0).$ We use the estimates in \Cref{main proposition exterior region} satisfied by $\gamma$ and its derivatives on $C_{\epsilon}^+\cap\mathcal{R}^{\mathrm{Ext}}_{\epsilon}$ to obtain that the coordinate $\tilde{V}$ satisfies the following bounds in $\mathcal{R}^{\mathrm{Ext}}_{\epsilon}$:
    \begin{equation}\label{bounds for tilde V exterior}
        \frac{dV}{d\tilde{V}}\sim1,\ \bigg|\frac{d^2V}{d\tilde{V}^2}\bigg|\lesssim|u_{\epsilon}|^{c^2+1},\ \bigg|\frac{d^3V}{d\tilde{V}^3}\bigg|\lesssim|u_{\epsilon}|^{2c^2+2}.
    \end{equation}

    We state the main result of this section, which together with the results in \Cref{noncollapsing interior region section} completes the proof of \Cref{main noncollapsing proposition}.
\begin{proposition}\label{exterior region epsilon proposition}
    The solution $\big(\mathcal{Q}_{\epsilon},\overline{g}_{\epsilon},r_{\epsilon},\phi_{\epsilon}\big)$ exists in the region $\mathcal{R}^{\mathrm{Ext}}_{\epsilon}$ and satisfies weighted $C^3$ estimates, both with respect to the double null coordinates $(u,\tilde{V})$ and the Bondi coordinates $(u,r_{\epsilon})$. Moreover, the difference between the solutions $\big(\overline{g}_{\epsilon},r_{\epsilon},\phi_{\epsilon}\big)$ and $\big(\overline{g},r,\phi\big)$ satisfies weighted $C^2$ estimates with respect to Bondi coordinates. Finally, on $C_{\mathrm{in}}^+\cap\mathcal{R}^{\mathrm{Ext}}_{\epsilon}$, the characteristic data induced by the solution $\big(\overline{g}_{\epsilon},r_{\epsilon},\phi_{\epsilon}\big)$ converges in $C^2$ to the characteristic data induced by the solution $\big(\overline{g},r,\phi\big)$.
\end{proposition}
\begin{proof}
    The first step of the proof is to show that the solution $\big(\overline{g}_{\epsilon},r_{\epsilon},\phi_{\epsilon}\big)$ exists and satisfies $C^3$ estimates in the region $\mathcal{R}^{\mathrm{Ext}}_{\epsilon}$. With respect to the double null coordinates $(u,\tilde{V})$, we view the solution $\big(\overline{g}_{\epsilon},r_{\epsilon},\phi_{\epsilon}\big)$ as the evolution of characteristic data on $C_0^-\cap\mathcal{R}^{\mathrm{Ext}}_{\epsilon}$ and $C_{\epsilon}^+\cap\mathcal{R}^{\mathrm{Ext}}_{\epsilon}$. While the data on $C_0^-\cap\mathcal{R}^{\mathrm{Ext}}_{\epsilon}$ is given by \Cref{region II epsilon part 2 proposition}, we recall that according to \eqref{non collapsing data exterior}, \eqref{relation between lapses on C epsilon}, the data on $C_{\epsilon}^+\cap\mathcal{R}^{\mathrm{Ext}}_{\epsilon}$ is given by:
    \begin{equation}\label{recall perturbed data on C epsilon}
        \phi_{\epsilon}\big(u_{\epsilon},\tilde{V}\big)=(1-\epsilon)\phi\big(u_{\epsilon},V(\tilde{V})\big),\ r_{\epsilon}\big(u_{\epsilon},\tilde{V}\big)=r\big(u_{\epsilon},V(\tilde{V})\big),\ \tilde{\Omega}_{\epsilon}^2(u_{\epsilon},\tilde{V})=|u_{\epsilon}|^{-\epsilon c^2(2-\epsilon)}\overline{\Omega}^2\big(u_{\epsilon},V(\tilde{V})\big).
    \end{equation}
    Using \eqref{bounds for tilde V exterior} and the bounds in \Cref{main proposition exterior region}, we obtain that the characteristic data on $C_{\epsilon}^+\cap\mathcal{R}^{\mathrm{Ext}}_{\epsilon}$ satisfies the estimates in \eqref{phi on C0-}-\eqref{Omega on C0-} for $k=3$, with $\tilde{V}$ instead of $V$ and with $\partial_{\tilde V}r_\epsilon\sim|u_\epsilon|^{c^2+2}.$

    In order to prove that the solution $\big(\overline{g}_{\epsilon},r_{\epsilon},\phi_{\epsilon}\big)$ exists in the region $\mathcal{R}^{\mathrm{Ext}}_{\epsilon},$ it suffices to carry out a similar argument to that in \Cref{main proposition auxiliary exterior region} with $k=2.$ As in \Cref{renormalized scalar field section}, we renormalize the scalar field by subtracting the leading order contribution from the characteristic data on $C_0^-\cap\mathcal{R}^{\mathrm{Ext}}_{\epsilon}:$ 
    \begin{equation}\label{renormalized psi epsilon definition noncollapsing}
        \psi_{\epsilon}(u,\tilde{V})=\phi_{\epsilon}(u,\tilde{V})-\sum_{i=0}^2\frac{\tilde{V}^i}{i!}\partial_{\tilde{V}}^i\phi_{\epsilon}(u,0).
    \end{equation}
    The only difference to \Cref{auxiliary solutions section} is that $\psi_{\epsilon}$ does not vanish on $C_{\epsilon}^+\cap\mathcal{R}^{\mathrm{Ext}}_{\epsilon}$, but instead it satisfies:
    \begin{equation}\label{renormalized psi epsilon on Cepsilon noncollapsing}
        \big|\psi_{\epsilon}\big|\lesssim\tilde{V}^3|u_{\epsilon}|^{3c^2+3},\ \big|\partial_{\tilde{V}}\psi_{\epsilon}(u_{\epsilon},\tilde{V})\big|\lesssim\tilde{V}^2|u_{\epsilon}|^{3c^2+3},\ \big|\partial_{\tilde{V}}^2\psi_{\epsilon}(u_{\epsilon},\tilde{V})\big|\lesssim\tilde{V}|u_{\epsilon}|^{3c^2+3}.
    \end{equation}
    One can simply repeat the bootstrap argument of \Cref{bootstrap exterior section} with $k=2,$ by noticing that \eqref{renormalized psi epsilon on Cepsilon noncollapsing} implies that the new flux terms obtained on $C_{\epsilon}^+\cap\mathcal{R}^{\mathrm{Ext}}_{\epsilon}$ satisfy admissible rates for the argument. Similarly to \Cref{pointwise estimates exterior section}, we obtain that the solution $\big(\overline{g}_{\epsilon},r_{\epsilon},\phi_{\epsilon}\big)$ satisfies $C^2$ estimates with respect to the double null coordinates $(u,\tilde{V}).$ Since the characteristic data on $C_{\epsilon}^+\cap\mathcal{R}^{\mathrm{Ext}}_{\epsilon}$ is in $C^3$, we can further commute by one more $\partial_{\tilde{V}}$ derivative to obtain the following $C^3$ estimates for $0\leq i\leq4,\ 1\leq j\leq 3,$ and $(u,\tilde{V})\in\mathcal{R}^{\mathrm{Ext}}_{\epsilon}:$
    \begin{align}
    r_{\epsilon}&=-\frac{u}{2}+O\big(|u|^{c^2+2}\big),\ \partial_ur_{\epsilon}=-\frac{1}{2}+O\big(|u|^{c^2+1}\big),\ \partial_{\tilde{V}}r_{\epsilon}\sim|u|^{c^2+2},\ |\partial_{\tilde{V}}^ir_{\epsilon}|\lesssim|u|^{i(c^2+1)+1}\label{r exterior epsilon},\\
    \tilde{\Omega}_{\epsilon}^2&\sim|u|^{c^2},\ |\partial_{\tilde{V}}^j\log\tilde{\Omega}_{\epsilon}^2|\lesssim|u|^{j(c^2+1)},\label{Lapse exterior epsilon}\\
    |\partial_{\tilde{V}}^j\phi_{\epsilon}|&\lesssim|u|^{j(c^2+1)},\ |\partial_u\phi_{\epsilon}|\lesssim|u|^{-1}.\label{phi exterior epsilon}
    \end{align}
    As usual, we can rewrite \eqref{r exterior epsilon}-\eqref{phi exterior epsilon} in Bondi coordinates to get that for $1\leq j\leq 3$ and $(u,\tilde{V})\in\mathcal{R}^{\mathrm{Ext}}_{\epsilon}:$
    \begin{align}
    \gamma_{\epsilon}&\sim|u|^{-2},\ |\partial_{r_{\epsilon}}^j\gamma_{\epsilon}|\lesssim|u|^{-2-j},\ |\overline{\gamma}_{\epsilon}|\lesssim1,\ |\partial_{r_{\epsilon}}^j\overline{\gamma}_{\epsilon}|\lesssim|u|^{-j},\\
    |\partial_{r_{\epsilon}}^j\phi_{\epsilon}|&\lesssim|u|^{-j},\ |n\phi_{\epsilon}|\lesssim|u|^{-1},\ |\partial_{r_{\epsilon}}^j n\phi_{\epsilon}|\lesssim|u|^{-1-j},\label{Bondi boundedness noncollapsing exterior}
\end{align}
where all the quantities are evaluated at $\big(u,r_{\epsilon}(u,\tilde{V})\big)$.

The second step of the proof is to establish $C^2$ difference estimates for the solutions. As before, we first derive $C^1$ difference estimates with respect to double null coordinates, then derive the $C^2$ difference estimates with respect to Bondi coordinates. For the purpose of proving double null difference estimates, we identify the coordinates $(u,\tilde{V})$ with the coordinates $(u,V)$ (thus, a common point $(u,V)$ represents $(u,\tilde{V}=V)$ for the perturbed solution). At this point we further decrease $V_0,$ independently of $\epsilon,$ so that $V_0<\tilde{V}_0$ and both solutions are defined in the smaller domain $\mathcal{R}^{\mathrm{Ext}}_{\epsilon}=[u_{\mathrm{in}},u_{\epsilon}]\times[0,V_0].$ Taking this approach in the exterior region is motivated by the difference estimates \eqref{r double null difference on C0-}-\eqref{phi double null difference on C0-} on $C_0^-\cap\mathcal{R}^{\mathrm{Ext}}_{\epsilon}.$

Using a similar bootstrap argument to the one in \Cref{bootstrap exterior difference section}, one can prove the following estimates for any $(u,V)\in\mathcal{R}^{\mathrm{Ext}}_{\epsilon}:$
    \begin{align}
        \int_{0}^V\big|\partial_{\tilde{V}}\phi_{\epsilon}-(1-\epsilon)\partial_V\phi\big|^2(u,V')dV'+\int_u^{u_{\epsilon}}&\int_{0}^V\frac{1}{|u'|}\big|\partial_{\tilde{V}}\phi_{\epsilon}-(1-\epsilon)\partial_V\phi\big|^2(u',V')dV'du'\lesssim\epsilon^2|u|^{2(c^2+1-2\eta)},\label{A1 ext diffference}\\
        \int_u^{u_{\epsilon}}|u'|\cdot\big|\partial_u\phi_{\epsilon}-(1-\epsilon)\partial_u\phi\big|^2(u',V)du'&\lesssim\epsilon^2|u|^{2(2-\alpha-2\eta)},\label{A2 ext diffference}\\
        \big|\tilde{\Omega}^2_{\epsilon}-\overline{\Omega}^2\big|(u,V)&\lesssim\epsilon|u|^{c^2-2\eta},\label{A3 ext diffference}\\
        \big|\partial_{\tilde{V}}r_{\epsilon}-\partial_Vr\big|(u,V)&\lesssim\epsilon|u|^{c^2+2-2\eta}.\label{A4 ext diffference}
    \end{align}
    We notice that the difference quantities do not vanish identically on $C_{\epsilon}^+\cap\mathcal{R}^{\mathrm{Ext}}_{\epsilon}$, but all the quantities are already small on $C_{\epsilon}^+\cap\mathcal{R}^{\mathrm{Ext}}_{\epsilon}$ (in particular, we use the fact that $|u_{\epsilon}|^{\eta}\lesssim\epsilon$). Moreover, we bound the difference quantities on $C_{0}^-\cap\mathcal{R}^{\mathrm{Ext}}_{\epsilon}$ using \eqref{Bondi n phi diff C0-} and \eqref{r double null difference on C0-}-\eqref{phi double null difference on C0-}.

    Using the estimates \eqref{A1 ext diffference}-\eqref{A4 ext diffference}, together with the previously established difference estimates on $C_{0}^-\cap\mathcal{R}^{\mathrm{Ext}}_{\epsilon}$ and $C_{\epsilon}^+\cap\mathcal{R}^{\mathrm{Ext}}_{\epsilon}$, it is straightforward to prove the following $C^1$ estimates for any $(u,V)\in\mathcal{R}^{\mathrm{Ext}}_{\epsilon}:$
    \begin{align}
    |r_{\epsilon}-r|&\lesssim\epsilon|u|^{c^2+2-2\eta},\ |\partial_ur_{\epsilon}-\partial_ur|\lesssim\epsilon\big(|u|^{2-2\eta}+V|u|^{c^2+1-2\eta}\big),\label{C1 diff ext double null 1}\\
    |\partial_u\phi_{\epsilon}-(1-\epsilon)\partial_u\phi|&\lesssim\epsilon|u|^{1-\alpha-2\eta},\ |\partial_{\tilde{V}}\phi_{\epsilon}-(1-\epsilon)\partial_V\phi|\lesssim\epsilon|u|^{c^2+1-2\eta}.\label{C1 diff ext double null 2}
    \end{align}

    Similarly to the proof of \Cref{region II epsilon part 1 proposition}, we can use \eqref{n to double null}-\eqref{dr2 to double null} and the $C^1$ difference estimates \eqref{C1 diff ext double null 1}-\eqref{C1 diff ext double null 2}, to get that the solution satisfies $C^1$ difference estimates with respect to Bondi coordinates. By also using the difference estimates \eqref{Bondi gamma diff C0-}-\eqref{Bondi drn phi diff C0-} on $C_{0}^-\cap\mathcal{R}^{\mathrm{Ext}}_{\epsilon}$ and \eqref{recall perturbed data on C epsilon} on $C_{\epsilon}^+\cap\mathcal{R}^{\mathrm{Ext}}_{\epsilon}$, one can then obtain the following $C^2$ difference estimates with respect to Bondi coordinates, for any $0\leq i\leq2,\ 1\leq j\leq2,$ and $(u,V)\in\mathcal{R}^{\mathrm{Ext}}_{\epsilon}$
    \begin{align}
    \Big|\partial_{r_{\epsilon}}^i\gamma_{\epsilon}\big(u,r_{\epsilon}(u,V)\big)-\partial_r^i\gamma\big(u,r(u,V)\big)\Big|&\lesssim\epsilon|u|^{-2-i-2\eta},\label{Bondi gamma diff exterior}\\
    \Big|\overline{\gamma}_{\epsilon}\big(u,r_{\epsilon}(u,V)\big)-\overline{\gamma}\big(u,r(u,V)\big)\Big|&\lesssim\epsilon\big(|u|^{2-2\eta}+V|u|^{c^2+1-2\eta}\big),\label{Bondi gamma bar diff exterior}\\
    \Big|\partial_{r_{\epsilon}}^j\overline{\gamma}_{\epsilon}\big(u,r_{\epsilon}(u,V)\big)-\partial_r^j\overline{\gamma}\big(u,r(u,V)\big)\Big|&\lesssim\epsilon|u|^{-j-2\eta},\label{Bondi dr gamma bar diff exterior}\\
    \Big|\partial_{r_{\epsilon}}^j\phi_{\epsilon}\big(u,r_{\epsilon}(u,V)\big)-(1-\epsilon)\partial_r^j\phi\big(u,r(u,V)\big)\Big|&\lesssim\epsilon|u|^{-j-2\eta},\label{Bondi dr phi diff exterior}\\
    \Big|n\phi_{\epsilon}\big(u,r_{\epsilon}(u,V)\big)-(1-\epsilon)n\phi\big(u,r(u,V)\big)\Big|&\lesssim\epsilon|u|^{1-\alpha-2\eta},\label{Bondi n phi diff exterior}\\
    \Big|\partial_{r_{\epsilon}}n\phi_{\epsilon}\big(u,r_{\epsilon}(u,V)\big)-(1-\epsilon)\partial_r n\phi\big(u,r(u,V)\big)\Big|&\lesssim\epsilon|u|^{-2-2\eta}.\label{Bondi drn phi diff exterior}
    \end{align}

    Finally, one can use a similar argument as above (see for example the proof of \Cref{region II epsilon part 1 proposition}) to show that the characteristic data induced by $\big(\overline{g}_{\epsilon},r_{\epsilon},\phi_{\epsilon}\big)$ on $C_{\mathrm{in}}^+\cap\mathcal{R}^{\mathrm{Ext}}_{\epsilon}$ converges to the characteristic data induced by $\big(\overline{g},r,\phi\big)$. More precisely, one can show that there exists a constant $C(n,|\Lambda|,|u_{\mathrm{in}}|)>0,$ such that for any $(u_{\mathrm{in}},r)\in\mathcal{R}^{\mathrm{Ext}}_{\epsilon}$ and $0\leq i\leq2:$
    \begin{equation}\label{C_in ext difference}
        \left|\partial_{r_{\epsilon}}^i\phi_{\epsilon}(u_{\mathrm{in}},r)-\partial_r^i\phi(u_{\mathrm{in}},r)\right|\leq C(n,|\Lambda|,|u_{\mathrm{in}}|)\epsilon,
    \end{equation}
    which completes the proof of the result.
\end{proof}

\section{Proof of \Cref{main theorem}}\label{main theorem section}
\begin{proof}[Proof of \Cref{main theorem}]
    We explain how to combine the results established in the paper and complete the proof of our main result. Firstly, we establish the existence of a family of locally naked singularity solutions $\big(g^n_0,\phi^n_0\big).$ For any parameter $c^2\in[3/4,1),$ we consider the solution constructed in \Cref{main proposition region I} in the region near the center $\mathcal{R}^I$ defined in \eqref{definition of RI}, for $|u_{\mathrm{in}}|$ sufficiently small in terms of $c$ and $|\Lambda|.$  According to \Cref{main proposition region II}, for $c$ satisfying \eqref{definition of c} with $n\geq4$, the solution exists in the region $\mathcal{R}^{II}$ near the cone and can be extended as a $C^3$ solution to the cone $C_0^-$. As explained in \Cref{exterior region section}, we apply \Cref{main proposition exterior region}, so we can extend the solution to the exterior region $\mathcal{R}_{\mathrm{Ext}}$ as a locally naked singularity spacetime, where $\mathcal{R}_{\mathrm{Ext}}$ is defined in \eqref{def of R ext} for $V_0, |u_{\mathrm{in}}|>0$ sufficiently small in terms of $n$ and $|\Lambda|.$ We obtain the desired $1$-parameter family of induced $C^3$ characteristic data on the initial outgoing cone $C^+_{\mathrm{in}}=\{u=u_{\mathrm{in}},\ 0\leq r\leq r_{\mathrm{in}}\},$ where $|u_{\mathrm{in}}|, r_{\mathrm{in}}=r(u_{\mathrm{in}},V_0)$ are sufficiently small in terms of $n$ and $|\Lambda|.$ In particular, we note that for $n=4$ our solutions are approximated by the numerical solutions in \cite{Pretorius,jalmuzna}, which agree at leading order on $\Gamma$ with the data that we prescribed in \Cref{main proposition region I} for $c^2=7/8.$

    As explained in the introduction, \Cref{WCC theorem} in \cite{WCC2} established weak cosmic censorship and showed the instability of locally naked singularities to the formation of a spacelike-only singularity. For each $n\geq4,$ this gives the existence of a 1-parameter family of solutions $\big(g^n_{\lambda},\phi^n_{\lambda}\big)$ with $\lambda>0,$ which contain trapped surfaces arbitrarily close to $b_{\Gamma}$ and terminate at a spacelike-only singularity, as required in \Cref{main theorem}.

    Finally, in \Cref{instability to non-collapse section} we establish the instability of the locally naked singularity solutions $\big(g^n_0,\phi^n_0\big)$ to non-collapse. More precisely, we take $\lambda=-\epsilon<0$ for the solutions constructed in \Cref{future non collapsing proposition} and \Cref{main noncollapsing proposition}. Thus, for each $n\geq4,$ we obtain a 1-parameter family of solutions $\big(g^n_{\lambda},\phi^n_{\lambda}\big)$ with $\lambda<0,$ which do not form singularities, as required in \Cref{main theorem}. 
\end{proof}

\bibliographystyle{amsalpha}
\bibliography{references}

@article {ChrBH,
    AUTHOR = {Christodoulou, D.},
     TITLE = {The formation of black holes and singularities in spherically
              symmetric gravitational collapse},
   JOURNAL = {Comm. Pure Appl. Math.},
  FJOURNAL = {Communications on Pure and Applied Mathematics},
    VOLUME = {44},
      YEAR = {1991},
    NUMBER = {3},
     PAGES = {339--373},
       DOI = {10.1002/cpa.3160440305},
       URL = {https://doi.org/10.1002/cpa.3160440305},
}

@article {Dafermos_extension,
    AUTHOR = {Dafermos, M.},
     TITLE = {On naked singularities and the collapse of self-gravitating
              {H}iggs fields},
   JOURNAL = {Adv. Theor. Math. Phys.},
  FJOURNAL = {Advances in Theoretical and Mathematical Physics},
    VOLUME = {9},
      YEAR = {2005},
    NUMBER = {4},
     PAGES = {575--591},
      ISSN = {1095-0761,1095-0753},
       DOI = {10.4310/atmp.2005.v9.n4.a3},
}

@article {Dafermos_trapped,
    AUTHOR = {Dafermos, M.},
     TITLE = {Spherically symmetric spacetimes with a trapped surface},
   JOURNAL = {Classical Quantum Gravity},
  FJOURNAL = {Classical and Quantum Gravity},
    VOLUME = {22},
      YEAR = {2005},
    NUMBER = {11},
     PAGES = {2221--2232},
      ISSN = {0264-9381,1361-6382},
       DOI = {10.1088/0264-9381/22/11/019},
}

@article {kommemi,
    AUTHOR = {Kommemi, J.},
     TITLE = {The global structure of spherically symmetric charged scalar
              field spacetimes},
   JOURNAL = {Comm. Math. Phys.},
  FJOURNAL = {Communications in Mathematical Physics},
    VOLUME = {323},
      YEAR = {2013},
    NUMBER = {1},
     PAGES = {35--106},
      ISSN = {0010-3616,1432-0916},
       DOI = {10.1007/s00220-013-1759-1},
}

@article{Cho93,
  title = {Universality and scaling in gravitational collapse of a massless scalar field},
  author = {Choptuik, M.},
  journal = {Phys. Rev. Lett.},
  volume = {70},
  issue = {1},
  pages = {9--12},
  numpages = {0},
  year = {1993},
  month = {1},
  publisher = {American Physical Society},
  doi = {10.1103/PhysRevLett.70.9},
  url = {https://link.aps.org/doi/10.1103/PhysRevLett.70.9}
}

@article {RSR23,
    AUTHOR = {Rodnianski, I. and Shlapentokh-Rothman, Y.},
     TITLE = {Naked singularities for the {E}instein vacuum equations: the
              exterior solution},
   JOURNAL = {Ann. of Math. (2)},
  FJOURNAL = {Annals of Mathematics. Second Series},
    VOLUME = {198},
      YEAR = {2023},
    NUMBER = {1},
     PAGES = {231--391},
       DOI = {10.4007/annals.2023.198.1.3},
       URL = {https://doi.org/10.4007/annals.2023.198.1.3},
}

@article{SR22,
      title={Naked Singularities for the {E}instein Vacuum Equations: The Interior Solution}, 
      author={Y. Shlapentokh-Rothman},
      year={2022},
      journal = {arXiv e-prints},
      pages = {\href{https://arxiv.org/abs/2204.09891}{arxiv:2204.09891}}, 
}

@article{AKU26,
      title={The moduli space of dynamical spherically symmetric black hole spacetimes and the extremal threshold}, 
      author={Y. Angelopoulos and C. Kehle and R. Unger},
      year={2026},
      journal = {arXiv e-prints},
      pages = {\href{https://arxiv.org/abs/2603.10378}{arxiv:2603.10378}}, 
}

@article{Pretorius,
  title = {Gravitational collapse in 2+1 dimensional {A}d{S} spacetime},
  author = {Pretorius, F. and Choptuik, M.},
  journal = {Phys. Rev. D},
  volume = {62},
  issue = {12},
  numpages = {15},
  year = {2000},
  month = {Nov},
  publisher = {American Physical Society},
  doi = {10.1103/PhysRevD.62.124012},
  url = {https://link.aps.org/doi/10.1103/PhysRevD.62.124012}
}

@article{Garfinkle,
  title = {Exact solution for (2+1)-dimensional critical collapse},
  author = {Garfinkle, D.},
  journal = {Phys. Rev. D},
  volume = {63},
  issue = {4},
  numpages = {5},
  year = {2001},
  month = {Jan},
  publisher = {American Physical Society},
  doi = {10.1103/PhysRevD.63.044007},
  url = {https://link.aps.org/doi/10.1103/PhysRevD.63.044007}
}

@article{jalmuzna,
  title = {Scalar field critical collapse in $2+1$ dimensions},
  author = {Jałmużna, J. and Gundlach, C. and Chmaj, T.},
  journal = {Phys. Rev. D},
  volume = {92},
  issue = {12},
  numpages = {27},
  year = {2015},
  month = {Dec},
  publisher = {American Physical Society},
  doi = {10.1103/PhysRevD.92.124044},
  url = {https://link.aps.org/doi/10.1103/PhysRevD.92.124044}
}

@article{BTZsurvey,
doi = {10.1088/0264-9381/12/12/005},
url = {https://doi.org/10.1088/0264-9381/12/12/005},
year = {1995},
month = {dec},
publisher = {},
volume = {12},
number = {12},
pages = {2853},
author = {Carlip, S.},
title = {The (2 + 1)-dimensional black hole},
journal = {Classical and Quantum Gravity}
}

@article {C94,
    AUTHOR = {Christodoulou, D.},
     TITLE = {Examples of naked singularity formation in the gravitational
              collapse of a scalar field},
   JOURNAL = {Ann. of Math. (2)},
  FJOURNAL = {Annals of Mathematics. Second Series},
    VOLUME = {140},
      YEAR = {1994},
    NUMBER = {3},
     PAGES = {607--653},
       DOI = {10.2307/2118619},
       URL = {https://doi.org/10.2307/2118619},
}

@article {BV,
    AUTHOR = {Christodoulou, D.},
     TITLE = {Bounded variation solutions of the spherically symmetric
              {E}instein-scalar field equations},
   JOURNAL = {Comm. Pure Appl. Math.},
  FJOURNAL = {Communications on Pure and Applied Mathematics},
    VOLUME = {46},
      YEAR = {1993},
    NUMBER = {8},
     PAGES = {1131--1220},
       URL = {https://doi.org/10.1002/cpa.3160460803},
}

@article {ChrWCC,
    AUTHOR = {Christodoulou, D.},
     TITLE = {The instability of naked singularities in the gravitational
              collapse of a scalar field},
   JOURNAL = {Ann. of Math. (2)},
  FJOURNAL = {Annals of Mathematics. Second Series},
    VOLUME = {149},
      YEAR = {1999},
    NUMBER = {1},
     PAGES = {183--217},
       DOI = {10.2307/121023},
       URL = {https://doi.org/10.2307/121023},
}

@article {dust,
    AUTHOR = {Christodoulou, D.},
     TITLE = {Violation of cosmic censorship in the gravitational collapse
              of a dust cloud},
   JOURNAL = {Comm. Math. Phys.},
  FJOURNAL = {Communications in Mathematical Physics},
    VOLUME = {93},
      YEAR = {1984},
    NUMBER = {2},
     PAGES = {171--195},
      ISSN = {0010-3616,1432-0916},
       URL = {http://projecteuclid.org/euclid.cmp/1103941053},
}

@article {HP,
    AUTHOR = {Cicortas, S.},
     TITLE = {Extensions of {L}orentzian {H}awking-{P}age solutions with
              null singularities, spacelike singularities, and {C}auchy
              horizons of {T}aub-{NUT} type},
   JOURNAL = {Ann. Henri Poincar\'e},
  FJOURNAL = {Annales Henri Poincar\'e. A Journal of Theoretical and
              Mathematical Physics},
    VOLUME = {26},
      YEAR = {2025},
    NUMBER = {11},
     PAGES = {3907--3961},
      ISSN = {1424-0637,1424-0661},
   MRCLASS = {83C75 (35A21 53C50)},
  MRNUMBER = {4970218},
       DOI = {10.1007/s00023-024-01507-1},
       URL = {https://doi.org/10.1007/s00023-024-01507-1},
}

@article {CKdss,
    AUTHOR = {Cicortas, S. and Kehle, C.},
     TITLE = {Discretely self-similar exterior-naked singularities for the {E}instein-scalar field system},
   JOURNAL = {Arch. Rational Mech. Anal.},
  FJOURNAL = {Archive for Rational Mechanics and Analysis},
    VOLUME = {250},
      YEAR = {2026},
    NUMBER = {37},
       DOI = {10.1007/s00205-026-02194-4},
}

@article{WCC2,
      title={Weak cosmic censorship for the circularly symmetric {E}instein-scalar field system in $2+1$ dimensions}, 
      author={S. Cicortas},
      year={2026},
      journal = {arXiv e-prints},
       pages = {\href{https://arxiv.org/abs/2605.19143}{arxiv:2605.19143}}, 
}

@article{kehle2024extremalblackholeformation,
      title={Extremal black hole formation as a critical phenomenon}, 
      author={C. Kehle and R. Unger},
      year={2024},
      journal = {arXiv e-prints},
      pages = {\href{https://arxiv.org/abs/2402.10190}{arxiv:2402.10190}},
}

@article{li2025interiorinstabilitynakedsingularities,
      title={Interior instability of naked singularities of a scalar field}, 
      author={J. Li},
      year={2025},
      journal = {arXiv e-prints},
      pages = {\href{https://arxiv.org/abs/2508.07655}{arxiv:2508.07655}},
}

@article{Gundlach2007,
      title={Critical Phenomena in Gravitational Collapse}, 
      author={Gundlach, C. and Hilditch, D. and Martín-García, J.},
      year={2025},
      journal = {arXiv e-prints},
      pages = {\href{https://arxiv.org/abs/2507.07636}{arxiv:2507.07636}}, 
}

@article {euler,
    AUTHOR = {Guo, Y. and Hadzic, M. and Jang, J.},
     TITLE = {Naked singularities in the {E}instein-{E}uler system},
   JOURNAL = {Ann. PDE},
  FJOURNAL = {Annals of PDE. Journal Dedicated to the Analysis of Problems
              from Physical Sciences},
    VOLUME = {9},
      YEAR = {2023},
    NUMBER = {1},
     PAGES = {Paper No. 4, 182},
      ISSN = {2524-5317,2199-2576},
       DOI = {10.1007/s40818-022-00144-3},
}

@phdthesis{Chr71,
author={Christodoulou, D.},
year={1971},
title={Investigations in gravitational collapse and the physics of black holes},
school={Princeton University},
}

@article {Singh1,
    AUTHOR = {Singh, J.},
     TITLE = {A construction of approximately self-similar naked
              singularities for the spherically symmetric {E}instein-scalar
              field system},
   JOURNAL = {Ann. Henri Poincar\'e},
  FJOURNAL = {Annales Henri Poincar\'e. A Journal of Theoretical and
              Mathematical Physics},
    VOLUME = {26},
      YEAR = {2025},
    NUMBER = {7},
     PAGES = {2355--2465},
      ISSN = {1424-0637,1424-0661},
       DOI = {10.1007/s00023-024-01489-0},
       URL = {https://doi.org/10.1007/s00023-024-01489-0},
}

@article{Zheng,
      title={Nonlinear stability of continuously self-similar naked singularities for the {E}instein-scalar field equations {I}: main results}, 
      author={W. Zheng},
      year={2026},
      journal = {arXiv e-prints},
       pages = {\href{https://arxiv.org/abs/2605.16235}{arxiv:2605.16235}}, 
}

@article{Zheng2,
      title={Nonlinear stability of continuously self-similar naked singularities for the {E}instein-scalar field equations {II}: linearized stability}, 
      author={J. Singh and W. Zheng},
      year={2026},
      journal = {arXiv e-prints},
       pages = {\href{https://arxiv.org/abs/2605.16095}{arxiv:2605.16095}}, 
}

@article {LiuLi,
    AUTHOR = {Li, J. and Liu, J.},
     TITLE = {A robust proof of the instability of naked singularities of a
              scalar field in spherical symmetry},
   JOURNAL = {Comm. Math. Phys.},
  FJOURNAL = {Communications in Mathematical Physics},
    VOLUME = {363},
      YEAR = {2018},
    NUMBER = {2},
     PAGES = {561--578},
      ISSN = {0010-3616,1432-0916},
       DOI = {10.1007/s00220-018-3157-1},
       URL = {https://doi.org/10.1007/s00220-018-3157-1},
}

@article {LiuLi2,
    AUTHOR = {Li, J. and Liu, J.},
     TITLE = {Instability of spherical naked singularities of a scalar field
              under gravitational perturbations},
   JOURNAL = {J. Differential Geom.},
  FJOURNAL = {Journal of Differential Geometry},
    VOLUME = {120},
      YEAR = {2022},
    NUMBER = {1},
     PAGES = {97--197},
      ISSN = {0022-040X,1945-743X},
       DOI = {10.4310/jdg/1641413698},
       URL = {https://doi.org/10.4310/jdg/1641413698},
}

@article {An,
    AUTHOR = {An, X.},
     TITLE = {Naked singularity censoring with anisotropic apparent horizon},
   JOURNAL = {Ann. of Math. (2)},
  FJOURNAL = {Annals of Mathematics. Second Series},
    VOLUME = {201},
      YEAR = {2025},
    NUMBER = {3},
     PAGES = {775--908},
      ISSN = {0003-486X,1939-8980},
       DOI = {10.4007/annals.2025.201.3.3},
       URL = {https://doi.org/10.4007/annals.2025.201.3.3},
}

@article{Weinst,
    author = {Weinstein, M.I.},
    title = {Schrödinger equations and sharp interpolation estimates},
    journal = {Comm. Math. Phys.},
    year = {1983},
    volume = {87},
    pages = {567-576}
}

@article{NakanishiSchlag2011,
  author    = {Nakanishi, K. and Schlag, W.},
  title     = {Global dynamics above the ground state energy for the focusing nonlinear {Klein--Gordon} equation},
  journal   = {Journal of Differential Equations},
  volume    = {250},
  number    = {5},
  pages     = {2299-2333},
  year      = {2011}
}

@article{MerleRaphaelSzeftel2013,
  author  = {Merle, F. and Rapha{\"e}l, P. and Szeftel, J.},
  title   = {The instability of {B}ourgain--{W}ang solutions for the {$L^2$} critical {NLS}},
  journal = {American Journal of Mathematics},
  year    = {2013},
  volume  = {135},
  number  = {4},
  pages   = {967--1017},
  doi     = {10.1353/ajm.2013.0033},
  eprint  = {1010.5168},
  archivePrefix = {arXiv},
  primaryClass  = {math.AP}
}

@article{RaphaelRodnianski2012,
  author    = {Rapha{\"e}l, P. and Rodnianski, I.},
  title     = {Stable blow up dynamics for the critical co-rotational wave maps and equivariant {Y}ang-{M}ills problems},
  journal   = {Publications Math{\'e}matiques de l'IH{\'E}S},
  volume    = {115},
  year      = {2012},
  pages     = {1--122},
  doi       = {10.1007/s10240-011-0037-z},
  url       = {https://doi.org/10.1007/s10240-011-0037-z}
}

@article{LukOhdisp,
    AUTHOR = {Luk, J. and Oh, S.-J.},
     TITLE = {Quantitative decay rates for dispersive solutions to the
              {E}instein-scalar field system in spherical symmetry},
   JOURNAL = {Anal. PDE},
  FJOURNAL = {Analysis \& PDE},
    VOLUME = {8},
      YEAR = {2015},
    NUMBER = {7},
     PAGES = {1603--1674},
      ISSN = {2157-5045,1948-206X},
   MRCLASS = {35Q76 (35B40 35B44 35P25 35R01)},
  MRNUMBER = {3399133},
       DOI = {10.2140/apde.2015.8.1603},
       URL = {https://doi.org/10.2140/apde.2015.8.1603},
}

@article {LukOhYangdisp,
    AUTHOR = {Luk, J. and Oh, S.-J. and Yang, S.},
     TITLE = {Solutions to the {E}instein-scalar-field system in spherical
              symmetry with large bounded variation norms},
   JOURNAL = {Ann. PDE},
  FJOURNAL = {Annals of PDE. Journal Dedicated to the Analysis of Problems
              from Physical Sciences},
    VOLUME = {4},
      YEAR = {2018},
    NUMBER = {1},
     PAGES = {Paper No. 3, 59},
      ISSN = {2524-5317,2199-2576},
   MRCLASS = {35Q75 (35Q76)},
  MRNUMBER = {3736754},
       DOI = {10.1007/s40818-017-0038-4},
       URL = {https://doi.org/10.1007/s40818-017-0038-4},
}

@article {LukOhstab,
    AUTHOR = {Luk, J. and Oh, S.-J.},
     TITLE = {Global nonlinear stability of large dispersive solutions to
              the {E}instein equations},
   JOURNAL = {Ann. Henri Poincar\'e},
  FJOURNAL = {Annales Henri Poincar\'e. A Journal of Theoretical and
              Mathematical Physics},
    VOLUME = {23},
      YEAR = {2022},
    NUMBER = {7},
     PAGES = {2391--2521},
      ISSN = {1424-0637,1424-0661},
   MRCLASS = {35Q76 (83C05)},
  MRNUMBER = {4439921},
       DOI = {10.1007/s00023-021-01148-8},
       URL = {https://doi.org/10.1007/s00023-021-01148-8},
}

@article{Merle1993,
  author  = {Merle, F.},
  title   = {Determination of blow-up solutions with minimal mass for nonlinear {S}chr{\"o}dinger equations with critical power},
  journal = {Duke Mathematical Journal},
  year    = {1993},
  volume  = {69},
  number  = {2},
  pages   = {427--454},
  doi     = {10.1215/S0012-7094-93-06919-0},
  url     = {https://doi.org}
}

@article{PayneSattinger1975,
  author    = {Payne, L. E. and Sattinger, D. H.},
  title     = {Saddle points and instability of nonlinear hyperbolic equations},
  journal   = {Israel Journal of Mathematics},
  year      = {1975},
  volume    = {22},
  number    = {3--4},
  pages     = {273--303},
  doi       = {10.1007/BF02761595},
  issn      = {0021-2172}
}

@article{GrillakisShatahStrauss1987,
  author  = {Grillakis, M. and Shatah, J. and Strauss, W.},
  title   = {Stability theory of solitary waves in the presence of symmetry, {I}},
  journal = {Journal of Functional Analysis},
  volume  = {74},
  number  = {1},
  pages   = {160--197},
  year    = {1987},
  doi     = {10.1016/0022-1236(87)90044-9}
}

@article{GrillakisShatahStrauss1990,
  author  = {Grillakis, M. and Shatah, J. and Strauss, W.},
  title   = {Stability theory of solitary waves in the presence of symmetry, {II}},
  journal = {Journal of Functional Analysis},
  volume  = {94},
  number  = {2},
  pages   = {308--348},
  year    = {1990},
  doi     = {10.1016/0022-1236(90)90016-E}
}

@article{MerleRaphael2005Annals,
  author  = {Merle, F. and Rapha{\"e}l, P.},
  title   = {The blow-up dynamic and upper bound on the blow-up rate for critical nonlinear {S}chr{\"o}dinger equation},
  journal = {Annals of Mathematics},
  volume  = {161},
  number  = {1},
  pages   = {157--222},
  year    = {2005},
  doi     = {10.4007/annals.2005.161.157}
}

@article{KriegerSchlagTataru2009,
  author  = {Krieger, J. and Schlag, W. and Tataru, D.},
  title   = {Slow blow-up solutions for the {$H^1(\mathbb{R}^3)$} critical focusing semilinear wave equation},
  journal = {Duke Mathematical Journal},
  volume  = {147},
  number  = {1},
  pages   = {1--53},
  year    = {2009},
  doi     = {10.1215/00127094-2009-005}
}

@article{BourgainWang1997,
  author    = {Bourgain, J. and Wang, W.-M.},
  title     = {Construction of blowup solutions for the nonlinear {Schr{\"o}dinger} equation with critical nonlinearity},
  journal   = {Annali della Scuola Normale Superiore di Pisa - Classe di Scienze},
  series    = {4},
  volume    = {25},
  number    = {1--2},
  pages     = {197--215},
  year      = {1997},
  issn      = {0391-173X},
  url       = {http://numdam.org}
}

@article{Banados:1992wn,
  author         = "Ba{\~n}ados, M. and Teitelboim, C. and Zanelli, J.",
  title          = "{The Black hole in three-dimensional space-time}",
  journal        = "Phys. Rev. Lett.",
  volume         = "69",
  pages          = "1849--1851",
  doi            = "10.1103/PhysRevLett.69.1849",
  year           = "1992"
  }

\end{document}